\documentclass[onecolumn,sort&compress,numbers]{els-mrw} 

\usepackage{graphicx} 
\usepackage{amsmath,amssymb,amsfonts,amsthm,makeidx,graphicx}
\usepackage{txfonts}
\usepackage{helvet}
\usepackage{subcaption}
\usepackage{placeins}
\usepackage{slashed}
\usepackage{bbold}
\usepackage[hidelinks]{hyperref}
\usepackage{float}
\usepackage{array}    
\usepackage{booktabs} 

\usepackage{color}
\usepackage{braket}
\usepackage{xcolor}
\usepackage{mathrsfs}

\newcommand{\cE}{\mathcal{E}}

\def\beq{\begin{equation}}
\def\eeq{\end{equation}}
\newcommand{\bea}{\begin{eqnarray}}
\newcommand{\eea}{\end{eqnarray}}

\DeclareRobustCommand{\Sec}[1]{Sec.~\ref{#1}}

\DeclareRobustCommand{\Fig}[1]{Fig.~\ref{#1}}

\newcommand{\fd}[2]{\parbox{#1}{\includegraphics[width=#1]{#2}}}

\newcommand{\nn}{\nonumber}

\newcommand{\img}{{\rm i}}
\newcommand{\df}{\mathrm{d}}

\newcommand{\gcusp}{\Gamma^{\mathrm{cusp}}}

\newcommand{\rd}{\mathrm{d}}

\definecolor{darkred}{rgb}{0.7,0.0,0.0}
\definecolor{darkblue}{rgb}{0.0,0.0,0.9}
\definecolor{darkgreen}{rgb}{0.0,0.5,0.0}
\definecolor{brown}{rgb}{0.0,0.0,0.0}

\newcommand{\blue}{\color{darkblue}}
\newcommand{\green}{\color{darkgreen}}

\def\ib{{\; \bar\imath}}

\newcommand{\panel}[2]{\vbox to #1{\vfill\hbox to \linewidth{\hfil\includegraphics[width=\linewidth,height=#1,keepaspectratio]{#2}\hfil}\vfill}}
\newcommand{\pairfig}[3]{\begin{minipage}[c]{0.48\linewidth}\centering\includegraphics[width=\linewidth,height=#1,keepaspectratio]{#2}\end{minipage}\hfill\begin{minipage}[c]{0.48\linewidth}\centering\includegraphics[width=\linewidth,height=#1,keepaspectratio]{#3}\end{minipage}}


\makeatletter\def\articlecopyright{\textcopyright\ 2026 Elsevier Ltd. All rights reserved.}\makeatother
\begin{document}

\chapter[Imaging Confinement, Matter, and Spin: A Review of Applications of Energy Correlators in Nuclear Physics]{Imaging Confinement, Matter, and Spin:\\A Review of Applications of Energy Correlators in Nuclear Physics}
\makeatletter\gdef\@authfoot{}\makeatother
\author[1,2]{Xiaohui Liu}, 
\author[3]{Ian Moult}, 
\author[4,5,2]{Hua Xing Zhu}
\address[1]{School of Physics and Astronomy, Beijing Normal University, and Key Laboratory of Multiscale Spin Physics (Beijing Normal University), Ministry of Education, Beijing 100875, China,}
\address[2]{Southern Center for Nuclear Science Theory (SCNT), Institute of Modern Physics, Chinese Academy of Science, Huizhou 516000, China,}
\address[3]{Department of Physics, Yale University, New Haven, CT 06511, USA,}
\address[4]{School of Physics, Peking University, Beijing 100871, China,}
\address[5]{Center for High Energy Physics, Peking University, Beijing 100871, China.}

\maketitle

\begin{abstract}[Abstract]
Our understanding of nuclear physics in terrestrial laboratories is derived from scattering experiments.
High-energy probes enable detailed studies of the microscopic structure of hot and cold nuclear matter. 
Within the modern theory of Quantum Chromodynamics (QCD), they also provide access to the dynamics of quarks and gluons, and the evolution of spin and charge in the hadronization process.
The details of these microscopic interactions are imprinted in patterns in asymptotic detectors, and must be decoded to extract information about the underlying theory. 
Over the past few years, energy correlators have been used with renewed vigor to link the patterns of energy flux seen at colliders directly to the underlying dynamics of QCD.
While the resurgence of interest in these observables was originally motivated by their connection to conformal field theory, they have since found numerous applications in the study of nuclear physics.
In particular, they enable a direct imaging of the dynamics of QCD as a function of scale, and their tensorial nature allows new probes of spin physics.
Combined with their exceptional theoretical control, this opens up many new opportunities in nuclear physics at colliders.
This review surveys this emerging field for an audience of nuclear theorists and experimentalists.
We outline the opportunities that energy correlators provide in current and future experiments, emphasizing confinement, hot and cold nuclear matter, hadron structure, spin physics, saturation, heavy-flavor hadrons, and few-neutron systems, and we introduce the underlying theory in a way that bridges the language of the nuclear physics and formal communities.
We hope that this review provides a roadmap for future energy correlator measurements in nuclear physics.

\end{abstract}


\section{Introduction}

%
\begin{figure}[tp]
\centering
\pairfig{4.6cm}{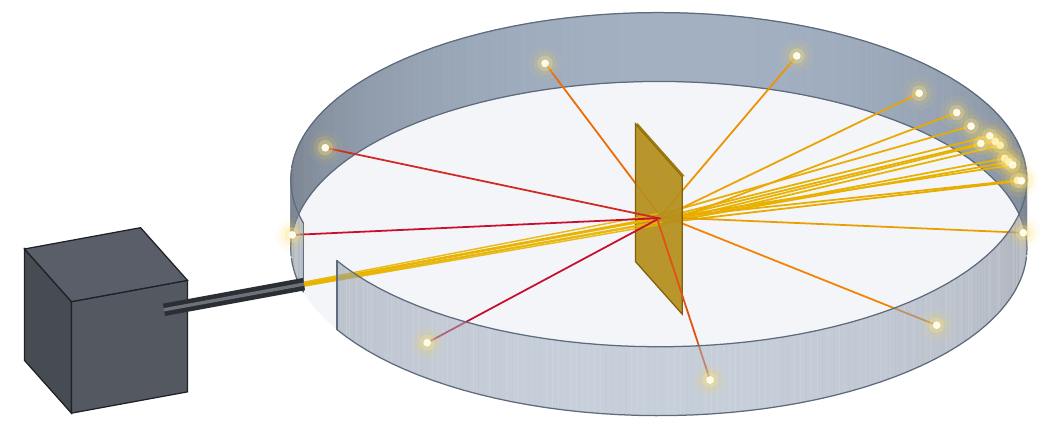}{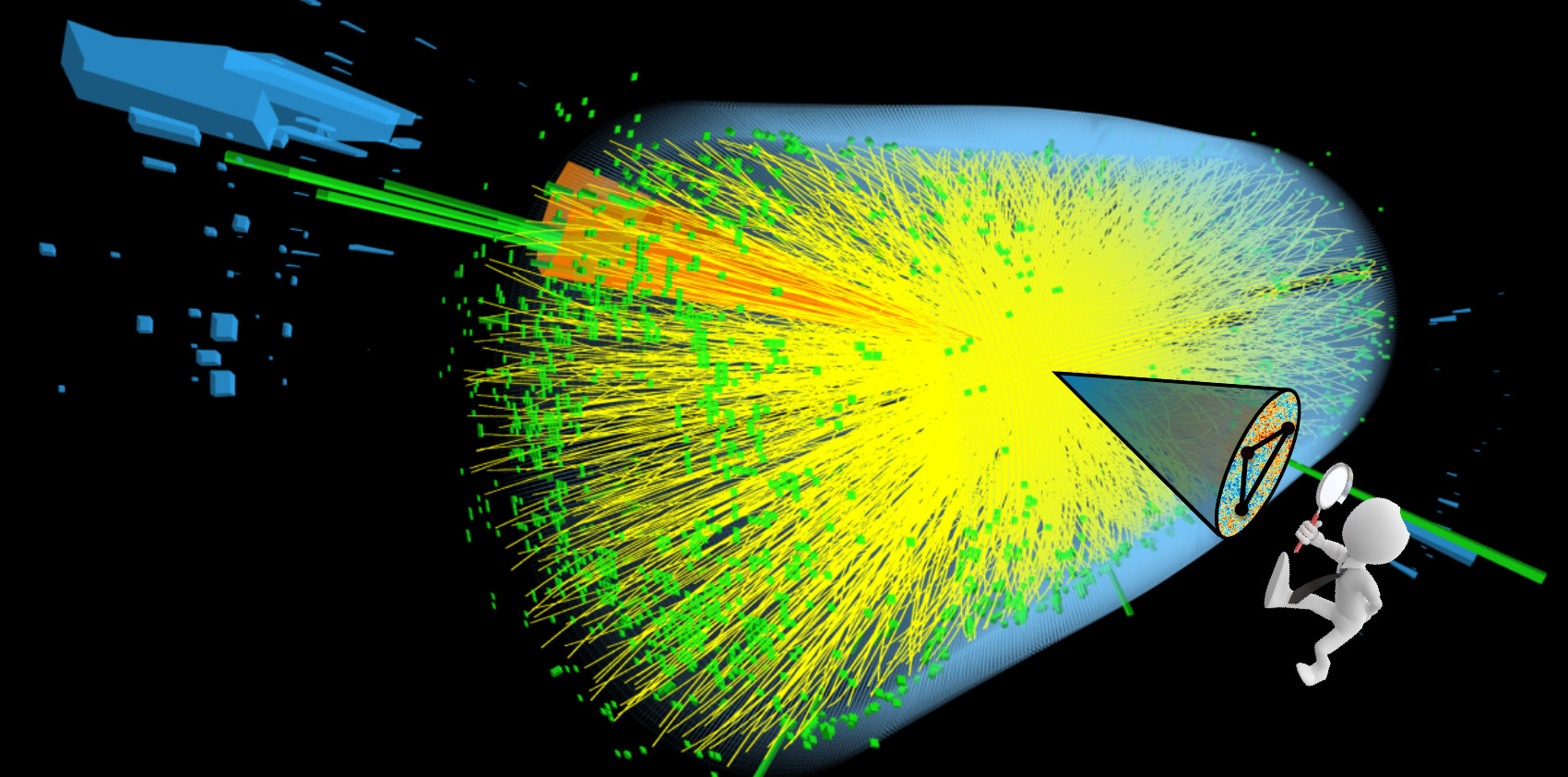}
\caption{The Rutherford experiment measured the one-point correlator, providing our original understanding of the structure of nuclear matter. Modern experiments enable the measurement of multi-point correlations in energy flux, for a wide variety of probes and targets.} 
    \label{fig:rutherford_fig}
\end{figure}

Since the pioneering Rutherford experiments illustrated in \Fig{fig:rutherford_fig}, the study of nuclear physics in terrestrial laboratories has centered on scattering experiments. With the development of modern collider experiments, the original Rutherford experiment has been vastly generalized, enabling collisions of a wide variety of beams and targets at tremendous energies. These experiments enable us to probe the internal structure of nuclei, create new phases of matter such as the quark-gluon plasma, and image the dynamics of the microscopic quarks and gluons of Quantum Chromodynamics (QCD), amongst many other applications. 

Our ability to derive the theoretical consequences of collider experiments relies on our ability to relate properties of the collision debris to the properties of the underlying microscopic collision. How well this can be achieved depends strongly on the complexity of the debris (multiplicity of particles), and the subtlety of the underlying effect.  At low multiplicities one can study the scattering angles of individual particles, which is described by the S-matrix, providing a direct connection to the underlying field theory. Due to the uncertainty principle, resolving shorter distances requires higher energies, resulting in collisions dominated by the production of enormous numbers of particles. An example from a collision of heavy nuclei is shown in \Fig{fig:rutherford_fig}.  This has forced a shift in how we analyze collider data, and how we relate experimental observables to properties of quantum field theory.

Inspired by the cosmic microwave background (CMB), which carries an imprint of the microscopic physics of the early universe, in high-multiplicity collisions we can go beyond an S-matrix description and instead focus on \emph{correlations} in fluxes (such as energy). In this context, the original Rutherford experiment can be viewed as the measurement of a one-point correlation function (strictly, of the flux of particle number rather than of energy). This perspective was originally advocated by Basham, Brown, Ellis, and Love to characterize energy patterns in electron-positron annihilation~\cite{Basham:1977iq,Basham:1978bw}, and the resulting observables are referred to as energy correlators. We define them more precisely in \Sec{standard-eec-definitions-kinematics-and-regime-structure}; in brief, they are statistical correlations of energy, $\langle \cE(\hat n_1) \cE(\hat n_2)  \cdots \cE(\hat n_k) \rangle$, computed as a function of angles on the celestial sphere, in close analogy with correlations of temperature fluctuations in the CMB. From a practical perspective, the beauty of energy correlator observables, much like correlation functions in general, is that they probe the underlying physics at a particular scale, in this case an angular scale. This is particularly convenient in a complicated multi-scale theory like QCD, as they allow one to isolate experimentally the dynamics at a particular scale. The angular information also captures the effects of spin.

The surprise, perhaps, is that energy correlators are not only an efficient way of analyzing collider data, but also provide an immediate and deep connection between experimentally measurable observables and the underlying quantum field theory. This connection exists because the ``energy flow operator" appearing in the definition of the energy correlator can be directly expressed in terms of an integral of the stress tensor
\cite{Korchemsky:1997sy}
\begin{equation}
\label{eq:EEC_detector}
\mathcal{E}(\hat n)
=
\int_{0}^{\infty} dt\,\lim_{r\to\infty} r^{2} n^{i}T^{0i}(t,r\hat n)=\fd{3cm}{figure/ANE_operator}\,.
\end{equation}
In the diagram on the right, the energy flow operator is depicted as an integral over future null infinity, which detects an excitation (shown in red).
This ``energy flow operator" appears in numerous areas of quantum field theory, ranging from constraints on renormalization group flows to entanglement entropy. This relation between experimental observables and the underlying stress tensor operators opens the door to the application of advanced theoretical techniques to real world collider physics experiments. This direct connection has generated significant interest, and progress, in both the formal and phenomenological communities. 

\begin{figure}[tp]
    \centering
    \includegraphics[width=.8\textwidth]{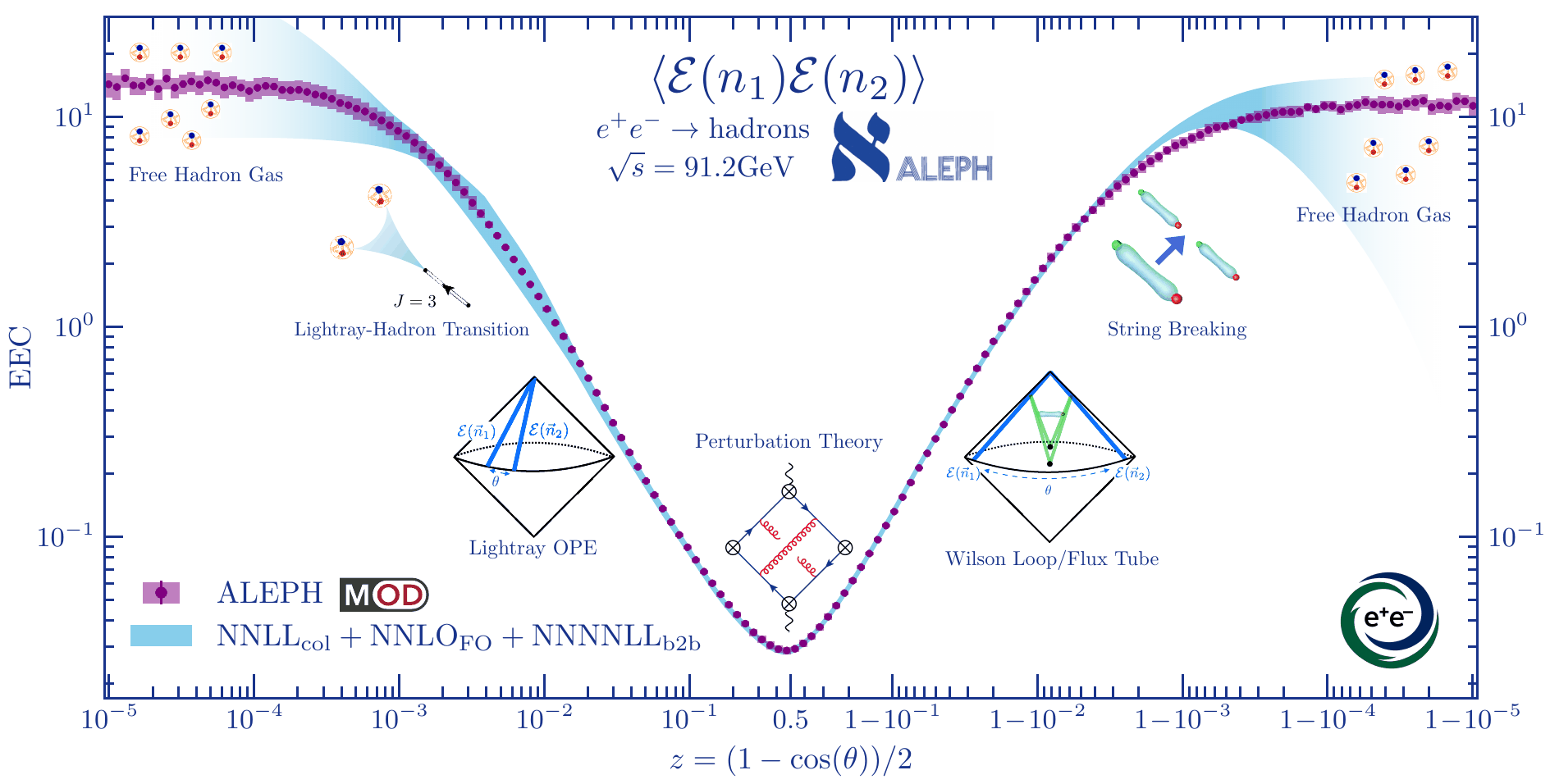}
    \caption{The two-point energy correlator measured in $e^+e^-$ collisions at the Z-pole \cite{Electron-PositronAlliance:2025fhk}.
    By varying the angles between the two detectors, one probes physics at different scales estimated by $Q \min[\sqrt{z},\sqrt{1-z}]$, exhibiting different scaling laws. 
    The $z\to0$ limit is controlled by collinear physics and the distribution scales as $z^{-1+\gamma(3)}$, whereas the $z\to 1$ limit probes the conventional transverse-momentum-dependent (TMD) regime. 
    The apparent symmetry of the distribution is accidental. 
    Figure reproduced from~\cite{Electron-PositronAlliance:2025fhk}.}
    \label{fig:LEP_EEC_overview}
\end{figure}

\begin{figure}[tp]
\centering
\pairfig{5.6cm}{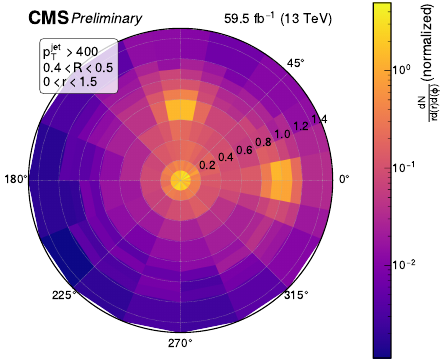}{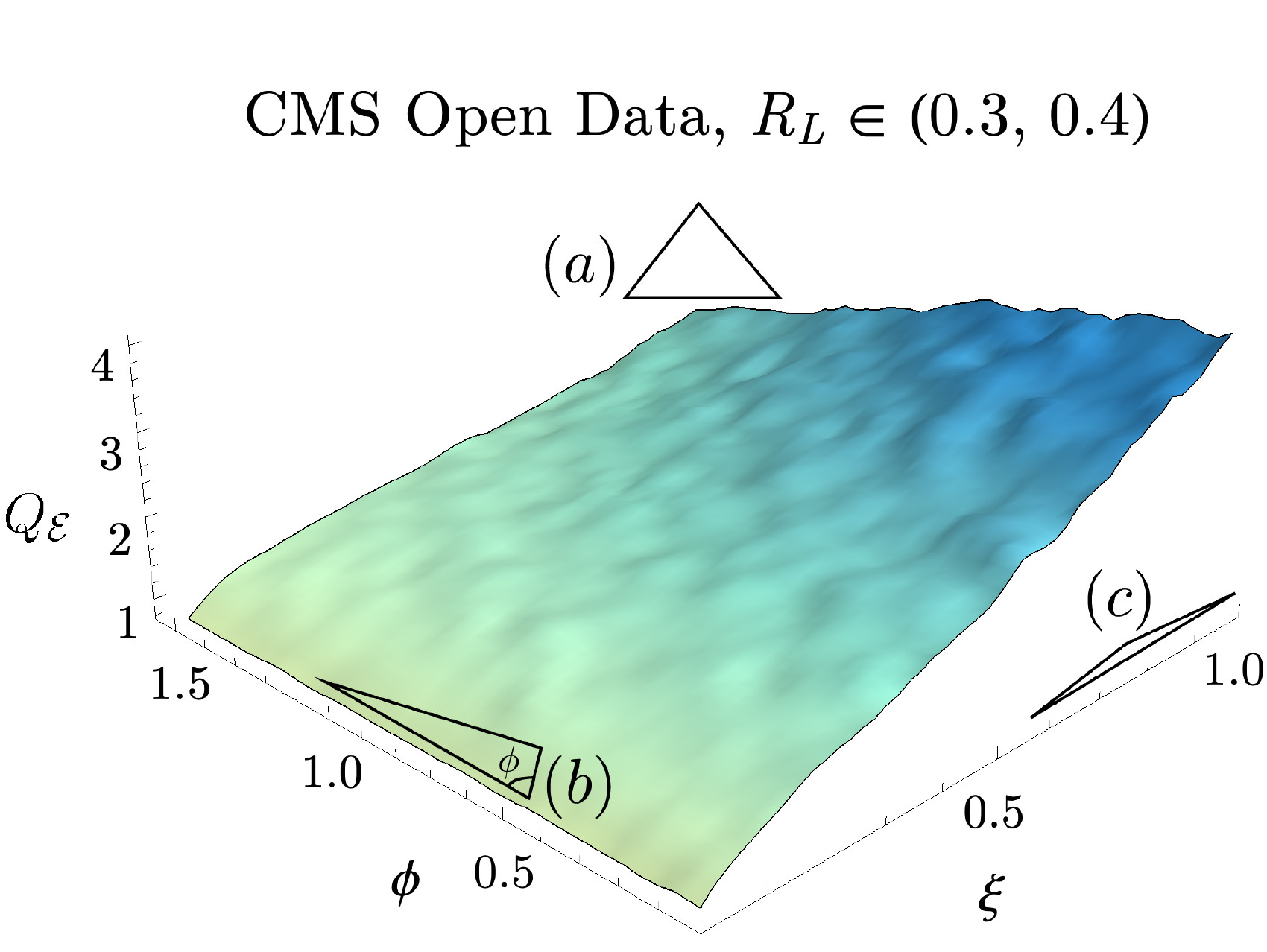}
\caption{Left: The first measurement of a four-point energy correlator, by the CMS collaboration (preliminary), in jets with $p_T>400$ GeV recoiling against a $Z$ boson. Three detectors are held fixed at the corners of a right triangle with sides in the ratio 3:4:5 and overall size $0.4<R<0.5$, and the distribution shows the energy flow into the fourth detector as a function of its distance $r$ (in units of $R$) and azimuthal angle $\phi$ relative to the triangle. The corners of the triangle appear as bright collinear enhancements. Right: the three-point correlator (non-gaussianity) inside jets, measured using CMS Open Data at $\sqrt s=7$ TeV, for triangles of detectors whose longest side $R_L$ lies between $0.3$ and $0.4$. It is shown as a function of the shape of the triangle, parametrized by $\xi$, the ratio of its shortest to its medium side, and by the angle $\phi$ that characterizes its shape, and is normalized by the corresponding product of two-point correlators, $Q_{\mathcal E}$, which isolates the genuinely three-point correlations. The labels (a)-(c) indicate equilateral, squeezed and flattened triangles. Left figure from \cite{CMS:2026dga,talk_Rothman}, right figure from \cite{Chen:2022swd}.}
    \label{fig:multipoint}
\end{figure}

The original application of energy correlators was to the (relatively) simple high-energy collisions of electrons and positrons \cite{Basham:1978zq,Basham:1979gh,Basham:1977iq,Basham:1978bw}, and mostly focused on the two-point correlator, commonly called the energy-energy correlator (EEC). It was measured extensively at PETRA and LEP, where it provided some of the early determinations of $\alpha_s$~\cite{PLUTO:1981gcc,JADE:1984taa,TASSO:1987mcs,DELPHI:1990sof,L3:1991qlf,OPAL:1991uui}, and its perturbative description was developed at next-to-leading order (NLO)~\cite{Richards:1982te}, more recently computed analytically at NLO~\cite{Dixon:2018qgp}, and extended numerically to NNLO~\cite{DelDuca:2016csb,Tulipant:2017ybb}. In terms of the particles observed in an experiment, it is defined as
\begin{align}
  \label{eq:EECdef_intro}
  \text{EEC}(z)= \frac{1}{\sigma}\sum_{i,j}\int d\sigma\ \frac{E_i E_j}{Q^2} \delta\left(z - \frac{1 - \cos\chi_{ij}}{2}\right) \,,
\end{align}
where, for later discussion, it is convenient to introduce
\begin{equation}
\label{eq:EEC_z_definition_intro}
z = \frac{1-\cos\chi}{2}\,,
\end{equation}
which parametrizes the angle $\chi$ between the two detectors. We will show shortly how this is related to a correlator of energy flow operators. The energy-energy correlator in electron-positron collisions provides a beautiful probe of vacuum QCD.
A precision measurement at the Z-pole using archival ALEPH data \cite{Electron-PositronAlliance:2025fhk} is shown in \Fig{fig:LEP_EEC_overview}. Using recent theoretical advances, it can be computed at the percent level \cite{Jaarsma:2025tck}. Modern theoretical techniques have enabled first explorations of higher-point correlations, analogous to non-gaussianities in the CMB. In \Fig{fig:multipoint} (right), we show a measurement of a three-point energy correlator inside LHC jets, obtained from CMS Open Data. This has now been extended to four detectors: the CMS collaboration has recently presented the first measurement of a four-point energy correlator, in jets recoiling against a $Z$ boson~\cite{CMS:2026dga,talk_Rothman}, based on the theoretical proposal of Ref.~\cite{Gonzalez:2026dzy} (\Fig{fig:multipoint}, left). In the three-point correlator, spin interference effects are present but numerically small, owing to a cancellation between different contributions, whereas the four-point correlator exhibits sizable spin interference and color correlations beyond those accessible with three detectors, and the measurement already provides new constraints on parton showers. Measurements of this kind illustrate the possibility of systematically exploring higher-point correlators in QCD as a way of mapping out its interactions.

The exceptional theoretical and experimental control achieved in studies of vacuum QCD has motivated the use of energy correlators for studying QCD at extremes, such as in hot or cold nuclear matter, or in the saturation regime. The well-understood theoretical baseline in vacuum suggests that energy correlators should provide a remarkably powerful new tool to understand modifications in energy flux in nuclear systems. Motivated by these advances, energy correlator observables have been significantly generalized in the last few years, and have been measured in a variety of different collider experiments, including proton-proton collisions, proton-nucleus collisions, nucleus-nucleus collisions, and electron-proton collisions.  While many of the original applications were motivated by questions in high energy physics, energy correlators are increasingly being applied in exciting ways to questions in nuclear physics. Examples include nucleon energy correlators (NECs)~\cite{Liu:2022wop,Liu:2023aqb,Cao:2023oef,Cao:2023qat,Gao:2025cwy,Mantysaari:2025mht}, semi-inclusive energy correlators (SIECs)~\cite{Liu:2024kqt,Zhu:2025qkx,Cao:2025icu}, one-point energy correlators (OPECs)~\cite{Cal:2019hjc,Riembau:2025wjc,Mi:2025abd,Gao:2025evv,Song:2025bdj,Fu:2025hpc,STARCollaboration:2026kaa,Kang:2026hig}, and transverse energy-energy correlators (TEECs)~\cite{Ali:1984yp,Ali:2012rn,Gao:2019ojf,Li:2020bub,Ali:2020ksn,Gao:2023ivm,Bhattacharya:2025bqa}.

Given the rapid developments in this area, we believe it is timely to review the applications of energy correlators to nuclear physics. While a general review of energy correlators exists \cite{Moult:2025nhu}, the field is now broad, ranging from experimental nuclear physics to formal theory, and much of its language originates in conformal field theory and is quite distinct from that used in nuclear physics. Our aim is to collect in one place the key measurements and the many proposals for new observables, so as to make theorists aware of the available data and experimentalists aware of the theoretical proposals, and to bridge the language used in nuclear physics and in the energy correlator literature. Rather than providing formal theoretical discussions, we emphasize the key physical features that make energy correlators ideal collider probes of nuclear physics.

The review is organized as follows. In \Sec{standard-eec-definitions-kinematics-and-regime-structure} we provide a gentle introduction to the physics of the energy correlator, using the two-point correlator in $e^+e^-$ collisions as a simple example. We emphasize the utility of the operator language, and the relation of the energy correlator to familiar physics, namely transverse-momentum-dependent (TMD) and collinear dynamics. We also show how energy correlators can be easily generalized to study other quantum numbers, such as charge. Finally, we summarize the many variants of energy correlators used in different experiments, and briefly discuss the prospects for non-perturbative calculations. This section can be read on its own. The remaining sections of the review survey the applications of energy correlators to a variety of different subjects of current and future experimental interest in nuclear physics. These sections are more specialized, and are tailored towards experimentalists and theorists working in these areas. Given the range of topics, we do not attempt to provide complete theoretical background, but focus on the advantages that energy correlators provide for probing different physical systems, and on providing an entry point into the specialized literature. In \Sec{confinement-eec} we highlight applications to confinement, in particular the one-point correlator at low energies, extractions of the Collins-Soper kernel, dihadron fragmentation functions, and energy flow around identified hadrons. In \Sec{energy-correlators-for-hot-and-cold-nuclear-matter} we review applications to hot and cold nuclear matter, collecting recent measurements in nucleus-nucleus and proton-nucleus collisions, and outlining future measurements in electron-nucleus collisions. In \Sec{energy-correlators-for-hadron-and-nuclear-structure} we describe an emerging program of applying energy correlators to hadron structure, spin physics, and small-$x$ and saturation physics, which is of particular importance for the forthcoming Electron-Ion Collider. In \Sec{eec-charm} we discuss applications to heavy-flavor hadrons, including quarkonium production and $B$-meson decays. In \Sec{eec-neutron} we describe how the same ideas extend to low-energy neutrons near unitarity, and in \Sec{eec-new-physics} we highlight how an improved understanding of these nuclear effects enables new searches for physics beyond the Standard Model. We conclude in \Sec{eec-conc} with an outlook on future measurements.

\section{An Invitation to the Physics of Energy Correlators}\label{standard-eec-definitions-kinematics-and-regime-structure}

In this section we give a high-level overview of the physics of energy correlators, with the aim of connecting them to observables and language familiar to the nuclear physics community. A more detailed review, emphasizing connections to formal theory, can be found in \cite{Moult:2025nhu}. We focus on the simplest possible setting: energy flux produced by a localized source in the vacuum. We describe the kinematic limits of the energy correlator and show how they are related to the familiar transverse-momentum-dependent (TMD) and collinear regimes of QCD. The nuclear physics applications in the remainder of the review exploit the same physics in more complicated environments, such as hot or cold nuclear matter or polarized hadrons, where the goal is to learn about the environment itself. A good understanding of the energy correlator in vacuum therefore provides an essential baseline.

Much of the theoretical interest in energy correlators, as compared with other collider observables, stems from their direct connection to correlation functions of local operators. In the long term, we expect this connection to enable genuinely non-perturbative approaches to collider observables. We therefore explain it in some detail, which also gives us the opportunity to introduce the operator language used in much of the recent literature.

\begin{figure}[tp]
\centering
\pairfig{5.2cm}{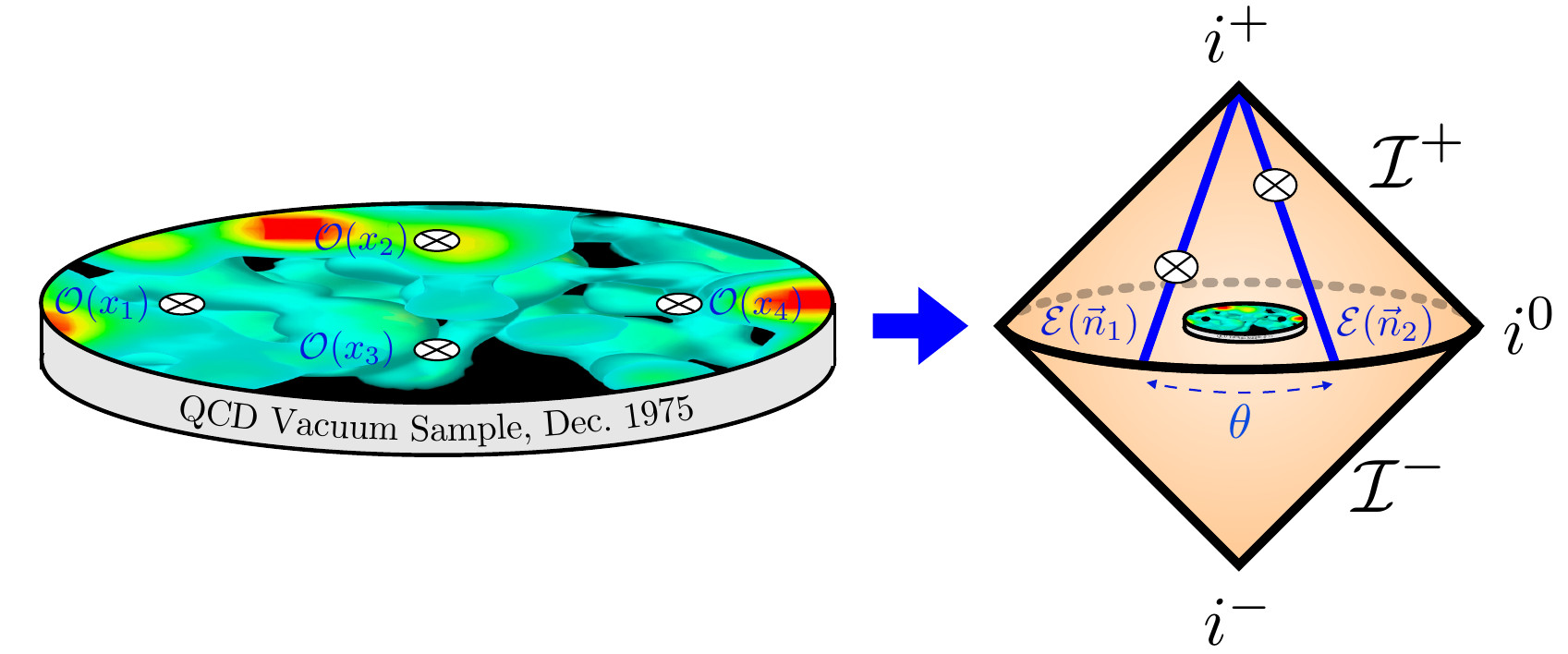}{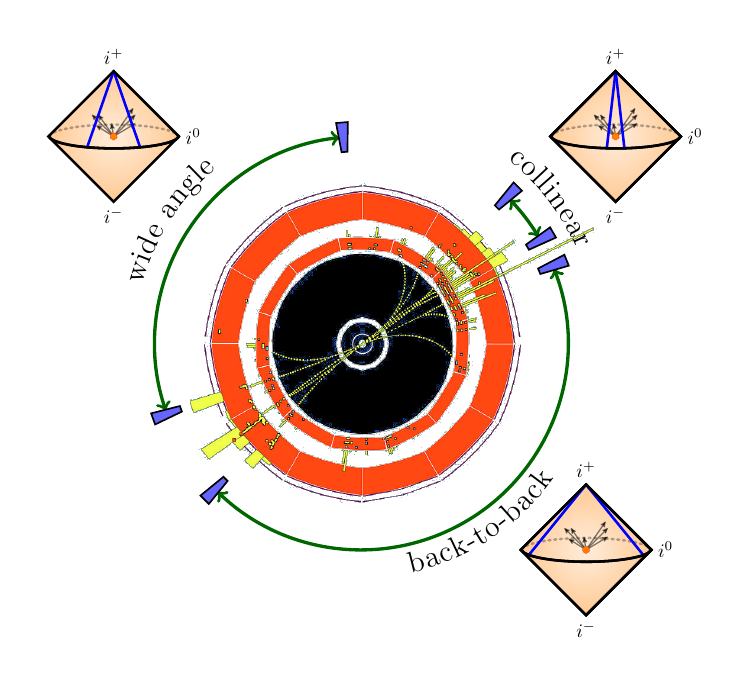}
\caption{On the left, we show the relation between a local correlator, and a correlation of detector operators. On the right, we show different kinematic configurations of the detector operators, which probe correlations in radiation as a function of angles on the detector. Figures from \cite{Electron-PositronAlliance:2025fhk}.}
    \label{fig:detector_fig}
\end{figure}

We begin with the simplest possible collider scenario, in which the QCD vacuum is excited by a localized source $J$ carrying total four-momentum $Q^\mu=(Q,\vec 0)$. In the real world this could be the electromagnetic current in $e^+e^-$ annihilation; for simplicity we take it to be a scalar, and return to the role of spin later. The excitation produced by the source propagates out to detectors far away, where it is measured. Many quantities could be measured, but we begin with the simplest, the flux of energy, as originally studied by Sterman \cite{Sterman:1975xv}. As illustrated in \Fig{fig:detector_fig}, we imagine measuring the energy deposited in calorimeter cells at different angles on the celestial sphere. Such a measurement is represented by the ``energy flow'' operator (sometimes called the average null energy operator), defined through its action on asymptotic multi-particle states \cite{Sterman:1975xv}
\begin{align}\label{eq:ANEC_particle}
\mathcal{E}(\hat n) |X \rangle = \sum\limits_{k\in X} k^0 \delta^{2}(\Omega_{n}-\Omega_{k}) |X\rangle\,.
\end{align}
Here $|X\rangle$ is a multi-particle state, and $\Omega_n$ and $\Omega_k$ denote, respectively, where the detector and a particle of momentum $k$ sit on the celestial sphere. This is simply the theorist's version of what an experimentalist does when filling a histogram of energy versus angle from a list of measured particles.

Using this operator, we define a family of observables, referred to generically as energy correlators \cite{Basham:1979gh,Basham:1978zq,Basham:1978bw,Basham:1977iq},
\begin{align}
\int \df ^4x\, e^{i Q\cdot x}\, \langle0| J^\dagger(x) \cE(\hat n_1) \cE(\hat n_2)  \cdots \cE(\hat n_k) J(0)|0 \rangle  \equiv \langle \cE(\hat n_1) \cE(\hat n_2)  \cdots \cE(\hat n_k) \rangle \,,
\end{align}
which are expectation values of products of energy flow operators in the state produced by the source. The simplest and best known of these are the one-point and two-point energy correlators,
\begin{align}
\text{EC}(\hat n) &=
\frac{1}{\sigma Q} \int \df^4x\, e^{\img Q\cdot x} \langle0| J^\dagger(x) \cE(\hat n) J(0)|0 \rangle 
\,,
\end{align}
and 
\begin{equation}
\label{eq:EEC_definition}
{\rm EEC}(\hat n_1,\hat n_2) =
\frac{
\int d^4x\, e^{iQ\cdot x}\,
\langle 0|J^\dagger(x)\,\mathcal{E}(\hat n_1)\,\mathcal{E}(\hat n_2)\,J(0)|0\rangle
}{
Q^2
\int d^4x\, e^{iQ\cdot x}\,
\langle 0|J^\dagger(x)\,J(0)|0\rangle
}\,,
\end{equation}
where the denominator, proportional to the total cross section $\sigma$, provides the normalization. By rotational invariance, for an unpolarized source the EEC depends only on the angle $\chi$ between $\hat n_1$ and $\hat n_2$, or equivalently on $z=(1-\cos\chi)/2$.

While these definitions may look unfamiliar when written in operator language, using the action of the energy flux operator in Eq.~\eqref{eq:ANEC_particle}, and inserting a complete set of asymptotic states, it is straightforward to write them in terms of phase space integrals of form factors. For example, for the two-point energy correlator, we reproduce the expression stated in the introduction
\begin{align}
  \label{eq:EECdef}
  \text{EEC}(z)= \frac{1}{\sigma}\sum_{i,j}\int d\sigma\ \frac{E_i E_j}{Q^2} \delta\left(z - \frac{1 - \cos\chi_{ij}}{2}\right) \,,
\end{align}
where $d\sigma$ is the differential cross section.

An important property of these observables is that they are infrared and collinear (IRC) safe: since each particle is weighted by its energy, neither the emission of an arbitrarily soft particle nor the collinear splitting of a particle into two changes the correlator. As a result, energy correlators can be computed in perturbation theory without reference to fragmentation functions, and they are insensitive to soft contamination, such as the underlying event in hadron collisions or the uncorrelated background in heavy-ion collisions, which enters only in proportion to its (small) energy. Variants that measure only charged particles, or weight by other quantum numbers (\Sec{charge-eec}), are not IRC safe in this strict sense, but their non-perturbative inputs are universal and can be described with track functions. We also note that normalization conventions for the EEC differ in the literature by constant factors (for example a factor of $1/2$ when summing over unordered pairs, or normalization to the Born rather than the total cross section); we will not track these, since they do not affect the angular dependence discussed below.

The definition in Eq.~\eqref{eq:ANEC_particle} specifies $\mathcal{E}(\hat n)$ through its action on asymptotic particle states. To connect it with the operators of QCD, it can be upgraded to an operator-level definition~\cite{Korchemsky:1997sy}
\begin{equation}
\label{eq:EEC_detector_v2}
\mathcal{E}(\hat n)
=
\int_{0}^{\infty} dt\,\lim_{r\to\infty} r^{2} n^{i}T^{0i}(t,r\hat n)\,,
\end{equation}
which expresses the energy flow directly as an integral of the stress tensor $T^{\mu\nu}$ over the time at which radiation reaches a detector at infinity. It is straightforward to check that this definition agrees with Eq.~\eqref{eq:ANEC_particle} on multi-particle states, but it is more general, since it does not rely on a particle interpretation and therefore makes sense non-perturbatively. In particular, collider measurements become expectation values of products of local operators, as illustrated in \Fig{fig:detector_fig}. The simplest member of this family has no detectors at all: the two-point function $\langle J^\dagger J\rangle$ of the source, which (as the Wightman function above, or equivalently as the imaginary part of the time-ordered correlator) gives the total cross section, e.g.\ the $R$-ratio in $e^+e^-\to$ hadrons. Each insertion of $\mathcal{E}$ adds one integrated stress tensor, so that the one-point and two-point correlators follow from the three- and four-point functions $\langle J^\dagger T J\rangle$ and $\langle J^\dagger T T J\rangle$. This connection was first exploited for calculations in \cite{Hofman:2008ar}, and was further developed in \cite{Belitsky:2013ofa,Belitsky:2013bja,Belitsky:2013xxa}.

Why is this useful? Correlation functions of local operators are among the best understood objects in quantum field theory. A correlator $\langle \mathcal{O}(x_1)\cdots\mathcal{O}(x_n)\rangle$ probes the theory at distances set by the separations $x_i-x_j$, and its behavior as two points approach each other is governed by the operator product expansion (OPE). Unfortunately, correlators of local operators at different spacetime points cannot be measured directly in a collider. Energy correlators are the next best thing: they are directly measurable, yet they are built from local operators of the theory. The role of the positions $x_i$ is now played by the positions $\hat n_i$ of the detectors on the celestial sphere (\Fig{fig:detector_fig}), and, just as for local correlators, varying the angles between detectors changes the scale at which the theory is probed.

\medskip\noindent\textbf{The kinematic regimes of the two-point correlator}\par\smallskip

We now turn to the physics of the two-point correlator as a function of angle, using the ALEPH measurement of \Fig{fig:LEP_EEC_overview} as a guide~\cite{Electron-PositronAlliance:2025fhk,Jaarsma:2025tck}. The key idea is that each angular region probes QCD at a definite momentum scale, and is dominated by a different physical picture:
\begin{itemize}
\item \emph{Central region}, $z\sim 1/2$. The only scale is the center-of-mass energy $Q$. By asymptotic freedom, the EEC here probes nearly free quarks and gluons, and is well described by fixed-order perturbation theory, up to non-negligible hadronization corrections. This region has been used to determine $\alpha_s$.
\item \emph{Back-to-back region}, $z\to 1$. A new scale $\mu^2\sim Q^2(1-z)$ appears. The two detectors measure energy in the two opposite jets, and the EEC is sensitive to the transverse momentum imbalance between them, i.e.\ to TMD dynamics. Physically, two energetic color charges fly apart, connected by color flux; when $Q^2(1-z)\sim\Lambda_{\rm QCD}^2$ this flux hadronizes.
\item \emph{Collinear region}, $z\to 0$. A new scale $\mu^2\sim Q^2 z$ appears. The two detectors resolve the internal structure of a single jet, and the EEC follows a scaling law $z^{-1+\gamma(3)}$ governed by collinear (DGLAP-like) evolution. When $Q^2 z\sim\Lambda_{\rm QCD}^2$, the quarks and gluons in the jet hadronize, and the distribution changes to that of free hadrons.
\end{itemize}
The two-point correlator therefore sweeps across the full range of QCD dynamics, and exhibits two distinct confinement transitions. In the rest of this section we describe the back-to-back and collinear limits in more detail, at the level needed to follow the applications in later sections. The same limits will reappear repeatedly: the back-to-back limit in applications to TMD physics, spin and saturation, and the collinear limit in applications to hadronization and to hot and cold nuclear matter.

\subsection{The Back-to-Back Limit of the EEC and TMD Dynamics}\label{back-to-back-eec-in-the-tmd-and-precision-regime}

We first consider the back-to-back limit, in which the two detectors are nearly opposite, $\chi\to\pi$. We will see that this region is governed by TMD dynamics, which plays a central role in many areas of nuclear physics. We present two complementary perspectives. The first is a formal one, valid in any conformal gauge theory, which provides an intuitive picture of the physics in terms of a flux tube between two color charges. The second is the familiar language of TMD factorization in QCD, which makes contact with TMD fragmentation functions, soft functions, and the Collins-Soper kernel. Readers primarily interested in phenomenology may skip directly to the second perspective, starting with Eq.~\eqref{eq:EEC_recoil_representation}.

In a gauge theory, as the detectors are moved apart they become sensitive to the conserved color flux that connects the energetic colored particles produced by the source. This can be made precise by noting that, as $z\to1$, the EEC is controlled by operators of large spin $J$ (formally, it corresponds to the light-cone limit of the four-point correlator $\langle J^\dagger TTJ\rangle$ \cite{Korchemsky:2019nzm,Chen:2023wah}). Here the twist of an operator, $\tau=\Delta-J$, is the difference between its scaling dimension $\Delta$ and its spin $J$; in QCD the leading operators have twist two. The scaling dimensions of the twist-two operators at large spin exhibit a famous logarithmic growth \cite{Korchemsky:1988si,Korchemsky:1992xv,Gubser:2002tv,Belitsky:2006en},
\begin{align}\label{eq:large_spin_def}
\Delta-J=2+ \Gamma_{\text{cusp}}(\lambda) (\ln J+\gamma_E) + B_\delta(\lambda) +\mathcal{O}(1/J)\,,
\end{align}
where $\lambda$ denotes the coupling, $\Gamma_{\text{cusp}}(\lambda)$ is the cusp anomalous dimension \cite{Polyakov:1980ca,Korchemsky:1987wg}, which also governs Sudakov double logarithms in QCD, and $B_\delta(\lambda)$ is a subleading ``collinear'' anomalous dimension. In planar $\mathcal{N}=4$ super Yang-Mills theory (SYM), a conformal cousin of QCD often used as a theoretical laboratory, both the cusp anomalous dimension \cite{Eden:2006rx,Beisert:2006ez}, and  $B_\delta$ \cite{Freyhult:2007pz,Freyhult:2009my,Fioravanti:2009xt} can be computed exactly using integrability. We use the normalization of $\Gamma_{\rm cusp}$ in which the large-spin anomalous dimension grows as $\Gamma_{\rm cusp}\ln J$, as in Eq.~\eqref{eq:large_spin_def}; conventions differing by a factor of two are common in the literature, and Eq.~\eqref{eq:b2b_factor} below holds in this normalization.

Exploiting the dominance of large-spin operators as $z\to1$, one can write down an all orders expression for its behavior
\begin{align}\label{eq:b2b_factor}
\text{EEC}_{z\to 1}\sim\frac{H(\lambda)}{8 (1-z)} \int\limits_0^\infty \df b\, b\, J_0(b) \exp \biggl[ -\frac{1}{2}\Gamma_{\text{cusp}}(\lambda)\ln^2 \Bigl( \frac{e^{2\gamma_E}\, b^2}{4(1-z)} \Bigr)+2B_\delta(\lambda) \ln \Bigl( \frac{e^{2\gamma_E}\, b^2}{4(1-z)} \Bigr)     \biggr]\,,
\end{align}
where $J_0(b)$ is a Bessel function, $b$ is a dimensionless variable conjugate to $\sqrt{1-z}$ (it will be identified with the impact parameter below), and $H(\lambda)$ is a normalization. This form can be argued on general grounds in any conformal gauge theory \cite{Alday:2007mf}, derived \cite{Korchemsky:2019nzm} from the correlator/Wilson-loop duality \cite{Alday:2010zy}, or derived using effective field theory \cite{Moult:2018jzp}. The double logarithm in the exponent, with coefficient $\Gamma_{\rm cusp}$, is the familiar Sudakov double logarithm.

To understand the physics of this result, it is useful to think in terms of the states that dominate. In the large-spin limit, the relevant state is a flux tube: two energetic color charges connected by a string of color flux, whose length grows like $\ln J$. At weak coupling this picture is not completely transparent, but at strong coupling it was shown in \cite{Alday:2007mf} that the light-like limit of the four-point correlator is dominated by a classical saddle point describing such a flux tube, whose action reproduces Eq.~\eqref{eq:b2b_factor}.

Pictorially,
\begin{align}
\fd{3cm}{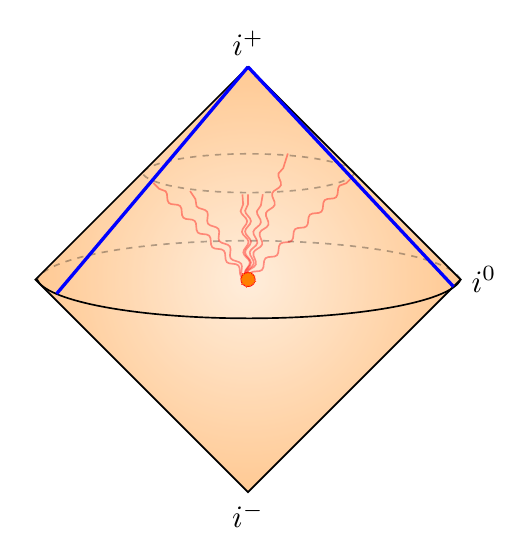}= \fd{3cm}{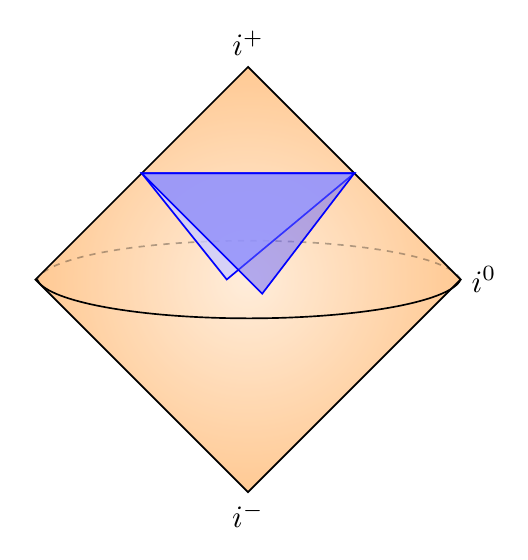}+\cdots\,,
\end{align}
where the left-hand side shows the correlator on a Penrose diagram, and the right-hand side shows that, as $z\to1$, the two energetic particles act as Wilson lines (i.e.\ as static color sources moving along light-like directions) with color flux between them, depicted by the blue triangles. The emergence of these Wilson lines can be seen from a direct analysis of the correlator \cite{Alday:2010zy,Chen:2025ffl}, or from effective field theory \cite{Moult:2018jzp}, where they appear in the soft function discussed below.

An interesting feature of Eq.~\eqref{eq:b2b_factor}, first observed in \cite{Parisi:1979se} (see also \cite{Collins:1984kg,Becher:2010tm}), is that the distribution approaches a constant as $z\to 1$, even at weak coupling. This behavior is visible in \Fig{fig:LEP_EEC_overview}. The Sudakov suppression of the ``exactly back-to-back'' configuration is so strong that the distribution is dominated by configurations in which the recoil is generated by many soft emissions, which is the physics of the Parisi-Petronzio mechanism familiar from Drell-Yan transverse momentum distributions. In the language above, it reflects the $\ln J$ growth of the anomalous dimensions, which strongly modifies the state from its free-theory form, or, more intuitively, the presence of the flux tube. This behavior is very different from that in the collinear limit, where, as we will see, the state remains close to a single weakly dressed parton. The distinction is important for understanding how confinement manifests itself differently in the two limits.

\begin{figure}[tp]
\centering
\pairfig{5.2cm}{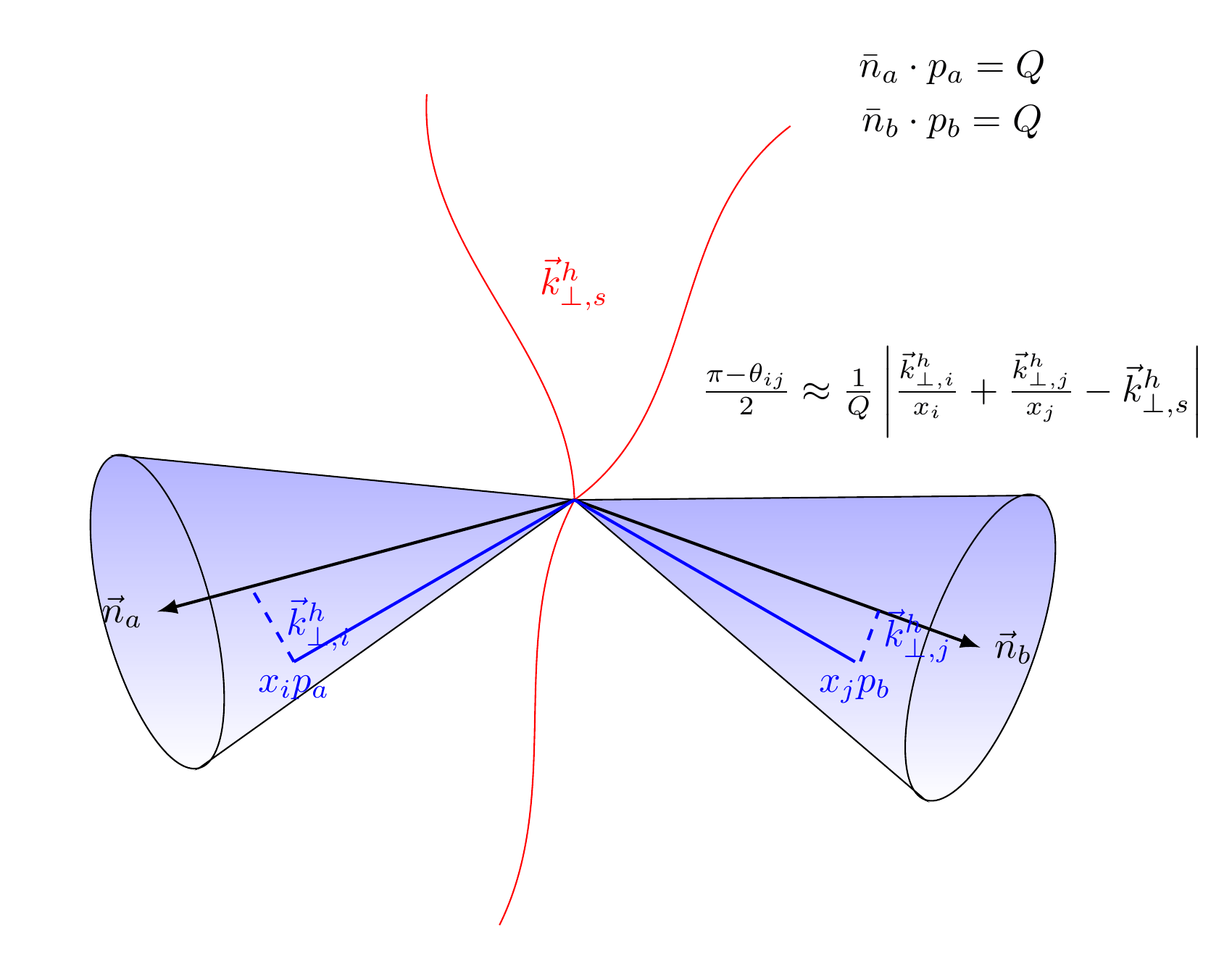}{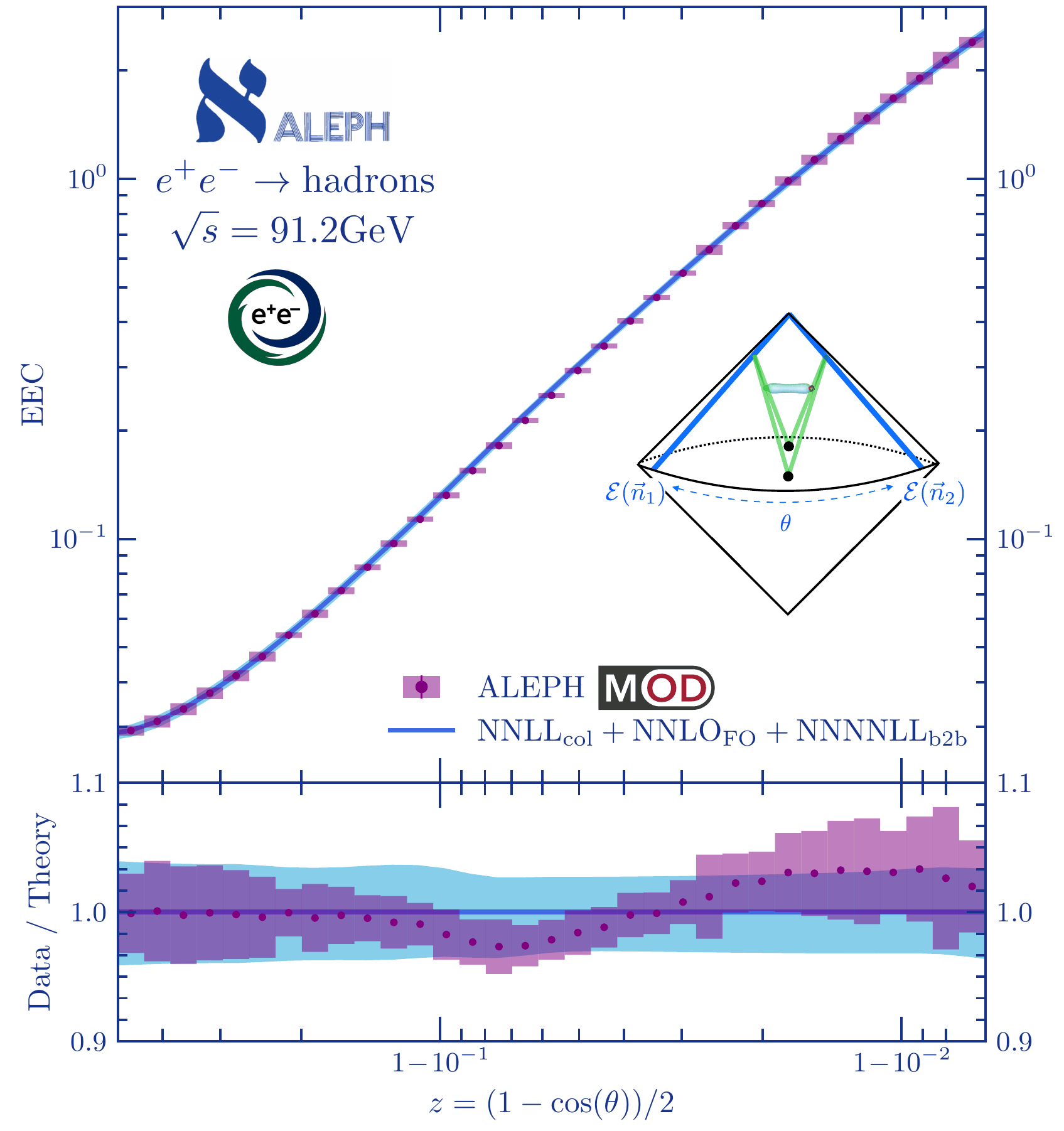}
\caption{Left: kinematics of the back-to-back EEC, emphasizing its relation to TMD physics. Right: a precision measurement of the back-to-back EEC compared with theoretical calculations. Left figure from \cite{Moult:2018jzp}. Right figure from \cite{Electron-PositronAlliance:2025fhk}.}
    \label{fig:b2b_fig}
\end{figure}

The conformal analysis makes the structure of the back-to-back limit transparent, but it is not sufficient for QCD. QCD is not conformal: the coupling runs, and at large distances it confines, so that the flux tube eventually breaks into hadrons. Moreover, to use the back-to-back EEC as a probe of nuclear physics, we want to express it in terms of the same universal objects that appear in other TMD processes, such as semi-inclusive deep-inelastic scattering (SIDIS) and Drell-Yan, so that information can be shared between them. Both goals are achieved by TMD factorization, derived for the EEC in its modern effective field theory form, including rapidity renormalization, in \cite{Moult:2018jzp} (building on earlier work in which TMD factorization and the Collins-Soper kernel were first formulated for precisely this observable~\cite{Collins:1981uk}, and on early resummation studies~\cite{Kodaira:1981nh,deFlorian:2004mp}). The dictionary between the two descriptions is simple:
\begin{itemize}
\item the variable $b$ in Eq.~\eqref{eq:b2b_factor} becomes the impact parameter $b_\perp$, conjugate to the transverse momentum imbalance between the two jets;
\item the Wilson lines in the Penrose diagram become the Wilson lines of the TMD soft function;
\item the cusp anomalous dimension controls the Sudakov double logarithms generated by the renormalization group and rapidity evolution of the soft and collinear functions, while $B_\delta$ is associated with the collinear anomalous dimensions;
\item the normalization $H(\lambda)$ becomes the hard function and the boundary terms of the collinear and soft functions.
\end{itemize}
What factorization adds is a systematic treatment of the running coupling and of the non-perturbative region of large $b_\perp$, and the identification of the non-perturbative inputs with universal TMD objects, in particular the Collins-Soper kernel.

The kinematics of the back-to-back limit is shown in \Fig{fig:b2b_fig}. At leading power, the final state consists of two energetic jets together with soft radiation. The two detectors each measure a particle in one of the jets, and the deviation of their angle from $\pi$ is determined by the transverse momentum of the collinear emissions within each jet and the recoil against soft radiation. To make contact with TMD factorization, it is convenient to trade the angular variable for a recoil momentum \cite{Moult:2018jzp},
\begin{equation}
\label{eq:EEC_recoil_representation}
\frac{d\Sigma}{dz}
= 
\frac{1}{2 \sigma }\sum_{i,j}\int dx_i\,dx_j\,x_i x_j\,
\frac{d^3\sigma}{dx_i\,dx_j\,dz},
\end{equation}
with
\begin{equation}
\label{eq:EEC_kperp_relation}
\frac{d^3\sigma}{dx_i\,dx_j\,dz}
=
\int d^2\vec k_\perp\,
\frac{d^3\sigma}{dx_i\,dx_j\,d^2\vec k_\perp}\,
\delta\!\left(1-z-\frac{\vec k_\perp^{\,2}}{Q^2}\right).
\end{equation}
Here \(x_i\) and \(x_j\) are the energy fractions of the measured particles, and \(\vec k_\perp\) is the net recoil transverse momentum, which vanishes in the exact back-to-back limit. Equation~\eqref{eq:EEC_kperp_relation} shows that the distance from \(z=1\) is set by \(k_\perp^2/Q^2\), placing the back-to-back EEC in the same recoil-sensitive class as standard TMD factorization observables~\cite{Collins:1981uk,Moult:2018jzp}.

In the back-to-back limit, \(1-z\sim k_\perp^2/Q^2\ll1\), the cross section for producing hadrons $i$ and $j$ factorizes at leading power~\cite{Moult:2018jzp} into a hard function \(H(Q,\mu)\), describing the short-distance production of the quark-antiquark pair, TMD fragmentation functions \(F_{q\to i}(x_i,\vec b_\perp/x_i,\mu,\nu)\) and \(F_{q\to j}(x_j,\vec b_\perp/x_j,\mu,\nu)\), describing the fragmentation of the two jets into the measured hadrons, and a soft function \(S_{\rm EEC}(\vec b_\perp,\mu,\nu)\), describing the recoil against soft radiation, combined in impact-parameter space. Here \(\mu\) and \(\nu\) are the renormalization and rapidity scales. This is exactly the structure of TMD factorization for back-to-back dihadron production in $e^+e^-$ annihilation: the EEC is obtained by weighting it with $x_ix_j$ and summing over hadrons. The rapidity scale $\nu$ arises because the soft and collinear functions separately contain rapidity divergences; their cancellation leads to evolution in $\nu$, governed by the Collins-Soper kernel.

The soft function is a vacuum matrix element of eikonal Wilson lines along the two jet directions, separated by the impact parameter $\vec b_\perp$~\cite{Moult:2018jzp}. Up to a change of rapidity variable, it is the same soft function that appears in TMD factorization for SIDIS and Drell-Yan. As a consequence, the back-to-back EEC is governed by the same Collins-Soper evolution as other TMD observables~\cite{Moult:2025nhu,Kang:2024dja,Cuerpo:2025zde,Gao:2025cwy}, which is what allows the Collins-Soper kernel to be extracted from $e^+e^-$ data, as discussed in \Sec{collins-eec}.

The collinear functions simplify considerably once we sum over hadrons with the energy weight. For perturbative $b_\perp\ll 1/\Lambda_{\rm QCD}$, each TMD fragmentation function can be expanded (matched) onto collinear fragmentation functions $D_{h/i}$ with perturbative coefficients $C_{if}$. The energy-weighted sum over hadrons then removes the collinear fragmentation functions altogether through the momentum sum rule $\sum_h\int dx\, x\, D_{h/i}(x)=1$, leaving the EEC jet function \cite{Gao:2025cwy}
\begin{eqnarray}
\label{eq:jet_sumrule}
J_f(b_\perp,E,\mu,\nu)
\equiv
\sum_h \int_0^1 dx\, x\,
F^{\rm OPE}_{h/f}\!\left(x,\frac{b_\perp}{x},E,\mu,\nu\right)
=
\sum_i \int_0^1 d\xi\, \xi\,
C_{if}\!\left(\xi,\frac{b_\perp}{\xi},E,\mu,\nu\right),
\end{eqnarray}
where \(E\) is the energy of the jet ($E_n$ or $E_{\bar n}$ for the jets along $n$ and $\bar n$), \(F^{\rm OPE}_{h/f}\) denotes the TMD fragmentation function of a parton of flavor $f$ into hadron $h$ expanded at small $b_\perp$, and \(x\) and \(\xi\) are hadronic and partonic momentum fractions. This is an important practical advantage of the EEC over identified-hadron observables: at perturbative $b_\perp$ the jet function is entirely calculable, and the only non-perturbative physics enters through the large-$b_\perp$ behavior, which is dominated by the Collins-Soper kernel and by power corrections. The factorization theorem for the EEC then reads
\begin{eqnarray}
\label{eq:b2b_fact_jet}
\frac{d\Sigma}{dz } \Big|_{z\to1}
=\frac{1}{2\sigma} 
H(Q,\mu) \int d^2\vec k_\perp 
\int \frac{d^2 \vec{b}_\perp}{(2\pi)^2} e^{-i \vec{b}_\perp\cdot \vec{k}_\perp}
\delta\left(1-z-\frac{\vec{k}_\perp^2}{Q^2}\right)
\,
J_{f}\!\left(\vec b_{\perp},E_n, \mu,\nu\right)
J_{{\bar f}}\!\left(\vec b_{\perp},E_{\bar n}, \mu,\nu\right)
S_{\rm EEC}(\vec b_{\perp},\mu,\nu)\, .
\end{eqnarray}
The back-to-back EEC thus probes the same dynamics as back-to-back dihadron production, with identified hadrons replaced by an energy-weighted measurement.

Solving the renormalization group and rapidity evolution equations, and evolving all functions to a common scale, one obtains the resummed prediction for the back-to-back EEC in QCD, which can be compared with Eq.~\eqref{eq:b2b_factor},
\begin{align}
  \label{eq:resformula}
\frac{d\sigma}{dz} = &\; \frac{1}{4} \int\limits_0^\infty db\, b
  J_0(bQ\sqrt{1-z})H(Q,\mu_h) j^q_\text{EEC}(b,b_0/b,Q) j^{\bar
  q}_\text{EEC}(b,b_0/b,Q) S_\text{EEC}( b,\mu_s, \nu_s) 
   \left(\frac{Q^2}{\nu_s^2}\right)^{\gamma^r_\text{EEC}(\alpha_s(b_0/b))}
\\
&\; \cdot
  \exp \left[ \int\limits_{\mu_s^2}^{\mu_h^2}
  \frac{d\bar{\mu}^2}{\bar{\mu}^2} \gcusp(\alpha_s(\bar \mu)) \ln
  \frac{b^2\bar{\mu}^2}{b_0^2}
+\int\limits_{\mu_h^2}^{b_0^2/b^2}\frac{d\bar{\mu}^2}{\bar{\mu}^2}
  \left(\gcusp(\alpha_s(\bar \mu)) \ln\frac{b^2 Q^2}{b_0^2} +
   \gamma^H (\alpha_s(\bar \mu)) \right) -
  \int\limits_{\mu_s^2}^{b_0^2/b^2}\frac{d\bar{\mu}^2}{\bar{\mu}^2}
   \gamma^s_\text{EEC} (\alpha_s(\bar \mu))  \right]\,. \nn
\end{align}
Here $b_0=2e^{-\gamma_E}$, $\mu_h\sim Q$ and $\mu_s,\nu_s$ are the hard and soft scales, $j^q_{\rm EEC}$ are the jet functions $J_q$ of Eq.~\eqref{eq:jet_sumrule} (in the notation of Ref.~\cite{Moult:2018jzp}) evaluated at their natural scale $b_0/b$, $\gamma^H$ and $\gamma^s_{\rm EEC}$ are the non-cusp anomalous dimensions of the hard and soft functions, and $\gamma^r_{\rm EEC}$ is the rapidity anomalous dimension. It is proportional to the Collins-Soper kernel $K(b_\perp,\mu)$ of \Sec{collins-eec}, with a sign and normalization that depend on the convention used for the rapidity scale. The structure is identical to that of Eq.~\eqref{eq:b2b_factor}, with the constant anomalous dimensions of the conformal theory replaced by integrals over the running coupling. In QCD, the $b$ integral extends to $b\gtrsim 1/\Lambda_{\rm QCD}$, where the coupling becomes strong; this region must be treated with a non-perturbative model, most importantly for the Collins-Soper kernel.

In $e^+e^-$ annihilation, the back-to-back EEC is now known at next-to-next-to-next-to-next-to-leading logarithmic (N$^4$LL) accuracy, matched to next-to-next-to-leading-order (NNLO) fixed-order calculations~\cite{Jaarsma:2025tck}. The comparison with data in \Fig{fig:b2b_fig} shows agreement at the percent level. This combination of a clear physical picture and exceptional precision is a key advantage of energy correlators. We view the two-point correlator in $e^+e^-$ annihilation as a ``role model'' observable, and are optimistic that a similar level of understanding can be reached in the more complicated systems of interest in nuclear physics.

Although we have focused on $e^+e^-$ annihilation, the relation between the back-to-back limit of energy correlators and TMD dynamics is general. Since much of the interest in TMD physics concerns the structure of hadrons, we will encounter the same limit in proton-proton, proton-nucleus and electron-proton collisions, where incoming hadrons add TMD parton distributions to the factorization theorem. Using the same formalism, N$^3$LL resummation has been achieved for the back-to-back transverse energy-energy correlator (TEEC) in $pp$ collisions~\cite{Gao:2019ojf,Gao:2023ivm} and for the energy correlator in the current fragmentation region of deep-inelastic scattering (DIS), Eq.~\eqref{eq:dis_spin_ec}~\cite{Gao:2025cwy}. Recently, factorization theorems have also been derived for back-to-back projected $N$-point correlators~\cite{Budhraja:2026pyi}.

\subsection{The Small-Angle Limit of the EEC and Collinear Dynamics}\label{small-angle-eec}

We now turn to the collinear limit, in which the two detectors are brought close together, $\chi\to 0$. This limit is the basis of most measurements of energy correlators inside jets at hadron colliders, including essentially all measurements in heavy-ion collisions. Here we discuss only its perturbative aspects; the non-perturbative physics of the confinement transition is discussed in \Sec{confinement-eec}. As for the back-to-back limit, we present two complementary descriptions: the light-ray OPE, which is based on symmetry and organizes the result in terms of operators with definite quantum numbers, and a factorization theorem, which is more familiar and better suited for precision calculations. Readers mainly interested in applications can skip the discussion of light-ray quantum numbers and go directly to the factorization theorem, Eq.~\eqref{eq:eec_small_z}.

It is useful to visualize the small-angle limit on a Penrose diagram. When the two detectors approach each other, we expect that their product can be expanded in a sum of single detector operators,
\begin{align}
\fd{3cm}{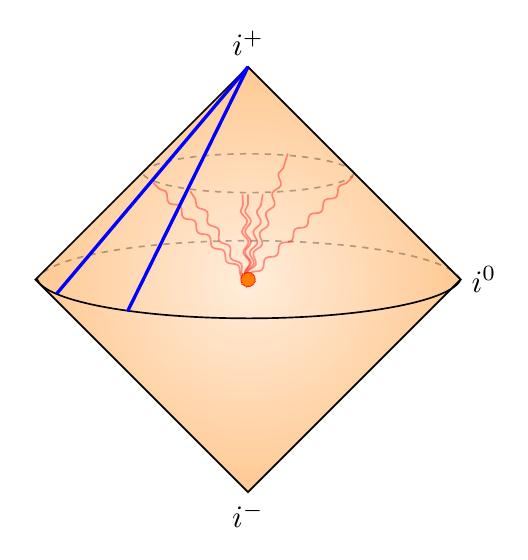}\sim \sum_i \fd{3cm}{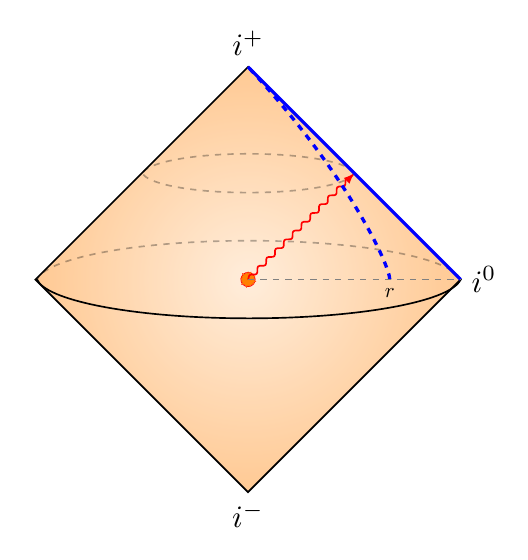}\,.
\end{align}
On the left, a generic state (red radiation) is measured by the product $\mathcal{E}(\hat n_1)\mathcal{E}(\hat n_2)$, which does not have definite quantum numbers. On the right, this product has been expanded in light-ray operators of definite quantum numbers, each of which projects onto a state of definite quantum numbers (the single squiggly red line). At weak coupling, the states created by the leading (twist-two) light-ray operators are close to single-parton states. Physically, when the two detectors are close together they resolve the substructure of a single energetic quark or gluon, and the dependence on the angle between them measures how that parton is dressed by collinear radiation. The scaling of the energy correlator in this limit therefore directly probes the anomalous dimensions of the theory's light-ray operators.

\begin{figure}[tp]
  \begin{center}
  \includegraphics[width=.8\textwidth]{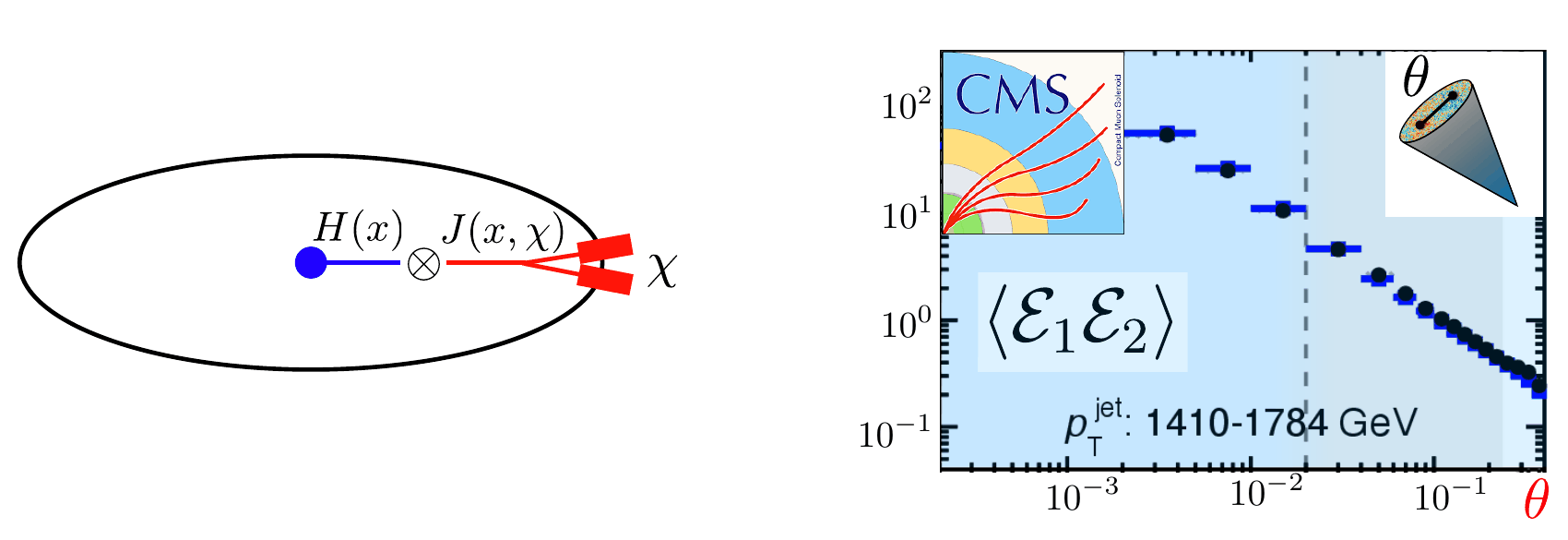}
  \end{center}
  \caption{On the left, we illustrate the collinear factorization theorem for the energy correlator. On the right, we show a comparison of theoretical predictions and data for the energy correlator measured inside jets at the LHC. The scaling behavior predicted by the factorization theorem is clearly seen. Left figure from \cite{Dixon:2019uzg}. Right figure adapted from \cite{CMS:2024mlf}.
  }
  \label{fig:collinear_fact}
\end{figure}

The structure of the detector OPE is easiest to see if we allow the detectors to carry general quantum numbers. A light-ray operator $\mathbb{O}^{[J]}$, obtained by integrating a local operator of dimension $\Delta$ and spin $J$ along a light ray (see Eq.~\eqref{eq:lightray_def} below), is characterized by two quantum numbers: its light-ray dimension, $-\Delta_L=J-1$, which counts powers of energy (for the energy flow operator, $J=2$ and $-\Delta_L=1$), and its light-ray spin, $J_L=1-\Delta$, which is its weight under boosts along the detector direction (for the energy flow operator, built from the stress tensor with $\Delta=4$, $J_L=-3$). For reference, in terms of $(J_L,-\Delta_L)$, the product $\mathcal{E}\mathcal{E}$ carries $(-6,2)$, a twist-$\tau$, spin-$J$ light-ray operator carries $(1-\tau-J,\,J-1)$, the angular variable $z$ carries $(2,0)$, and the scales $\Lambda_{\rm QCD}$ and $Q$ carry $(0,1)$. For two light-ray operators the OPE then reads, schematically,
\begin{align} \label{eq: schematic_ope_ansatz}
\mathbb{O}^{[J_1]}_{J_{L,1}}(n_1)\, \mathbb{O}^{[J_2]}_{J_{L,2}}(n_2) &\sim \sum \# \, (n_1\cdot n_2)^\kappa\, \mathbb{O}^{[J]}_{J_L,j}(n_2,\varepsilon)+ \text{transverse derivatives}\,,
\end{align}
where $j$ is the transverse spin of the operator on the right-hand side. As for local operators, $J$ and $\kappa$ are fixed by matching quantum numbers on the two sides. The light-ray dimensions add, which gives $J=J_1+J_2-1$. A boost along the common direction of the two detectors acts on the celestial sphere as a dilatation about that point, under which $n_1\cdot n_2$ carries light-ray spin $2$; matching the boost weights, which is simply dimensional analysis on the celestial sphere, gives $\kappa=(J_{L,1}+J_{L,2}-J_L)/2$.

Applied to a pair of energy flow operators ($J_1=J_2=2$, $J_{L,1}=J_{L,2}=-3$), these rules give $J=3$ and, for an exchanged operator of twist $\tau_i$ with $J_L=-2-\tau_i$, $\kappa=(\tau_i-4)/2$:
\begin{align}\label{eq:EE_OPE}
\mathcal{E}(n_1)\mathcal{E}(n_2) &\sim \sum_i \#\, (n_1\cdot n_2)^{\frac{\tau_i-4}{2}} \mathbb{O}_{i}^{[J=3]} (n_2) + \text{transverse derivatives}.
\end{align}
Each term in this sum is a definite power law in the angle, with exponent set by the twist $\tau_i$ of the exchanged operator. In a weakly coupled gauge theory the low-twist spectrum is sparse, so at small angles the measured distribution is dominated by the twist-2 operators, with higher twists appearing as power-suppressed corrections. We will make repeated use of this organization when discussing confinement and nuclear modification, where the higher-twist terms carry the physics of interest.

To make Eq.~\eqref{eq:EE_OPE} concrete in QCD, we need the light-ray operators themselves. Given a local primary operator of dimension $\Delta$, spin $J$ and transverse spin $j$, $\mathcal{O}^{\mu_1\dots\mu_J;\nu_1\dots\nu_j}$, we can define a corresponding light-ray operator as \cite{Kravchuk:2018htv,Chen:2021gdk}
\begin{align}\label{eq:lightray_def}
 \mathbb{O}^{[J]}(\hat{n},\varepsilon) =  &\
 \lim_{r\to \infty} r^{\Delta-J}\int_{0}^{\infty}\! dt\; \mathcal{O}^{\mu_1\dots\mu_J;\nu_1\dots\nu_j}(t,r\hat{n})
\bar{n}_{\mu_1}\dots\bar{n}_{\mu_J}\varepsilon_{\nu_1}\dots\varepsilon_{\nu_j}\,,
\end{align}
where $n^\mu=(1,\vec{n}), \bar{n}^\mu=(1,-\vec{n})$, and the polarization vector $\varepsilon$ obeys $\varepsilon^2=\varepsilon\cdot n = \varepsilon\cdot \bar{n}=0$. At weak coupling each such light-ray operator acts as a detector for a particular type of particle, determined by the field content of $\mathcal{O}$. The relevant operators at small angles are the twist-2 operators, which in QCD are
\begin{align}
\mathcal{O}_q^{[J]}=\frac{1}{2^J}\bar{\psi}\gamma^{+}(iD^+)^{J-1}\psi\,,\qquad
\mathcal{O}_{g}^{[J]} = -\frac{1}{2^J} F_{c}^{i +}(iD^+)^{J-2}F_{c}^{i +}, \qquad
\mathcal{O}_{\tilde{g},\lambda}^{[J]}=-\frac{1}{2^J} F_{c}^{i +}(iD^+)^{J-2}F_{c}^{j +} \varepsilon_{\lambda,i} \varepsilon_{\lambda,j} \,.
\end{align}
Their light transforms, i.e.\ their integrals along the light ray as in Eq.~\eqref{eq:lightray_def}, have a simple interpretation in the free theory~\cite{Chen:2021gdk}: $\mathbb{O}_q^{[J]}(\hat n)$ and $\mathbb{O}_g^{[J]}(\hat n)$ are number operators that count quarks and gluons moving in the direction $\hat n$, weighted by $E^{J-1}$, while $\mathbb{O}_{\tilde g,\lambda}^{[J]}(\hat n)$ flips the helicity of the gluon ($a^\dagger_{\lambda}a_{-\lambda}$) and is therefore sensitive to its linear polarization. The small-angle limit of any $N$-point energy correlator is controlled by these operators \cite{Hofman:2008ar,Chen:2021gdk}: physically, the product of energy detectors is rewritten as a sum over quark and gluon detectors.

At leading twist, the OPE of two energy detectors has been computed at one loop in Ref.~\cite{Chen:2021gdk}, with coefficients given by differences of the twist-two anomalous dimensions at spins two and three.

This result illustrates an important feature of the light-ray OPE: the product of two energy detectors contains not only the unpolarized quark and gluon detectors $\mathbb{O}_q^{[3]}$ and $\mathbb{O}_g^{[3]}$, but also the helicity-flip gluon detectors $\mathbb{O}_{\tilde g,\pm}^{[3]}$, which carry transverse spin $j=2$. They appear multiplied by $e^{\mp 2i\phi}$, where $\phi$ is the azimuthal orientation of the pair of detectors, and therefore give a characteristic $\cos(2\phi)$ dependence that is sensitive to the linear polarization of gluons. This was used in \cite{Chen:2021gdk} to show that, in its squeezed limit, the three-point correlator measures the spin of the intermediate gluon. The same observation underlies later energy correlator proposals for gluon polarimetry in hadron structure~\cite{Li:2023gkh,Song:2025bdj}, discussed in \Sec{energy-correlators-for-hadron-and-nuclear-structure}.

The light-ray OPE makes the structure of the collinear limit manifest, and is particularly powerful for organizing corrections: higher-twist operators give power corrections in the angle, and, as we will see in \Sec{confinement-eec} and \Sec{energy-correlators-for-hot-and-cold-nuclear-matter}, both hadronization and nuclear modification can be understood as modifications of the matrix elements of such operators. On its own, however, the OPE at a fixed order does not account for the large logarithms of the angle that arise in QCD from the running of the coupling and from repeated collinear emissions, and it does not directly tell us how to combine the collinear limit with a given production process, such as jet production at the LHC. For this, it is convenient to rephrase the same physics in the language of factorization and the renormalization group, which is likely more familiar to many readers.

The dictionary between the two languages is straightforward. The OPE coefficients, which describe how a single parton is resolved by two detectors, become the jet function. The matrix elements $\langle \mathbb{O}^{[J=3]}\rangle$ of the light-ray operators, which describe the probability of producing a quark or gluon with a given energy, become the third Mellin moment of the hard function, $\int dx\, x^2\, \vec H(x)$. The anomalous dimension of $\mathbb{O}^{[J=3]}$, which fixes the power law in Eq.~\eqref{eq:EE_OPE}, is the third Mellin moment of the time-like splitting functions, which controls the evolution of the hard function. With this dictionary in mind, we now present the factorization theorem.

The leading-power factorization theorem for the small-angle EEC in QCD was derived in \cite{Dixon:2019uzg}, and is conveniently written for the cumulant
\begin{align}
  \label{eq:cumulant}
\Sigma\Bigl(z, \ln \frac{Q^2}{\mu^2} , \mu\Bigr)\
\equiv\ \frac{1}{\sigma_0}
\int^z_0 dz' \, 
\frac{d\sigma}{dz} \Bigl(z', \ln\frac{Q^2}{\mu^2}, \mu\Bigr) \,,
\end{align}
where $z = (1 - \cos\chi)/2$ and $\sigma_0$ is the Born cross section.
At small angles, the two detectors resolve the substructure of a single energetic parton. The cumulant therefore factorizes into a hard function $\vec H$, giving the probability to produce a quark or gluon with energy fraction $x$, and a jet function $\vec J$, describing the energy correlator measured on the radiation from that parton (see \Fig{fig:collinear_fact}):
\begin{align}
\label{eq:eec_small_z}
 \Sigma(z, \ln \frac{Q^2}{\mu^2} , \mu)
= \int_0^1 dx\, x^2 \vec{J} (\ln\frac{z x^2 Q^2}{\mu^2},\mu)
   \cdot  \vec{H} (x,\frac{Q^2}{\mu^2},\mu) \,.
\end{align}
All dependence on the production process sits in $\vec H$, while $\vec J$ is universal. This is what makes the small-angle limit such a convenient probe in different collision systems: changing the process, or embedding the jet in a nuclear environment, changes the ``source'' but not the structure of the measurement. The hard functions are standard objects, known to three loops in $e^+e^-$ \cite{He:2025hin} and to two loops for many LHC processes \cite{Czakon:2021ohs,Czakon:2024tjr}.

The key feature of Eq.~\eqref{eq:eec_small_z} is that the jet function depends on only one physical scale, the transverse momentum $\mu_J\sim xQ\sqrt z$ resolved by the pair of detectors. Varying the angle therefore scans this scale continuously, and the measured distribution directly traces the renormalization group evolution of $\vec J$. This is the origin of the clean scaling behavior seen in the data of \Fig{fig:collinear_fact}, and it is also why deviations from this scaling, whether due to hadronization or to a nuclear medium, can be assigned to a definite scale.

The hard function evolves with the time-like DGLAP equation
\begin{align}
  \label{eq:hardRG}
  \frac{d \vec{H} (x, \frac{Q^2}{\mu^2},\mu)}{d \ln \mu^2} = - \int_x^1 \frac{dy}{y} \widehat P_T(y,\mu) \cdot \vec{H}\left(\frac{x}{y}, \frac{Q^2}{\mu^2},\mu\right) \,,
\end{align}
where $\widehat P_T$ denotes the matrix of singlet time-like splitting kernels
\begin{align}
  \label{eq:splitK}
  \widehat P_T = 
  \begin{pmatrix}
    P_{qq} &  P_{qg}
\\
    P_{gq} & P_{gg}
  \end{pmatrix} \,,
\end{align}
whose Mellin moments define the time-like anomalous dimensions
\begin{equation}
\label{eq:gammaPTrelation}
\gamma_T(N)\ \equiv\ - \int_0^1 dy \, y^{N-1} \, \widehat{P}_T(y).
\end{equation}
Consistency of Eq.~\eqref{eq:eec_small_z} then fixes the evolution of the jet function,
\begin{align}
  \label{eq:jetRG}
\frac{d \vec{J}(\ln\frac{z Q^2}{\mu^2}, \mu) }{d \ln \mu^2} = \int_0^1 dy\, y^2 \vec{J} (\ln\frac{z y^2 Q^2}{\mu^2}, \mu) \cdot \widehat P_T(y,\mu) \,.
\end{align}

At leading-logarithmic accuracy the solution reproduces the classic jet-calculus result \cite{Konishi:1979cb},
\begin{align}
  \label{eq:jetLLresum}
  \vec{J}_{\rm LL}(\ln\frac{z Q^2}{\mu^2}, \mu) = (1,1) \cdot V \left[\left(\frac{\alpha_s(\sqrt{z} Q)}{\alpha_s(\mu)} \right)^{-\frac{\vec{\gamma}_T^{(0)}}{\beta_0}}\right]_D \! V^{-1} \,,
\end{align}
where $\beta_0 = (11C_A-2n_f)/3$, $V$ diagonalizes the one-loop anomalous dimension matrix $\gamma_T^{(0)}$, and $\vec{\gamma}_T^{(0)}$ contains its eigenvalues. In QCD the scaling is therefore set by both the spin-3 anomalous dimension and the running coupling, evaluated at $\sqrt z Q$, unlike in a conformal theory where a pure power law $z^{-1+\gamma(3)}$ would result. The result can be systematically improved to higher logarithmic accuracy, and is currently known at NNLL \cite{Dixon:2019uzg}.

Two features of this result are worth emphasizing for applications. First, the coupling is evaluated at the scale $\sqrt z\, Q$: the small-angle limit probes the infrared of the theory, and perturbative predictions are reliable only as long as $\sqrt z\, Q\gg\Lambda_{\rm QCD}$. Below this scale, the factorization theorem remains valid, but the jet function becomes non-perturbative; this is the confinement transition discussed in \Sec{dihadron-eec}. Second, the slope of the distribution in the perturbative region is controlled by the anomalous dimensions, and hence by $\alpha_s$, while much of the dependence on the production process (the hard function) and on non-perturbative corrections cancels in ratios of correlators. Such ratios therefore provide clean measurements of the strong coupling. Using the ratio E$^3$C/EEC in jets at $\sqrt s=13$ TeV, CMS obtained $\alpha_s(m_Z)=0.1229^{+0.0040}_{-0.0050}$~\cite{CMS:2024mlf}, the most precise determination of $\alpha_s$ from jet substructure to date (\Fig{fig:collinear_fact}).

For readers interested in the experimental implementation, it is useful to state how the collinear limit is measured at hadron colliders, where the center-of-mass frame of the hard scattering is not known. Jets are reconstructed (typically with the anti-$k_T$ algorithm), and for each jet the correlator is computed from its constituents, using boost-invariant variables,
\begin{equation}
\label{eq:EEC_jet}
\frac{d\Sigma}{dR_L}=\frac{1}{N_{\rm jet}}\sum_{\rm jets}\sum_{i,j\in{\rm jet}}\frac{p_{T,i}\,p_{T,j}}{p_{T,{\rm jet}}^2}\,\delta\!\left(R_L-\Delta R_{ij}\right)\,,\qquad \Delta R_{ij}=\sqrt{\Delta\eta_{ij}^2+\Delta\phi_{ij}^2}\,,
\end{equation}
in bins of jet transverse momentum. At small angles $R_L\simeq \chi\simeq 2\sqrt z$ (for a jet at central rapidity), and the jet transverse momentum plays the role of $Q$. The sum is usually restricted to charged particles, using the track detectors of \Sec{charge-eec}, since the angular resolution of tracking is much better than that of calorimeters. The same factorization theorem applies, with the hard function replaced by the appropriate jet production cross section (see \cite{Moult:2025nhu} for a review). The distribution is usually shown as $d\Sigma/d\ln R_L$ on a log-log plot, in which case the perturbative power law appears as a straight line, the free-hadron region as a line of slope two, and the transition between them as a peak.

The relation between the light-ray OPE and the factorization theorem is discussed in more detail in \cite{Chen:2023zzh}. Throughout this review we will switch between the two languages depending on which is more convenient.

\subsection{Charge and Flavor: Correlators Beyond Energy}\label{charge-eec}

The energy flux detector is the most inclusive detector, measuring the energy of any particle, independent of flavor, spin, charge, etc. In many nuclear physics applications one wants additional information, or particular particles, such as heavy-flavor mesons, are of special interest. In these cases one can construct detectors that are sensitive to other properties, i.e.\ detectors carrying different quantum numbers (charge conjugation, flavor, etc.), which can then be used to isolate specific effects. For example, analogous to the construction of the energy flow operator, we can construct a charge flow operator
\begin{align}
\label{eq:chargedet}
\mathcal{Q}_J(\hat n) = \lim_{r\to\infty} r^2 \int_{0}^\infty dt\, n^i\, J_i(t, r\hat n)\,,
\end{align}
which is a $C$-odd detector.  There has been significant theoretical interest in exploring the ``space of detector operators". We will not discuss the theoretical construction of other operators in detail; instead, we highlight some of the detectors that have been studied, and explain why they are important for the nuclear physics applications discussed later in this review.

{\bf{Detectors Involving Charge:}} A variety of detectors incorporating charge information have been proposed \cite{Lee:2023npz,Lee:2023tkr,Monni:2025zyv}. These include the charge detector $\mathcal{Q}_J(\hat n)$ itself, as well as energy flow detectors restricted to positively or negatively charged particles, $\mathcal{E}_{\pm}(\hat n)$. Combinations such as $\mathcal{E}_+-\mathcal{E}_-$ are odd under $C$, and are used below to access the odderon and the Sivers and Collins effects. Two-point charge-charge correlators, $\langle\mathcal{Q}(\hat n_1)\mathcal{Q}(\hat n_2)\rangle$, measure how electric charge is correlated in angle, and are therefore sensitive to how charge is locally compensated during hadronization; their small-angle behavior depends on how charge is shared among hadrons, which is non-perturbative, but it is universal and can be described using (joint) track functions~\cite{Lee:2023npz,Lee:2023tkr}, and their back-to-back limit has recently been analyzed in detail~\cite{Monni:2025zyv}.

{\bf{Detectors Involving Powers of Energy:}} The energy detector can be generalized to detectors measuring $E^{J-1}$, i.e.\ the light-ray operators $\mathbb{O}^{[J]}$ of the previous section. Choosing $J>2$ suppresses soft radiation, while $J<2$ enhances it and connects to BFKL physics \cite{Chang:2025zib}.

{\bf{Detectors Involving Flavor:}} One can also measure energy flux on hadrons of a given flavor, for example $b$-hadrons or charmonium, defining detectors $\mathcal{E}_b(\hat n)$ or $\mathcal{E}_{J/\psi}(\hat n)$ \cite{Craft:2022kdo,Chen:2024nfl}. These play an important role in studying heavy-quark mass effects and the hadronization of heavy mesons and quarkonia.

{\bf{Detectors Involving Tracks:}} Detectors that measure energy only on charged particles, $\mathcal{E}_{\text{tr}}(\hat n)$, are used in most experimental measurements, since tracking provides far better angular resolution than calorimetry. Their theoretical description requires track functions, which are non-perturbative but universal \cite{Chen:2020vvp,Li:2021zcf,Jaarsma:2023ell}. Track functions, and their modification in heavy-ion collisions, are discussed further in \Sec{energy-correlators-heavy-ion}.

{\bf{Flavor Flux Correlators:}} The charge detector of Eq.~\eqref{eq:chargedet} can be constructed for any conserved $U(1)$ current. Choosing the vector currents of individual quark flavors, $J^\mu_f=\bar f\gamma^\mu f$, defines flavor flux detectors $\mathcal{Q}_f(\hat n)$, $f=u,d,s,c,b$, which weight each hadron by its net flavor quantum number (e.g.\ $+1$ for a $B^-$ and $-1$ for a $B^+$ in the case of $b$ flavor, following the sign of the $\bar b\gamma^\mu b$ current, which is opposite to the PDG bottomness convention)~\cite{Lee:2026bcq}. Their correlators $\langle \mathcal{Q}_f(\hat n_1)\cdots\mathcal{Q}_f(\hat n_N)\rangle$, and mixed correlators with energy or charge detectors, characterize how flavor is distributed in angle throughout the final state. For light flavors, these correlators are sensitive to the non-perturbative dynamics of hadronization, which determines how flavor is shared among the hadrons. For heavy flavors, however, the large quark mass $m_Q\gg\Lambda_{\rm QCD}$ takes the heavy flavor out of the low-energy theory, so that hadronization can redistribute it only at the level of $\Lambda_{\rm QCD}/m_Q$ power corrections. Heavy flavor flux correlators are therefore particularly clean perturbative observables. As a first application, the heavy-quark forward-backward asymmetry at the $Z$ pole, which shows the largest tension in global electroweak fits~\cite{ALEPH:2005ab}, was reformulated in Ref.~\cite{Lee:2026bcq} as the one-point $b$-flavor flux correlator, which is controlled by a mixed electroweak anomaly involving the heavy-quark flavor current and was computed to N$^3$LO. Flavor flux correlators can be measured with archival $e^+e^-$ data, at Belle~II and at future colliders, and in the nuclear context they provide a natural tool to follow heavy-flavor production and transport, for example in cold and hot nuclear matter.

\begin{figure}[tp]
\centering
\begin{subfigure}[t]{0.45\linewidth}
\panel{5.2cm}{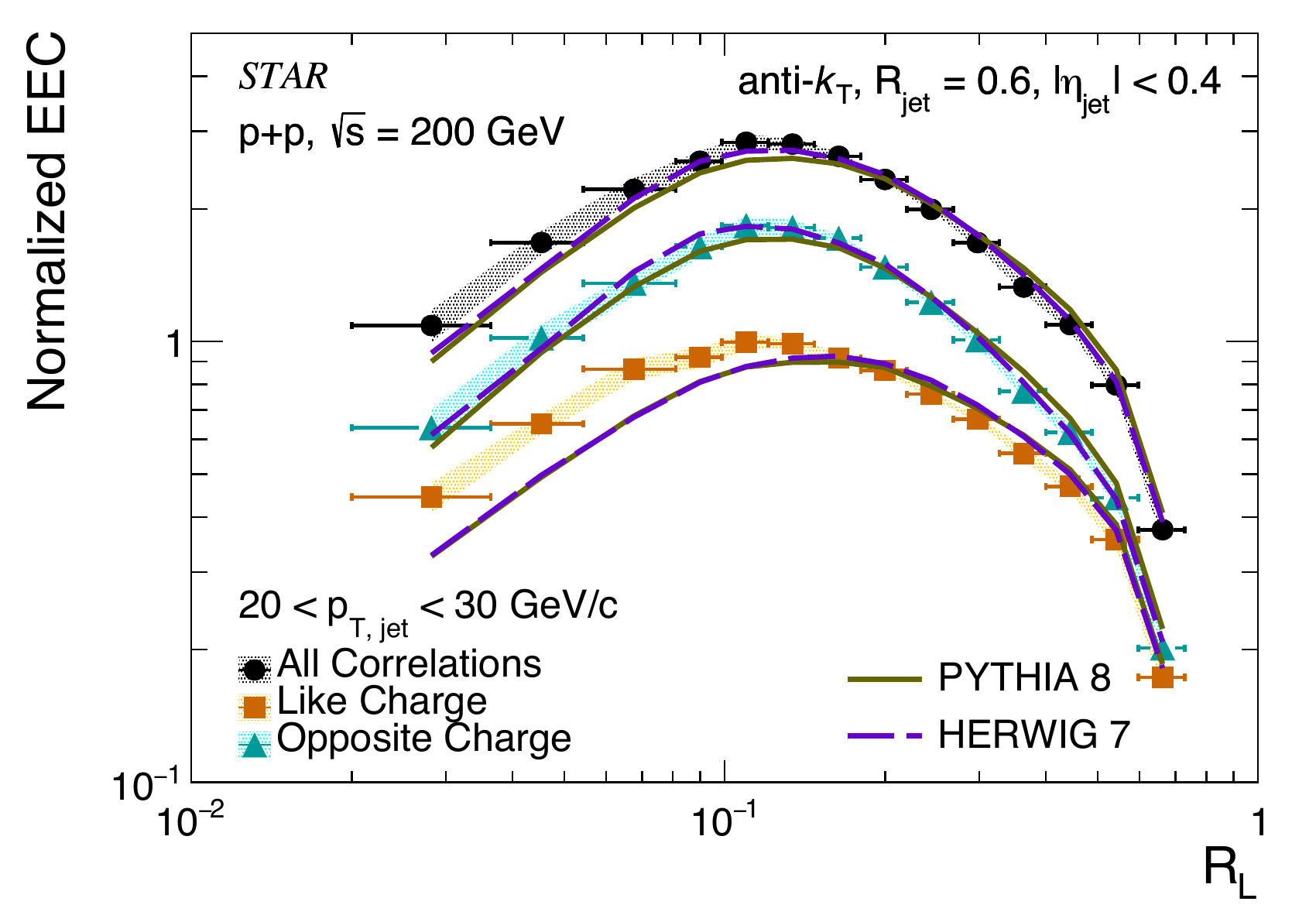}
\caption{}\label{fig:fig_STAR_charged_a}
\end{subfigure}\hfill
\begin{subfigure}[t]{0.45\linewidth}
\panel{5.2cm}{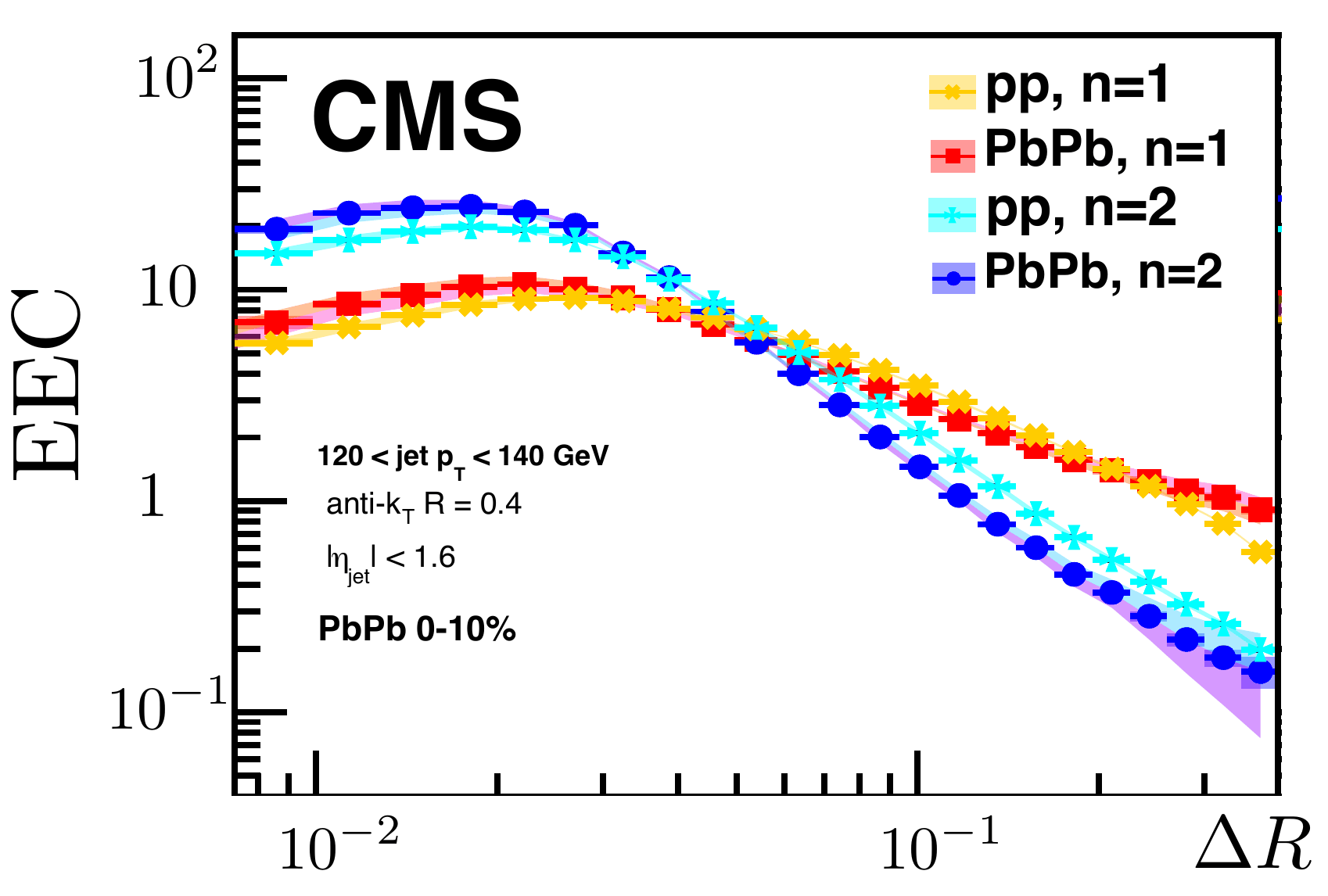}
\caption{}\label{fig:fig_STAR_charged_b}
\end{subfigure}\\[4pt]
\begin{subfigure}[t]{0.92\linewidth}
\panel{5.6cm}{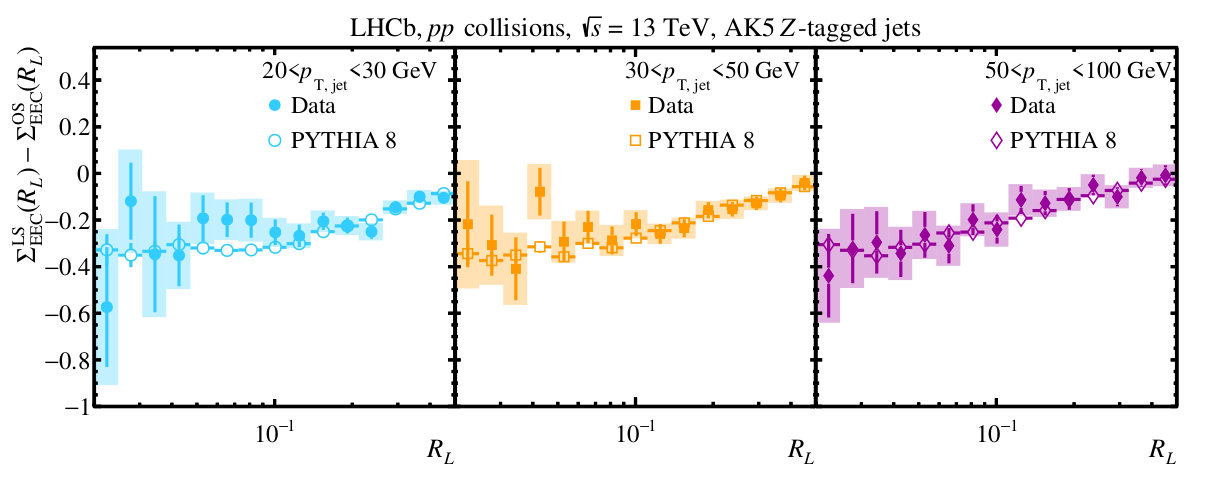}
\caption{}\label{fig:fig_STAR_charged_c}
\end{subfigure}
\caption{Experimental measurements of ``generalized detectors", which measure quantities beyond energy. (a) Measurements of the like-sign and opposite-sign correlators, $\langle \mathcal{E}_+ \mathcal{E}_+ \rangle$ and $\langle \mathcal{E}_- \mathcal{E}_+ \rangle$, in jets in $pp$ collisions at $\sqrt{s}=200$ GeV by the STAR collaboration. (b) Measurements of correlators of higher powers of the energy, $\mathcal{E}^n$ with $n=2$, by the CMS collaboration. (c) The difference between the like-sign (LS) and opposite-sign (OS) EEC in $Z$-tagged jets in $pp$ collisions at $\sqrt{s}=13$ TeV, in three bins of jet transverse momentum, measured by the LHCb collaboration 
and compared with \textsc{Pythia} 8. Figures from \cite{STAR:2025jut}, \cite{CMS:2024ovv,CMS:2025ydi}, and \cite{LHCb:2026bod}.
}
\label{fig:fig_STAR_charged}
\end{figure}

Experimental examples are shown in \Fig{fig:fig_STAR_charged}. \Fig{fig:fig_STAR_charged_a} shows a STAR measurement of the like-sign and opposite-sign correlators $\langle \mathcal{E}_+ \mathcal{E}_+ \rangle$ and $\langle \mathcal{E}_- \mathcal{E}_+ \rangle$ in jets at RHIC, and \Fig{fig:fig_STAR_charged_b} a CMS measurement of correlators of the squared energy, $\langle \mathcal{E}^2\mathcal{E}^2\rangle$~\cite{CMS:2024ovv,CMS:2025ydi}, which has been computed in Ref.~\cite{Gonzalez:2026aha}. At the LHC, charge-dependent energy correlators have been measured by ALICE in $pp$ and $p$-Pb collisions~\cite{ALICE:2026zyx} (\Sec{energy-correlators-pA}), and presented by LHCb 
in $Z$-tagged jets, which are dominated by light-quark-initiated jets~\cite{LHCb:2026bod}. \Fig{fig:fig_STAR_charged_c} shows the difference between the like-sign and opposite-sign correlators measured by LHCb. Opposite-sign pairs dominate, particularly at small angles, reflecting the local conservation of charge in hadronization, in which neighboring hadrons produced by string breaking tend to carry opposite charges. In these preliminary results, the difference is well described by \textsc{Pythia}, which implements the string-breaking picture. Measurements of this type in jets initiated by heavy quarks are a natural next step.

\begin{figure}[tp]
\centering
\includegraphics[width=0.55\textwidth]{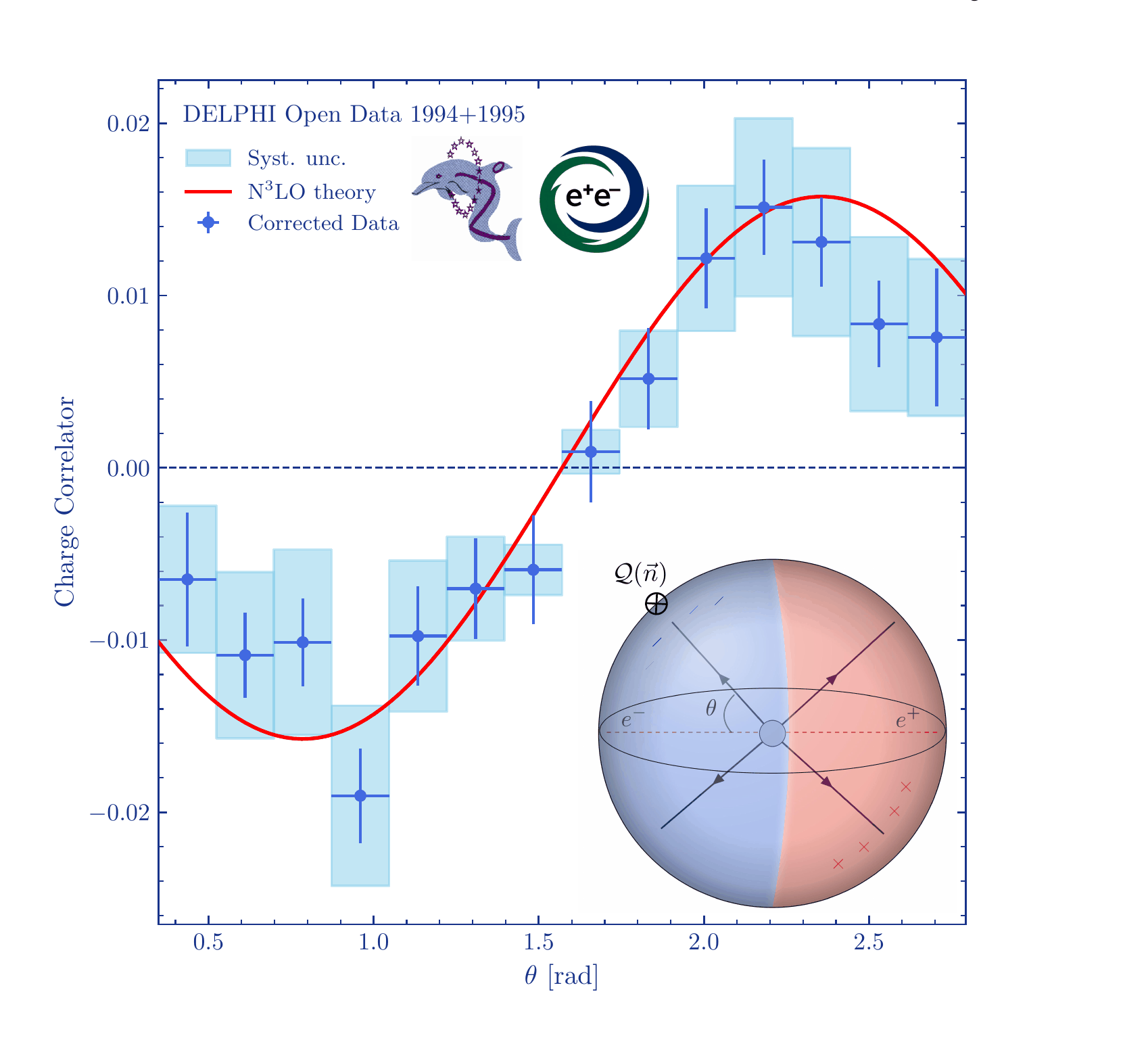}
\caption{The first measurement of the one-point charge-flux correlator, which records how the electric charge of the hadrons is distributed in angle, in $e^+e^-\to$ hadrons at $\sqrt s=m_Z$ using archival DELPHI data, compared with the N$^3$LO QCD prediction. The parity-odd modulation arises from a mixed electroweak anomaly involving the electromagnetic current. Figure from \cite{Zhang:2026emt,Zhang:2026esd}.}
\label{fig:delphi_charge}
\end{figure}

The one-point charge correlator has recently been measured for the first time. At the $Z$ pole, the chiral couplings of the $Z$ generate a parity-odd angular flow of electric charge in hadronic $Z$ decays, the physics underlying the forward-backward asymmetries measured at LEP and SLC. Traditionally these were measured by assigning a charge to each jet or hemisphere and reconstructing the quark direction, procedures that receive sizable QCD and hadronization corrections. The one-point charge correlator $\langle\mathcal{Q}(\hat n)\rangle$ instead measures the charge flux carried by all hadrons directly versus the polar angle $\theta$ to the beam, without reference to jets or quark directions. It is proportional to $\cos\theta$ (appearing as a $\sin 2\theta$ modulation once the solid-angle Jacobian is included), and its coefficient is a three-point function $\langle J_Z^\dagger\, J_{\rm em}\, J_Z\rangle$ of currents that is controlled by a mixed electroweak anomaly, so that it is protected against large QCD corrections~\cite{Zhang:2026emt,Zhang:2026esd}. Using archival DELPHI data, the first measurement of this correlator was recently performed~\cite{Zhang:2026emt,Zhang:2026vdo,Zhang:2026esd}, and is shown in \Fig{fig:delphi_charge}. It clearly exhibits the expected parity-odd modulation, in agreement with the N$^3$LO QCD prediction. Beyond its intrinsic interest for electroweak physics, this measurement establishes the experimental techniques needed to measure charge-weighted flux, in particular the control of charge misreconstruction, which are required for many of the spin and small-$x$ applications discussed later in this review.

The detector paradigm is therefore quite flexible, and these detectors can be combined arbitrarily in multi-point correlators. Many of them will appear in later sections of this review.





\subsection{A Summary of the Energy Correlator Family of Observables}\label{diff-eec}

\begin{figure}[tp]
\centering
\pairfig{5.0cm}{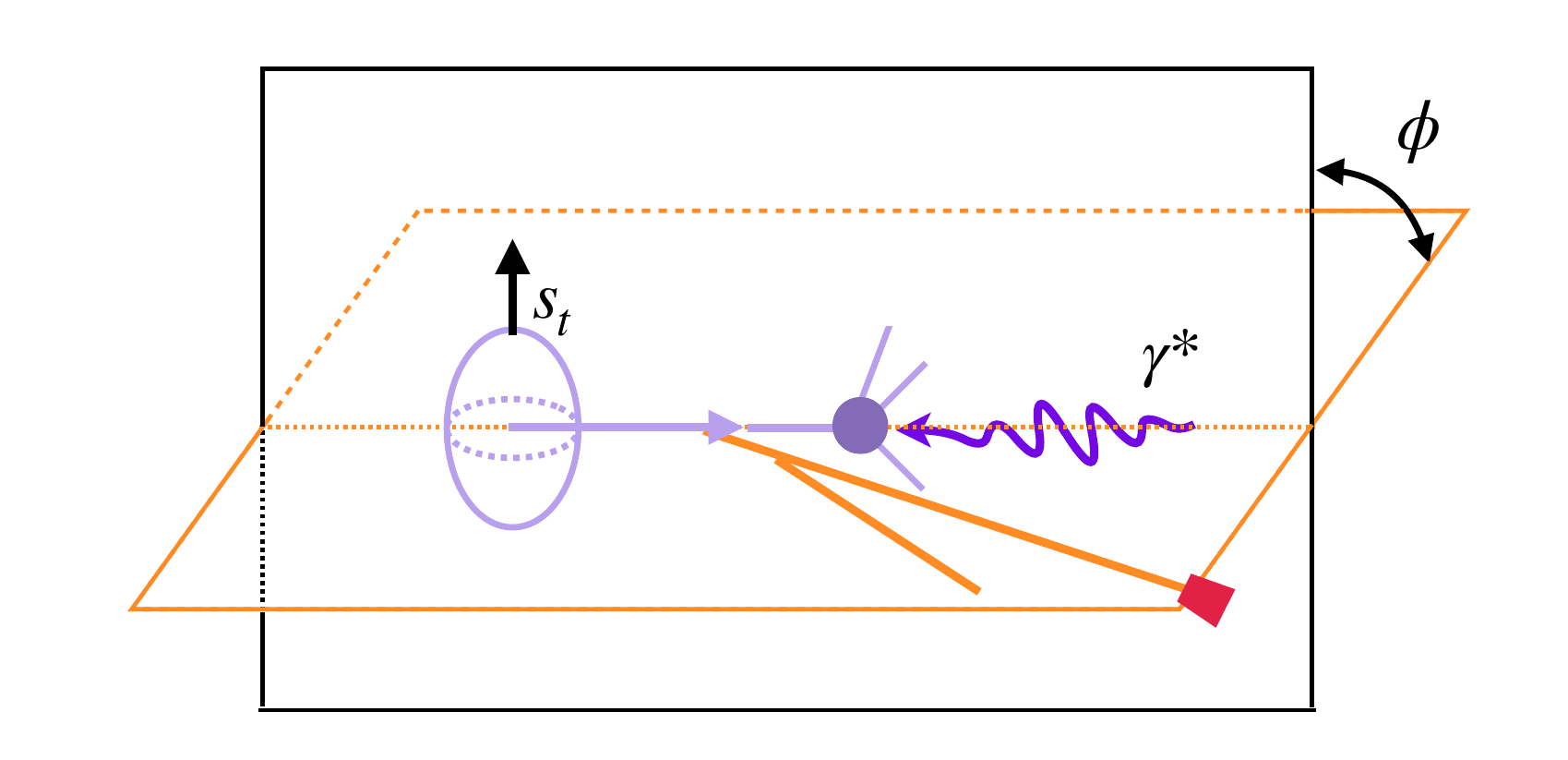}{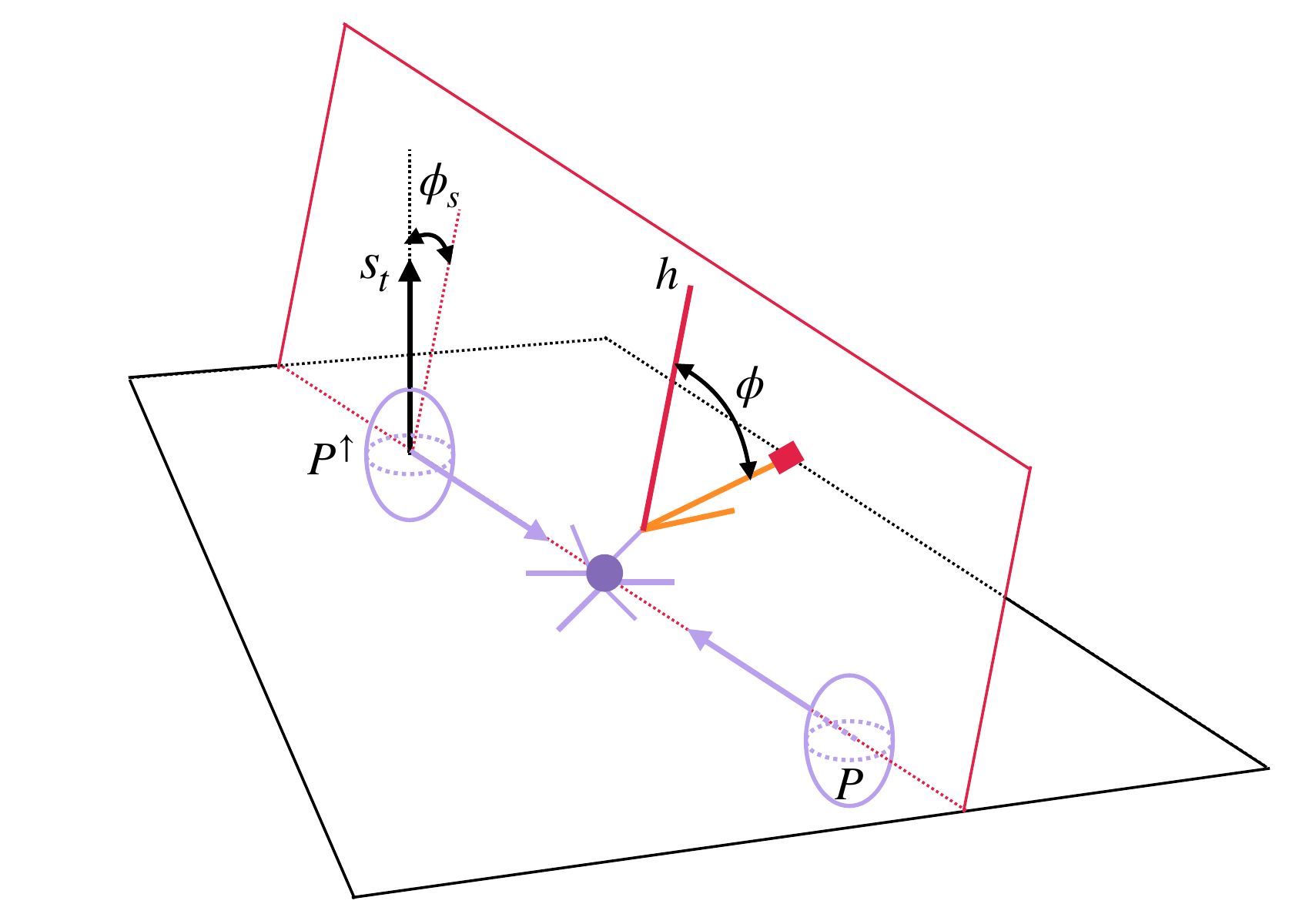}
\caption{In collisions involving preferred axes or spins, energy correlators provide powerful approaches to spin physics. Left: A nucleon energy correlator in a DIS collision, which is sensitive to the Sivers effect. Right: A semi-inclusive energy correlator in a polarized proton-proton collision, which is sensitive to the Collins effect. Figures from \cite{Liu:2024kqt}.}
\label{fig:diff_spins}
\end{figure}

Up to now we have focused on the simplest case, a spinless local source in the vacuum. Most collider systems in nuclear physics single out additional directions or particles: the beam axis, the spin of a polarized beam, an identified hadron, a heavy-flavor meson, and so on. Energy correlators generalize naturally to these situations, since they can depend not only on the angles between detectors, but also on the angles between each detector and these preferred directions. For example, in the presence of a spin $\vec s$, the one-point correlator $\langle \mathcal{E}(\hat n)\rangle$ can depend on $\vec s\cdot\hat n$, which makes energy correlators natural observables for spin physics. Two examples are shown in \Fig{fig:diff_spins}: a nucleon energy correlator in DIS, measured relative to the direction of the incoming nucleon, which is sensitive to the Sivers effect, and a semi-inclusive energy correlator in polarized proton-proton collisions, measured relative to an identified hadron, which is sensitive to the Collins effect. We discuss these in detail in \Sec{energy-correlators-for-hadron-and-nuclear-structure}.

\begin{figure}[tp]
    \centering
    \begin{subfigure}[b]{0.54\textwidth}
        \panel{6cm}{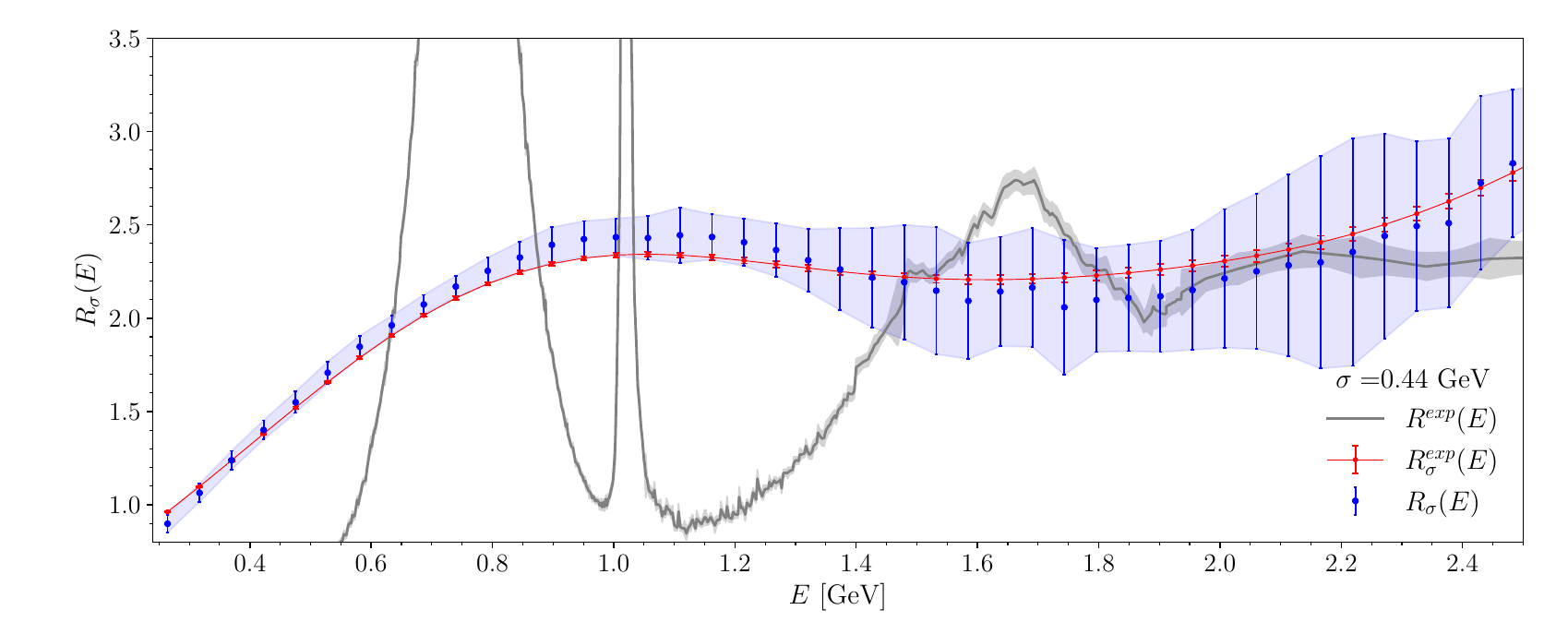}
        \caption{}
        \label{fig:smeared_R_ratio}
    \end{subfigure}\hfill
    \begin{subfigure}[b]{0.42\textwidth}
        \panel{6cm}{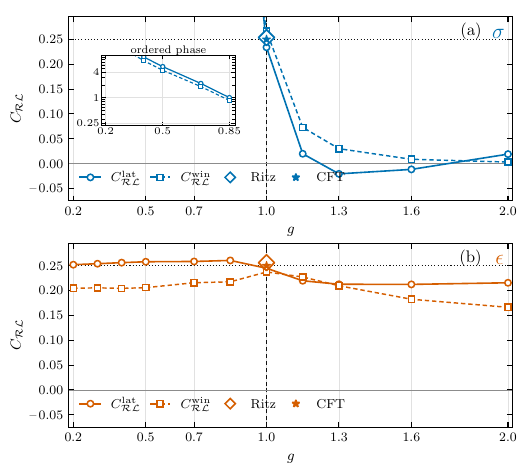}
        \caption{}
        \label{fig:ising_CRL}
    \end{subfigure}
    \caption{Non-perturbative approaches to correlators of energy flow. (a) Lattice QCD calculation of the $e^+e^-\to$ hadrons cross section ($R$-ratio) smeared over a width of $0.44$ GeV, compared with experimental data smeared in the same way. This is the zero-detector correlator $\langle JJ\rangle$. Figure from \cite{ExtendedTwistedMassCollaborationETMC:2022sta}. (b) Two-point correlator of left- and right-moving lattice energy detectors, $C_{\mathcal{R}\mathcal{L}}=\langle\mathcal{E}_R\mathcal{E}_L\rangle$, in the transverse-field Ising chain in $1+1$ dimensions, as a function of the transverse field $g$, for wave packets created by the spin operator $\sigma$ (upper) and the energy operator $\epsilon$ (lower). Circles and squares show a static construction and a real-time construction based on energy flow through a cut in the chain, and the stars show the CFT prediction at the critical point $g=1$. Figure from \cite{Barata:2026aoq}.}
    \label{fig:nonpert}
\end{figure}

\begin{table}[tp]
\centering
\small
\renewcommand{\arraystretch}{1.35}
\setlength{\tabcolsep}{5pt}
\begin{tabular}{>{\bfseries}l p{4.3cm} p{3.3cm} p{5.0cm}}
\toprule
\textbf{Acronym} & \textbf{Full name} & \textbf{Collision systems} & \textbf{Applications} \\
\midrule
EEC & Energy-energy correlator & $e^+e^-$, $pp$, $pA$, $AA$, $eA$ & Precision $\alpha_s$, Collins-Soper kernel, confinement, nuclear modification \\
E$^3$C / EEEC & Energy-energy-energy correlator & $e^+e^-$, $pp$, $AA$ & Precision $\alpha_s$, medium response, jet wakes \\
PENC / EEC$_\nu$ & Projected $N$-point energy correlator ($N$ may be non-integer) & $e^+e^-$, $pp$, $AA$ & Precision $\alpha_s$, scaling of nuclear modification \\
OPEC & One-point energy correlator & $e^+e^-$ (indirect), $pp$, $ep$, $eA$ & Confinement, transversity, gluon polarization, saturation \\
TEEC & Transverse energy-energy correlator & $pp$, $pA$, $ep$, $eA$ & Precision $\alpha_s$, Collins-Soper kernel, saturation, cold nuclear matter \\
NEC & Nucleon energy correlator & $ep$, $eA$ & Target fragmentation, spin physics, saturation, odderon \\
SIEC (FEC) & Semi-inclusive energy correlator, measured around an identified hadron (its non-perturbative input, the fragmenting energy correlator) & $e^+e^-$, $ep$, $pp$ & TMD moments, Collins effect, hadronization \\
QEC & Quarkonium energy correlator & $pp$ & Quarkonium production mechanisms \\
QC / QQC & One-point charge correlator / charge-charge correlator & $e^+e^-$, $pp$, $ep$ & Electroweak anomalies and forward-backward asymmetries, hadronization, Sivers effect \\
FFC & Flavor flux correlator & $e^+e^-$ & Heavy-quark forward-backward asymmetries, heavy-flavor production \\
\bottomrule
\end{tabular}
\caption{Summary of energy correlator observables discussed in this review, the collision systems in which they have been measured or proposed, and their main applications in nuclear physics.}
\label{tab:energy_correlators}
\end{table}

\begin{table}[tp]
\centering
\small
\renewcommand{\arraystretch}{1.25}
\setlength{\tabcolsep}{4pt}
\begin{tabular}{l l l p{5.3cm} l}
\toprule
\textbf{Experiment} & \textbf{System} & $\sqrt{s_{(NN)}}$ & \textbf{Observable} & \textbf{Ref.} \\
\midrule
ALEPH (archival) & $e^+e^-$ & 91.2 GeV & Track EEC & \cite{Electron-PositronAlliance:2025fhk} \\
DELPHI (archival) & $e^+e^-$ & 91.2 GeV & Track EEC & \cite{Zhang:2025nlf} \\
DELPHI (archival) & $e^+e^-$ & 91.2 GeV & One-point charge correlator & \cite{Zhang:2026emt,Zhang:2026vdo,Zhang:2026esd} \\
H1 & $ep$ & 319 GeV & Energy correlator in the Breit frame (preliminary) & \cite{H1:2024dof} \\
ATLAS & $pp$ & 7, 8, 13 TeV & TEEC in multijet events; $\alpha_s$ determination & \cite{ATLAS:2015yaa,ATLAS:2017qir,ATLAS:2023tgo} \\
CMS Open Data & $pp$ & 7 TeV & EEC and E$^3$C (non-Gaussianity) in jets & \cite{Komiske:2022enw,Chen:2022swd} \\
CMS & $pp$ & 13 TeV & EEC and E$^3$C in jets; $\alpha_s$ from E$^3$C/EEC & \cite{CMS:2024mlf} \\
CMS & $pp$ ($Z$+jet) & 13 TeV & Resolved four-point energy correlator in jets (preliminary) & \cite{CMS:2026dga} \\
ALICE & $pp$ & 5.02 TeV & EEC in charged-particle jets & \cite{ALICE:2024dfl} \\
ALICE & $pp$ & 13 TeV & EEC in charm-tagged jets & \cite{ALICE:2025igw} \\
STAR & $pp$ & 200 GeV & EEC in jets, including charge-selected correlators & \cite{STAR:2025jut} \\
STAR & $pp$ & 200 GeV & E$^3$C/EEC and charge-weighted correlators in jets (preliminary) & \cite{Tamis:2025rog} \\
STAR & $p^\uparrow p$ & 200 GeV & Spin asymmetries of OPEC and EEC in jets & \cite{STARCollaboration:2026kaa} \\
STAR & $pp$ & 500 GeV & $J/\psi$ energy correlator (preliminary) & \cite{talk_Shen} \\
CMS & Pb-Pb, $pp$ & 5.02 TeV & EEC and $\langle\mathcal{E}^2\mathcal{E}^2\rangle$ in jets & \cite{CMS:2024ovv,CMS:2025ydi} \\
CMS & Pb-Pb, $pp$ & 5.02 TeV & EEC of charged particles in $Z$+jet events, without a jet algorithm (preliminary) & \cite{CMS:2025jam} \\
ALICE & Pb-Pb, $p$-Pb, $pp$ & 5.02 TeV & EEC in charged-particle jets (Pb-Pb preliminary) & \cite{talk_Ananya,ALICE:2026giw} \\
ALICE & $pp$, $p$-Pb & 5.02 TeV & Charge-dependent EECs in jets & \cite{ALICE:2026zyx} \\
STAR & Ru+Ru, Zr+Zr & 200 GeV & EEC in jets (preliminary) & \cite{talk_Tamis} \\
LHCb & $pp$ ($Z$+jet) & 13 TeV & EEC and charge-dependent (like-/opposite-sign) EEC in $Z$-tagged jets  & \cite{LHCb:2026bod} \\
sPHENIX & $pp$ & 200 GeV &  Transverse EEC & \cite{talk_Grossberndt} \\
\bottomrule
\end{tabular}
\caption{A summary of modern measurements of energy correlators discussed in this review. They cover a broad range of energies and collision systems. Some entries are listed for completeness and are not discussed in detail in the text.}
\label{tab:measurements}
\end{table}

Because of this flexibility, many variants of the energy correlator have been proposed and measured. Although they are all expectation values of the same energy flow operator (or its generalizations from \Sec{charge-eec}), evaluated in different states and with different reference directions, several of them have acquired their own names. For convenience, in Table~\ref{tab:energy_correlators} we collect the acronyms used in the literature, together with the collision systems in which they have been measured or proposed and their main applications in nuclear physics. The physics of each is discussed in the sections that follow. The measurements that have been performed so far are collected in Table~\ref{tab:measurements}. Among these, higher-point correlators deserve special mention. Correlators with $N>2$ detectors can be studied either with full dependence on the shape formed by the detectors, as for the three-point correlator of \Fig{fig:multipoint}, or projected onto the largest angular separation, giving the projected $N$-point correlators, which can be analytically continued in $N$~\cite{Chen:2020vvp,Chen:2022swd,Budhraja:2026pyi}. Such correlators are the analogue of non-gaussianities in the CMB, and, as we will see in \Sec{energy-correlators-heavy-ion}, provide a powerful handle for disentangling different physical effects in nuclear collisions.

\subsection{Towards Non-Perturbative Calculations}\label{nonpert-eec}

Writing collider measurements in terms of operators of the underlying theory has two main theoretical benefits. The first is that operator techniques, most importantly the OPE, become available. The light-ray OPE is used throughout this review, and it is what allows universal behavior (scaling laws, power corrections, and the matrix elements that multiply them) to be identified. The second is that an operator definition is a prerequisite for any genuinely non-perturbative calculation, since lattice QCD, quantum simulation and the bootstrap all compute matrix elements of operators rather than cross sections of partons. Because so many of the questions of interest in nuclear physics are non-perturbative, we expect this second point to become increasingly important, and we briefly summarize the current status.

The most developed non-perturbative tool is lattice QCD. Lattice calculations are performed in Euclidean signature, and real-time quantities such as cross sections must be recovered from Euclidean correlators, which is an ill-posed inverse problem. A practical way forward, already anticipated in the early days of QCD \cite{Poggio:1975af}, is to compute the cross section smeared over a finite energy window. Methods to carry out this program were developed in \cite{Hansen:2017mnd,Hansen:2019idp,Bulava:2021fre}, and have now been used in full lattice QCD computations of the smeared $R$-ratio \cite{ExtendedTwistedMassCollaborationETMC:2022sta,ExtendedTwistedMass:2025tpc} and of inclusive $\tau$ decays \cite{ExtendedTwistedMass:2024myu}; see \cite{Rothkopf:2022fyo,Bergamaschi:2023xzx,Bulava:2023mjc,Blum:2024hyr,Bruno:2024fqc,Hashimoto:2025ohw,Jay:2025dzl} for further developments. \Fig{fig:smeared_R_ratio} shows the lattice result for the $R$-ratio smeared with a width of $0.44$ GeV, which agrees well with the correspondingly smeared data. In the language of this section, this is a first-principles calculation of the ``zero-detector'' correlator $\langle JJ\rangle$. The natural next target is to insert one or two energy flow operators, i.e.\ to compute smeared one- and two-point energy correlators in the few-GeV region. Although lattice spacings limit such calculations to relatively low energies, this is precisely the region explored by BESIII and a future Super Tau-Charm Facility, and where confinement effects are largest (see \Sec{ec}). Lattice QCD has also begun to contribute directly to TMD physics: the Collins-Soper kernel, which governs the back-to-back region of the EEC, can be computed on the lattice~\cite{Shanahan:2020zxr,Shanahan:2021tst,LatticePartonLPC:2023pdv,Avkhadiev:2023poz,Avkhadiev:2024mgd,Bollweg:2024zet} and combined with collider data \cite{Avkhadiev:2025wps}.

Quantum simulation offers a complementary route, since it works directly in real time. First studies of energy and charge correlators in low-dimensional lattice gauge theories and scalar field theories on quantum hardware and classical emulators have been carried out in \cite{Barata:2024apg,Lee:2024jnt,Cao:2026nyj,Barata:2026aoq}. In Ref.~\cite{Lee:2024jnt}, for example, energy correlators were obtained from the real-time evolution of a lattice gauge theory.

A basic conceptual question for any such calculation is how a detector, which in the continuum sits at null infinity, can be realized in a finite system evolved for a finite time. Ref.~\cite{Barata:2026aoq} addressed this in the transverse-field Ising chain in $1+1$ dimensions, defining a lattice detector, using only energy conservation, as the net energy that flows through a cut in the chain during a time window, after a wave packet has passed but before reflections from the boundary return. At the critical point, where the chain is described by the two-dimensional Ising CFT, the correlator $\langle\mathcal{E}_R\mathcal{E}_L\rangle$ between the left- and right-moving detectors agrees with the CFT prediction, which saturates the unitarity bound of $1/4$ for scalar states, at the level of a few percent (\Fig{fig:ising_CRL}). Since the construction requires only energy conservation, it remains meaningful away from criticality and in higher dimensions, and the Ising chain can already be realized in analog quantum simulators such as arrays of Rydberg atoms. Quantum simulation is being actively developed within the nuclear physics community (see \cite{Bauer:2022hpo,Bauer:2023qgm} for reviews), and the operator definition makes energy correlators a natural target. In the longer term we expect such computations to be most powerful when combined with factorization, where they would supply the non-perturbative matrix elements appearing in the factorization theorems discussed below. Finally, in conformal field theories the numerical conformal bootstrap has recently been used to obtain non-perturbative results for energy correlators \cite{Dempsey:2025yiv}, the first numerical-bootstrap determination of a collider observable.




\section{Energy Correlators for Confinement}\label{confinement-eec}

Understanding how quarks and gluons are converted into hadrons remains one of the central open problems in QCD. Traditionally, hadronization is studied through identified-hadron spectra and fragmentation functions, or modeled in event generators. Energy correlators offer a complementary approach: because they probe the theory at a scale set by the angle between detectors, the transition from partons to hadrons appears as a change in the behavior of the correlator at a definite angular scale, which can be measured and, increasingly, computed from first principles. In this section we discuss four examples. We begin with the one-point correlator at low energies, where confinement changes the angular distribution of energy in $e^+e^-$ annihilation (\Sec{ec}). We then discuss the two confinement transitions of the two-point correlator identified in \Sec{standard-eec-definitions-kinematics-and-regime-structure}: near $z\to1$, where it enters through the non-perturbative Collins-Soper kernel (\Sec{collins-eec}), and in the collinear limit, where it is described by dihadron fragmentation functions (\Sec{dihadron-eec}). Finally, we discuss energy correlators measured around an identified hadron, which provide information on the hadronization of specific hadron species (\Sec{siec-confinement}).

\subsection{One-Point Energy Correlator}\label{ec}

The one-point energy correlator (OPEC) is the simplest member of the energy-correlator family. Instead of measuring pairwise energy correlations, it measures the angular distribution of energy flow relative to a chosen reference direction. For the OPEC induced by a vector current like in $e^+e^-$ annihilation, rotational invariance and energy positivity fix the one-point energy distribution up to a single parameter~\cite{Basham:1977iq,Hofman:2008ar,Zhiboedov:2013opa,Riembau:2024tom,Riembau:2025wjc}
\begin{eqnarray}
\label{eq:opec_vector_current}
\langle {\cal E}(\hat n)\rangle
=
\frac{\langle E\rangle}{4\pi}
\left[
1+a_{2}
\left(
\frac{1}{2}\sin^2\theta-\frac{1}{3}
\right)
\right]\,,
\qquad
-\frac{3}{2}\leq a_{2}\leq 3\,,
\end{eqnarray}
where $\theta$ is measured from the beam axis and $\langle E\rangle=Q$ is the total energy. The bounds on $a_2$ are the conformal collider bounds of Hofman and Maldacena~\cite{Hofman:2008ar}. They follow from requiring that the energy flux be positive in every direction for an arbitrary polarization $\hat\epsilon$ of the source, for which the distribution is $1+a_2(|\hat\epsilon\cdot\hat n|^2-1/3)$; the form above, with $\theta$ measured from the beam, follows after averaging over the transverse polarizations of the virtual photon. (In \Sec{eec-neutron} the analogous angle is instead measured from the polarization vector.) The two endpoints are saturated by free theories with different matter content, and are familiar from elementary QED: a pair of free fermions produced by a virtual photon has the angular distribution $1+\cos^2\theta$, corresponding to $a_2=-3/2$, while a pair of free scalars has the distribution $\sin^2\theta$, corresponding to $a_2=3$. QCD provides a particularly interesting realization of this observable, since it interpolates between the two. At high energies the vector current produces nearly free quarks, and $a_2$ is close to the fermionic value. At low energies, confinement forces the same current to produce a few hadrons, and in the region of the $\rho$ resonance the dominant final state is a pair of pions, i.e.\ of scalars. The one-point correlator is therefore a remarkably simple, single-number probe of how confinement reorganizes the angular distribution of energy. Its energy dependence can be reconstructed by matching perturbative QCD at high energies with chiral perturbation theory and exclusive hadronic channels at low energies.

\begin{figure}[tp]
\centering
\includegraphics[width=.82\textwidth]{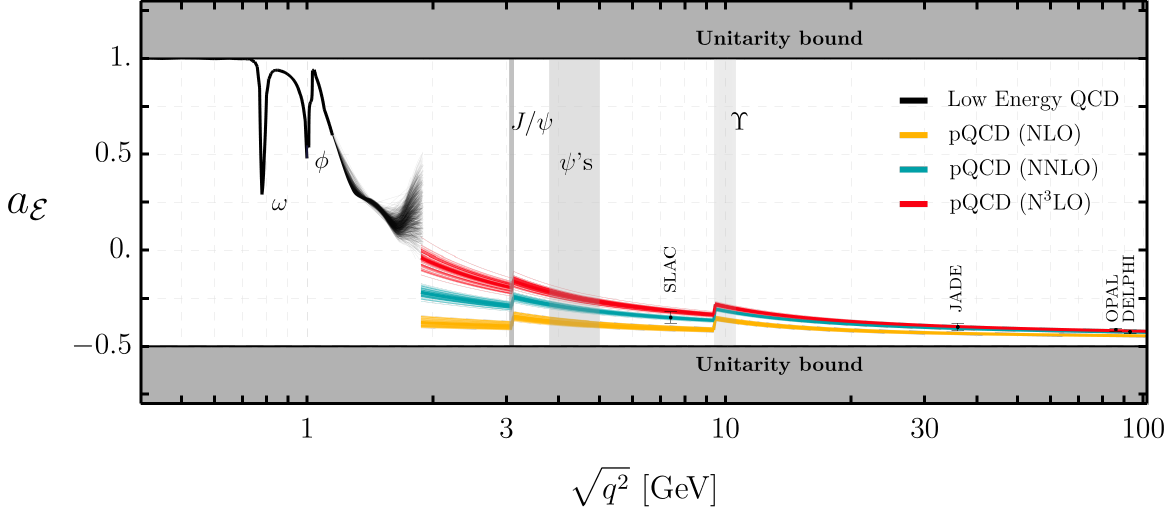}
\caption{
QCD flow of the OPEC parameter \(a_{\cal E}  = a_2/3\) as a function of the center-of-mass energy.
The gray regions are excluded by the energy-positivity bound
\(-1/2\leq a_{\cal E}\leq 1\).  The black band denotes the low-energy QCD reconstruction,
while the colored curves show perturbative-QCD predictions at increasing fixed-order
accuracy.  Existing indirect determinations from SLAC, JADE, OPAL, and DELPHI are also shown.
The low-energy and charmonium regions are especially important for testing how the
fermionic short-distance energy flow is reorganized into hadronic degrees of freedom.
Figure from Ref.~\cite{Riembau:2025wjc}.
}
\label{fig:opec_qcd_flow}
\end{figure}

\Fig{fig:opec_qcd_flow} shows the resulting theoretical estimate of $a_{2} = 3 a_{\cal E}$ as a function of energy~\cite{Riembau:2025wjc}. At high energies, $a_2$ approaches the fermionic end of the allowed region. At low energies, the current produces a small number of exclusive hadronic channels, several of which are fixed by symmetry to lie at the boundaries: two-pseudoscalar states saturate the upper (scalar) endpoint, while three-pseudoscalar and vector-pseudoscalar channels, governed by the anomalous Wess-Zumino-Witten interaction, are driven toward the lower endpoint~\cite{Riembau:2025wjc}. The energy dependence of $a_2$ thus traces the transition from hadronic to partonic degrees of freedom.

Existing information on $a_{2}$ is indirect, and relies on reinterpreting measurements of the longitudinal and transverse fragmentation functions, or related inclusive observables. A direct measurement of the angular distribution of energy would test the confinement-driven flow in \Fig{fig:opec_qcd_flow}, and requires only calorimetric information, with no need to identify or reconstruct individual hadrons. BESIII, and in the future the Super Tau-Charm Facility, cover precisely the energy range in which $a_{2}$ is expected to change most rapidly~\cite{BESIII:2020nme,Achasov:2023gey}, and archival data at higher energies could provide the complementary perturbative baseline. We will see in \Sec{eec-neutron} that the same one-point observable, and the same positivity bounds, also arise for low-energy neutrons.

\subsection{Collins-Soper Kernel}\label{collins-eec}

Historically, TMD factorization and the Collins-Soper kernel were first formulated precisely for the back-to-back EEC~\cite{Collins:1981uk}, followed by early resummation studies~\cite{Kodaira:1981nh,deFlorian:2004mp}, so that the EEC is in a sense the original TMD observable. In \Sec{back-to-back-eec-in-the-tmd-and-precision-regime} we saw that the back-to-back limit of the EEC is described by TMD factorization, with the soft function given by a correlator of Wilson lines, and that the perturbative description is now available at N$^4$LL. This makes the back-to-back EEC in $e^+e^-$ annihilation an attractive laboratory for TMD dynamics, free of the complications of incoming hadrons and of identified-hadron fragmentation functions. At the current level of precision, however, the perturbative description alone is not sufficient: the behavior of the rapidity evolution at large $b_\perp$, which is encoded in the non-perturbative Collins-Soper kernel, becomes numerically important, together with other non-perturbative corrections~\cite{Jaarsma:2025tck}. Recall that the Collins-Soper kernel $K(b_\perp,\mu)$ governs the dependence of TMD distributions on the rapidity scale $\zeta$, $\partial\ln \tilde F(b_\perp;\zeta,\mu)/\partial\ln\sqrt{\zeta}=K(b_\perp,\mu)$, and is therefore responsible for the energy dependence of TMD observables. It is universal, i.e.\ the same in $e^+e^-$ annihilation, SIDIS and Drell-Yan. It is perturbative for $b_\perp\ll 1/\Lambda_{\rm QCD}$, but at larger $b_\perp$ it must be modeled, typically by a function that grows like $b_\perp^2$ at intermediate $b_\perp$, or extracted from data or the lattice. The EEC therefore provides a new way to constrain the Collins-Soper kernel, and several analyses have recently appeared~\cite{Kang:2024dja,Cuerpo:2025zde,Avkhadiev:2025wps,Jaarsma:2025tck,Aglietti:2026bhu}.

\begin{figure}[tp]
\centering
\pairfig{5.0cm}{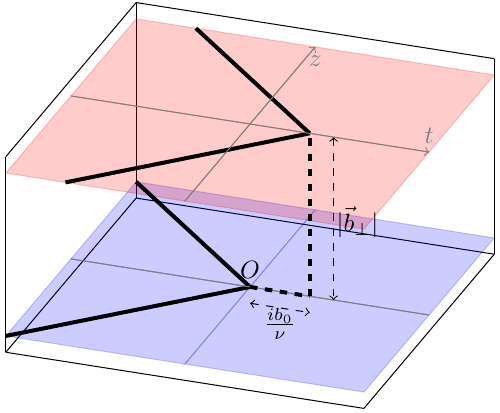}{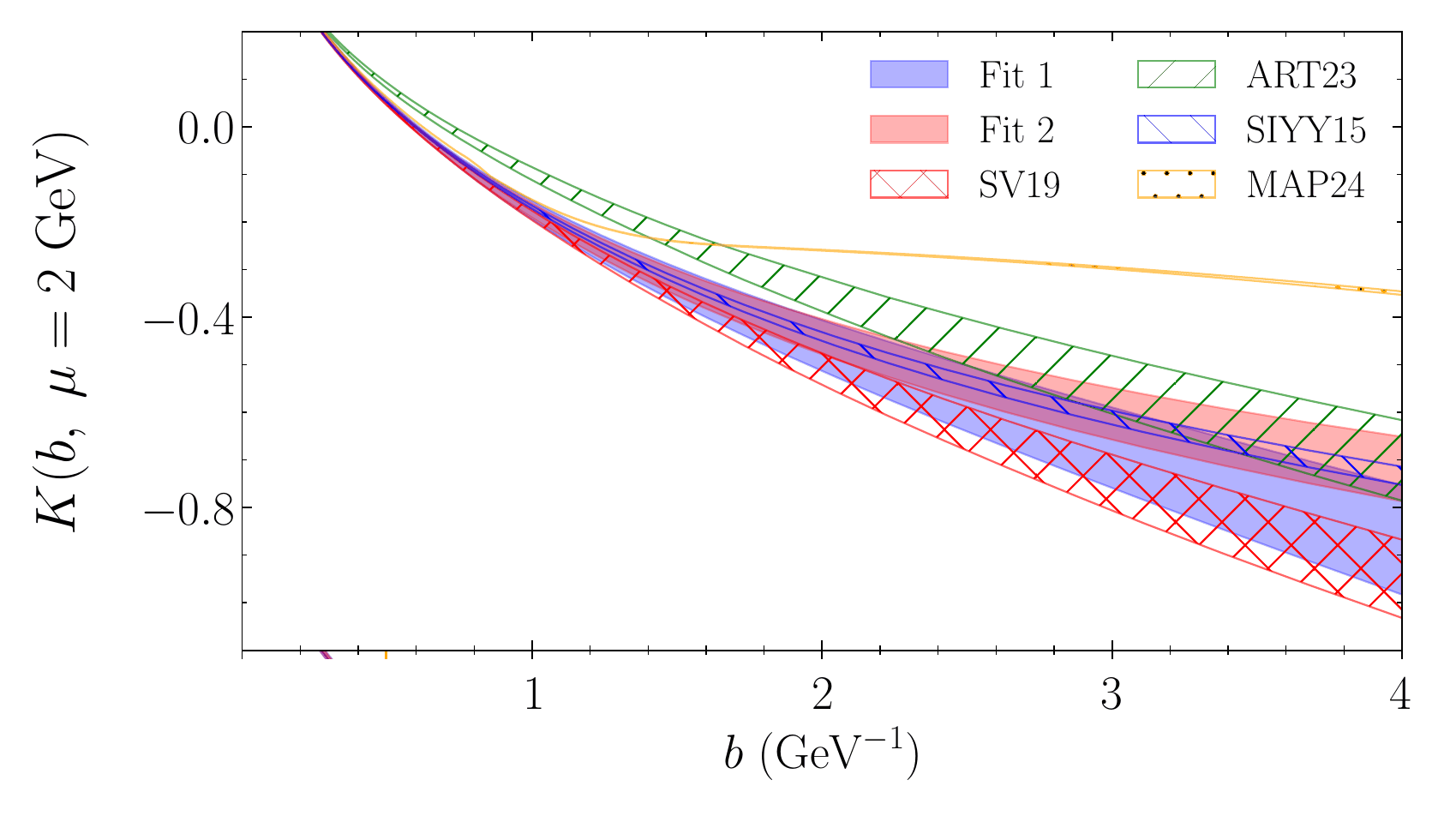}
\caption{Left: The Wilson line matrix element whose rapidity evolution defines the Collins-Soper kernel appearing in the back-to-back energy correlator. Right: A comparison of the Collins-Soper kernel $K(b, \mu=2 \rm{GeV})$ extracted from the EEC in Ref.~\cite{Kang:2024dja} with other phenomenological extractions~\cite{Scimemi:2019cmh,Sun:2014dqm,Moos:2023yfa,Bacchetta:2024qre}. Left figure from \cite{Moult:2018jzp}. Right figure from Ref.~\cite{Kang:2024dja}. }
\label{fig:CS}
\end{figure}

In Ref.~\cite{Kang:2024dja}, $\alpha_s(m_Z)$ and the non-perturbative Collins-Soper kernel were fitted simultaneously to back-to-back EEC data at N$^3$LL accuracy. The resulting kernel is compared with other phenomenological determinations in \Fig{fig:CS}. Ref.~\cite{Cuerpo:2025zde} revisited this strategy at N$^4$LL and concluded that existing data constrain the kernel only weakly, but that a measurement at the $5\%$ level at Belle~II would provide a significant improvement. Ref.~\cite{Avkhadiev:2025wps} combined experimental information with lattice QCD calculations of the kernel, illustrating the interplay with the non-perturbative methods discussed in \Sec{nonpert-eec}; lattice calculations of the kernel have been performed by several groups~\cite{Shanahan:2020zxr,Shanahan:2021tst,LatticePartonLPC:2023pdv,Avkhadiev:2023poz,Avkhadiev:2024mgd,Bollweg:2024zet}. The older $e^+e^-$ data sets used in these analyses are calorimetric and do not exploit the angular resolution of tracking. The recent re-analysis of archival ALEPH data at the $Z$ pole~\cite{Electron-PositronAlliance:2025fhk}, which uses tracks and is fully corrected for detector effects, therefore provides an important new input; it has been included, together with N$^3$LL resummation matched to NNLO, in the global analysis of Ref.~\cite{Aglietti:2026bhu}.

The Collins-Soper kernel also has a simple physical interpretation. It is the rapidity anomalous dimension of the soft function, i.e.\ it describes how the vacuum expectation value of the Wilson lines in the left panel of \Fig{fig:CS}, separated by a transverse distance $b_\perp$, changes under boosts. At small $b_\perp$ it is controlled by the cusp anomalous dimension, i.e.\ by the flux-tube picture of \Sec{back-to-back-eec-in-the-tmd-and-precision-regime}. Once $b_\perp\sim 1/\Lambda_{\rm QCD}$, the Wilson lines probe the color flux between the receding charges at distances where it is confined, so that the non-perturbative kernel measures how the confining vacuum responds to a pair of rapidly separating color sources. The back-to-back EEC isolates this physics in the simplest possible setting, a color-singlet source in vacuum with no hadrons in the initial state, and comparisons of the kernel extracted from the EEC with those from Drell-Yan and SIDIS, and from lattice QCD, provide a direct test of its universality.

\subsection{The Collinear Confinement Transition and Dihadron Fragmentation Functions}\label{dihadron-eec}

  \begin{figure}[tp]
  \centering
  \includegraphics[width=0.4\linewidth]{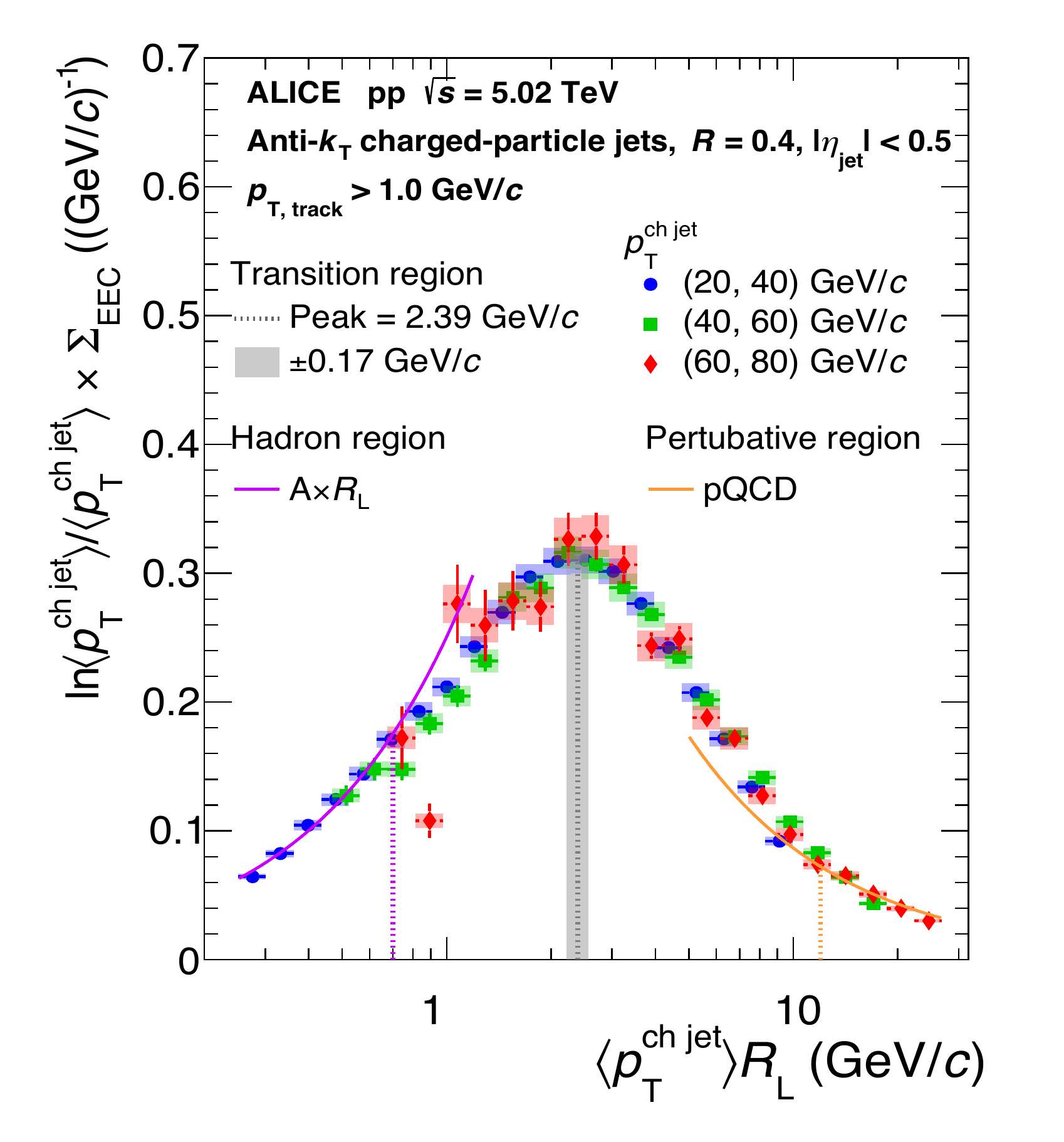}\qquad \qquad
  \includegraphics[width=0.4\linewidth]{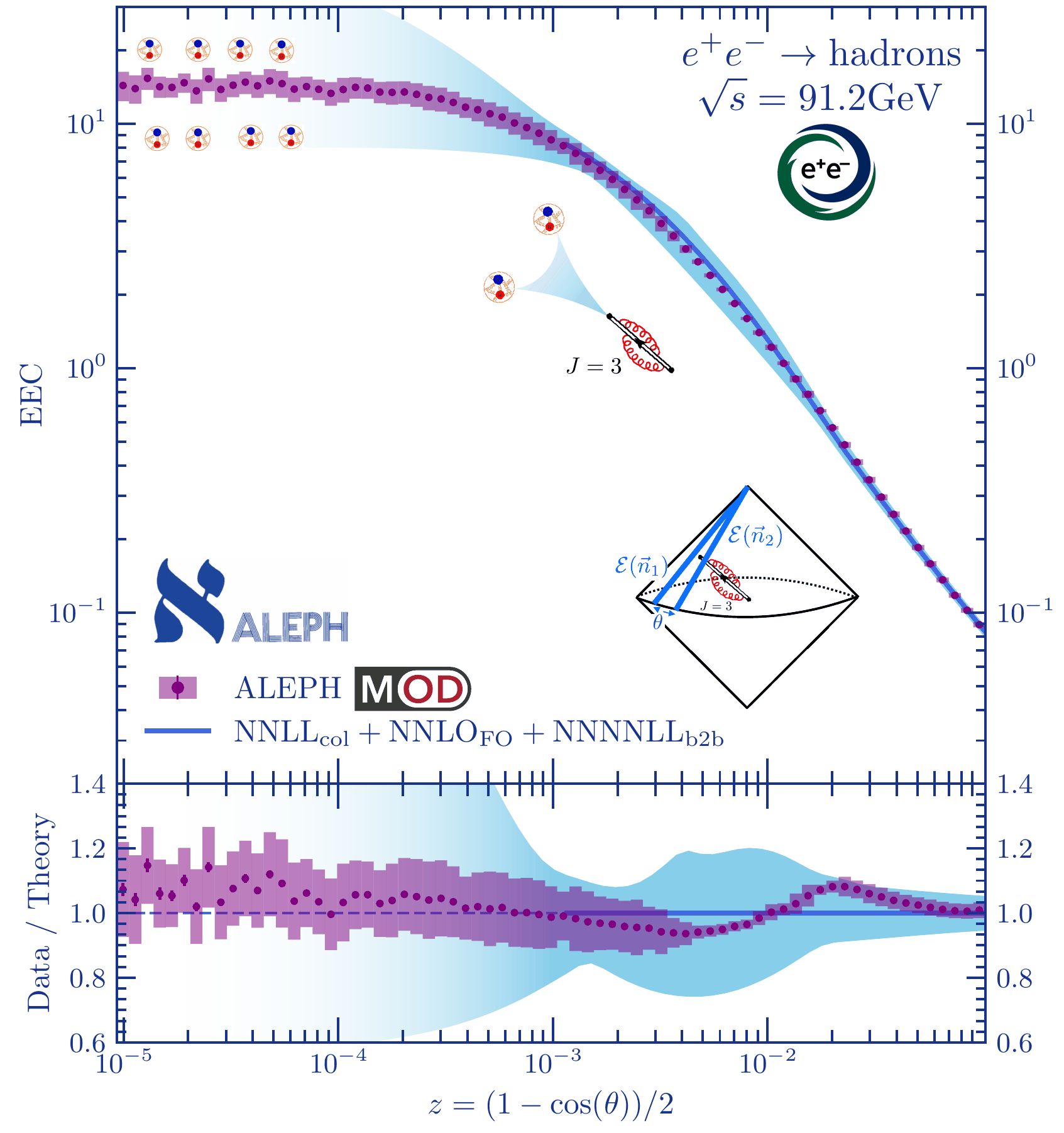}
  \caption{The confinement transition in the small-angle EEC, measured in jets in proton-proton collisions (left) and in electron-positron annihilation (right). In both cases the distribution changes from the anomalous-dimension scaling of weakly coupled quarks and gluons at large angles to the integer scaling of free hadrons at small angles. Note that the two plots use different Jacobians. Figures from \cite{ALICE:2024dfl} and \cite{Electron-PositronAlliance:2025fhk}.
  }
  \label{fig:alice_eec}
  \end{figure}

\Fig{fig:alice_eec} shows the small-angle EEC measured in jets at the LHC and in $e^+e^-$ annihilation. Reading the plots from large to small angles, three regions can be distinguished:
\begin{itemize}
\item a \emph{perturbative region}, $Q\sqrt z\gg\Lambda_{\rm QCD}$, where the correlator follows the anomalous-dimension scaling of \Sec{small-angle-eec}, up to small power corrections;
\item a \emph{transition region}, $Q\sqrt z\sim$ few $\Lambda_{\rm QCD}$, where the distribution turns over, and whose location scales with $1/Q$, i.e.\ it occurs at a fixed transverse momentum between the two detected particles;
\item a \emph{free-hadron region}, $Q\sqrt z\ll\Lambda_{\rm QCD}$, where $d\Sigma/dz$ becomes constant (a plateau). This is the behavior expected for pairs of free particles that are uniformly distributed in solid angle at small separations, since the phase space $d^2\Omega\propto dz$. When plotted as $d\Sigma/d\ln R_L$ on a log-log plot, with $R_L\simeq 2\sqrt z$ as is conventional at hadron colliders, the plateau becomes a line of slope two, hence the ``integer scaling'' of free hadrons, in contrast with the non-integer scaling of interacting quarks and gluons.
\end{itemize}
The remarkable feature of these measurements is how sharply the perturbative and free-hadron regimes are separated, which makes the collinear energy correlator an ideal observable for studying the transition from partons to hadrons. In this section we discuss our current theoretical understanding of each region, and how it can be used to extract non-perturbative information.


\medskip\noindent\textbf{Power corrections in the perturbative region}\par\smallskip

In the perturbative region, the leading non-perturbative power correction to Eq.~\eqref{eq:eec_small_z}, of order $\Lambda_{\rm QCD}/Q$, was derived in Ref.~\cite{Schindler:2023cww} by analyzing the leading renormalon ambiguity of the EEC in $e^+e^-$ annihilation. It takes the form
\begin{eqnarray}\label{eq:eec_small_power}
\frac{d\Sigma^{NP}}{dz} \Big|_{z\to 0}
=  \frac{1}{2}\frac{\Omega_{1,q}}{Q[z(1-z)]^{3/2}}\,,
\end{eqnarray}
where $\Omega_{1,q}$ is a universal non-perturbative matrix element of the transverse energy flow in the presence of Wilson lines along the two jet directions, the same parameter that controls the leading power corrections to $e^+e^-$ event shapes in the dijet limit~\cite{Korchemsky:1999kt,Belitsky:2001ij,Berger:2003iw,Lee:2006nr,Becher:2013iya}. Since the leading-power distribution scales as $1/z$, this correction is of relative size $\Lambda_{\rm QCD}/(Q\sqrt z)$, i.e.\ $\Lambda_{\rm QCD}$ divided by the transverse momentum resolved by the pair of detectors, which makes clear why it becomes of order one in the transition region discussed below.

This result admits a simple physical interpretation. At lowest order in $\alpha_s$, the leading $\Lambda_{\rm QCD}/Q$ correction arises when one of the energy-flow detectors is aligned with soft hadrons with energies of order $\Lambda_{\rm QCD}$, while the other is aligned with one of the two energetic jets. Ref.~\cite{Lee:2024esz} further generalized this result to projected $N$-point energy correlators in $e^+e^-$ and showed that, for any $N$, the leading correction is governed by the same universal parameter $\Omega_{1,q}$. 

\begin{figure}[tp]
\centering
\pairfig{5.4cm}{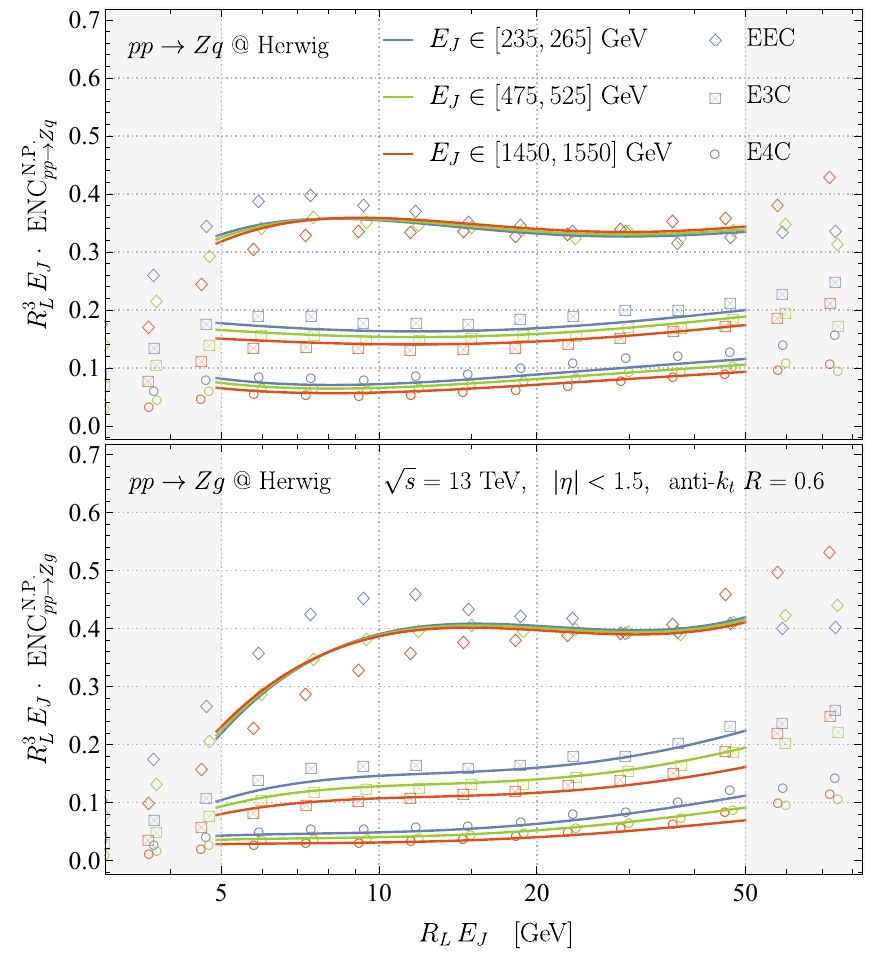}{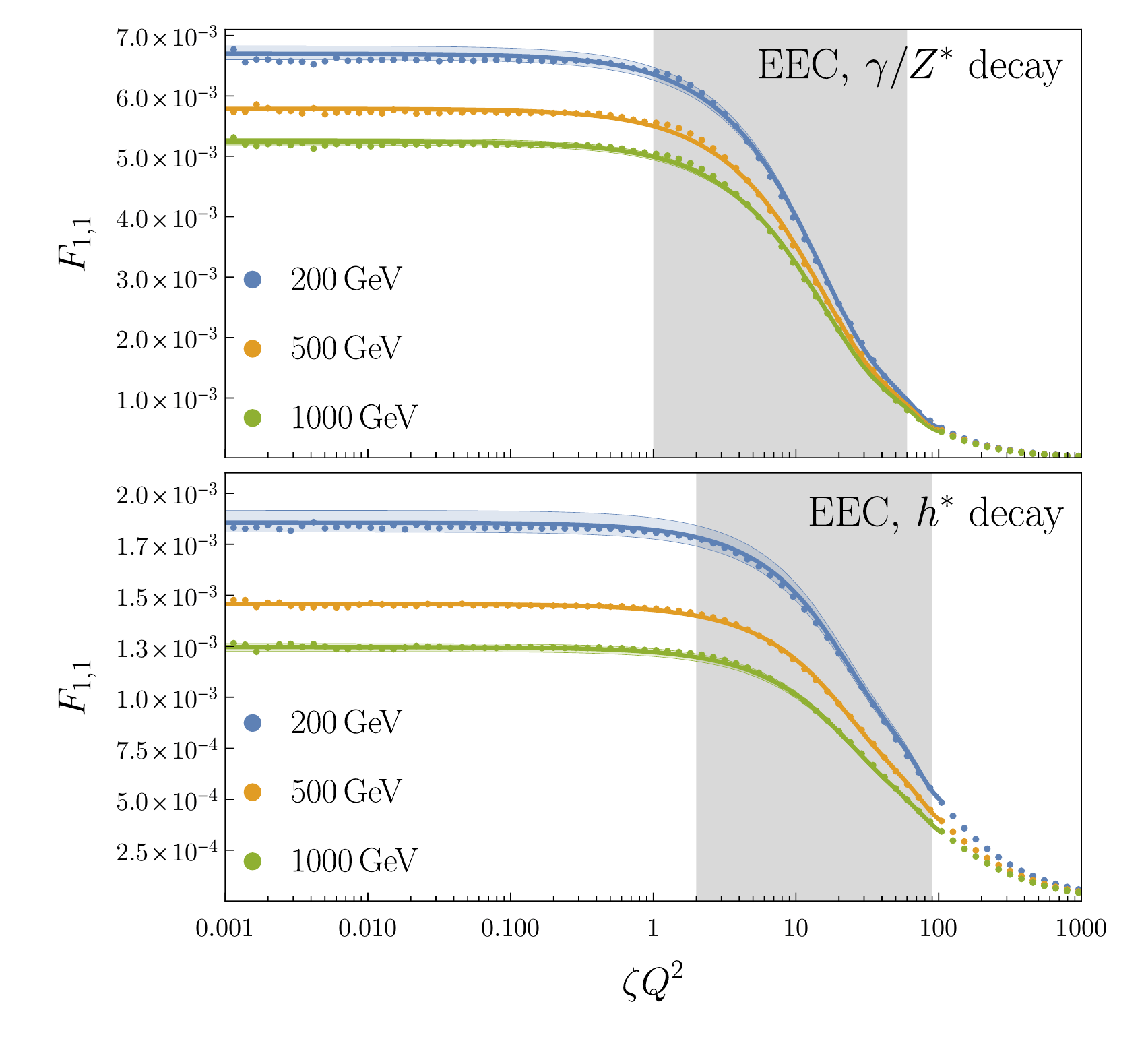}
\caption{On the left we show the scaling of the leading non-perturbative power correction for projected $N$-point energy correlators (ENC) in the perturbative small angle region. Here $E_J\sim Q$ and $R_L \simeq \chi \simeq 2\sqrt{z}$. On the right we show the scaling of the plateau height. 
Figure from~\cite{Chen:2024nyc}.}\label{fig:eec_evolution}
\end{figure}

A complementary perspective was developed in Ref.~\cite{Chen:2024nyc}, which uses the light-ray OPE of \Sec{small-angle-eec} to organize the power corrections without assuming an explicit operator form. Non-perturbative effects can only enter the OPE through terms suppressed by powers of $\Lambda_{\rm QCD}$, and their quantum numbers are fixed by symmetry. Since $\Lambda_{\rm QCD}$ carries light-ray dimension but no light-ray spin (\Sec{small-angle-eec}), the leading $\Lambda_{\rm QCD}/z^{3/2}$ correction must be accompanied by the spin-2 twist-2 light-ray operators, i.e.\ the energy-weighted quark and gluon detectors~\cite{Chang:2025zib}, rather than by the spin-3 operators that control the perturbative scaling. The renormalization group evolution of these operators, governed by the second Mellin moment of the time-like splitting functions~\cite{Chen:2020adz,Chen:2021gdk,Chen:2023zzh,Caron-Huot:2022eqs}, then predicts how the power correction changes with energy: the combination $Q z^{3/2}\,d\Sigma^{NP}/dz$ is independent of $Q$ up to logarithmic evolution, so that a measurement at one energy predicts it at all others. Such predictions are shown in \Fig{fig:eec_evolution} for $pp\to Zq$ and $pp\to Zg$ in \textsc{Herwig} simulations. The same strategy applies to projected $N$-point correlators, and has recently been extended to generic angles~\cite{Chen:2026hmd}, where detector matching~\cite{Chang:2025zib} relates the relevant anomalous dimension to the BFKL detector eigenvalue, tying the scaling of power corrections to Regge dynamics.

%

%
%

\medskip\noindent\textbf{The transition region: a guide for experimentalists}\par\smallskip

Between the perturbative and free-hadron regions lies the transition region, where the distribution turns over. From an experimental perspective, the most important observation is that the location of the turnover is set by a fixed transverse momentum rather than a fixed angle: in the conventions of Eq.~\eqref{eq:EEC_jet}, the peak occurs at $R_L\,p_{T,{\rm jet}}$ of a few GeV, so that plotting the correlator against $R_L\, p_{T,{\rm jet}}$ approximately aligns the transition for different jet energies. Remarkably, the transition appears at similar values of this variable in $pp$ collisions at the LHC and RHIC and in $e^+e^-$ annihilation~\cite{ALICE:2024dfl,STAR:2025jut,Electron-PositronAlliance:2025fhk}, suggesting that it reflects universal features of hadronization rather than details of the collision system. Several practical points are worth keeping in mind. First, the transition region is where hadronization models in event generators differ most from each other, and it is therefore the region with the greatest power to discriminate between them. Second, since most measurements use charged particles only, the height and precise location of the peak depend on the track selection, which should be reported in a way that allows direct comparison with theory. Third, the transition is not described by fixed-order perturbation theory supplemented by the leading power corrections discussed above, which break down precisely where the correlator turns over. A first-principles description of the full transition region is an important open problem. Current approaches include fits over the full angular range based on dihadron fragmentation functions~\cite{Kang:2025zto,Lee:2025okn}, factorization with resummation of the near-side region~\cite{Guo:2025zwb}, and dedicated analyses of the transition in $e^+e^-$ annihilation~\cite{Herrmann:2025fqy,Lee:2024esz}. Because the transition scale can be measured precisely and compared across collision systems, it is also a natural observable for studying how hadronization is modified in nuclear environments, as discussed in \Sec{energy-correlators-for-hot-and-cold-nuclear-matter}.

\medskip\noindent\textbf{The free-hadron region and dihadron fragmentation functions}\par\smallskip

In the free-hadron region the EEC develops a plateau, observed in $pp$ collisions by ALICE and STAR~\cite{ALICE:2024dfl,STAR:2025jut} and in $e^+e^-$ annihilation~\cite{Electron-PositronAlliance:2025fhk}. In the ALICE presentation of \Fig{fig:alice_eec}, which is equivalent to normalizing the EEC by the squared jet energy $Q^2\sim\langle p_T^{\text{ch jet}}\rangle^2$, the plateau height is approximately independent of $Q$, up to mild $\ln Q$ corrections. This $Q^2$ scaling is hard to accommodate in strong-coupling-inspired models~\cite{Hofman:2008ar}, which reproduce the plateau but predict a $Q$-independent EEC, and hence a $Q^{-2}$ behavior for EEC$/Q^2$. 

Since the EEC is dimensionless, an approximate $Q^2$ scaling requires a second, intrinsic scale to compensate the dimensions. A conformal theory has no such scale, but in QCD the natural candidate is $\Lambda_{\rm QCD}$, suggesting $d\Sigma/dz \sim Q^2/\Lambda_{\rm QCD}^2$ in the free-hadron region. A simple way to understand this is to note that at small angles $z\approx k_T^2/Q^2$, where $k_T$ is (up to momentum fractions) the relative transverse momentum of the two hadrons. Hence $d\Sigma/dz = Q^2\, d\Sigma/dk_T^2$, and for $k_T\ll\Lambda_{\rm QCD}$ the distribution in $k_T^2$ is a smooth function whose size is set by hadronization, $d\Sigma/dk_T^2\sim 1/\Lambda_{\rm QCD}^2$. This suggests the existence of a non-perturbative distribution, describing pairs of hadrons produced in the fragmentation of a single parton, that controls this region. Indeed, recent studies~\cite{Lee:2025okn,Chang:2025kgq,Guo:2025zwb,Kang:2025zto,Herrmann:2025fqy} uncovered the dihadron fragmentation nature of this region, which showed that the jet function $j_a$ (the component of $\vec J$ in Eq.~\eqref{eq:eec_small_z} for a parton of type $a$) is related to the dihadron fragmentation function (DiFF) by 
\begin{eqnarray}
\label{eq:eec_diff}
 j_a (z\xi^2 Q^2,\mu^2,\Lambda_{\rm QCD}^2)
= 
\sum_{h_1,h_2}
\int dw_1\, dw_2\,  d^2\vec R_T\, 
\delta\!\left(
z -\frac{\vec R_T^2}{\xi^2 Q^2}\frac{1}{ w_1^2w_2^2}
\right)
\,w_1 w_2\, {\cal D}^{h_1 h_2/a}(w_1,w_2,\vec R_T,\mu^2)  \,, 
\end{eqnarray}
where ${\cal D}^{h_1h_2/a}$ is the unpolarized DiFF for parton $a \to h_1 h_2$. $\vec{R}_T$ is the relative transverse momentum of $h_1$ and $h_2$. 
$\xi$ is the parton momentum fraction and $w_{1/2}$ is the hadron momentum fraction with respect to the fragmenting parton.

\begin{figure}[tp]
\centering
\pairfig{5.0cm}{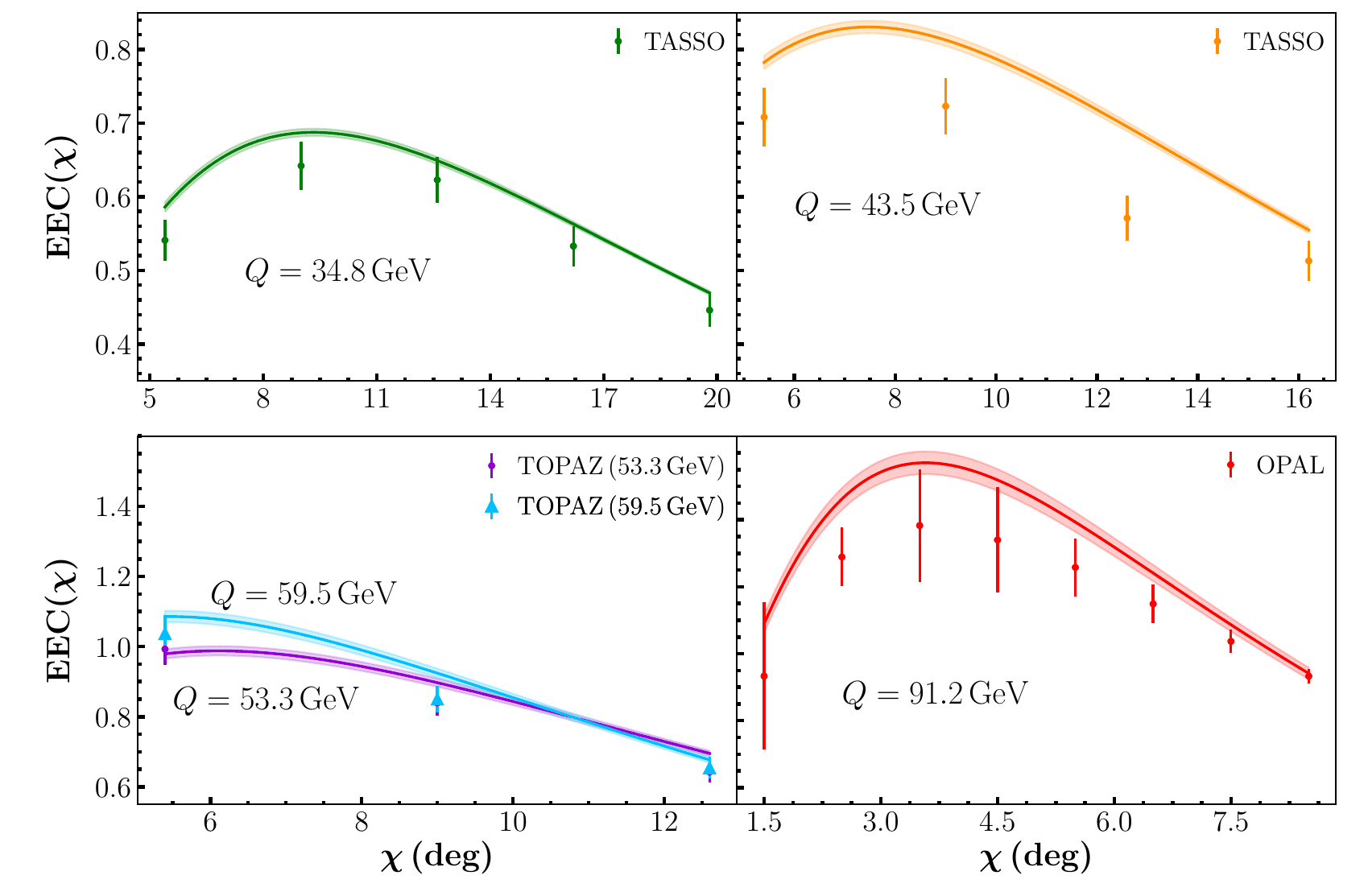}{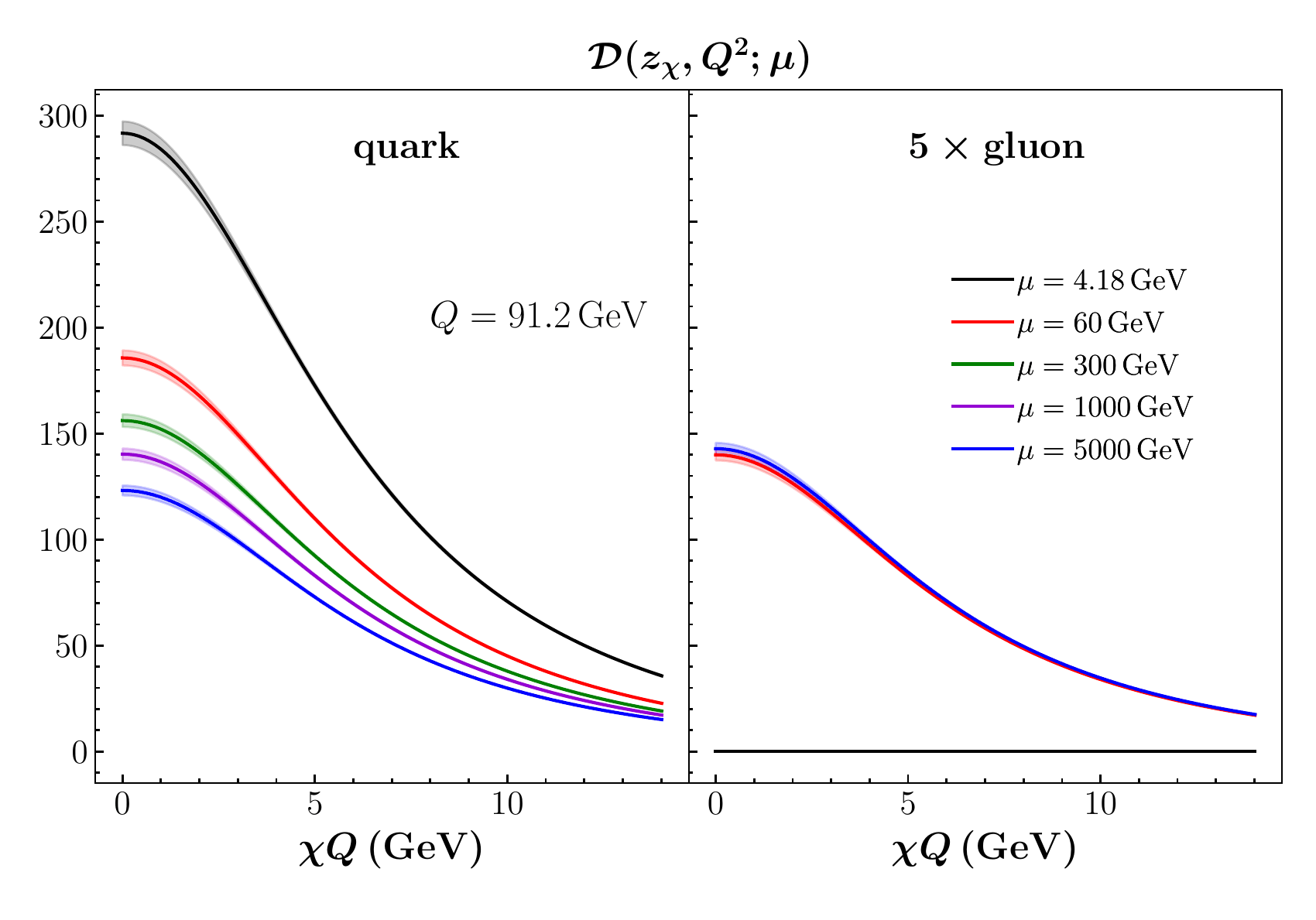}
\caption{Left: fits of the small-angle EEC in $e^+e^-$ annihilation, across the collinear transition, to TASSO, TOPAZ and OPAL data at center-of-mass energies from $34.8$ to $91.2$ GeV. Right: the dihadron fragmentation functions extracted from these fits. Figures from \cite{Kang:2025zto}.
}
\label{fig:dihadron_fit}
\end{figure}

This relation turns the energy correlator into a new tool for extracting DiFFs, which are otherwise measured using identified hadron pairs and play an important role in spin physics. In \cite{Kang:2025zto}, it was used to perform a first extraction of DiFFs from energy correlator data. The fits, and the extracted DiFFs, are shown in \Fig{fig:dihadron_fit}.

One can further expand in $z$ (or equivalently $\vec R_T$) to find~\cite{Chang:2025kgq} 
\begin{eqnarray}
\label{eq:eec_diff_expansion}
 j_a (z\xi^2 Q^2,\mu^2,\Lambda_{\rm QCD}^2)|_{z\to0} 
=  \pi\,\xi^2Q^2
\sum_{h_1,h_2}
\int dw_1\, dw_2\,   
\,w_1^3 w_2^3\, {\cal D}^{h_1 h_2/a}(w_1,w_2,\vec 0,\mu^2)  + \dots \,, 
\end{eqnarray}
where $\dots$ represents terms suppressed as $z \to 0$, and the factors of $\pi$ and $w_i$ follow from performing the $\vec R_T$ integral in Eq.~\eqref{eq:eec_diff} with the normalization of ${\cal D}$ used there. 
Plugging the expanded jet function back into Eq.~\eqref{eq:eec_small_z}, one finds
\begin{eqnarray}
\label{eq:eec_diff_post_confine}
 \frac{d\Sigma}{dz} 
=  \pi\,Q^2 \sum_a \left[ 
\sum_{h_1,h_2}
\int dw_1\, dw_2\,   
\,w_1^3 w_2^3 \, {\cal D}^{h_1 h_2/a}(w_1,w_2,\vec 0,\mu^2)
\right] \times 
\left[  
\frac{1}{\sigma}\int d\xi \xi^4
H_a\left(\xi,\ln\frac{Q^2}{\mu^2}\right) \right]  + {\cal O}(z)\,,
\end{eqnarray}
which predicts the $Q^2$ scaling of the plateau. The first factor is a moment of the DiFF at zero relative transverse momentum, which is non-perturbative but universal; the second is the fifth Mellin moment ($N=5$, i.e.\ $\int d\xi\,\xi^4 H_a$) of the probability to produce a parton with momentum fraction $\xi$, which is perturbative. The residual (logarithmic) dependence on $Q$ therefore follows from the DGLAP evolution of these two factors: once the height of the plateau is measured at one energy $Q_0$, its height at any other energy $Q$ is predicted, with the evolution controlled by the anomalous dimension of the fifth Mellin moment ($J=5$) of the time-like splitting functions~\cite{Chang:2025kgq}. This ``quantum scaling'' of the free-hadron region is a striking prediction: although the hadrons in this region are non-interacting, the height of the plateau remembers the perturbative evolution of the partons that produced them.

The same result can be obtained directly from the light-ray OPE, without assuming the DiFF representation~\cite{Chang:2025kgq}. Using the light-ray quantum numbers of \Sec{small-angle-eec}, a $z^0$ plateau in $\langle\mathcal{E}\mathcal{E}\rangle$ must be multiplied by $\Lambda_{\rm QCD}^{-2}$, which in turn requires a twist-two operator with $J=5$; its matrix element is the fifth Mellin moment of the single-parton production rate and scales as $Q^4$. The OPE coefficient can then be identified with the moment of the DiFF in Eq.~\eqref{eq:eec_diff_post_confine}. The OPE analysis also extends to terms suppressed by powers of $z$, and to correlators of higher powers of energy, $\mathcal{E}^m$~\cite{Chang:2025kgq}.

Beyond its connection to DiFFs, Ref.~\cite{Chang:2025kgq} proposed using the quantum scaling of the free-hadron plateau height to determine \(\alpha_s\), with controlled non-perturbative inputs (${\cal D}_g$ and ${\cal D}_q$). Although the current theoretical control is limited to LL/NLL accuracy, this framework could be extended to NNLL resummation matched to N$^3$LO fixed-order results in $e^+e^-$~\cite{He:2025hin} and $ep$~\cite{Dong:2026uvw} collisions, as well as to N$^2$LO at the LHC~\cite{Czakon:2025yti}, by adapting calculations that are already available. Further progress on the four-loop splitting functions~\cite{Gehrmann:2026qbl} could, once completed, push the resummation accuracy to N$^3$LL.


\subsection{Fragmenting and Semi-Inclusive Energy Correlators}\label{siec-confinement}

\begin{figure}[tp]
\centering
\pairfig{3.2cm}{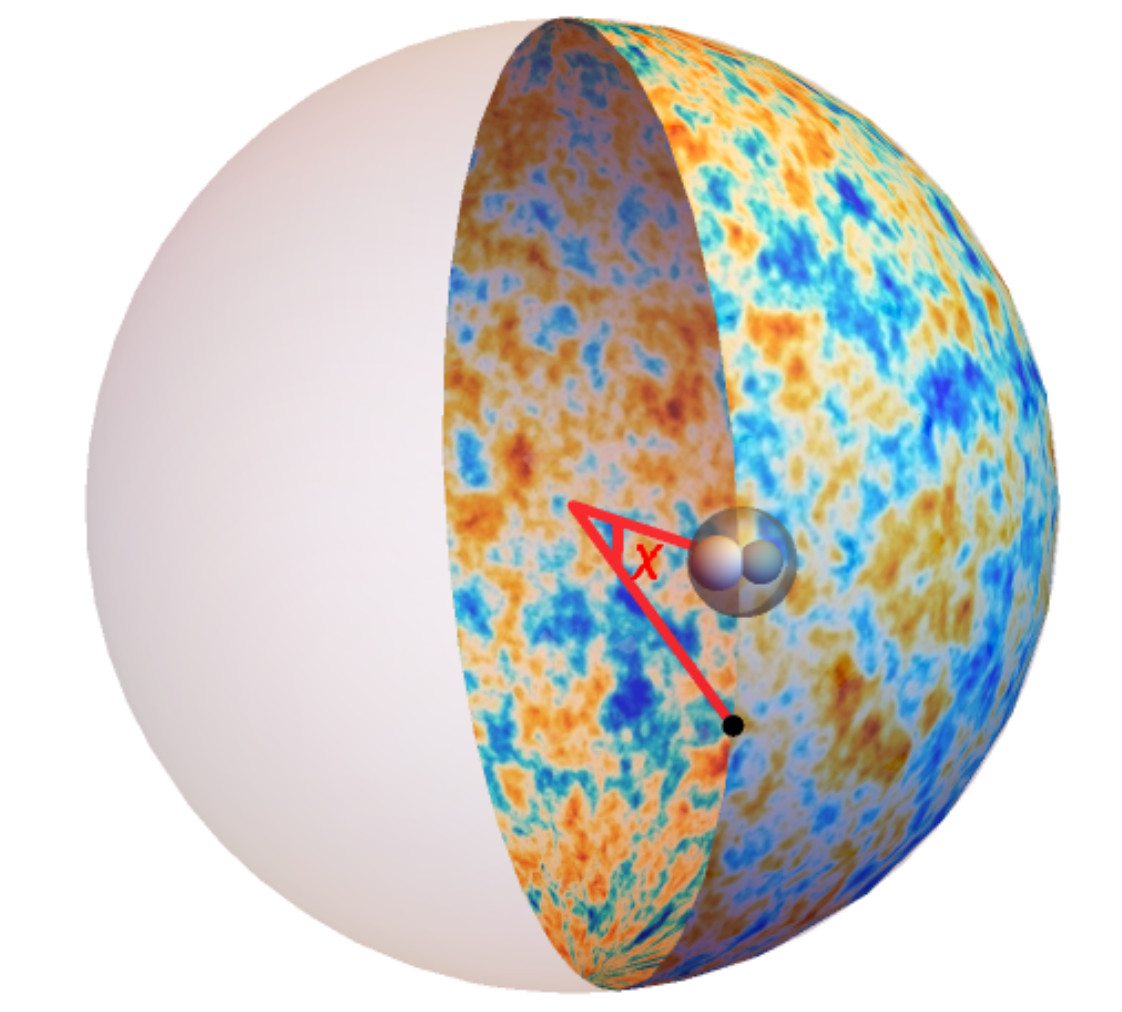}{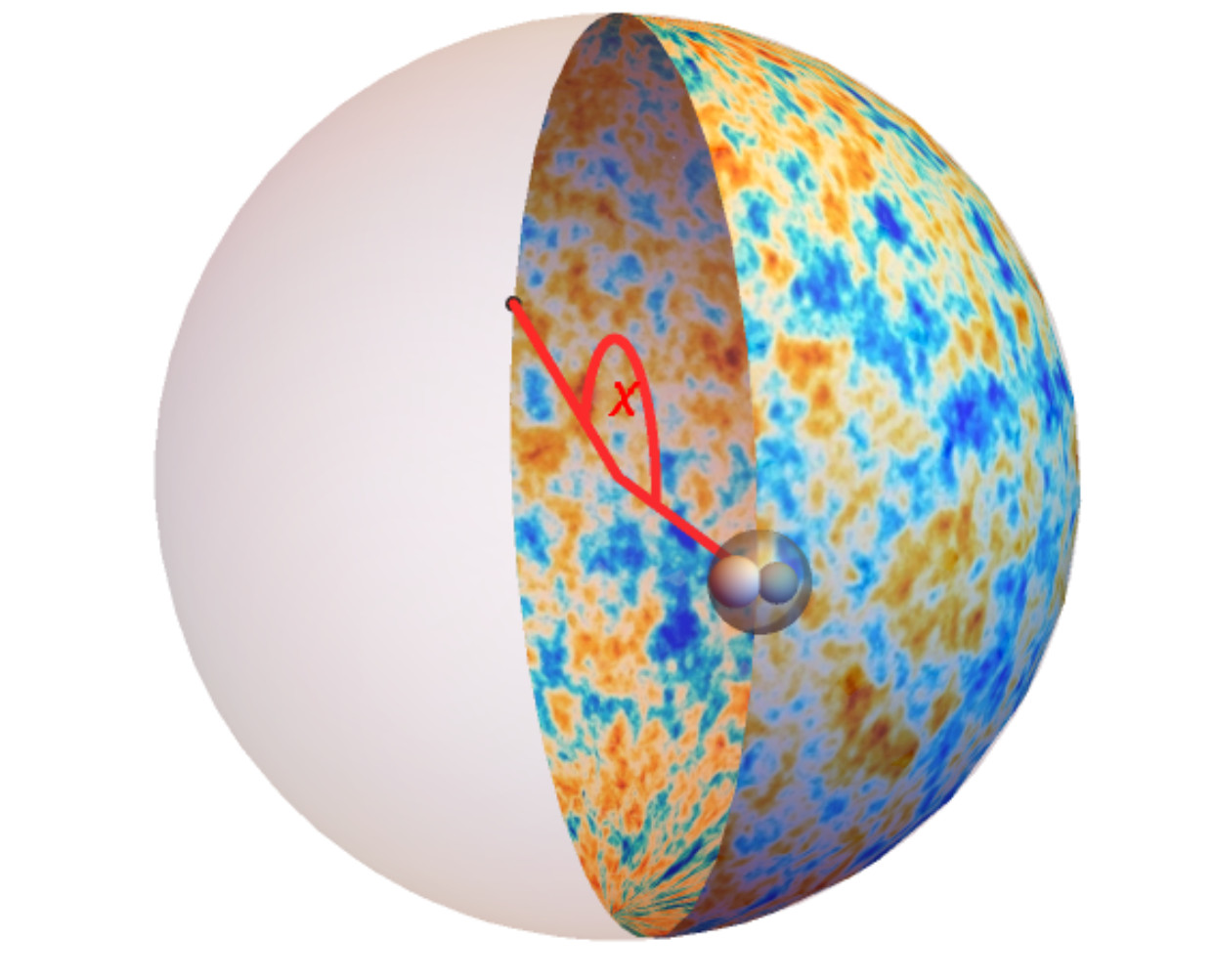}\\[8pt]
\pairfig{5.0cm}{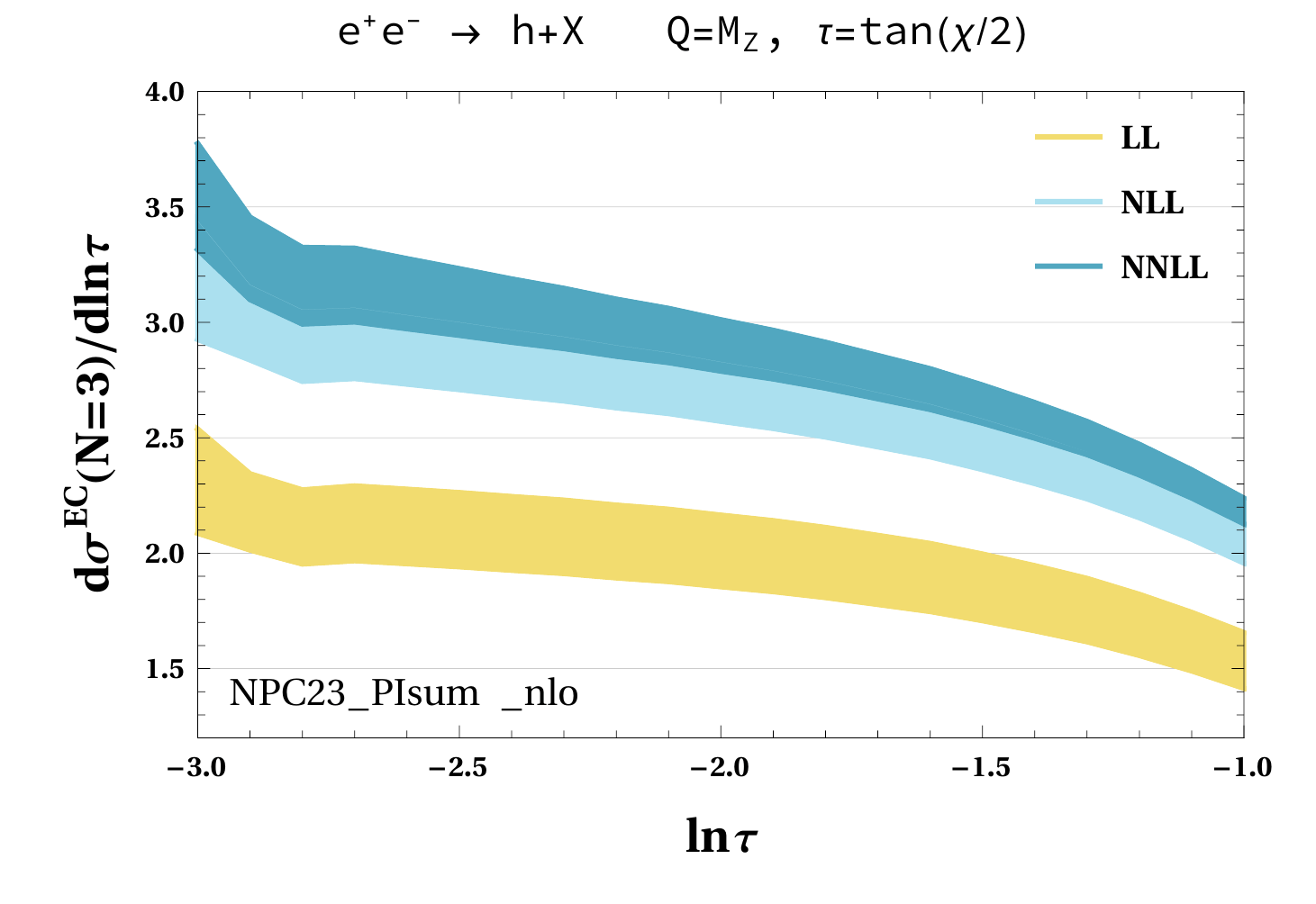}{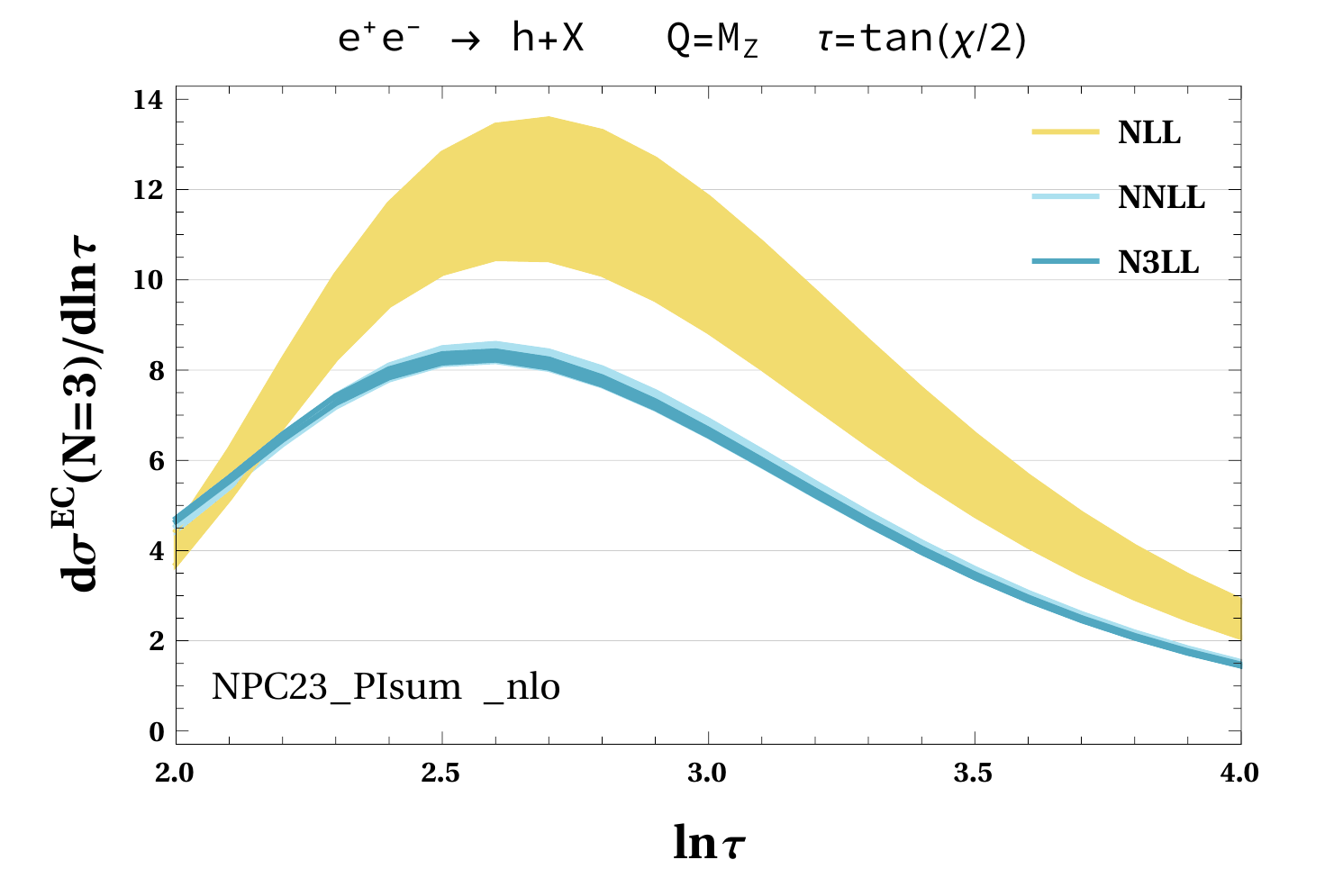}
\caption{Semi-inclusive energy correlators in $e^+e^-$ annihilation. Top row: schematic of the measurement, in which the energy flow is recorded at an angle $\chi$ from an identified hadron, at small angles (left) and near back-to-back kinematics (right). Bottom row: the corresponding resummed predictions for $e^+e^-\to h+X$ at $Q=m_Z$, at increasing logarithmic accuracy. Figure from \cite{Zhu:2025qkx}.
  }
  \label{fig:SIEC_ee}
  \end{figure}

The EEC sums over all pairs of hadrons, and therefore averages over the identity of the particles whose energy is correlated. For studies of hadronization it is often useful to single out a particular hadron, for example a leading pion, kaon, proton or heavy meson, and ask how energy is distributed around it. This is the idea behind the semi-inclusive energy correlator (SIEC)~\cite{Liu:2024kqt,Zhu:2025qkx}, which measures the energy flow in the presence of an identified hadron $h$. In $e^+e^-$ annihilation it is defined as~\cite{Zhu:2025qkx}

\begin{align}
\langle \mathcal{E}(\hat n)  \rangle_h
= \int \rd^4 x \, e^{i Q\cdot x}
\langle 0| J^\dagger(x) \mathcal{E}(\hat n) a_h^\dagger a_h  J(0) |0 \rangle\,,
\end{align}
where $a_h^\dagger a_h$ counts the identified hadron $h$, and $\hat n$ is the direction in which the energy flow is measured. The SIEC is therefore a one-point correlator evaluated in a state that contains $h$, and it depends on the momentum fraction of $h$ and on the angle between $h$ and $\hat n$. Like the EEC, it has two simple limits, both of which are shown in \Fig{fig:SIEC_ee}.

When $\hat n$ is nearly opposite to the identified hadron, the energy flow and the hadron are produced in different jets, and the observable is governed by TMD dynamics. It is then closely related to back-to-back two-hadron production, whose standard TMD factorization reads~\cite{Collins:2011zzd}

\begin{align}
&\frac{\rd \sigma_{\ell+ \ell'\to h_A+h_B+X}}{\rd z_A \rd z_B \rd \cos\theta\, \rd^2 \vec q_\perp}
\simeq 
\frac{N_c}{2} \frac{4 \pi \alpha_e^2}{Q^4}
L_{\mu \nu}
\sum_f
H_f(Q^2\,,\mu)
\int 
 \frac{\rd^2\vec b_\perp}{(2\pi)^2}
 e^{-i\vec b_\perp\cdot \vec q_\perp}
  \mathcal{S}(b_\perp,\mu,\nu)
   \mathrm{Tr}\left [
   \mathscr{F}_{ h_{\blue{A}}/\bar {f}}
\gamma^\mu
\mathscr{F}_{ h_{\green{B}}/f}
\gamma^\nu
 \right  ]
   \nn\\
   =&
    \frac{4 \pi \alpha_e^2}{Q^4}
   N_c \frac{1+\cos^2\theta}{8}
    \sum_f
H_f(Q^2\,,\mu)
\int 
 \frac{\rd^2\vec b_\perp}{(2\pi)^2}
  e^{-i\vec b_\perp\cdot \vec q_\perp}
  \mathcal{S}(b_\perp,\mu,\nu)
    \mathscr{F}_{ h_{\blue{A}}/\bar {f}}\left(z_A,\frac{b_\perp}{z_A},
E_{n},\mu,\nu \right)
\mathscr{F}_{ h_{\green{B}}/f}\left(z_B,\frac{b_\perp}{z_B},
E_{\bar n},\mu,\nu\right)\,,
\end{align}

where $H_f(Q^2,\mu)$ is the hard function, obtained by crossing the hard matching coefficient of SIDIS~\cite{Becher:2006mr,Baikov:2009bg,Gehrmann:2010tu}, $z_{A,B}$ are the hadron momentum fractions (in this subsection $z$ denotes a hadron momentum fraction, not the angular variable of \Sec{standard-eec-definitions-kinematics-and-regime-structure}), $E_n$ ($E_{\bar{n}}$) are the energies of the fragmenting partons, $\theta$ is the angle to the beam, and $\mathscr{F}_{h/f}$ are the TMD fragmentation functions. For the SIEC, hadron $h_A$ is identified while hadron $h_B$ is replaced by an energy-weighted sum over all hadrons. Exactly as in Eq.~\eqref{eq:jet_sumrule}, the momentum sum rule turns the corresponding TMD fragmentation function into the universal EEC jet function $J_f$, so that the back-to-back SIEC probes a single TMD fragmentation function, together with the same soft function and Collins-Soper evolution as the EEC. The SIEC therefore interpolates between the fully inclusive EEC and two-hadron TMD measurements, while retaining sensitivity to the species of the identified hadron.

In the opposite limit, when $\hat n$ approaches the direction of the identified hadron, the SIEC resolves the radiation accompanying the hadron inside the same jet. The relevant non-perturbative objects are then fragmenting energy correlators (FECs)~\cite{Liu:2024kqt,Zhu:2025qkx}, which are collinear fragmentation functions with an energy flow operator inserted into the final state. Their gauge-invariant operator definitions are
\begin{align}
\left[D_{h/q}^\text{FEC}\right]^{ij}\left(z,\ln \frac{E_h \sin\chi}{\mu},\mu\right)
&\equiv
z
\int \frac{\rd t^-}{2 \pi} e^{i t^-\frac{ P_h^+}{z}}
\langle 0 | W(\infty\,,t^-)\Psi_i(t^-)
\hat{\mathcal{E}}(\chi)
| h;X\rangle
\langle h;X|
\bar \Psi_j W(0\,,\infty)
  |0\rangle\,,
   \nn\\
\left[D_{h/g}^\text{FEC}\right]^{\mu\nu}\left(z,\ln \frac{E_h \sin\chi}{\mu},\mu\right)
  &\equiv
  \frac{z^2}{2P_h^+} \int \frac{\rd t^-}{2 \pi} e^{i t^-\frac{ P_h^+}{z}}
  \langle 0 | \mathcal{W}(\infty\,,t^-)
  F^{+\mu}(t^-)
   \hat{\mathcal{E}}(\chi)
  | h;X\rangle
  \langle h;X|
  F^{+\nu}\mathcal{W}(0\,,\infty)
    |0\rangle\,,
\end{align}
where $\hat{\mathcal{E}}(\chi)$ measures the energy flow at an angle $\chi$ from the identified hadron. An FEC describes jointly the probability for a parton to fragment into $h$ with momentum fraction $z$, and the angular pattern of energy surrounding $h$. As $\chi$ is decreased, the transverse momentum $E_h\sin\chi$ resolved by the measurement decreases, and the FEC probes the formation of $h$ over a range of scales, from perturbative splittings down to the confinement transition, in close analogy with the collinear EEC discussed in \Sec{dihadron-eec}. Like ordinary fragmentation functions, FECs also carry spin indices, and so describe the transfer of spin to the observed hadron~\cite{Metz:2016swz}; Collins-type FECs are discussed in \Sec{sec:transversity}.

At leading power in the small-angle limit, the energy-weighted single-inclusive cross section for producing $h$ with momentum fraction $x$ is given by the twist-2 FECs convolved with the same perturbative coefficient functions that appear in single-inclusive hadron production~\cite{Liu:2024kqt,Zhu:2025qkx},

 \begin{align}
 \label{eq:fac-x-space}
\frac{\rd  \sigma^{\text{EC}}(x,Q, \chi)}{\rd x} \simeq
&
\frac{1}{2} \frac{4\pi \alpha_e^2}{3 Q^2}N_c
\bigg\{\,
\sum_{i=1}^{N_f} Q_i^2 \,
D^{\text{FEC,NS}}_{h/i}(\chi,\mu)
\otimes
\mathscr{C}_{i}^\text{NS}(Q,\mu) + \left(\sum_{i=1}^{N_f} Q_i^2\right)
 \bigg[
 \frac{1}{N_f} D^\text{FEC}_{h/q}(\chi,\mu) \otimes \mathscr{C}_{q}^\text{S}(Q,\mu)   
  + D^\text{FEC}_{h/g}(\chi,\mu)\otimes  2\mathscr{C}_{g}^\text{S}(Q,\mu) 
 \bigg]
 \bigg\}
 \,,
 \end{align}

where the nonsinglet and singlet combinations of the FECs are defined as
\begin{align}
D^\text{FEC}_{h/q}(z,\chi)=&\sum_{i=1}^{N_f} \left[D^\text{FEC}_{h/i}(z,\chi)+ D^\text{FEC}_{h/\ib}(z,\chi)\right]\,,
\nn\\
D^\text{FEC,NS}_{h/i}(z,\chi) =&  D^\text{FEC}_{h/i}(z,\chi)+ D^\text{FEC}_{h/\ib}(z,\chi)
-\frac{1}{N_f}D^\text{FEC}_{h/q}(z,\chi)\,.
\end{align}
The FECs obey renormalization group equations analogous to those of ordinary fragmentation functions, and their dependence on the angle enters through logarithms of $E_h\sin\chi/\mu$, whose resummation is controlled by collinear evolution. Measurements of the SIEC for different identified hadrons, as shown in \Fig{fig:SIEC_ee}, therefore provide a way to study the hadron-species dependence of the confinement transition, which is invisible in the fully inclusive EEC. Archival $e^+e^-$ data, as well as future data from Belle~II, are well suited for such measurements, and the same functions appear in SIDIS and in $pp$ collisions, where they can be used to test universality.

\section{Energy Correlators for Hot and Cold Nuclear Matter}\label{energy-correlators-for-hot-and-cold-nuclear-matter}

The study of hot and cold nuclear matter is an immense subject, whose experimental avenues range from collider physics to, more recently, neutron stars. We cannot begin to cover even its collider aspects here, and refer instead to the reviews \cite{Connors:2017ptx,Busza:2018rrf,Cunqueiro:2021wls,Apolinario:2022vzg}. The use of jets and their substructure as probes of nuclear matter is by now a mature field. Our goals in this section are more modest: first, to collect the measurements of energy correlators that have been performed in nuclear collisions, so that this review can serve as a reference for practitioners; second, to emphasize the specific advantages of energy correlators for understanding the dynamics of nuclear media; and third, to highlight future directions that we hope will be explored experimentally.

Measurements of energy correlators in nuclear collisions have recently generated significant excitement, since nuclear modifications have been observed not only in nucleus-nucleus collisions but also in proton-nucleus collisions. There is considerable ongoing theoretical effort to understand the physics driving these modifications. The possibility of measuring higher-point correlators is particularly exciting in this regard, since it offers a way to disentangle the different microscopic mechanisms that contribute. We discuss nucleus-nucleus, proton-nucleus, and electron-nucleus collisions in turn. Most measurements so far use energy correlators as jet substructure observables, but we will also highlight how they can be used to image the medium itself and the initial stages of the collision. Applications of energy correlators in $p$-A and $e$-A collisions to gluon saturation, which mostly use the back-to-back limit, are discussed separately in \Sec{eec-smallx}. The measurements discussed in this section are collected, together with those in other collision systems, in Table~\ref{tab:measurements}.

\subsection{Energy Correlators in Heavy-Ion Collisions}\label{energy-correlators-heavy-ion}

A heavy-ion collision produces thousands of particles, most of which originate from the bulk of the quark-gluon plasma (QGP) rather than from a hard scattering. Energy correlators in heavy-ion collisions have therefore so far been measured mainly as jet substructure observables, after subtraction of the uncorrelated background. In the spirit of the Rutherford experiment of \Fig{fig:rutherford_fig}, the jet acts as an external probe produced inside the QGP, and since the vacuum baseline is well understood as a function of angle (\Sec{small-angle-eec}), any modification of the angular pattern of energy flow can be associated with a definite angular, and hence momentum, scale. The basic observable is the ratio to a proton-proton baseline, $R_{AA}^{\rm EEC}(\theta)=(d\Sigma_{AA}/d\theta)/(d\Sigma_{pp}/d\theta)$, with the jet definition and kinematic cuts kept fixed. A detailed discussion of the many theoretical approaches to energy correlators in heavy-ion collisions can be found in Ref.~\cite{Moult:2025nhu}; here we summarize the key measurements and then focus on the directions that we believe will shape the future of the field.

Two experimental aspects deserve comment. First, the large uncorrelated background from the underlying event must be removed. In practice, the contribution of pairs involving background particles is estimated and subtracted, using for example particles in cones perpendicular to the jet, mixed events, or the embedding of simulated jets into minimum-bias events. The energy weighting, and the resulting IRC safety discussed in \Sec{standard-eec-definitions-kinematics-and-regime-structure}, make the correlator comparatively robust, since soft background particles enter only in proportion to their energy; requiring a minimum particle $p_T$ further suppresses the background. Second, the measured distributions are unfolded for detector effects and residual background fluctuations, so that they can be compared directly with calculations at the particle level. The details of both steps, and the residual sensitivity to them, are an important part of the comparison between theory and data.

\begin{figure}[tp]
\centering
\begin{subfigure}[b]{0.48\textwidth}
    \panel{6.4cm}{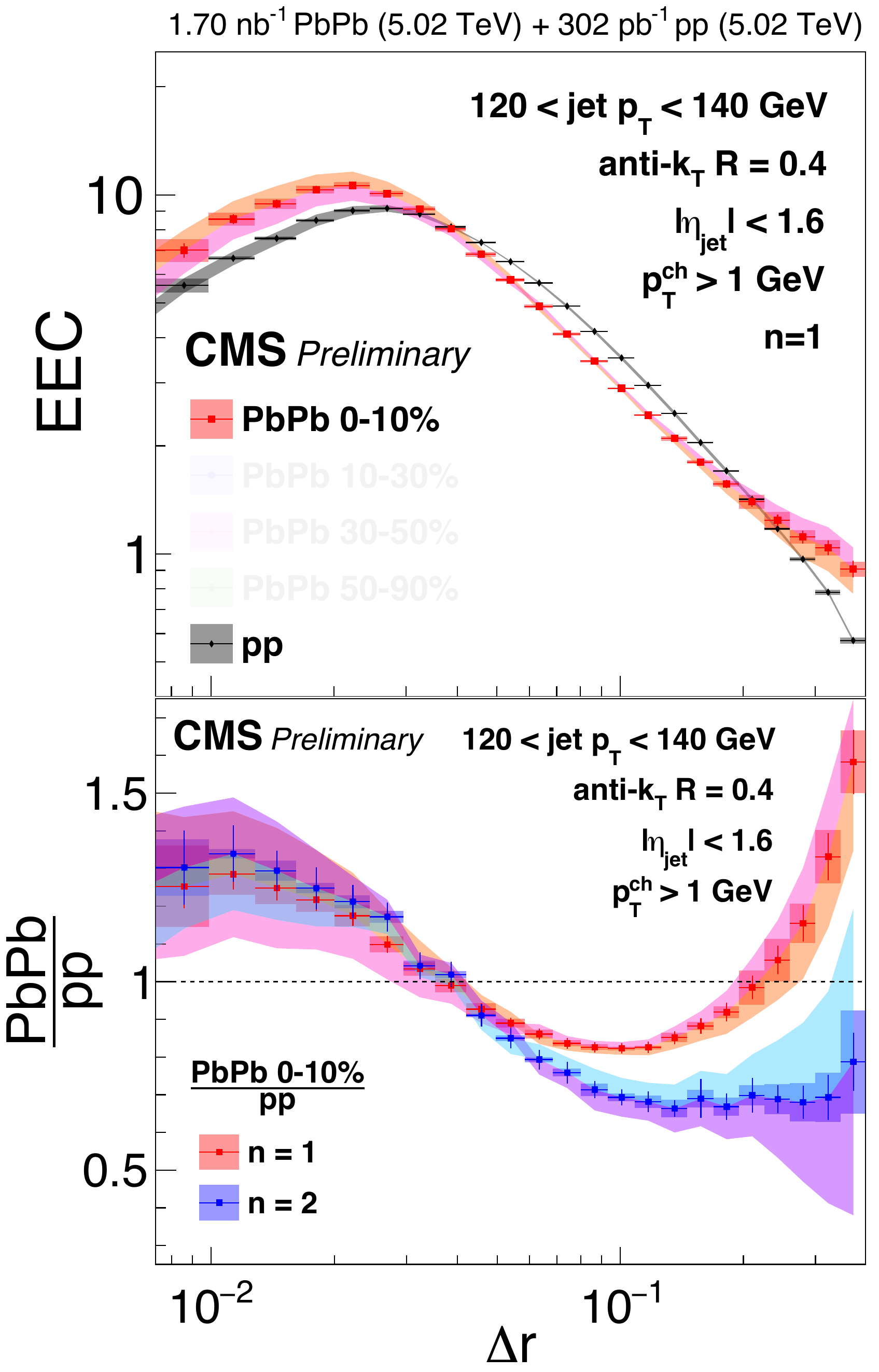}
    \caption{}
    \label{fig:CMS_raw_compare_a}
\end{subfigure}\hfill
\begin{subfigure}[b]{0.48\textwidth}
    \panel{6.4cm}{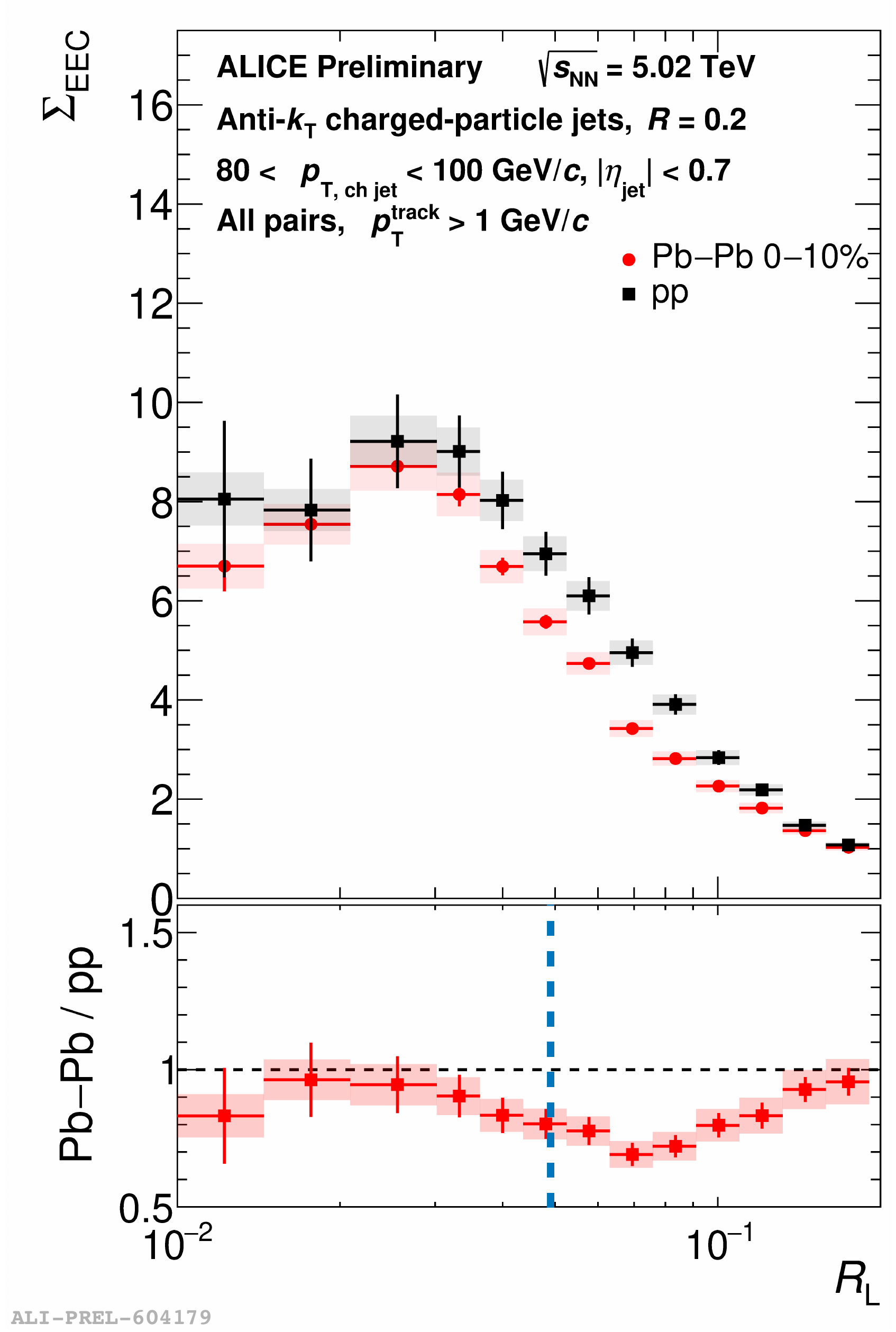}
    \caption{}
    \label{fig:CMS_raw_compare_b}
\end{subfigure}\\[4pt]
\begin{subfigure}[b]{0.48\textwidth}
    \panel{5.2cm}{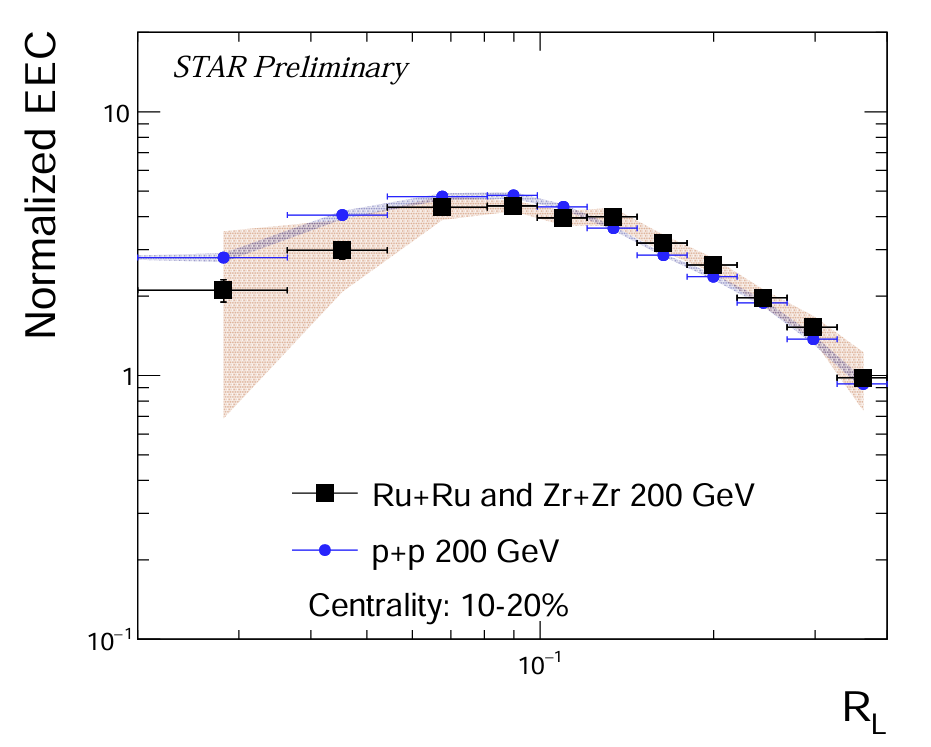}
    \caption{}
    \label{fig:star_isobar_a}
\end{subfigure}\hfill
\begin{subfigure}[b]{0.48\textwidth}
    \panel{5.2cm}{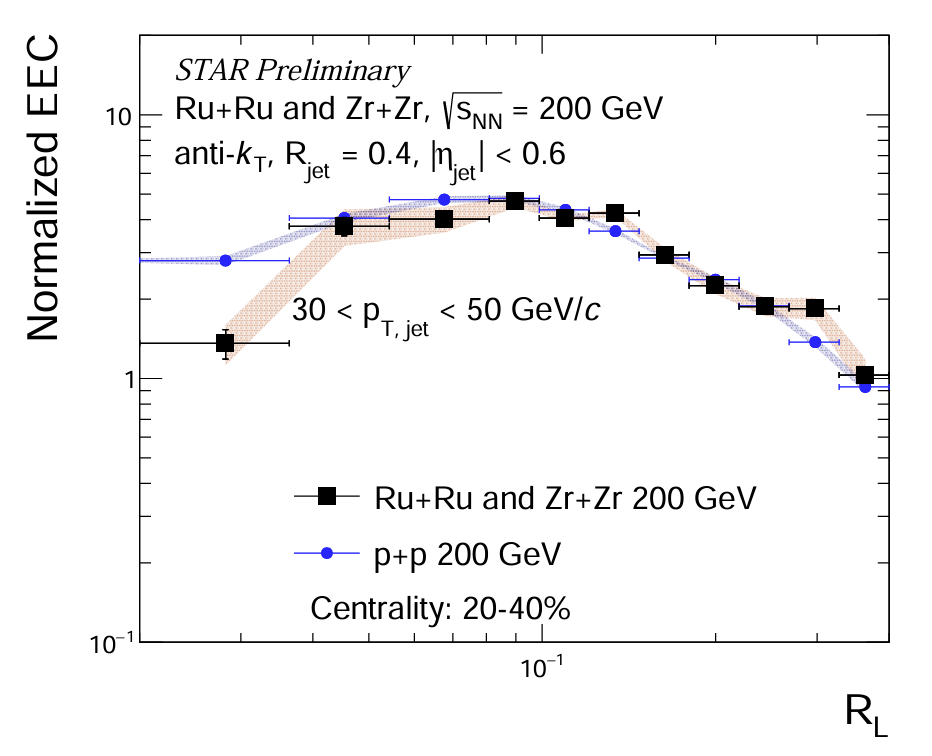}
    \caption{}
    \label{fig:star_isobar_b}
\end{subfigure}
\caption{Two-point energy correlators measured inside jets in heavy-ion collisions. (a) CMS and (b) ALICE measurements in $pp$ and Pb-Pb collisions at $\sqrt{s_{NN}}=5.02$ TeV; the upper panels show the distributions, and the lower panels their ratios. Figures from \cite{CMS:2024ovv,CMS:2025ydi} and \cite{talk_Ananya}; the ALICE Pb-Pb results are preliminary. (c), (d) The first RHIC heavy-ion measurement: STAR preliminary results for $30<p_{T,{\rm jet}}<50$ GeV jets in isobar (Ru+Ru and Zr+Zr) collisions at $\sqrt{s_{NN}}=200$ GeV (black), compared with the STAR $pp$ measurement at the same energy (blue), for (c) 10-20\% and (d) 20-40\% centrality. Figures from \cite{talk_Tamis}.}
\label{fig:CMS_raw_compare}
\end{figure}

The first measurement, by CMS in high-$p_T$ jets in Pb-Pb collisions, observed a significant modification relative to $pp$: an enhancement at large angles and a suppression at small angles~\cite{CMS:2024ovv,CMS:2025ydi} (\Fig{fig:CMS_raw_compare_a}). Measurements have also been presented by ALICE~\cite{talk_Ananya} (\Fig{fig:CMS_raw_compare_b}), and CMS has measured correlators of the squared energy, $\langle\mathcal{E}^2\mathcal{E}^2\rangle$ (\Fig{fig:fig_STAR_charged_b})~\cite{CMS:2024ovv,CMS:2025ydi,Gonzalez:2026aha}, which respond differently to the soft particles produced by the medium response. At RHIC, where jets have lower energies and the medium is cooler and shorter-lived, STAR has presented a first measurement, using the isobars Ru+Ru and Zr+Zr at $\sqrt{s_{NN}}=200$ GeV~\cite{talk_Tamis} (\Fig{fig:star_isobar_a} and \Fig{fig:star_isobar_b}). Within current uncertainties no strong modification relative to the STAR $pp$ baseline~\cite{STAR:2025jut} is observed, which is not unexpected given that the jet selection of this first measurement favors less-quenched jets; measurements at lower jet momenta, with larger jet radii, and in Au+Au collisions, including with sPHENIX, will provide greater sensitivity.

\begin{figure}[tp]
\centering
\begin{subfigure}[b]{0.48\textwidth}
    \panel{4.6cm}{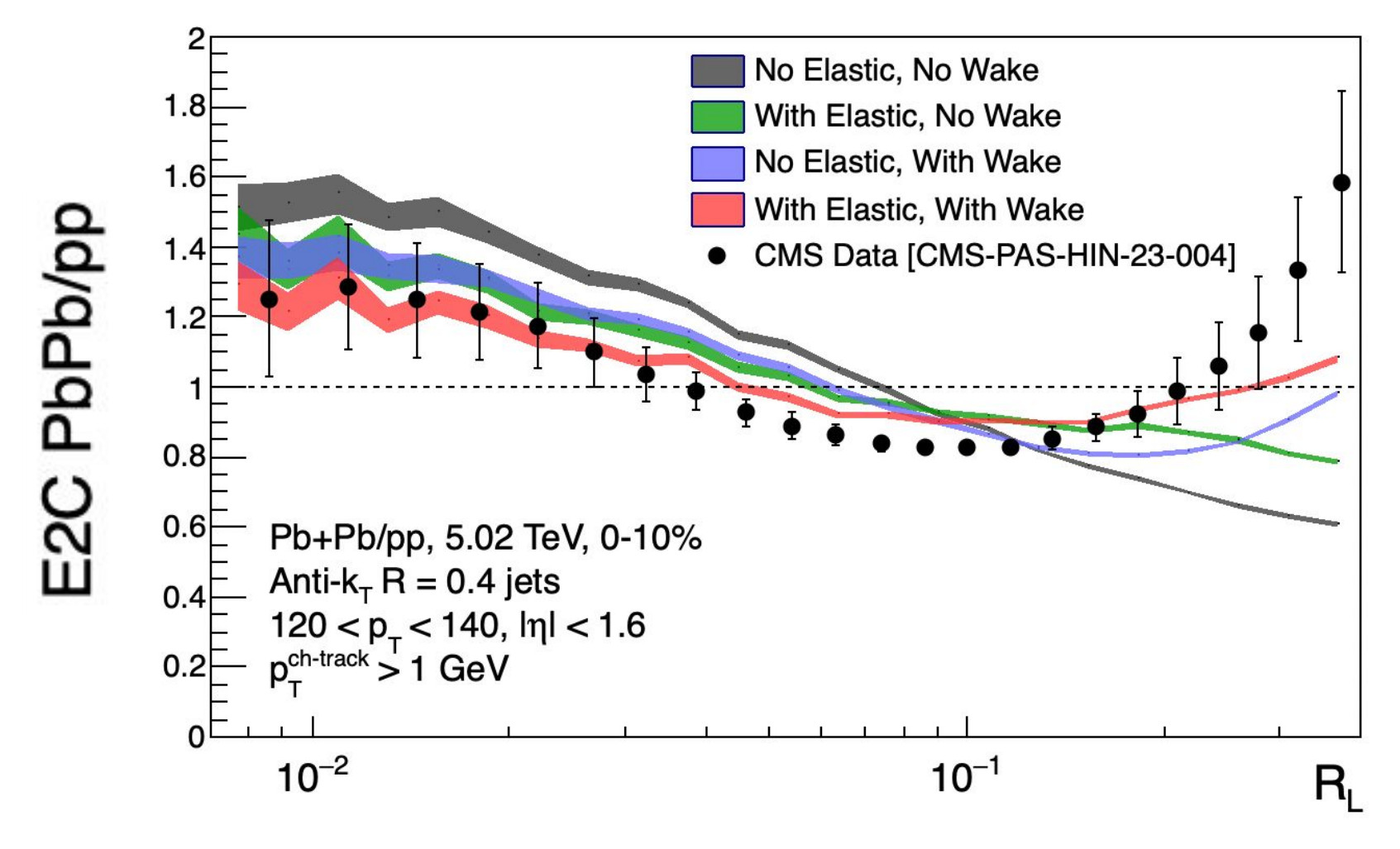}
    \caption{}
    \label{fig:AA_theory_a}
\end{subfigure}\hfill
\begin{subfigure}[b]{0.48\textwidth}
    \panel{4.6cm}{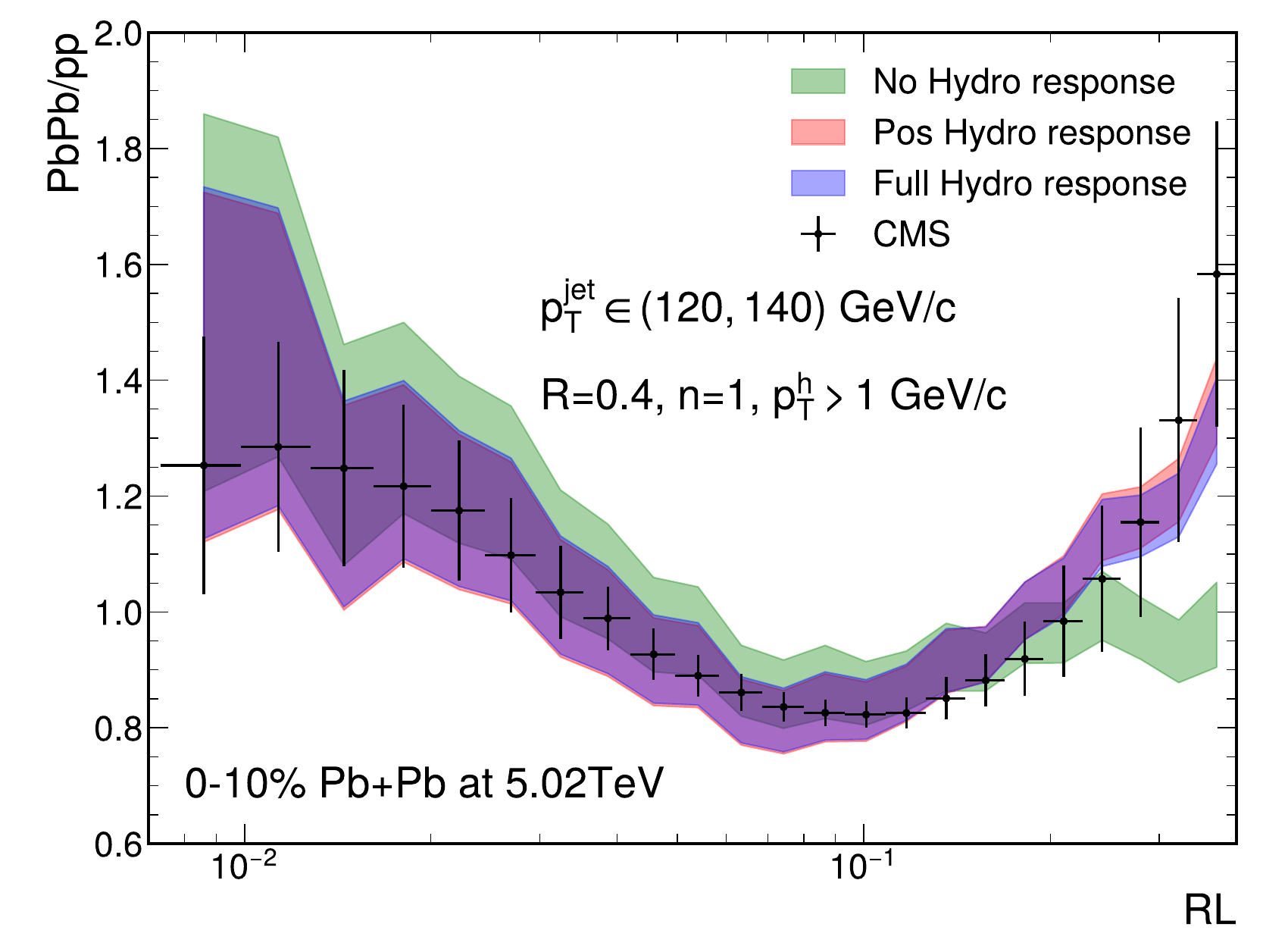}
    \caption{}
    \label{fig:AA_theory_b}
\end{subfigure}\\[4pt]
\begin{subfigure}[b]{0.48\textwidth}
    \panel{4.4cm}{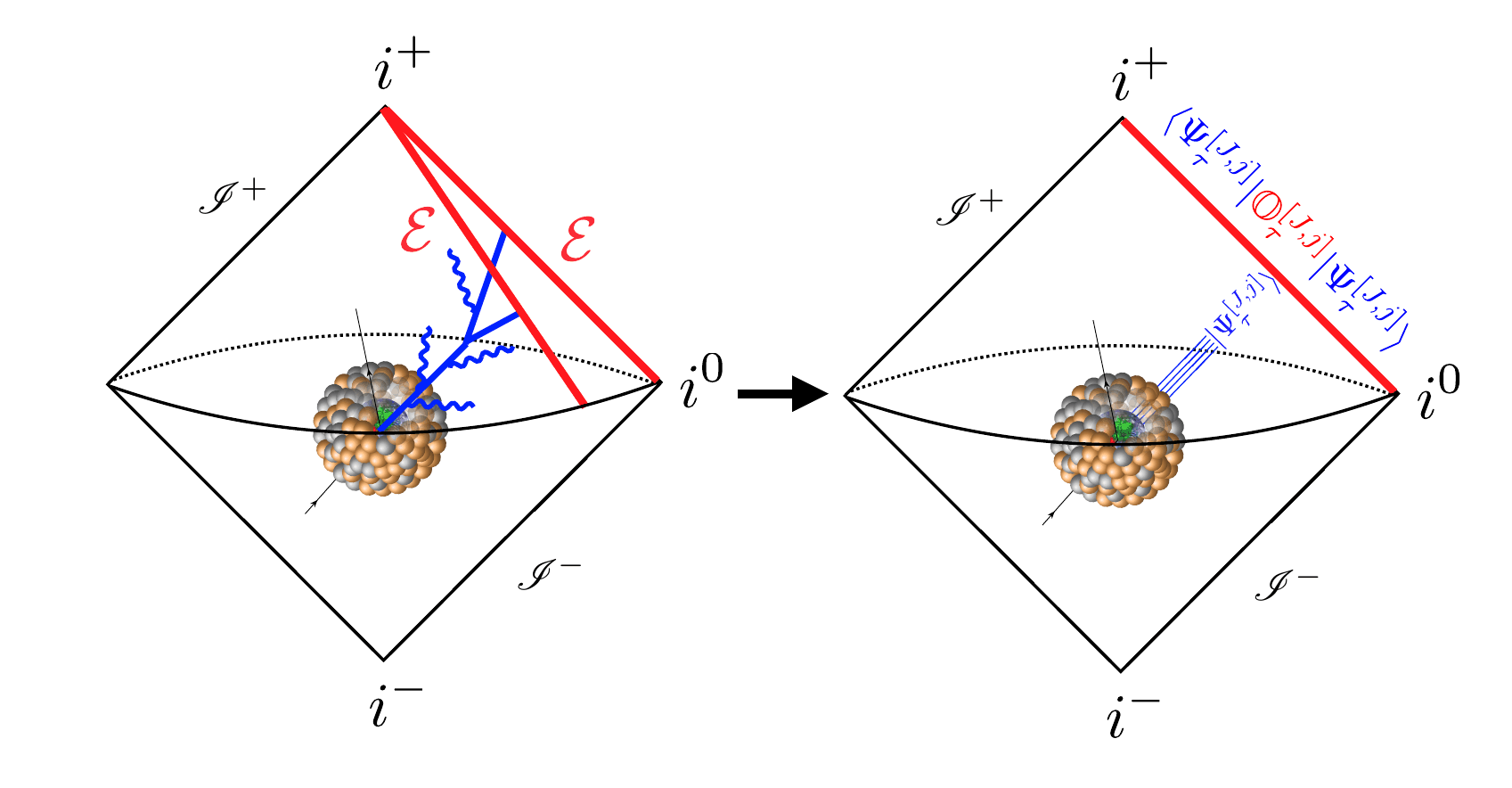}
    \caption{}
    \label{fig:QGP_OPE_schem_a}
\end{subfigure}\hfill
\begin{subfigure}[b]{0.48\textwidth}
    \panel{4.4cm}{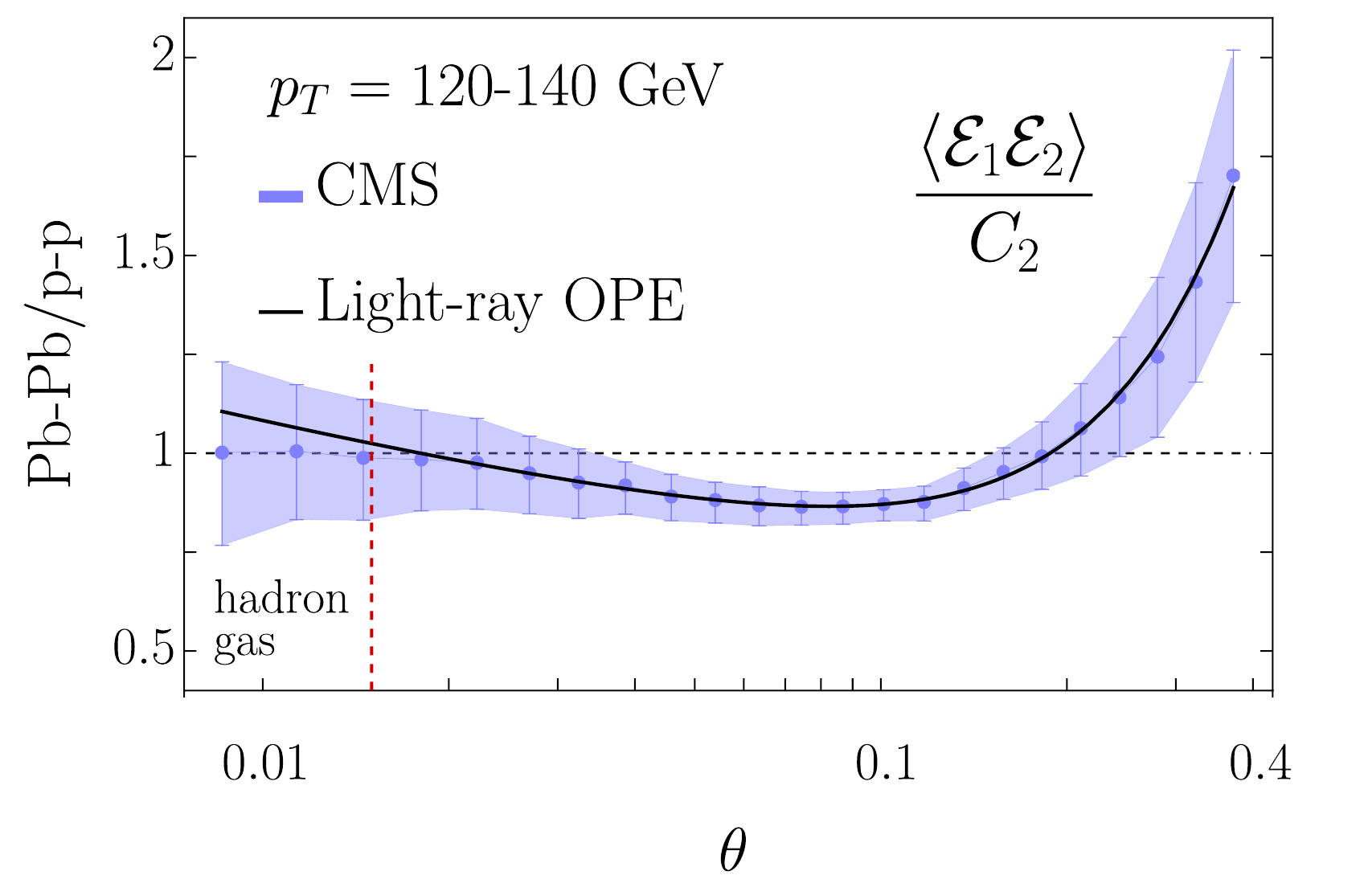}
    \caption{}
    \label{fig:QGP_OPE_schem_b}
\end{subfigure}\\[4pt]
\begin{subfigure}[b]{0.48\textwidth}
    \panel{4.4cm}{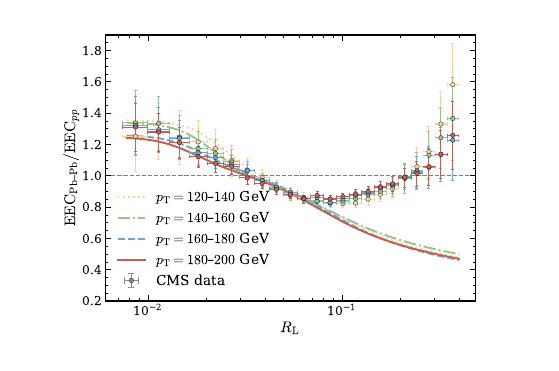}
    \caption{}
    \label{fig:colors_a}
\end{subfigure}\hfill
\begin{subfigure}[b]{0.48\textwidth}
    \panel{4.4cm}{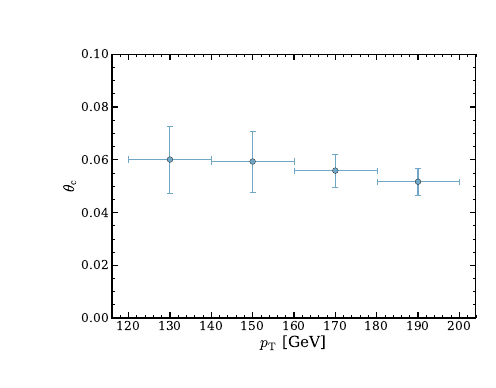}
    \caption{}
    \label{fig:colors_b}
\end{subfigure}
\caption{Theoretical approaches to the energy correlator in heavy-ion collisions. (a) Ratio of the EEC in Pb-Pb and $pp$ collisions measured by CMS, compared with representative theoretical calculations. The measured ratio contains both genuine medium modification and the bias induced by selecting quenched jets at fixed reconstructed energy. Figure from Ref.~\cite{CMS:2025ydi}. (b) Calculation of the modification with the coupled linear Boltzmann transport model combined with hydrodynamics (CoLBT-hydro). Figure from Ref.~\cite{Yang:2023dwc}. (c) Schematic light-ray OPE description of the small-angle EEC in a nuclear state, in which the medium dependence enters through the matrix elements of the light-ray operators, and (d) the resulting $1+a\theta^2$ description of heavy-ion and proton-nucleus data. Figures from Ref.~\cite{Andres:2024xvk}. (e) The CMS Pb-Pb/$pp$ ratio in several jet $p_T$ bins, compared with a combined EEC and jet-$R_{AA}$ fit including color decoherence, and (f) the extracted medium resolution angle $\theta_c$ as a function of jet $p_T$. Figures from \cite{Bossi:2026mdz}.}
\label{fig:AA_theory}
\end{figure}

Interpreting these ratios requires care, since perturbative radiation, elastic scattering, recoiling medium partons, hydrodynamic response, and hadronization all contribute, and since at fixed reconstructed jet energy the ratio is affected by selection bias: jets that lost energy originate from higher initial parton energies, and have a different quark-gluon composition, than $pp$ jets at the same $p_T$. Calculations based on the Baier-Dokshitzer-Mueller-Peign\'e-Schiff-Zakharov (BDMPS-Z) formalism for medium-induced gluon radiation~\cite{Baier:1996kr,Baier:1996sk,Zakharov:1996fv,Zakharov:1997uu,Dominguez:2019ges,Isaksen:2020npj} showed that the EEC exhibits an enhancement at the angle at which the QGP resolves the color structure of the jet, and quantified the effect of selection bias~\cite{Andres:2022ovj,Andres:2023xwr,Andres:2023ymw,Andres:2024ksi,Andres:2024hdd,Andres:2024pyz}, while transport-plus-hydrodynamics calculations, such as those based on the coupled linear Boltzmann transport (CoLBT) model, attribute the large-angle enhancement mainly to medium response~\cite{Yang:2023dwc}; representative calculations are compared with the CMS data in \Fig{fig:AA_theory_a} and \Fig{fig:AA_theory_b}. Further theoretical developments address anisotropic matter, collinear in-medium evolution, effective field theory factorization, and energy-loss functions~\cite{Barata:2023zqg,Barata:2023bhh,Singh:2024vwb,Barata:2024bmx}, the renormalization group evolution of in-medium jet functions in the thin-medium regime~\cite{Ke:2025ibt}, and the control of multiplicity-dependent selection biases~\cite{Duan:2026icj}. A joint fit to the CMS EEC and the jet nuclear modification factor $R_{AA}$, which measures how strongly jets are suppressed, found evidence that the QGP partially resolves the color structure of jets, with a medium resolution angle $\theta_c\simeq0.06$ for the jet transverse momenta of the CMS measurement, with a mild $p_T$ dependence~\cite{Bossi:2026mdz,Mehtar-Tani:2026bmr} (\Fig{fig:colors_a} and \Fig{fig:colors_b}). Heavy-flavor jets, whose dead cone is partially filled by medium-induced radiation, provide an additional handle~\cite{Dokshitzer:1991fd,Armesto:2003jh,Xing:2024yrb,Apolinario:2025vtx}, with the ALICE charm-tagged measurement~\cite{ALICE:2025igw} as vacuum baseline. Finally, the light-ray OPE of \Sec{small-angle-eec} provides a model-independent organization of the small-angle region (\Fig{fig:QGP_OPE_schem_a}): since the medium enters only through the matrix elements of universal light-ray operators, the leading nuclear effect in the normalized ratio takes the form
\begin{eqnarray}
\label{eq:qgp_ope_ratio_normalized}
\left[
\frac{\Sigma_{\rm nuc}(\theta)}{\Sigma_{pp}(\theta)}
\right]_{\rm norm.}
\simeq
1+a\,\theta^2+\cdots ,
\end{eqnarray}
with $a$ determined by the enhancement of twist-four matrix elements in the nuclear state. Here ``twist'' refers to the light-ray operators of \Sec{small-angle-eec}, whose twist-four matrix elements give a $\theta^2$ correction relative to the leading twist-two term. This is distinct from the higher-twist formalism of cold nuclear matter discussed in \Sec{energy-correlators-eA}, where twist refers to local operators in the collinear expansion and nuclear-size-enhanced matrix elements produce corrections suppressed by $1/Q^2$; in both cases the nuclear environment enhances power-suppressed multi-parton correlations, but a precise dictionary between the two has not yet been established. This form describes both the A-A and $p$-A data over the angular range of current measurements~\cite{Andres:2024xvk} (\Fig{fig:QGP_OPE_schem_b}), and shows that the leading effect of the medium is to enhance higher-twist correlations of energy flow, in analogy with the description of cold nuclear matter in \Sec{energy-correlators-eA}.

\begin{figure}[tp]
\centering
\begin{subfigure}[b]{0.47\textwidth}
    \panel{5.2cm}{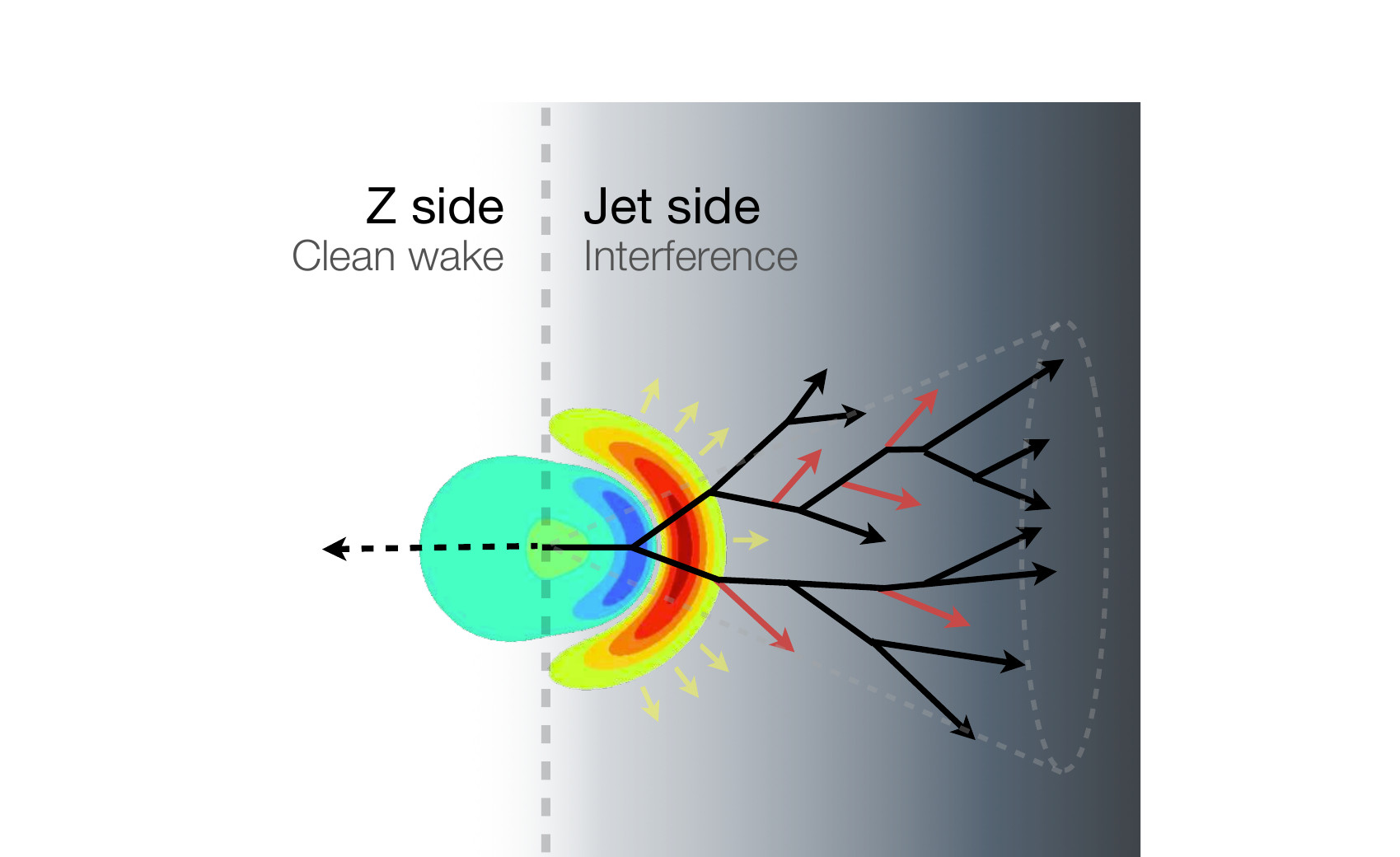}
    \caption{}
    \label{fig:Ztagged_a}
\end{subfigure}\hfill
\begin{subfigure}[b]{0.47\textwidth}
    \panel{5.2cm}{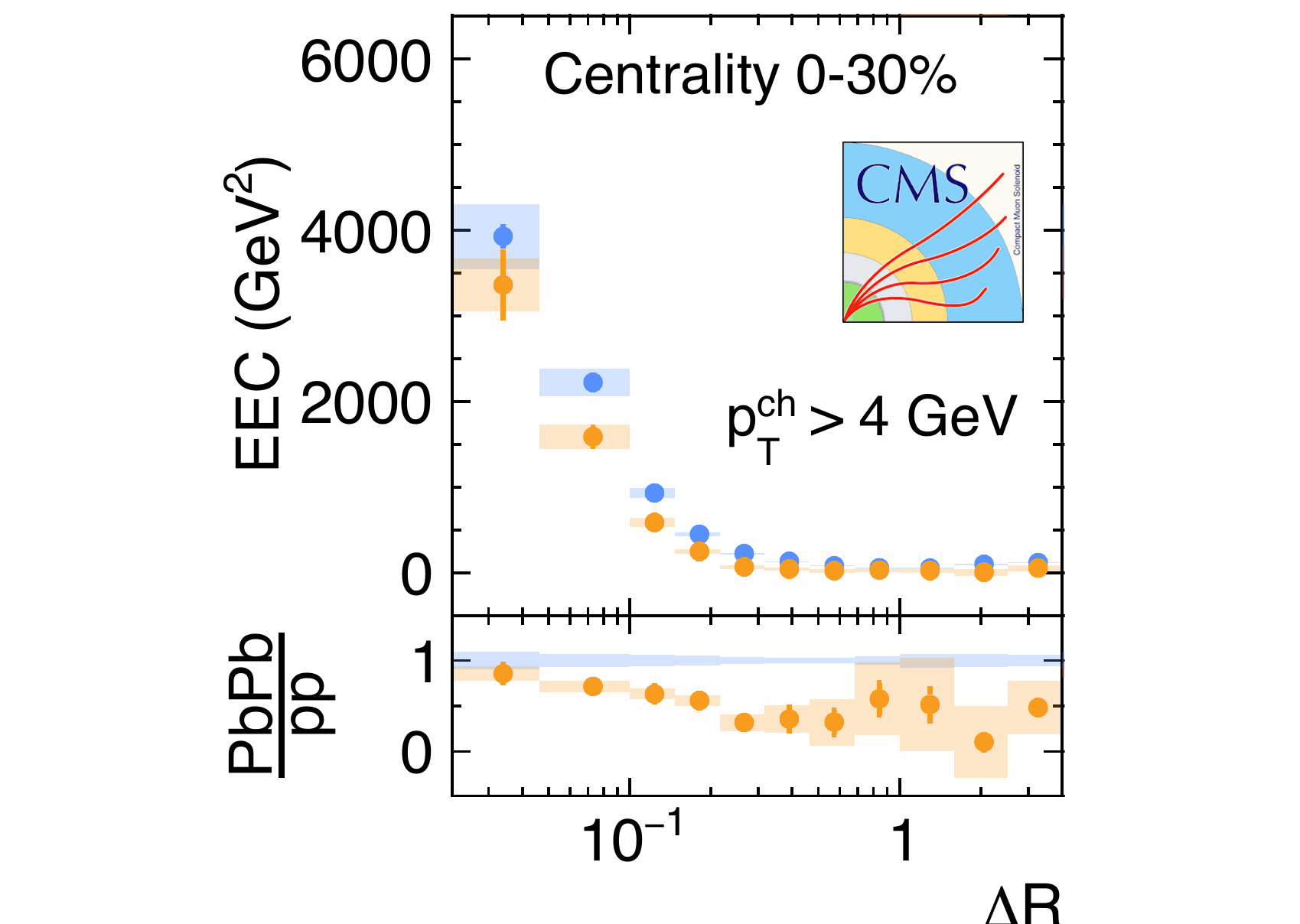}
    \caption{}
    \label{fig:Ztagged_b}
\end{subfigure}
\caption{Energy correlators in events with a $Z$ boson in heavy-ion collisions. (a) Schematic of a $Z$ boson recoiling against a jet in the QGP. The $Z$ boson does not interact with the medium, so that the energy flow in the event directly images the jet and the response of the medium to it, including the wake. (b) CMS measurement (preliminary) of the two-point energy correlator of charged particles with $p_T^{\rm ch}>4$ GeV in events with a $Z$ boson with $p_T>40$ GeV, in $pp$ collisions (blue) and in 0-30\% central Pb-Pb collisions (orange) at $\sqrt{s_{NN}}=5.02$ TeV, together with their ratio. Since no jet algorithm is used, the measurement extends to angles $\Delta R\gtrsim 1$. Figures from Refs.~\cite{Moult:2025nhu,CMS:2025jam}.}
\label{fig:Ztagged}
\end{figure}

Selection bias can be largely avoided in events with a $Z$ boson, which escapes the medium without interacting and approximately fixes the energy of the initiating parton (exactly only at leading order, since initial-state radiation and multi-jet configurations break the balance). The energy correlator can then be measured on all charged particles in the event, without a jet algorithm, and so extends to large angles where it captures the energy transferred to the medium. The first such measurement, by CMS~\cite{CMS:2025jam}, is shown in \Fig{fig:Ztagged}; it reveals a suppression in central Pb-Pb collisions that increases from small to intermediate angles, for which a theoretical interpretation is not yet available. CMS has also reported evidence for the hydrodynamic wake of the jet in $Z$-hadron correlations~\cite{CMS:2025dua}. Measurements of this kind move energy correlators in heavy-ion collisions beyond jet substructure, towards imaging the entire event.

Having established that energy correlators are sensitive to the medium, the central question for the future is which aspects of the QGP and of the collision they can isolate. The rest of this section highlights several directions that we believe are particularly promising: track functions, which characterize the full pattern of in-medium fragmentation; higher-point correlators and their decomposition into celestial blocks; energy correlators of the medium itself; the initial stages of the collision, including the Glasma; smaller collision systems; and, finally, the prospects for a closer connection between theory and experiment.

\medskip\noindent\textbf{Track functions}\par\smallskip

\begin{figure}[tp]
\centering
\begin{subfigure}[b]{0.52\textwidth}
    \panel{5.0cm}{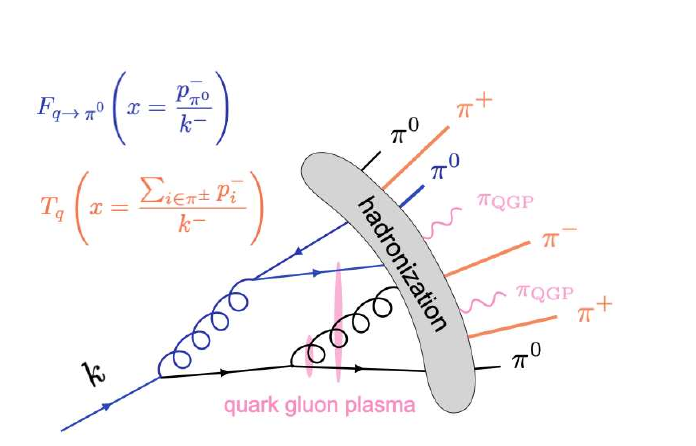}
    \caption{}
    \label{fig:track_QGP_a}
\end{subfigure}\hfill
\begin{subfigure}[b]{0.44\textwidth}
    \panel{5.0cm}{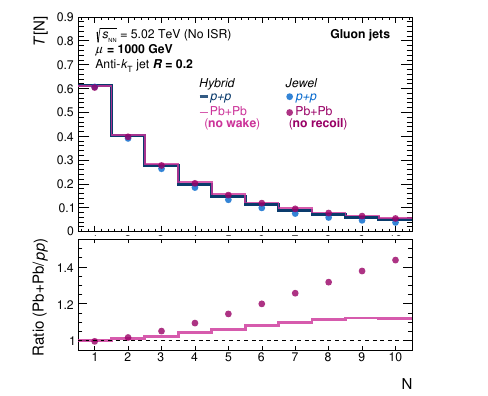}
    \caption{}
    \label{fig:track_QGP_b}
\end{subfigure}
\caption{Track functions in heavy-ion collisions. (a) A parton fragmenting in the QGP. The track function $T_q$ measures the fraction $x$ of the parton's light-cone momentum carried by all charged hadrons (orange), and is therefore sensitive to the entire fragmentation pattern, unlike the fragmentation function to a single hadron (blue). (b) Moments $T[N]$ of the gluon track function for jets with $R=0.2$ in $pp$ (blue) and Pb-Pb (pink) collisions, from the \textsc{Hybrid} (lines) and \textsc{Jewel} (points) jet quenching models, with their ratio in the lower panel. Figures from \cite{Barata:2026kkv}.}
\label{fig:track_QGP}
\end{figure}

Most precision measurements of jet substructure, including those of energy correlators, use only charged particles, whose directions are measured much more precisely than those of neutral particles. The flow of energy from a parton into charged hadrons is described by track functions~\cite{Chang:2013rca,Chang:2013iba}, universal non-perturbative distributions $T_i(x)$ of the fraction $x$ of the energy of a parton of type $i$ carried by all charged hadrons that it produces. Unlike fragmentation functions, which describe a single identified hadron, track functions encode correlations among all of the hadrons produced in the fragmentation, and as a result obey a non-linear renormalization group evolution~\cite{Li:2021zcf,Jaarsma:2022kdd}. They are therefore sensitive to the entire fragmentation process, as illustrated in \Fig{fig:track_QGP_a}. Using the formalism of Ref.~\cite{Lee:2023xzv}, the ATLAS collaboration has recently measured the moments of jet track functions in $pp$ collisions at $\sqrt{s}=13$ TeV, and has observed the mixing between different moments predicted by their non-linear evolution~\cite{ATLAS:2025qtv}. In heavy-ion collisions, energy loss and medium-induced radiation modify the entire fragmentation pattern of the jet, and track functions provide a natural way to characterize this modification~\cite{Barata:2024nqo,Barata:2024bmx}. Ref.~\cite{Barata:2026kkv} studied track functions in Pb-Pb collisions using two Monte Carlo models of jet quenching, \textsc{Jewel} and the \textsc{Hybrid} strong/weak-coupling model. In both models, higher track-function moments and cumulants differ substantially from their vacuum values, reflecting a relative enhancement of jets in which charged hadrons carry a large fraction of the energy, as shown in \Fig{fig:track_QGP_b}. The size of the modification, however, differs significantly between the two models, identifying track functions as observables that can discriminate between different microscopic pictures of jet-medium interactions. Meanwhile, the scale evolution of the leading moments in the medium remains in qualitative agreement with the vacuum evolution, which suggests that measurements of track functions in heavy-ion collisions could directly test QCD renormalization group evolution inside a QGP.

\medskip\noindent\textbf{Higher-point correlators}\par\smallskip

\begin{figure}[tp]
\centering
\begin{subfigure}[b]{0.48\textwidth}
    \panel{4.6cm}{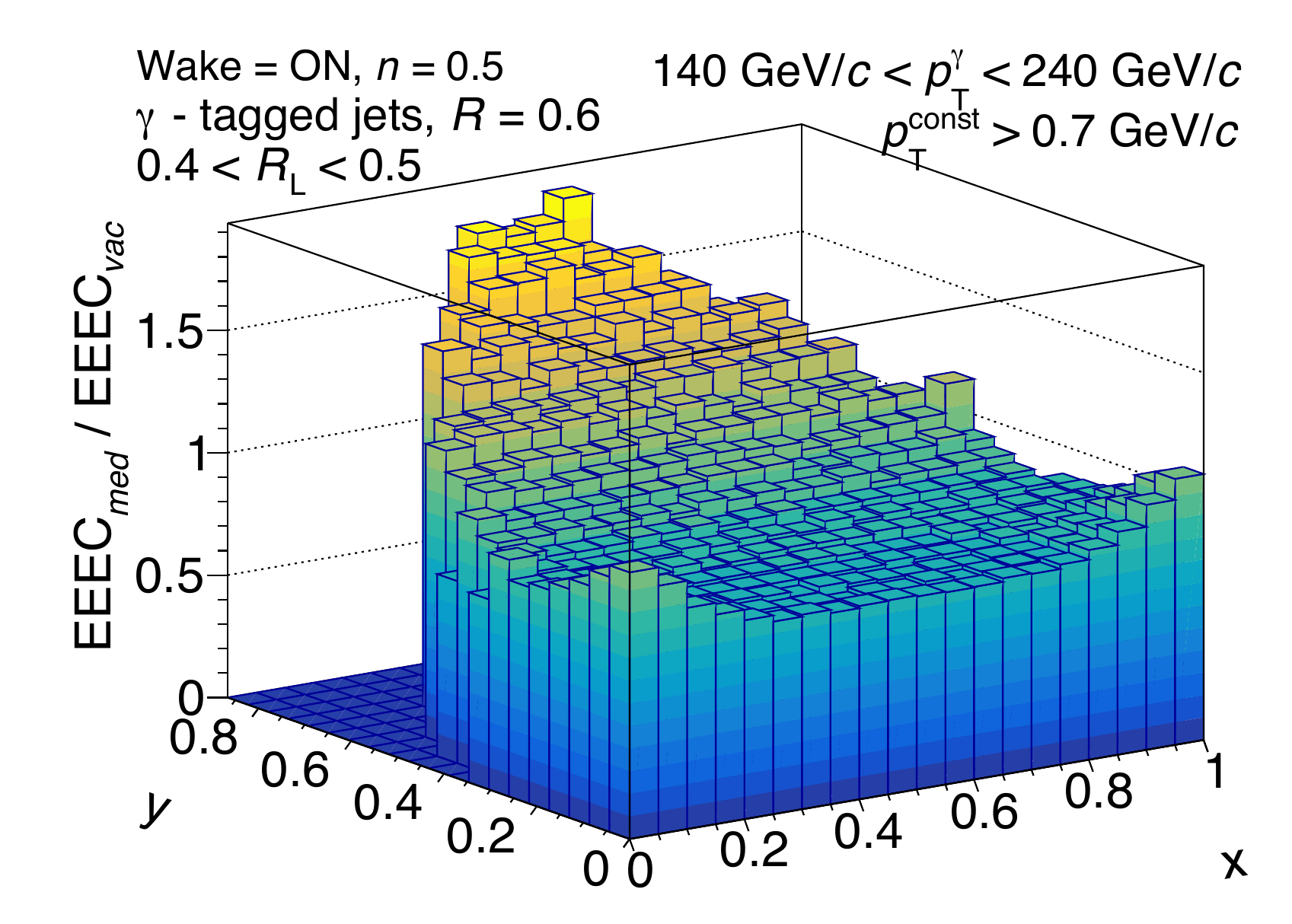}
    \caption{}
    \label{fig:EEC_wake}
\end{subfigure}\hfill
\begin{subfigure}[b]{0.48\textwidth}
    \panel{4.6cm}{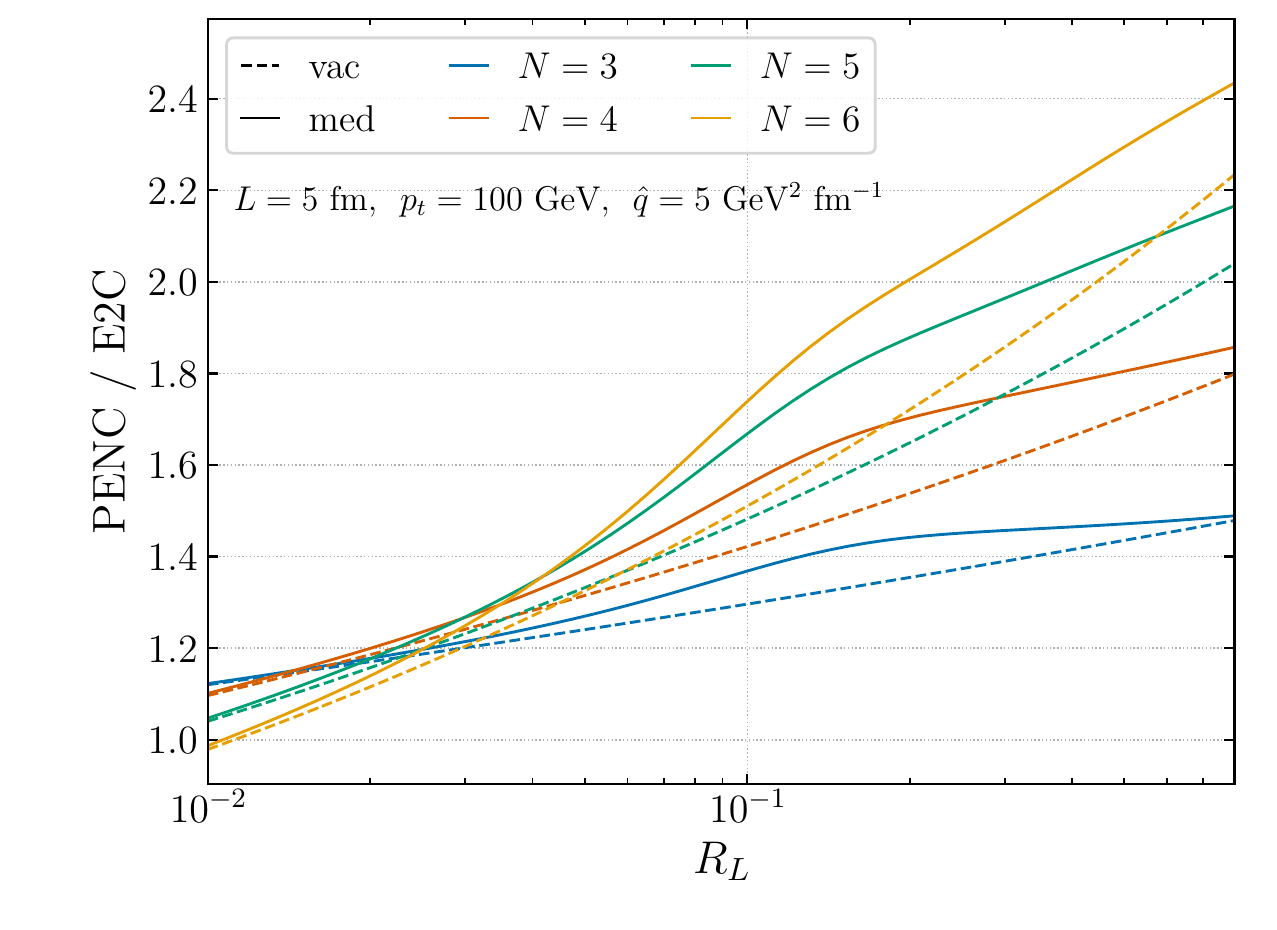}
    \caption{}
    \label{fig:PENC_hi}
\end{subfigure}\\[4pt]
\begin{subfigure}[b]{0.38\textwidth}
    \panel{7.0cm}{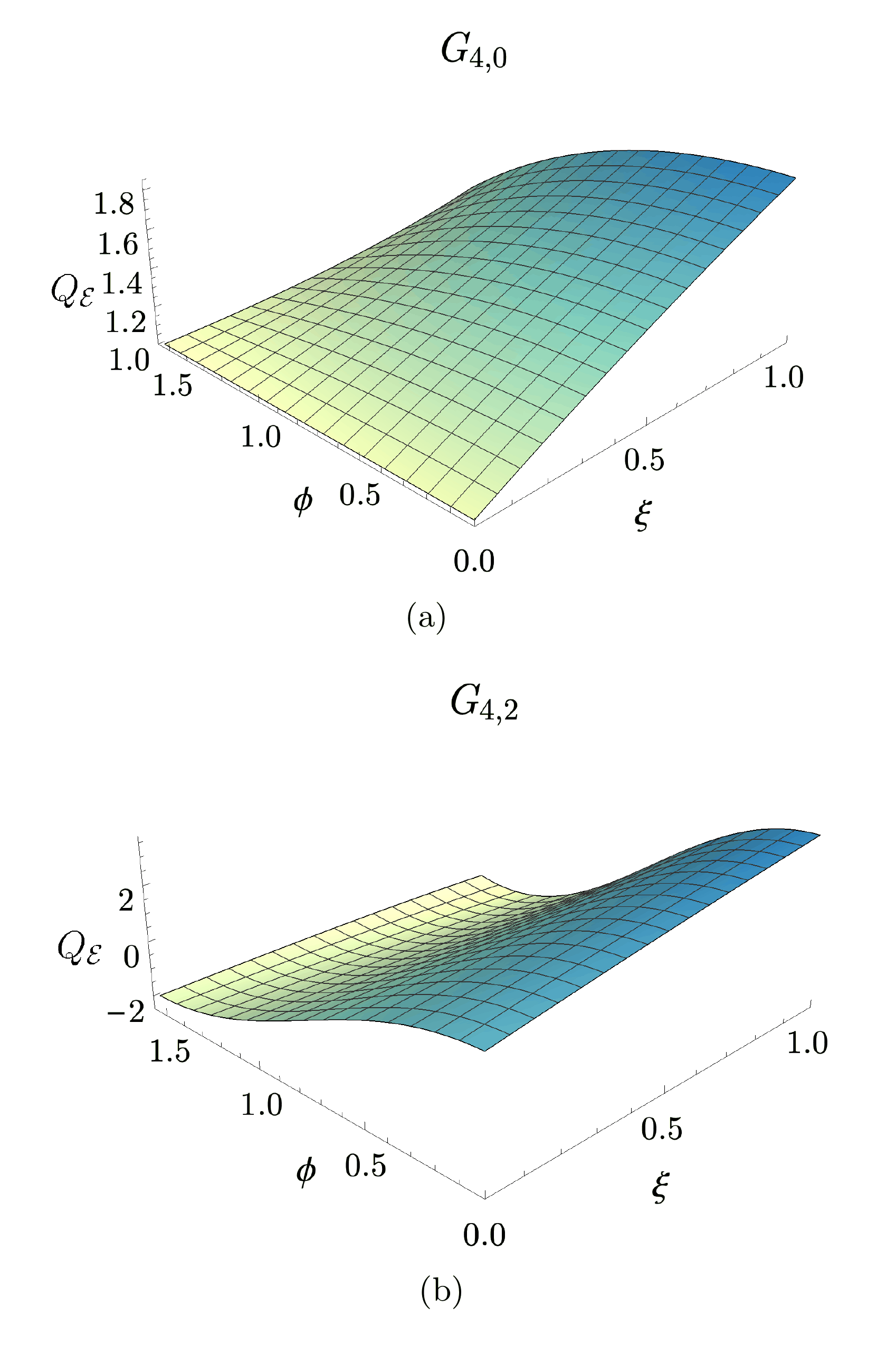}
    \caption{}
    \label{fig:block_plots}
\end{subfigure}\hfill
\begin{subfigure}[b]{0.60\textwidth}
    \panel{7.0cm}{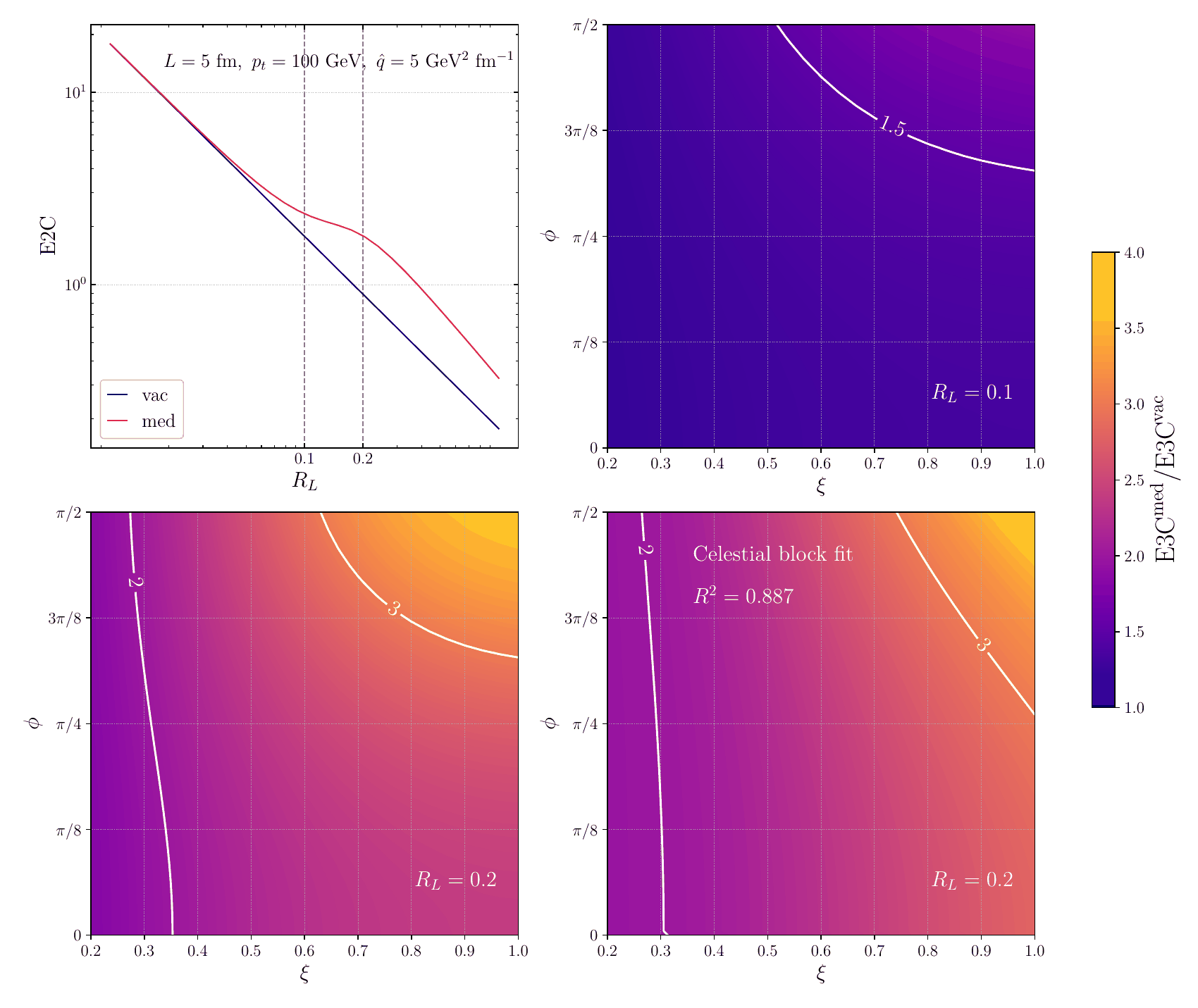}
    \caption{}
    \label{fig:threepoint_hi}
\end{subfigure}
\caption{Higher-point correlators in heavy-ion collisions. (a) The shape-dependent three-point correlator is sensitive to the wake induced by the jet in the QGP. Figure from Ref.~\cite{Bossi:2024qho}. (b) Projected $N$-point correlators in vacuum and in medium, which separate perturbative modification of the cascade from hydrodynamic back-reaction. Figure from Ref.~\cite{Barata:2025fzd}. (c) Multi-point energy correlators can be decomposed into partial waves, referred to as celestial blocks, each of which corresponds to a characteristic pattern of energy on the detector. Figure from \cite{Chen:2022jhb}. (d) The three-point energy correlator in a heavy-ion environment exhibits enhanced contributions from twist-four blocks. Figure from \cite{Barata:2025fzd}.}
\label{fig:higher_point}
\end{figure}

The two-point correlator identifies the angular scale of the nuclear modification; higher-point correlators probe the geometry of the radiation at that scale. Within the hybrid strong/weak-coupling model, the first shape-resolved study of the three-point correlator showed that configurations with three well-separated detectors are especially sensitive to hadrons produced by the wake that the jet excites in the QGP~\cite{Bossi:2024qho} (\Fig{fig:EEC_wake}). A subsequent two- and three-point analysis in the same framework, including elastic scattering and wakes sourced by recoiling partons, improved the comparison with CMS and ALICE data and motivated correlator variants with enhanced sensitivity to the wake~\cite{Bossi:2025kac}. The hydrodynamic response has also been treated analytically for the energy flux and the two-point correlator, where the medium back-reaction produces a large-angle contribution that competes with the perturbative component~\cite{Barata:2024ukm}. Ref.~\cite{Barata:2025fzd} developed a systematic multi-point treatment of jets in a dense QGP, showing how projected $N$-point and shape-dependent three-point correlators distinguish perturbative modification of the cascade from hydrodynamic back-reaction (\Fig{fig:PENC_hi}).

Multi-point correlators also raise a practical question: with many possible detector configurations, how should the measurements be organized? Here the operator formulation of \Sec{standard-eec-definitions-kinematics-and-regime-structure} provides a powerful answer. Just as a correlator of local operators can be decomposed into conformal partial waves, each corresponding to the exchange of an operator with definite quantum numbers, a multi-point energy correlator can be decomposed into ``celestial blocks''~\cite{Kologlu:2019mfz,Chen:2022jhb,Chang:2022ryc}. The blocks are fixed entirely by the symmetry of the problem (in the collinear limit, they are the familiar conformal blocks of a two-dimensional CFT on the celestial plane), while their coefficients carry the dynamics. Each block corresponds to a characteristic pattern of energy on the detector, labeled by the twist and transverse spin of the exchanged light-ray operator, several of which are shown in \Fig{fig:block_plots}. Since the three-point correlator is measured directly, the contributions of operators with different quantum numbers can in principle be read off from the data.

This decomposition is particularly useful in heavy-ion collisions. Ref.~\cite{Barata:2025fzd} computed the shape-dependent three-point correlator in a medium using a cascade approximation and fitted it to a sum of celestial blocks. As shown in \Fig{fig:threepoint_hi}, the medium-modified correlator exhibits enhanced contributions from twist-four blocks, consistent with the enhancement of twist-four matrix elements inferred from the two-point correlator in Eq.~\eqref{eq:qgp_ope_ratio_normalized}. A first-principles calculation of the in-medium three-point correlator requires, in the collinear limit, the medium modification of the triple-collinear $1\to3$ splitting functions that determine the three-point correlator in vacuum. A first step in this direction was taken in Ref.~\cite{Iqbal:2026ytv}, which computed the triple-collinear $q\to qc\bar c$ splitting function at first order in opacity, and studied whether its factorization into products of $1\to2$ splitting functions in strongly ordered limits persists in the presence of the medium. We expect such decompositions to become a practical tool for organizing multi-point measurements in nuclear collisions, where the number of possible shapes is large and a symmetry-based classification can help identify which configurations carry the most information.

\medskip\noindent\textbf{Energy correlators of the medium}\par\smallskip

Energy correlators can also be studied directly on the many-body QCD state, rather than only on jets propagating through it. Ref.~\cite{Barata:2026pgh} showed that in a near-equilibrium state the small-angle correlator passes through several dynamical regimes. At the largest separations the disconnected contribution is set by the medium's collective flow, giving a classical hydrodynamic scaling. At smaller separations, connected stress-tensor fluctuations become important and the correlator is controlled by hydrodynamic modes. At still smaller angles the hydrodynamic description must be matched onto the light-ray OPE, before the correlator eventually reaches the dilute hadronic regime. An explicit construction using Gubser flow, an analytic, boost-invariant solution of conformal hydrodynamics with transverse expansion, shows how collective geometry and azimuthal perturbations are imprinted on the final-state energy flow. We return to the connection between this picture and energy correlators in conformal field theories at the end of this section.

\medskip\noindent\textbf{The initial stages and the Glasma}\par\smallskip

\begin{figure}[tp]
\centering
\begin{minipage}[c]{0.40\textwidth}
\begin{subfigure}[b]{\linewidth}
    \panel{8.0cm}{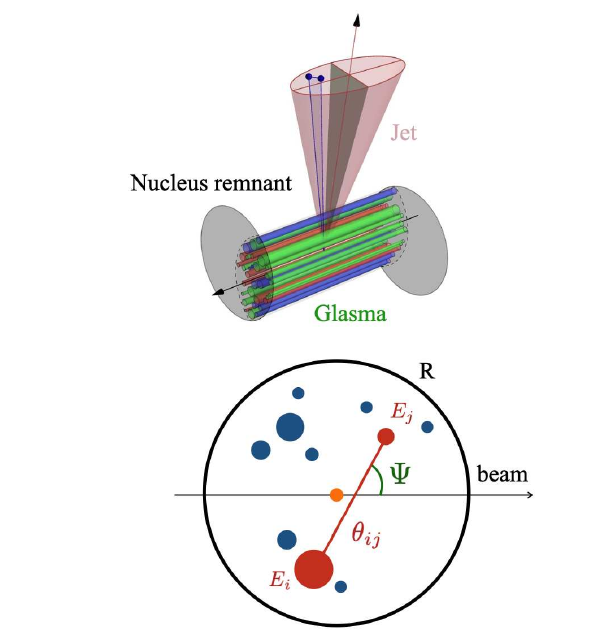}
    \caption{}
    \label{fig:glasma_a}
\end{subfigure}
\end{minipage}\hfill
\begin{minipage}[c]{0.55\textwidth}
\begin{subfigure}[b]{\linewidth}
    \panel{3.8cm}{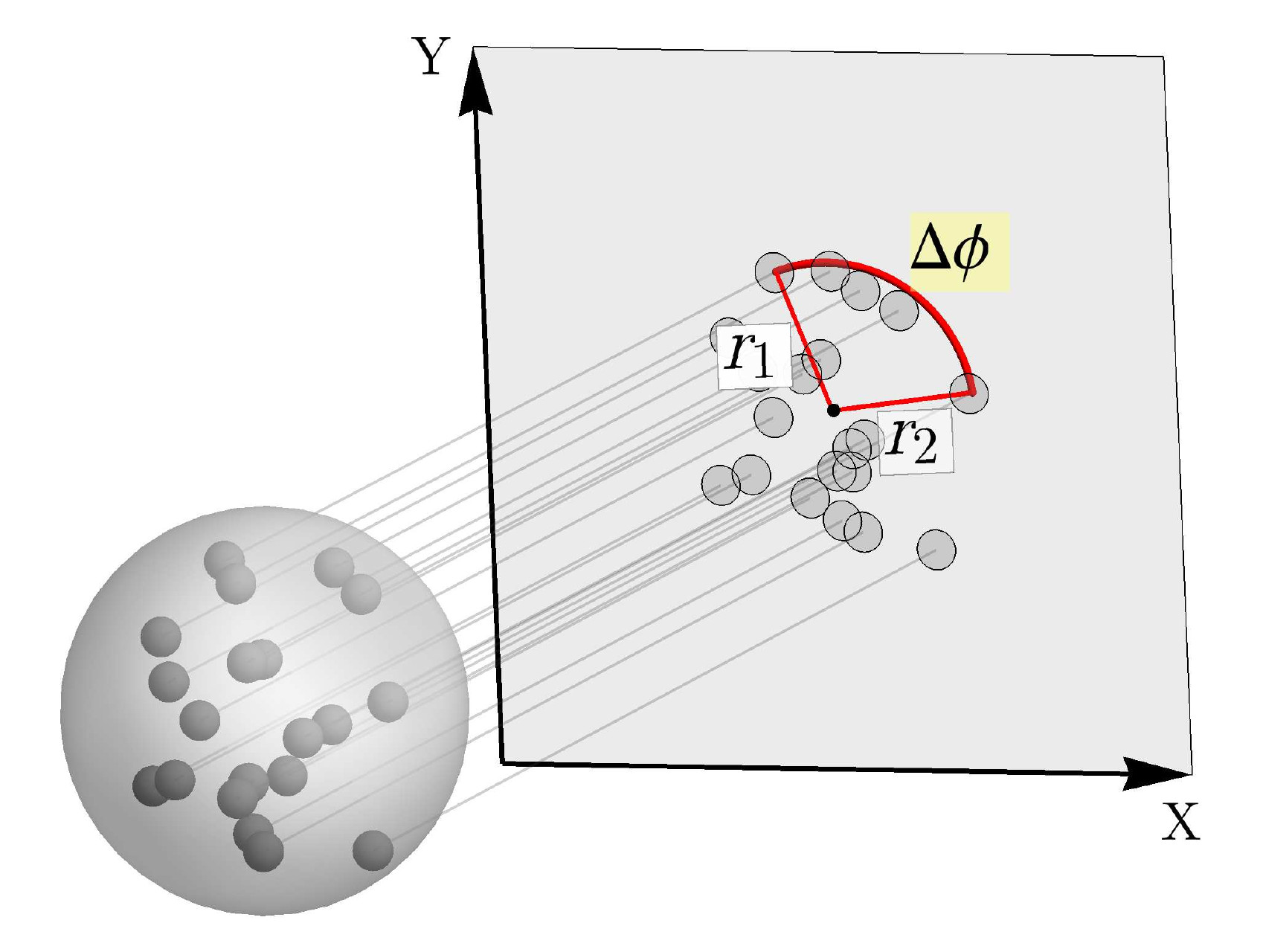}
    \caption{}
    \label{fig:glasma_b}
\end{subfigure}\\[4pt]
\begin{subfigure}[b]{\linewidth}
    \panel{3.8cm}{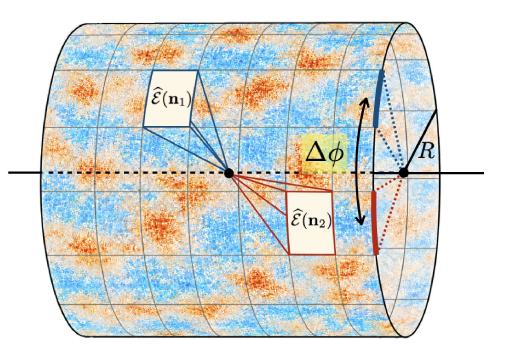}
    \caption{}
    \label{fig:glasma_c}
\end{subfigure}
\end{minipage}
\caption{Energy correlators as probes of the initial stages of heavy-ion collisions. (a) A jet produced at mid-rapidity traverses the Glasma, whose color flux tubes are stretched along the beam, which deforms the energy distribution inside the jet along the beam direction (top). The in-jet EEC depends on the angle $\theta_{ij}$ between two particles and the orientation $\Psi$ of the pair relative to the beam (bottom). (b), (c) Matching nuclear structure to energy flow. Azimuthal correlations of the positions of nucleons in the colliding nuclei (b) are mapped, through the early-time energy density and its subsequent evolution, onto azimuthal correlations of the asymptotic energy flux measured by detectors in the final state (c). Figures from \cite{Barata:2025zku} and \cite{Barata:2026aak}.}
\label{fig:glasma}
\end{figure}

The earliest stages of heavy-ion collisions remain among the least understood. In the color glass condensate (CGC) effective theory of high-energy nuclei, the collision of two nuclei produces a dense, highly anisotropic configuration of classical gluon fields, the Glasma~\cite{Kovner:1995ja,Kovner:1995ts,Krasnitz:1999wc,Gelis:2010nm}, with longitudinal color-electric and color-magnetic flux tubes stretched between the receding nuclei. This far-from-equilibrium state subsequently isotropizes and evolves towards the hydrodynamic QGP. Since conventional soft observables are dominated by the later hydrodynamic evolution, the early stages have proven difficult to access experimentally. Energy correlators offer two complementary handles on them, both of which exploit their azimuthal resolution.

The first uses jets, which are produced before the medium forms and therefore traverse the Glasma. Because the Glasma fields point along the beam, the momentum broadening of a jet in the early stages is anisotropic, with a jet quenching parameter that differs along the beam and transverse to it, and the energy distribution inside a jet at mid-rapidity is correspondingly deformed along the beam direction, as illustrated in \Fig{fig:glasma_a}. Such effects were first studied for jets in anisotropic matter in Ref.~\cite{Barata:2023zqg}, and the impact of the Glasma on heavy-flavor correlations was studied in Ref.~\cite{Avramescu:2024poa}. Ref.~\cite{Barata:2025zku} computed the azimuthally differential EEC, as a function of the angle between two particles and of the orientation $\Psi$ of the pair relative to the beam, for jets traversing a medium modeled with classical Yang-Mills simulations of the Glasma followed by effective kinetic theory. Decomposing the result into the celestial blocks introduced above, the anisotropy of the medium appears first in the $\cos 2\Psi$ harmonic, which can be isolated by a ``clover'' EEC that takes the difference between pairs oriented along the beam and transverse to it. For jets at mid-rapidity the hydrodynamic flow gradients are predominantly radial, so that a nonvanishing clover EEC directly reflects anisotropies originating in the earliest, pre-hydrodynamic stages of the collision. These expectations were confirmed qualitatively in a \textsc{Jewel} simulation with an anisotropic medium, and higher-point correlators, in which the triangle formed by the detectors can be rotated relative to the beam, would provide further sensitivity.

The second handle uses the soft energy flow of the entire event. Ref.~\cite{Barata:2026aak} showed that the azimuthal Fourier harmonics of the event-wide EEC of soft particles, which are energy-weighted analogues of the anisotropic flow coefficients and have not yet been measured, provide a natural bridge between the colliding nuclei and the final state. Expressing the energy reaching the detectors in terms of the stress tensor at early times, the familiar linear hydrodynamic response to the initial eccentricities emerges as the leading term of a systematic expansion in which higher radial moments and non-linear response appear as identifiable corrections. Combined with the CGC relation between the saturation scale and the nuclear thickness, the $n$-th harmonic of the EEC is then proportional to the expectation value $\langle \hat Q_n\hat Q_n^\dagger\rangle$ of a multipole operator in the nuclear ground state, as illustrated in \Fig{fig:glasma_b} and \Fig{fig:glasma_c}. Since both ends of this chain are expressed in terms of the stress tensor, this provides a systematically improvable framework for connecting measurements in collisions of deformed nuclei, of the RHIC isobars, and of light ions such as oxygen and neon at the LHC, to many-body correlations in the nuclear ground state, such as deformation and clustering, linking high-energy collider experiments directly to the structure of nuclei.

\medskip\noindent\textbf{Smaller systems}\par\smallskip

\begin{figure}[tp]
\centering
\pairfig{5.0cm}{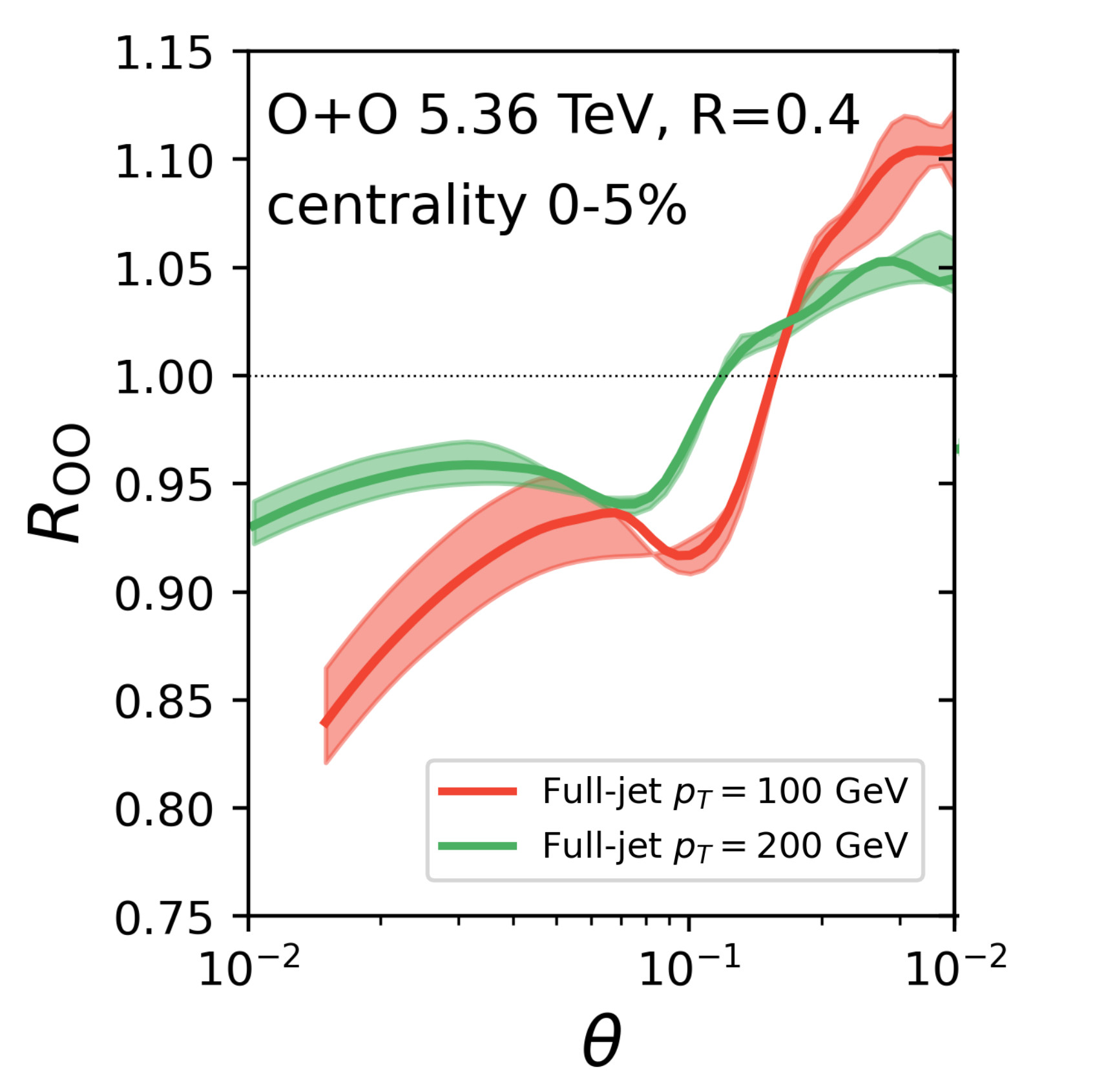}{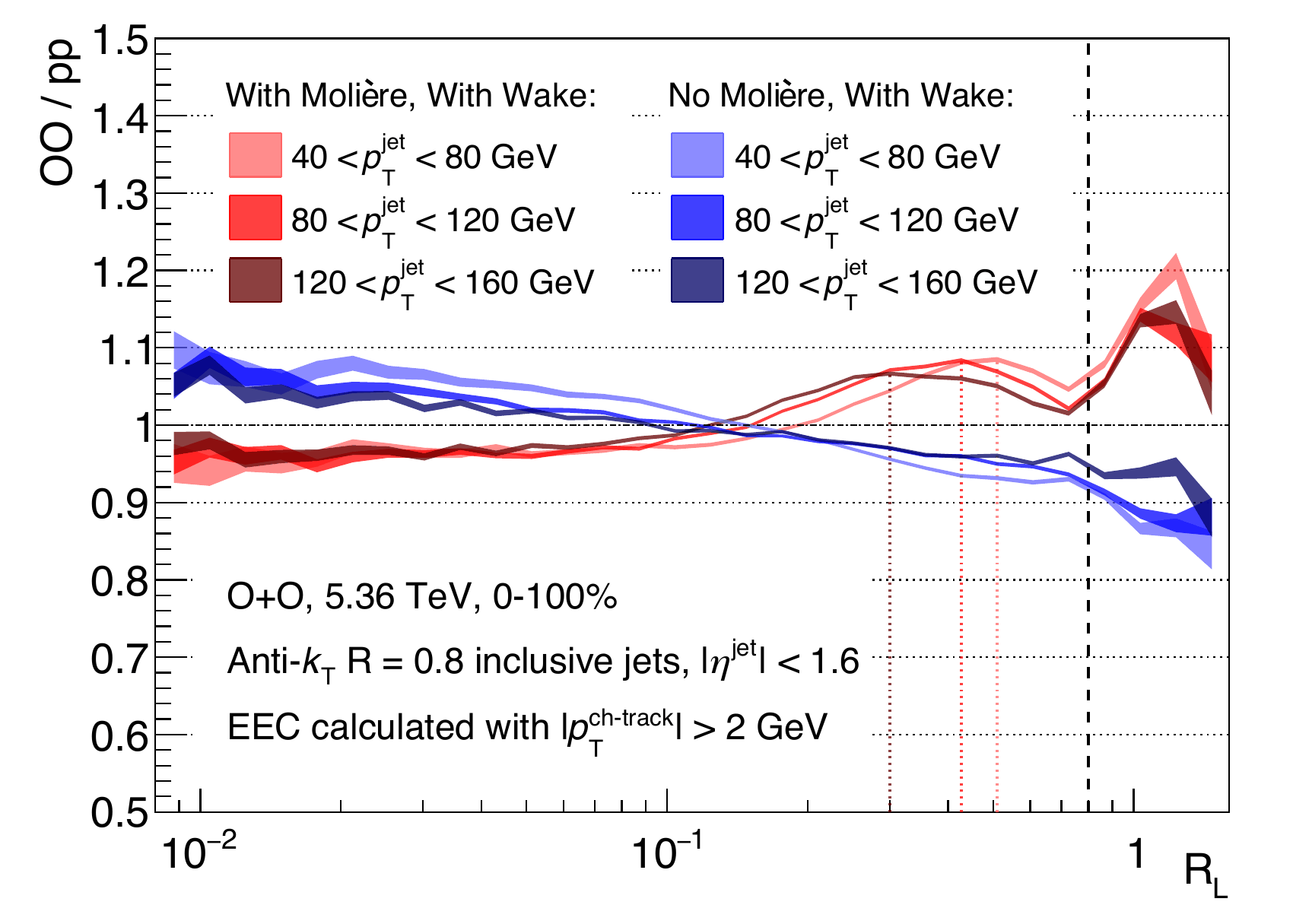}
\caption{Predictions for energy correlators in oxygen-oxygen collisions, suggesting observable effects even in small systems. Figures from Ref.~\cite{Ke:2025ibt} and Ref.~\cite{Kudinoor:2026wcs}.}
\label{fig:oxygen}
\end{figure}

An important open question is how small a system can be while still producing measurable modification of jet substructure. The recent oxygen-oxygen run at the LHC provides a unique opportunity to address it, bridging proton-nucleus and large nucleus-nucleus collisions. Predictions for energy correlators in oxygen-oxygen collisions are shown in \Fig{fig:oxygen}: the thin-medium calculation of Ref.~\cite{Ke:2025ibt}, based on soft-collinear effective theory~\cite{Bauer:2000ew,Bauer:2000yr,Bauer:2001ct,Bauer:2001yt,Bauer:2002nz} with Glauber interactions~\cite{Ovanesyan:2011xy,Ovanesyan:2011kn}, provides predictions for the modification of the EEC, while Ref.~\cite{Kudinoor:2026wcs} proposed using jet substructure observables, including energy correlators, to search for Moli\`ere scattering, i.e.\ rare large-angle scatterings off point-like constituents of the medium. The latter is a particularly direct realization of the Rutherford analogy of the introduction.

\medskip\noindent\textbf{Outlook: connecting theory and experiment}\par\smallskip

A central difficulty in interpreting jet substructure in heavy-ion collisions is that the measured distributions receive contributions from many sources at once: medium-induced radiation, the response of the medium, selection biases, hadronization, and background subtraction. Theoretical descriptions of each of these typically rely on models, and it is often difficult to decide which features of the data are genuinely diagnostic of the properties of the plasma. The operator definition of the energy correlator suggests a way forward: to identify regimes, or projections, of the correlators whose form is fixed by symmetry or by an effective field theory, so that measurements can be compared with sharp theoretical expectations rather than only with full event generators.

Several recent developments illustrate this program. In conformal field theories, states with a large global charge are described by a superfluid effective field theory, providing a controlled example of energy flow from a dense many-body state. Ref.~\cite{Cuomo:2025pjp} showed that energy and charge correlators in such states factorize at leading order in the inverse charge into classical expectation values fixed by symmetry, while at the next order sound waves propagating in the superfluid produce a pronounced enhancement of the correlation between nearby detectors. The hydrodynamic regime identified in Ref.~\cite{Barata:2026pgh} for the matter produced in heavy-ion collisions, discussed above, exhibits closely analogous behavior, with connected contributions controlled by hydrodynamic modes giving an angular dependence similar to that found at large charge. For the jet wake, Ref.~\cite{Kurkela:2026fiu} showed that decomposing the asymptotic energy flux into angular moments $\ell$ cleanly separates the physics: the $\ell=0,1$ moments are fixed by the energy and momentum that the jet deposits, the $\ell=2$ moment is related to the shear viscosity, and hydrodynamics contributes nothing beyond $\ell=2$ in the long-wavelength limit. CMS has recently reported evidence for the negative jet wake in $Z$-hadron correlations~\cite{CMS:2025dua}, which makes a measurement of its higher angular moments appear within reach. Within the long-wavelength linear-response framework of Ref.~\cite{Kurkela:2026fiu}, a nonzero moment with $\ell\geq3$ would provide direct evidence for non-hydrodynamic modes of the quark-gluon plasma.

What these results have in common is that they translate a question about the plasma into a specific, well-defined projection of the energy flow, for which the hydrodynamic or conformal expectation serves as a null hypothesis. Realizing this program will require measurements designed with such projections in mind, including fully corrected correlators over a wide angular range, azimuthally resolved and multi-point information, and the higher angular moments of the jet wake, together with theoretical calculations presented in the same variables. We believe that this closer alignment between what is computed and what is measured is one of the most promising directions for the field.

\subsection{Energy Correlators in $p$-A Collisions}\label{energy-correlators-pA}

\begin{figure}[tp]
\centering
\pairfig{5.4cm}{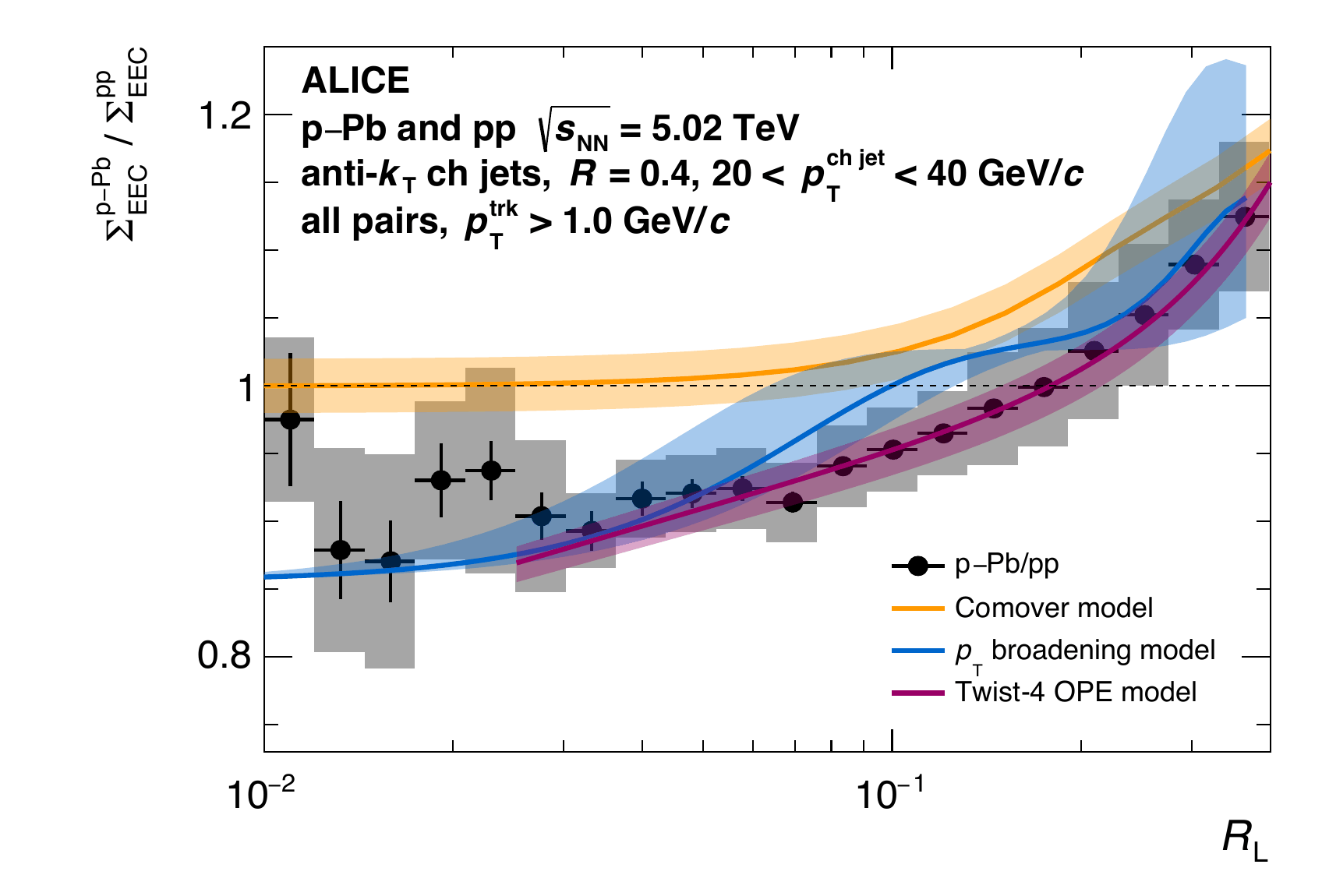}{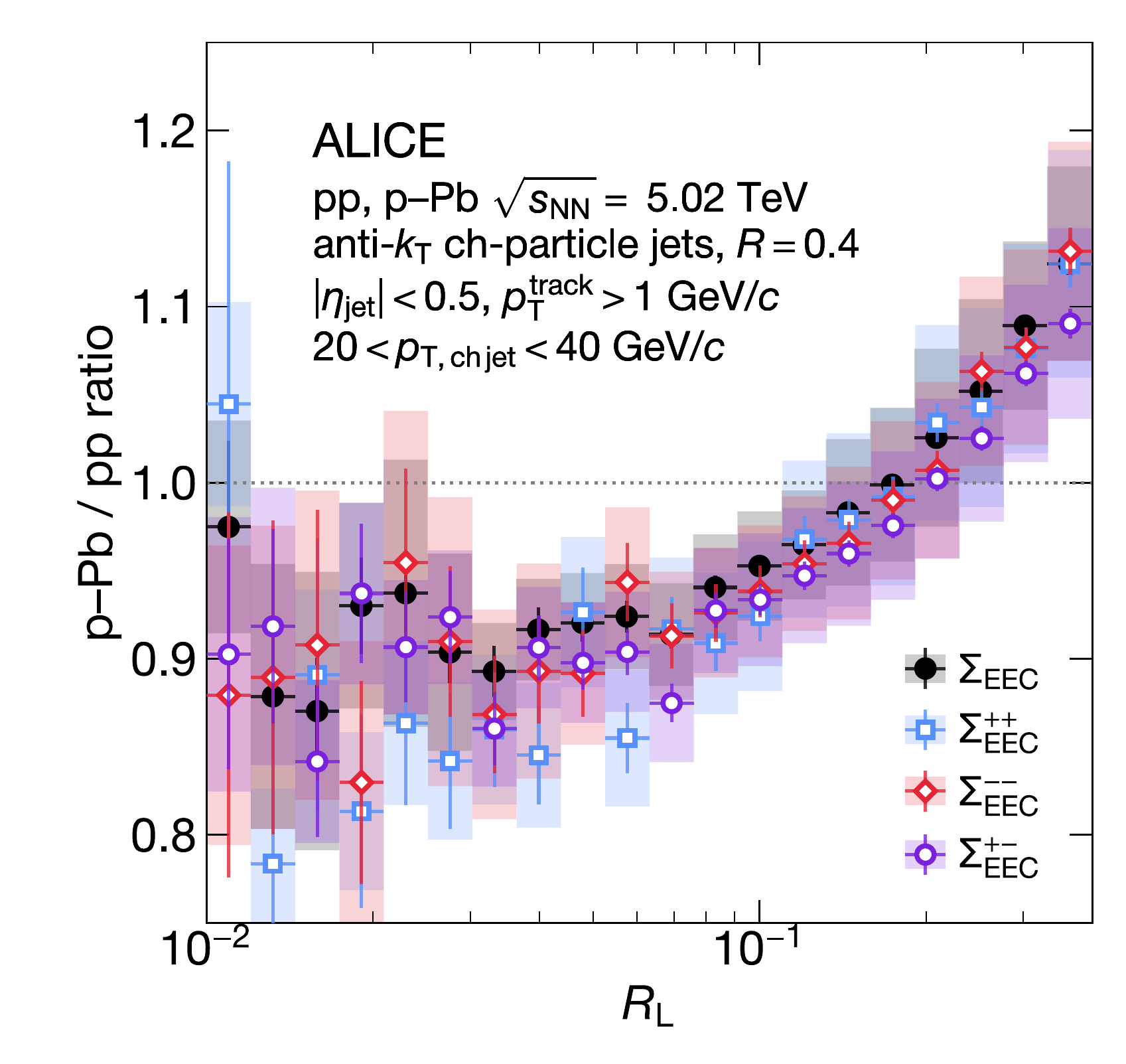}
\caption{Measurements of energy correlators in $p$-Pb collisions by the ALICE collaboration. Left: the two-point correlator inside jets, and its ratio to $pp$. Right: charge-dependent correlators. Figures from \cite{ALICE:2026giw} and \cite{ALICE:2026zyx}.
  }
  \label{fig:ALICE_pA}
  \end{figure}

Proton-nucleus collisions were long regarded as a baseline for heavy-ion collisions, in which no QGP was expected to form. Signatures usually associated with collectivity, such as azimuthal anisotropies of soft particles, have since been observed in high-multiplicity $pp$ and $p$-A collisions (see Ref.~\cite{Nagle:2018nvi} for a review), while no significant jet quenching has been established in these systems. It was therefore a surprise that energy correlators inside jets in $p$-Pb collisions also exhibit a modification relative to $pp$~\cite{ALICE:2026giw}. The ALICE measurement is shown in \Fig{fig:ALICE_pA}, together with a measurement of charge-dependent correlators in small systems~\cite{ALICE:2026zyx}, which use the charge-dependent detectors of \Sec{charge-eec}. Energy correlators have been studied in $p$-A collisions in two distinct kinematic regimes: as jet substructure observables, where they probe the modification of jets by the nucleus, and near back-to-back kinematics, where the transverse energy-energy correlator (TEEC) probes transverse-momentum broadening and, at small $x$, gluon saturation in the nucleus. Here we focus on the jet substructure measurements; the back-to-back TEEC in $p$-A and $e$-A collisions is discussed together with other probes of saturation in \Sec{eec-smallx}.


For the jet substructure measurements, $p$-A collisions have the theoretical advantage that they can be organized within standard hard-scattering factorization~\cite{Collins:1985ue,Collins:1989gx}, with nuclear effects entering through nuclear PDFs, multiple scattering, and nuclear-enhanced higher-twist matrix elements. Several descriptions of the observed modification have been put forward. The light-ray OPE analysis described above, Eq.~\eqref{eq:qgp_ope_ratio_normalized}, describes the $p$-A data with an enhanced twist-four contribution~\cite{Andres:2024xvk}, in close analogy with the heavy-ion case. Ref.~\cite{Fu:2024pic} computed the EEC in cold nuclear matter at leading order in the jet-medium interaction, finding a modification that depends on the jet energy, the scattering power of the cold medium, and the path length in the nucleus. Ref.~\cite{Barata:2024wsu} extended the collinear EEC framework to single-inclusive jet production in $pp$ and $p$-A collisions, combining perturbative evolution with a non-perturbative model that covers the full angular range of current measurements. Distinguishing between these descriptions, and understanding whether the $p$-A modification shares a common origin with the one in Pb-Pb collisions, is an important open problem. Measurements as a function of event activity and of the jet rapidity (which controls the $x$ probed in the nucleus), as well as higher-point correlators, would help to settle it.

\subsection{Energy Correlators in $e$-A Collisions}\label{energy-correlators-eA}

Electron-nucleus collisions at the EIC will provide the cleanest environment in which to study how nuclear matter modifies energy flow. Unlike in $p$-A and A-A collisions, the kinematics of the hard scattering is fully determined by the scattered lepton, there is no QGP and little underlying event, and the size of the nuclear target can be varied systematically. Moreover, at EIC energies the struck quark hadronizes at distances comparable to the nuclear size, so that the nucleus acts as a femtometer-scale detector of the space-time structure of hadronization. Existing measurements of hadron attenuation and transverse-momentum broadening in nuclear semi-inclusive DIS at HERMES~\cite{HERMES:2007plz} and CLAS~\cite{CLAS:2021jhm} provide the natural baseline for such studies. Energy correlator measurements in $e$-A collisions could be pursued at lower energies at Jefferson Lab with CLAS12~\cite{Dudek:2012vr,Burkert:2020akg}, at the EIC, at the proposed Electron-Ion Collider in China (EicC)~\cite{Anderle:2021wcy}, and at higher energies at the proposed LHeC~\cite{LHeC:2020van}. Here we focus on the interplay with the jet substructure program in heavy-ion collisions discussed above; applications to saturation physics are discussed in \Sec{eec-smallx}.

\begin{figure}[tp]
\centering
\begin{subfigure}[b]{0.47\textwidth}
    \panel{5.2cm}{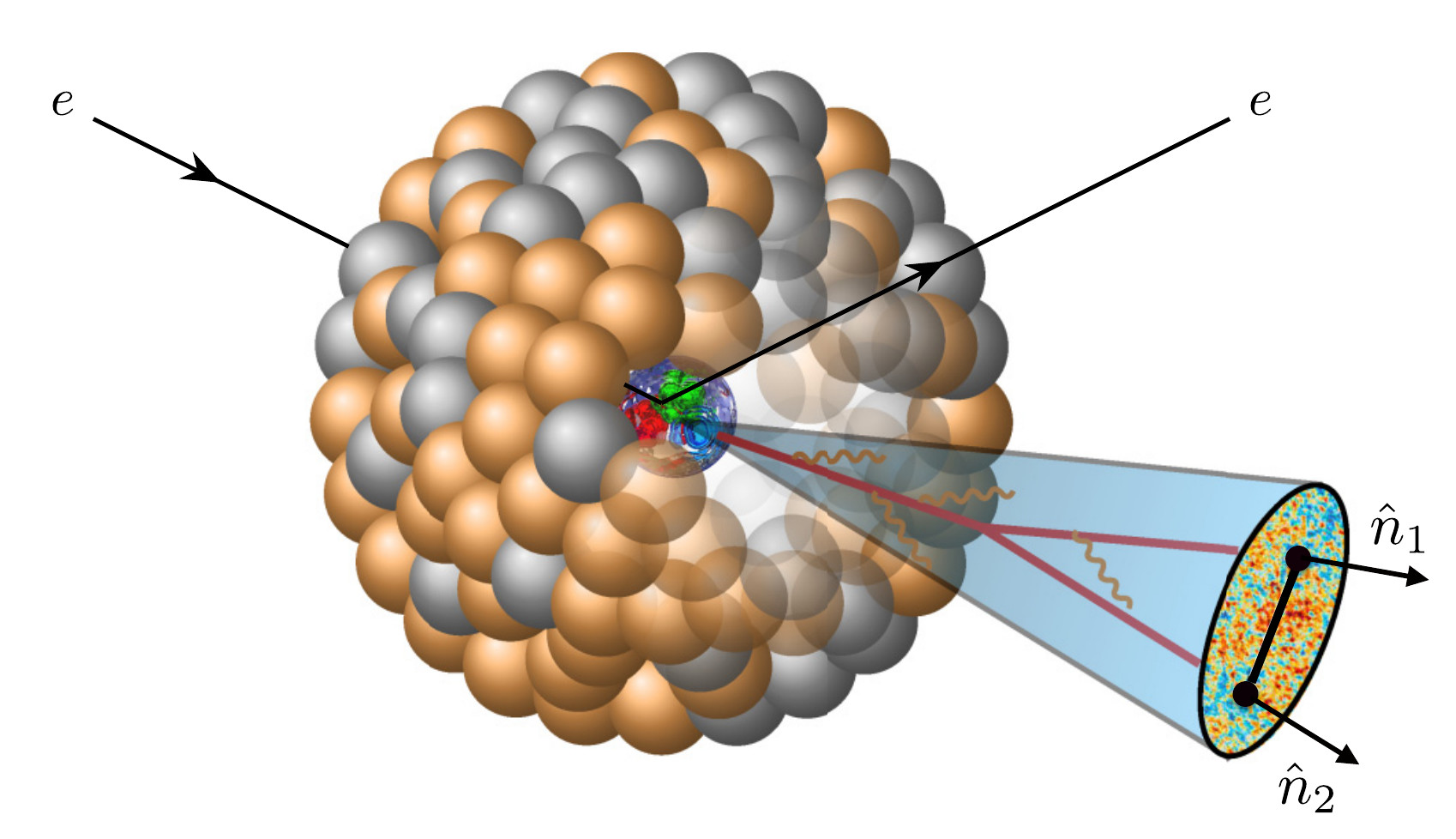}
    \caption{}
    \label{fig:eA_a}
\end{subfigure}\hfill
\begin{subfigure}[b]{0.47\textwidth}
    \panel{5.2cm}{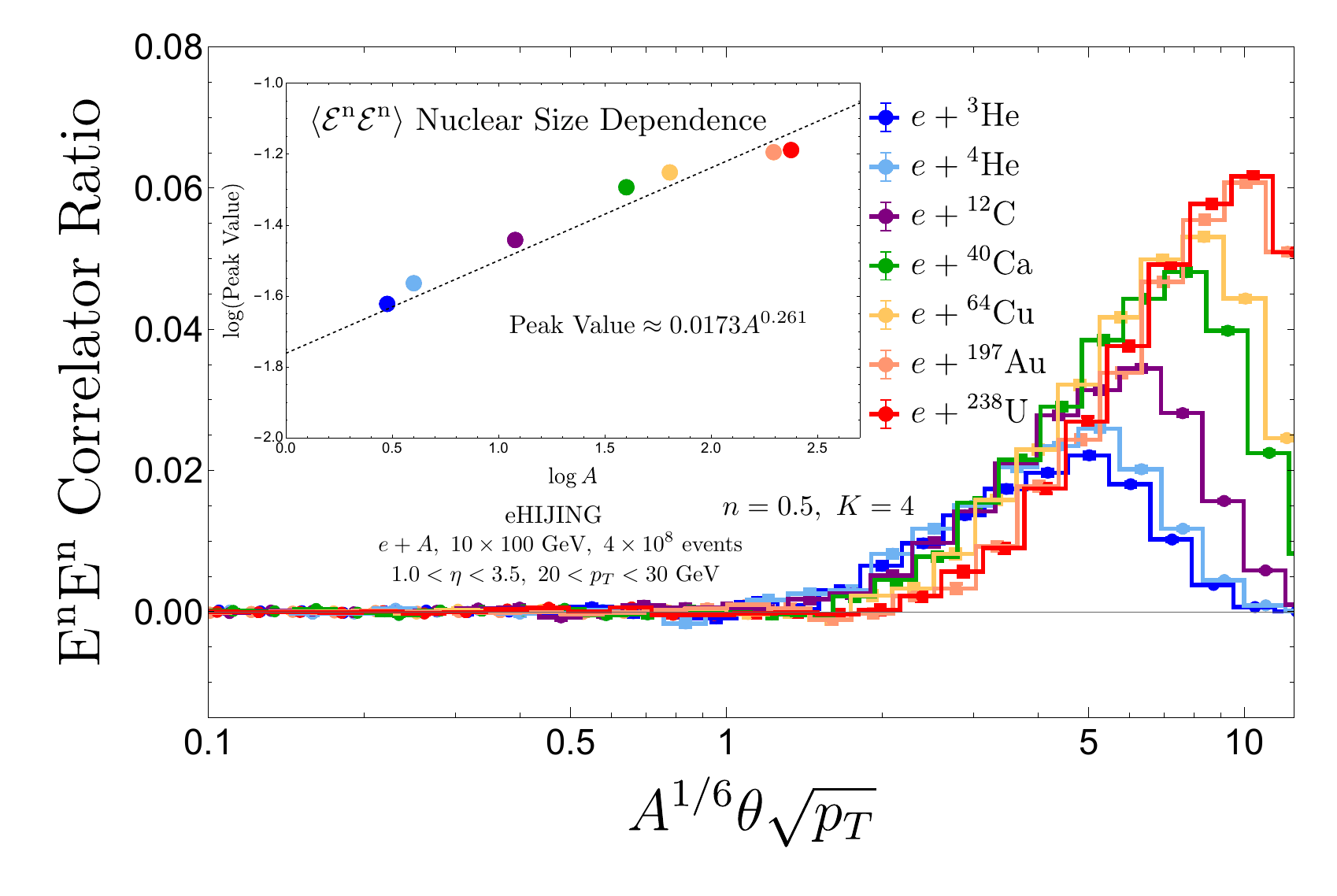}
    \caption{}
    \label{fig:eA_b}
\end{subfigure}
    \caption{Energy correlators in the collinear limit in $e$-A collisions. (a) Schematic, and (b) the modification of the EEC for different nuclei. The nuclear size is imprinted as an angular scale in the final-state energy flux, so that different nuclear targets leave distinguishable signatures. Figures reproduced from Ref.~\cite{Devereaux:2023vjz}.}
    \label{fig:eA}
\end{figure}

In cold nuclear matter, the modification of the angular energy flow can be described with the higher-twist formalism, in which multiple scattering in the nucleus is encoded in nuclear-size-enhanced higher-twist matrix elements~\cite{Politzer:1980me,Jaffe:1981td,Ellis:1982cd,Ellis:1982wd,Jaffe:1982pm,Jaffe:1983hp,Qiu:1990xy,Qiu:1990xxa,Luo:1991bj,Luo:1992eq,Luo:1992fz,Luo:1993ui,Luo:1994np}, developed long before the modern interest in energy correlators (here ``twist'' refers to local operators in the collinear expansion; see the discussion following Eq.~\eqref{eq:qgp_ope_ratio_normalized}). Energy correlators provide an angular observable in which such matrix elements can be organized and constrained, and they connect naturally to the light-ray OPE description of Eq.~\eqref{eq:qgp_ope_ratio_normalized}, in which nuclear effects appear as enhanced higher-twist light-ray matrix elements. Using the eHIJING event generator, Ref.~\cite{Devereaux:2023vjz} showed that the nuclear size is imprinted as an onset angle for the modification of the EEC in $e$-A collisions, and that an $A^{1/6}$ rescaling aligns the onset for different nuclei (\Fig{fig:eA_b}; the setup is sketched in \Fig{fig:eA_a}). The analytic leading-order calculation of Ref.~\cite{Fu:2024pic}, discussed above for $p$-A collisions, applies also to $e$-A collisions. Complementary to these jet-based observables, one-point energy correlators in $e$-A collisions provide an inclusive probe of cold nuclear matter broadening and of TMD-sensitive nuclear modification at EIC kinematics~\cite{Fu:2025hpc}. The back-to-back limit, which in $e$-A collisions probes the nuclear gluon distribution at small $x$~\cite{Kang:2023oqj}, is discussed in \Sec{eec-smallx}.

Taken together, the measurements and calculations described in this section show that energy correlators provide a common angular language for cold nuclear baselines, hot-medium response, wake dynamics, and energy-loss bias, in which the scale of a modification can be read off directly. The combination of $e$-A measurements at the EIC, where the nuclear geometry and kinematics are controlled, with $p$-A and A-A measurements at RHIC and the LHC offers the prospect of following the same observable from cold to hot nuclear matter.

\section{Energy Correlators for Hadron Structure and Spin Physics}\label{energy-correlators-for-hadron-and-nuclear-structure}

Understanding the structure of the nucleon, and of nuclei, in terms of quarks and gluons is one of the central goals of nuclear physics, and a primary motivation for the EIC. Recently, a growing body of work~\cite{Liu:2022wop,Liu:2023aqb,Cao:2023qat,Kang:2023big,Liu:2024kqt,Guo:2024vpe,Zhu:2025qkx,Gao:2025cwy,Gao:2025evv,Cao:2025icu,Song:2025bdj,Bhattacharya:2025bqa,Mantysaari:2025mht,Kang:2026hig,Kang:2026qbm,Cao:2026qtu} has extended the energy correlator program to hadron structure. In this context energy correlators play two roles. They provide more inclusive, calorimetric alternatives to observables built from identified hadrons or reconstructed jets, and they define genuinely new non-perturbative objects, correlators of energy flow in hadronic states, which complement the conventional TMD parton distribution and fragmentation functions.

Two features make energy correlators particularly well suited to this program. First, the direction of each detector is measured, so that all angular, and hence spin, information is retained. Much of the interest in hadron structure concerns distributions that are odd under naive time reversal (T-odd), such as the Sivers function, or odd under chirality, such as the transversity distribution and the Collins function. These distributions produce characteristic azimuthal modulations, which energy correlators can isolate by correlating the detector direction with the spin or the lepton plane. Second, as discussed in \Sec{charge-eec}, the quantum numbers of the detectors can be chosen: charge-weighted detectors, for example, isolate $C$-odd structures. In this section we show how these features lead to clean observables for the Sivers and Collins effects, the transversity distribution, and the longitudinal spin structure of the nucleon, and we conclude with applications to small-$x$ physics and gluon saturation.

\begin{figure}[tp]
\centering
\begin{subfigure}[b]{0.4\textwidth}
  \panel{4.6cm}{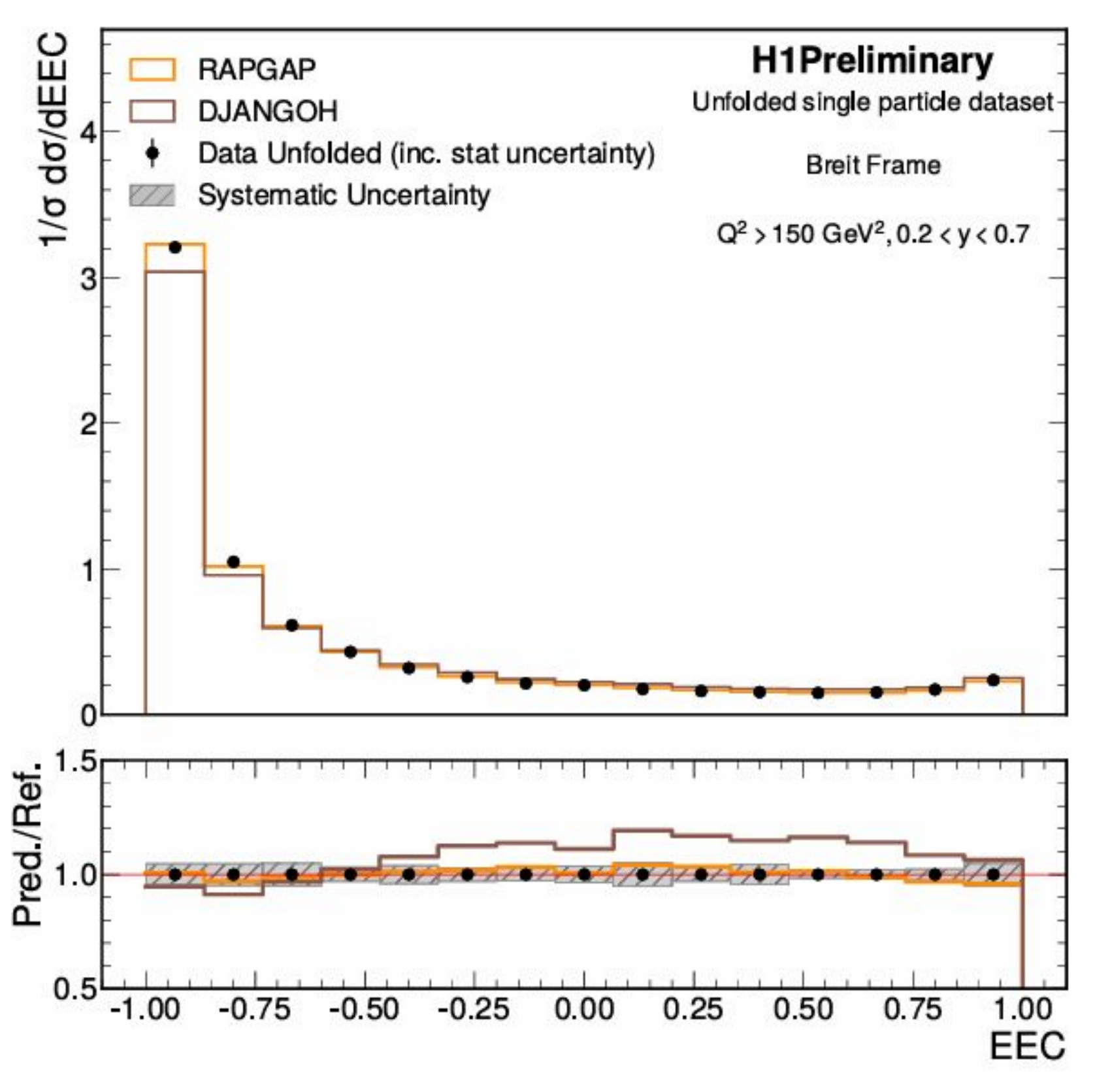}
  \caption{}\label{fig:ep_measure_a}
\end{subfigure}\qquad
\begin{subfigure}[b]{0.4\textwidth}
  \panel{4.6cm}{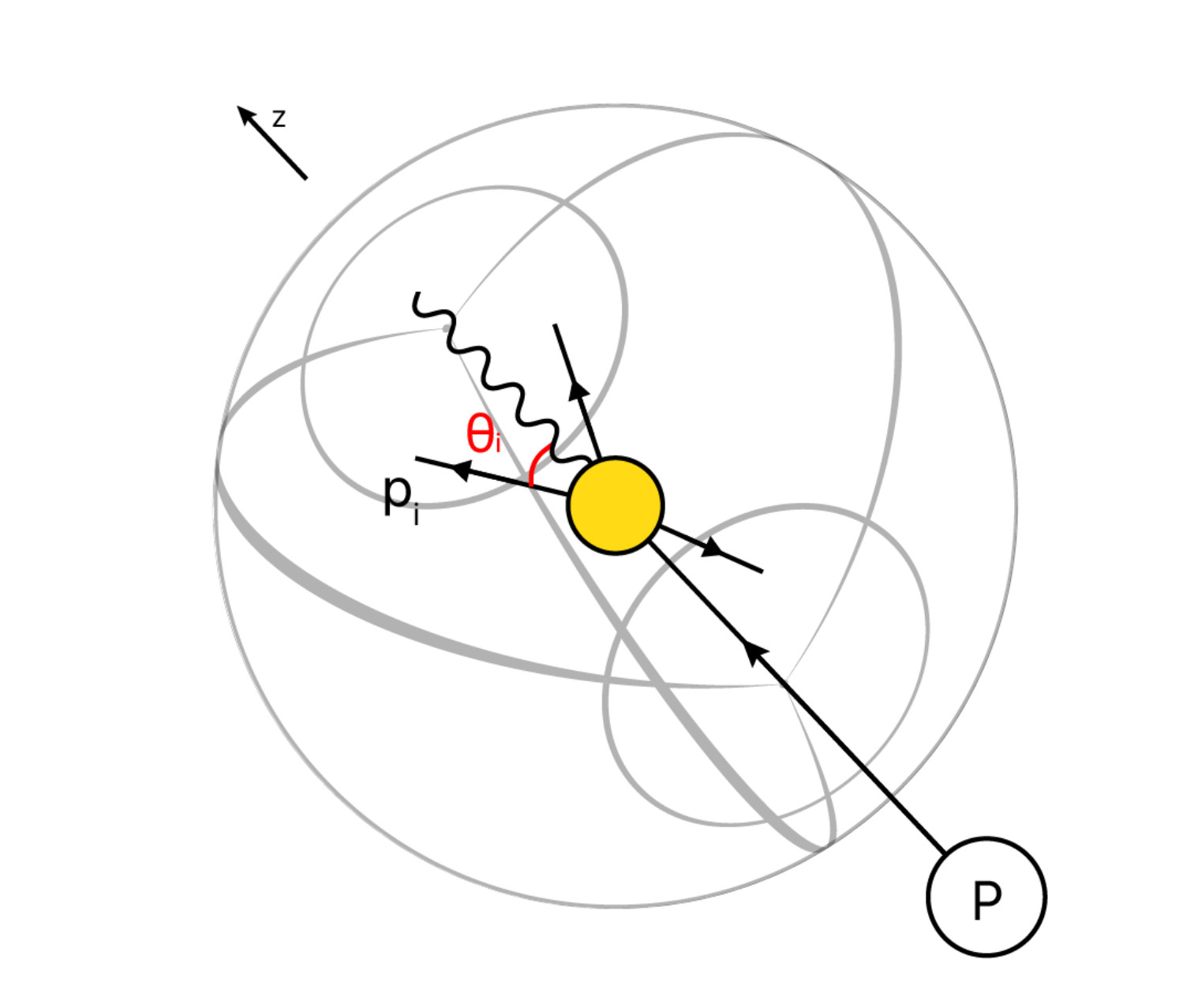}
  \caption{}\label{fig:ep_measure_b}
\end{subfigure}\\[6pt]
\begin{subfigure}[b]{0.95\textwidth}
  \centering
  \includegraphics[width=0.25\textwidth]{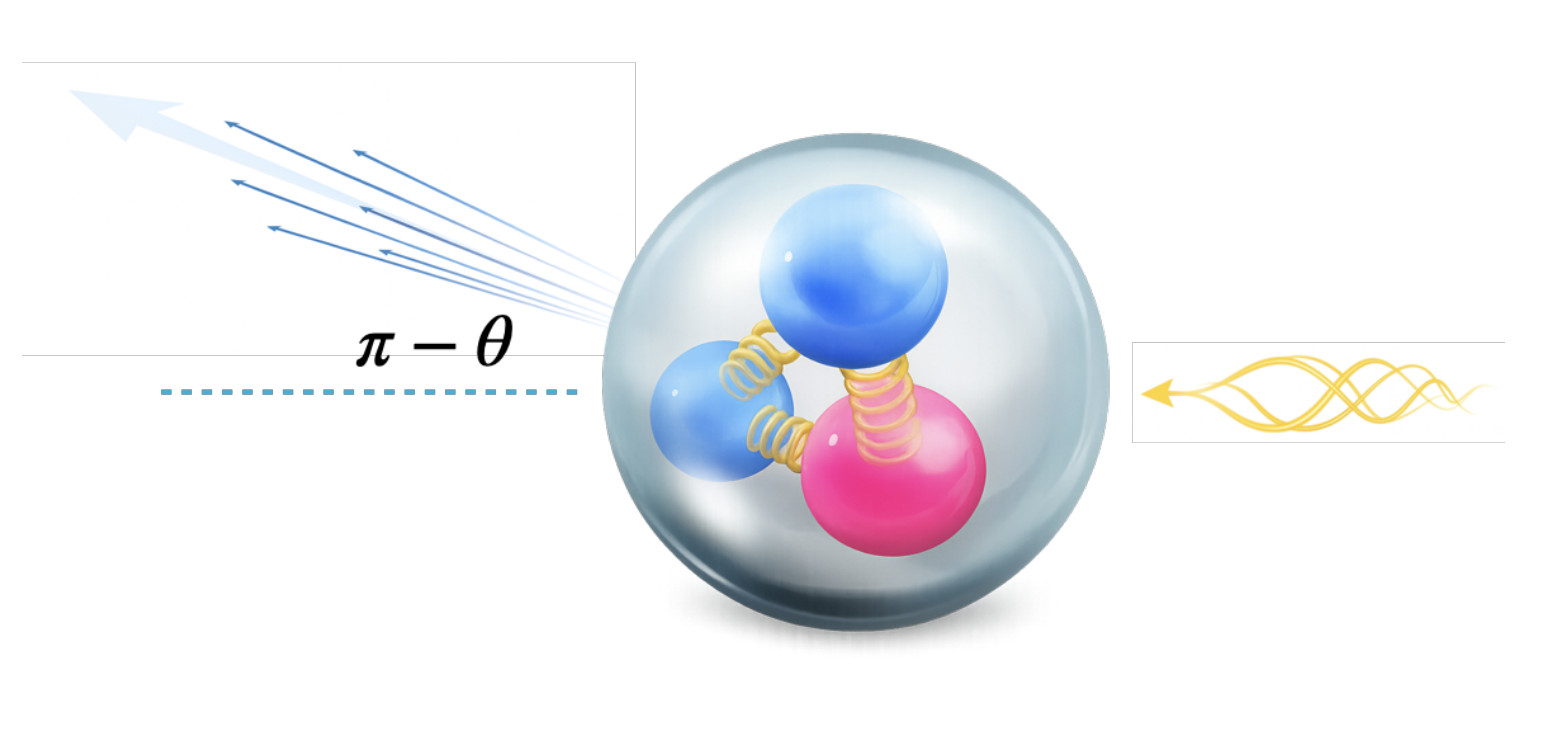}
  \includegraphics[width=0.4\textwidth]{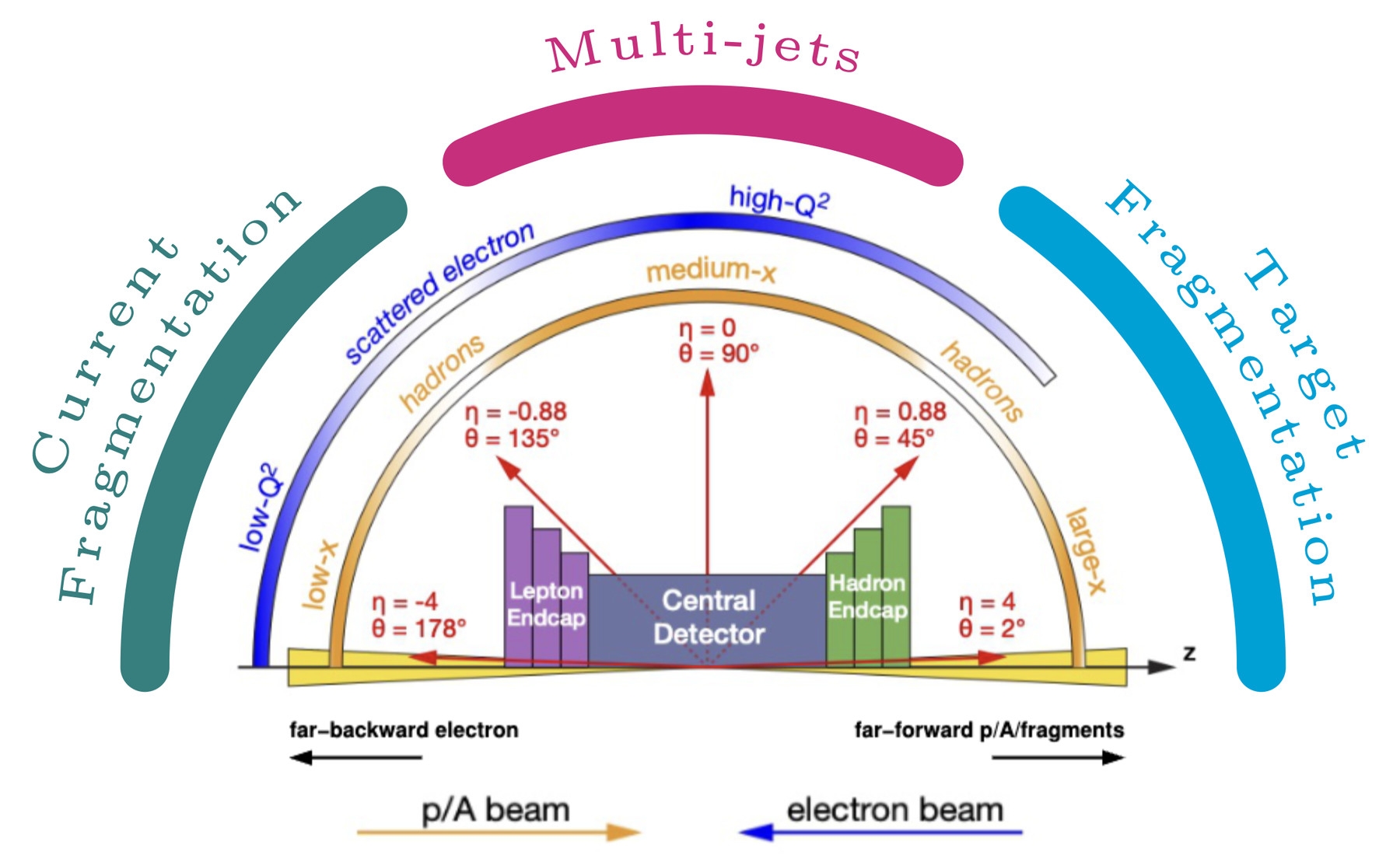}
  \includegraphics[width=0.225\textwidth]{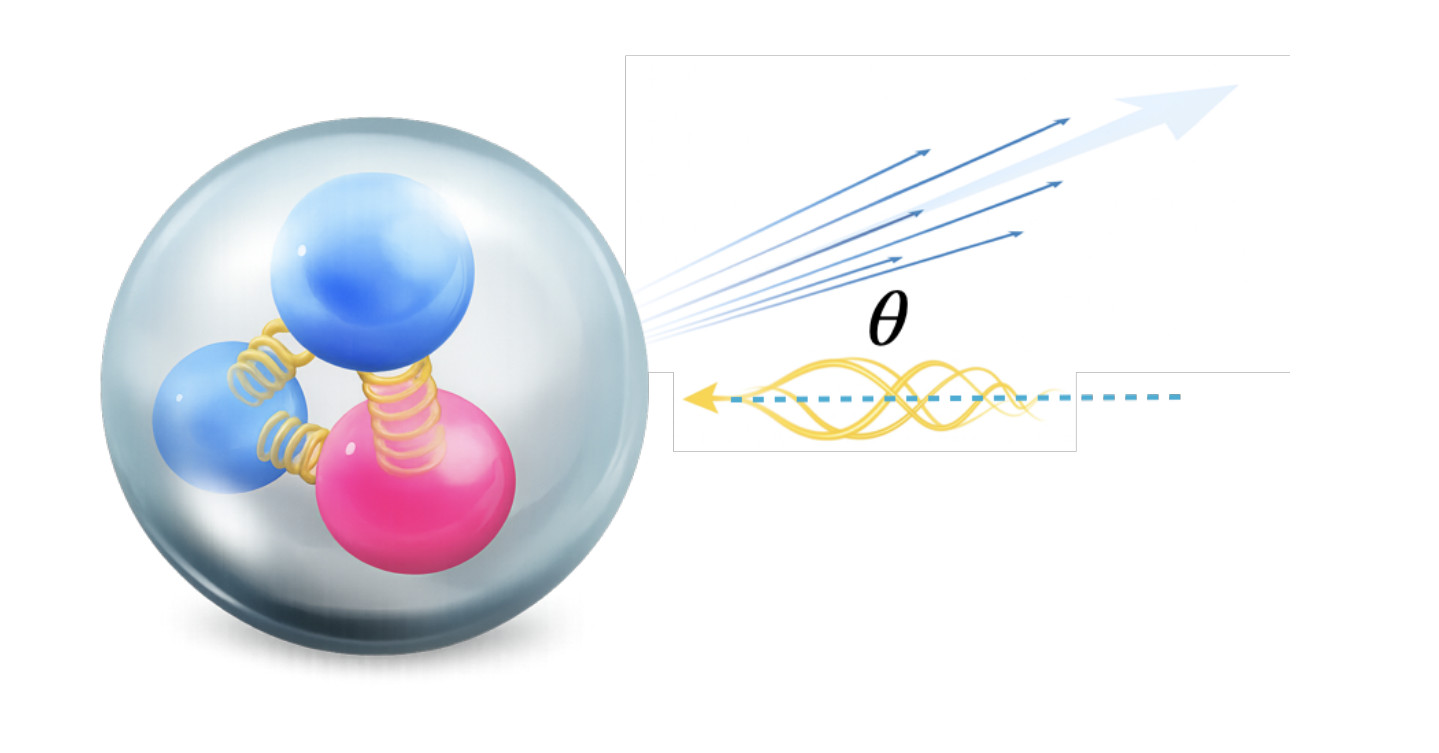}
  \caption{}\label{fig:TFRCFR}
\end{subfigure}
\caption{Energy correlators in deep-inelastic scattering. (a) The H1 measurement (preliminary) of the Breit-frame energy correlator, the first in electron-proton DIS, and (b) a schematic of the measurement in the Breit frame. (c) Kinematic regions of the DIS final state. Hadrons in the current fragmentation region (left) originate from the struck quark, and those in the target fragmentation region (right) from the remnant of the nucleon. The center panel shows the layout of a detector at the EIC. Figures from \cite{H1:2024dof}, \cite{Cao:2023qat}, and adapted from \cite{AbdulKhalek:2021gbh,Gao:2025cwy}.}
\label{fig:ep_measure}
\end{figure}

While much of this work targets the EIC, HERA data can already be used for measurements of energy correlators in DIS. The H1 collaboration recently reported the first such measurement (preliminary)~\cite{H1:2024dof}, as part of a program to unfold the full hadronic final state of high-$Q^2$ DIS events. It is shown in \Fig{fig:ep_measure_a}, together with a schematic of the measurement in the Breit frame in \Fig{fig:ep_measure_b}. The measured quantity is the energy-weighted angular distribution
\begin{align}
\frac{1}{\sigma} \frac{d\Sigma}{d\cos \theta} = \frac{1}{\sigma} \sum_{h} \int d\sigma_{ep \to e+h+X} \, z_h\, \delta(\cos \theta_{hP} - \cos \theta) \,, \qquad z_h \equiv \frac{P \cdot p_h}{P \cdot\left(\sum_i p_i\right)}\,,
\label{eq:ep_EEC_def}
\end{align}
where $P$ and $p_h$ are the momenta of the incoming proton and of hadron $h$, the sum over $i$ runs over all final-state hadrons, $\theta_{hP}$ is the angle of hadron $h$ relative to the proton direction in the Breit frame, and $\sigma$ denotes the DIS cross section within the measured phase space. It is closely related to the energy correlators proposed in Ref.~\cite{Cao:2023qat}, which follow the energy flow continuously from the target to the current fragmentation region discussed below.

A distinctive feature of energy correlators in DIS is that the final state contains two regions with very different physics, illustrated in \Fig{fig:TFRCFR}: the current fragmentation region (CFR), where the struck quark hadronizes, and the target fragmentation region (TFR), where the nucleon remnant hadronizes. Energy correlators can be designed to study each region separately, or to follow the energy flow continuously from one to the other. We begin with the target fragmentation region.



\subsection{Nucleon Energy Correlators and Target-Fragmentation Tomography}\label{nucleon-energy-correlators-and-target-fragmentation-tomography}

\begin{figure}[tp]
\centering
\begin{subfigure}[b]{0.3\textwidth}
\panel{4.2cm}{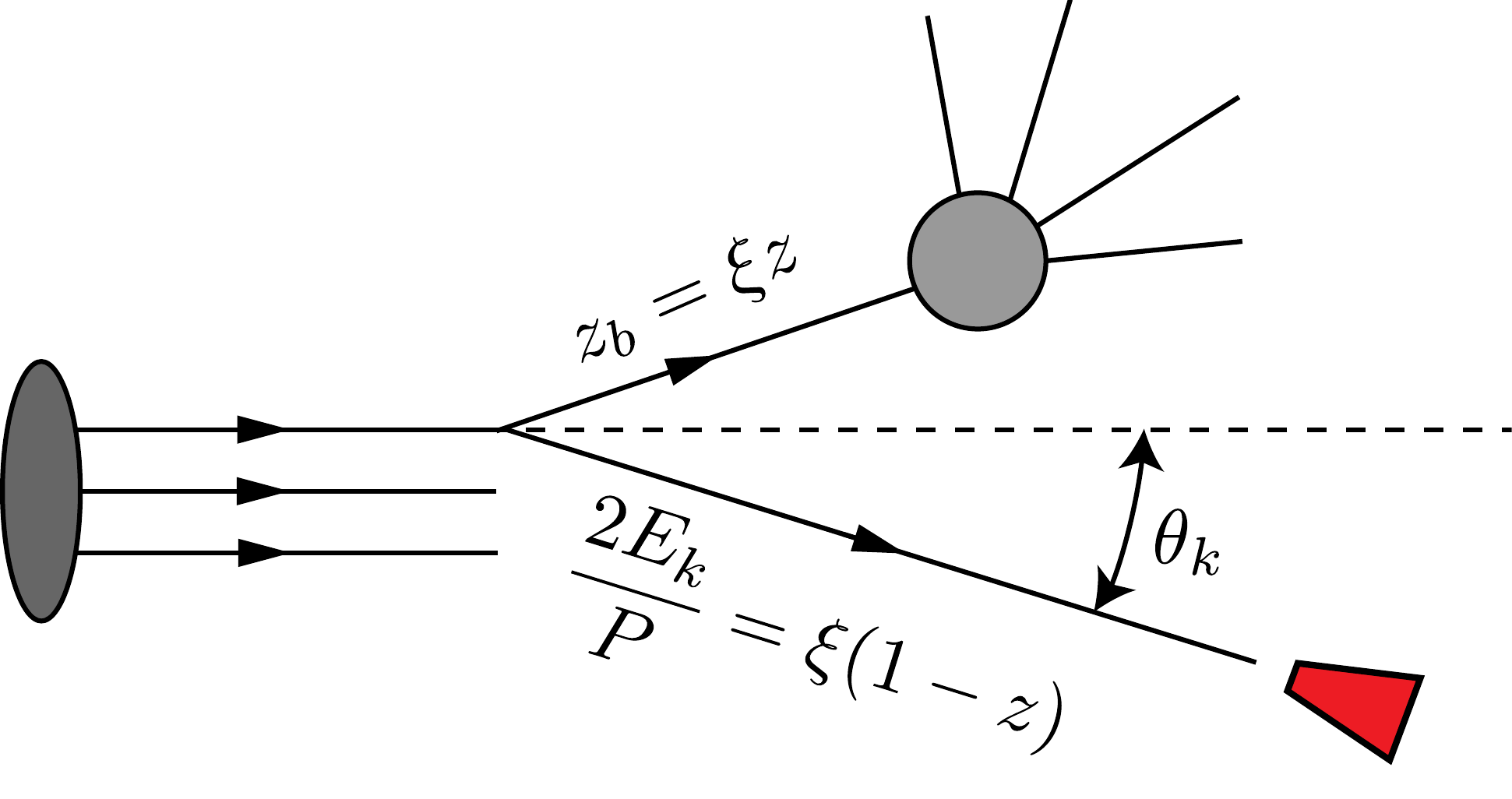}
\caption{}\label{fig:nucleon_EEC_a}
\end{subfigure}\hfill
\begin{subfigure}[b]{0.3\textwidth}
\panel{4.2cm}{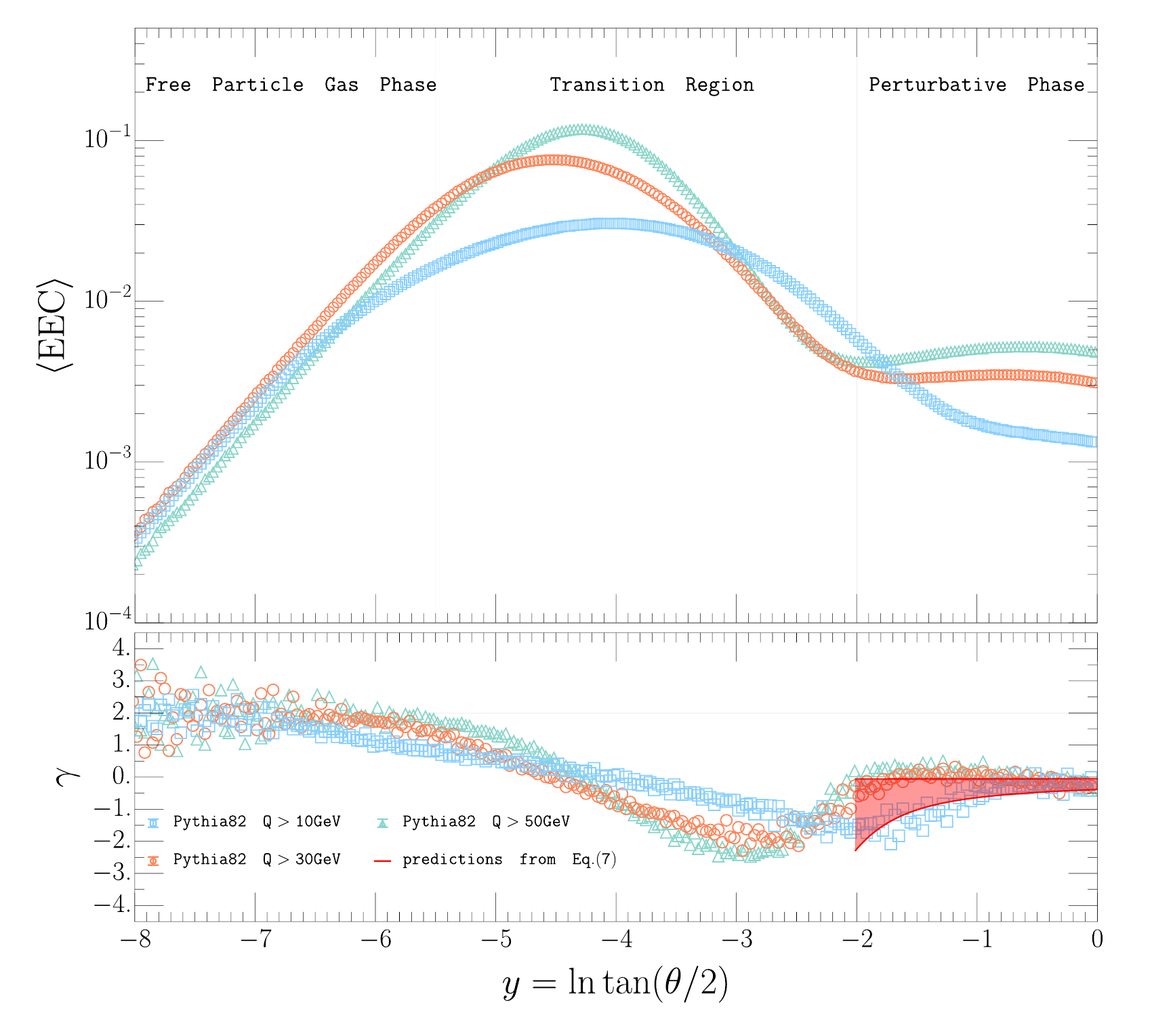}
\caption{}\label{fig:nucleon_EEC_b}
\end{subfigure}\hfill
\begin{subfigure}[b]{0.36\textwidth}
\panel{4.2cm}{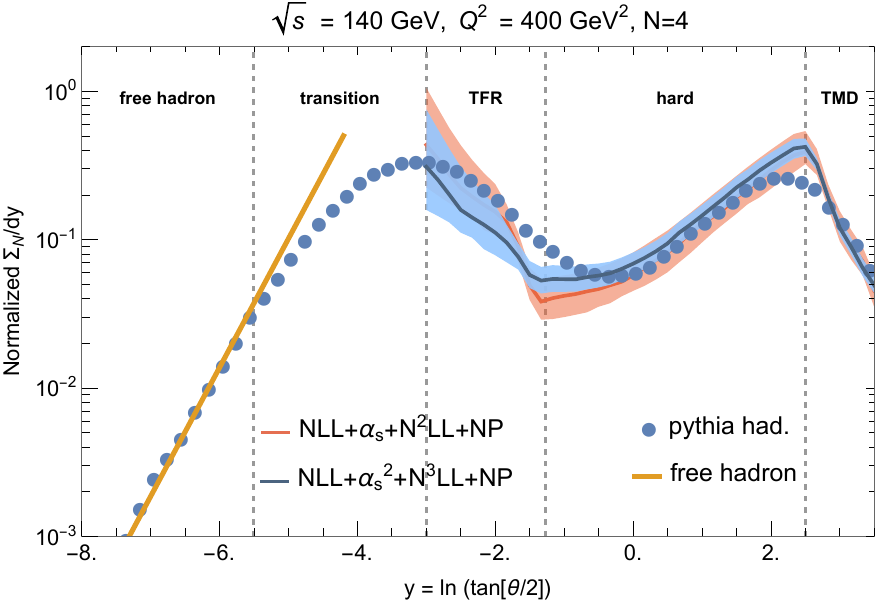}
\caption{}\label{fig:neec_distribution}
\end{subfigure}
\caption{(a), (b) The nucleon energy correlator at leading order, with one energy detector placed in the target fragmentation region. An initial-state splitting produces a parton with momentum fraction $z_b = \xi z$, which enters the hard scattering, and a parton with energy $E_k$, which is recorded by a detector at angle $\theta_k$ from the beam. Figures from \cite{Liu:2022wop}. (c) The unpolarized NEC spectrum, first predicted in Ref.~\cite{Cao:2023qat}. The spectrum prediction for longitudinally polarized NEC with NNLL in the TFR and N$^3$LL in the CFR can be found in~\cite{Gao:2025cwy}.}
\label{fig:nucleon_EEC}
\end{figure}

The nucleon energy correlator (NEC) was introduced as the DIS analogue of the EEC, with the energy flow operator evaluated in a nucleon state rather than in the vacuum~\cite{Liu:2022wop}. Rather than correlating two final-state directions, the NEC correlates the final-state energy flow with the direction of the incoming nucleon. In the Breit frame, where the nucleon moves along the $+z$ axis, the basic measurement is the angular distribution of hadronic energy in the target fragmentation region (TFR), as illustrated in \Fig{fig:nucleon_EEC}. Intuitively, when a parton is removed from the nucleon by the virtual photon, the remnant is left with a transverse momentum that balances that of the struck parton, and the angle at which its energy emerges measures this transverse momentum. The NEC can therefore be thought of as a parton distribution that is ``resolved'' in the angle of the energy flow left behind. In analogy with Eq.~\eqref{eq:EECdef}, it is defined as
\begin{eqnarray}
\label{eq:neec_event_definition}
\frac{d\Sigma}{dQ^2\,dx_B\, d\Omega}
=
\sum_{i\in X}
\int  
d\sigma(x_B,Q^2,p_i)\,
\frac{E_i}{E_P}\,
\delta(\Omega-\Omega_i)\, ,
\end{eqnarray}
where \(x_B=Q^2/(2P\cdot q)\) is the Bjorken variable, \(Q^2=-q^2\) is the virtuality of the virtual photon, \(E_P\) is the energy of the incoming nucleon, \(E_i\) is the energy of a detected final-state hadron, and \(\Omega_i\) is the angle measured from the nucleon beam direction. For notational simplicity, the dependence on the azimuthal angle is suppressed unless it is explicitly needed. The corresponding energy-flow operator acts as
\begin{eqnarray}
\label{eq:neec_energy_flow_operator}
\frac{1}{E_P}{\cal E}(\hat \Omega)\,|X\rangle
=
\sum_{i\in X}
\frac{E_i}{E_P}\,
\delta(\Omega-\Omega_i)\,
|X\rangle .
\end{eqnarray}
The DIS energy pattern can therefore be written as the hadronic tensor with an inserted energy-flow operator,
\begin{eqnarray}
\label{eq:neec_hadron_tensor}
\frac{d\Sigma}{dQ^2\,dx_B\,d\Omega}
=
\frac{\alpha_{\rm em}^2}{Q^4}
L_{\mu\nu}
\int d^4y\,e^{iq\cdot y} \frac{1}{E_P} 
\langle P|
j^{\mu\dagger}(y)\,
{\cal E}(\hat\Omega)\,
j^\nu(0)
|P\rangle ,
\end{eqnarray}
where \(L_{\mu\nu}\) is the lepton tensor and \(j^\mu\) is the electromagnetic current. Equation~\eqref{eq:neec_hadron_tensor} makes the main distinction from a standard final-state EEC explicit. The energy measurement is still calorimetric and inclusive, but the matrix element now probes how a struck parton is correlated with the angular energy distribution of the target remnant.

The distinction is the most manifest in the TFR, where the hard scattering and target fragmentation are separated by the Bjorken limit. The leading-power factorization has the form~\cite{Liu:2022wop,Cao:2023oef}
\begin{eqnarray}
\label{eq:neec_tfr_factorization}
\frac{d\Sigma}{dQ^2\,dx_B \, d\Omega}
=
\sum_{a}
\int_{x_B}^{1}\frac{d\xi}{\xi}\,
\hat{\sigma}_{ a}\!\left(\frac{x_B}{\xi},Q,\mu\right)
f^{\cal E}_{a}(\xi,\Omega,\mu)
+
{\cal O}\!\left(\frac{\Lambda_{\rm QCD}}{Q}\right),
\end{eqnarray}
where \(a=q,\bar q,g\) labels the struck parton, \(\hat\sigma_{a}\) is the same short-distance partonic cross section that appears in inclusive DIS, and the parton distribution function is replaced by a new non-perturbative object, the unpolarized nucleon energy correlator, defined for quarks as 
\begin{eqnarray}
\label{eq:quark_nec_operator}
f^{\cal E}_{q}(x,\Omega)
=
\int\frac{dy^-}{4\pi}\,
e^{-ixP^+y^-}
\langle P|
\bar\psi(y^-)\,
W^\dagger(y^-)
\frac{\gamma^+}{2}\,
\frac{{\cal E}(\Omega)}{P^+/2}\,
W(0)\psi(0)
|P\rangle \,,
\end{eqnarray}
where $W$ is a collinear Wilson line; the gluon NEC is defined analogously~\cite{Cao:2023oef}. Comparing with the standard operator definition of the quark PDF, the only difference is the insertion of the energy flow operator between the incoming and outgoing quark fields. Integrating over all angles therefore simply measures the total energy of the remnant, which carries the fraction $1-x$ of the nucleon energy, so that at leading power the NEC reduces to the ordinary PDF, $\int d\Omega\, f^{\cal E}_q(x,\Omega)=(1-x)\,f_q(x)$. Spin-dependent NECs, sensitive for example to the Sivers function or to the longitudinal polarization of the proton, have also been defined~\cite{Liu:2022wop,Gao:2025cwy,Chen:2024bpj,Huang:2025ljp}.

The factorization theorem and the operator definition show that the NEC in the TFR is controlled by collinear dynamics, in close analogy with the small-angle EEC. The transverse structure of the target is not accessed through an explicit transverse-momentum measurement, but through the angular distribution of the energy flow. An important practical consequence is that no hadron needs to be identified or reconstructed: the NEC is a purely calorimetric measurement of the energy flow in the nucleon direction, which places emphasis on the forward acceptance of EIC detectors.

\Fig{fig:neec_distribution}~\cite{Cao:2023qat} shows the NEC distribution over the full polar-angle range at EIC kinematics, obtained from \textsc{Pythia} simulations and perturbative-QCD calculations. The NEC spectrum displays the same qualitative pattern as the EEC distribution. In the TFR, the small-angle limit \(\theta\to0\) is characterized by the perturbative scaling \(d\Sigma/d\theta\sim\theta^{-1+\gamma}\), where the anomalous dimension \(\gamma\) is generated by DGLAP-like evolution and is determined by the spacelike splitting functions. Deviations from this scaling mark the transition from partonic to hadronic degrees of freedom. At still smaller angles, in the free-hadron region, the NEC develops an approximately uniform distribution, paralleling the plateau observed in the small-angle EEC. 

Compared with the standard EEC, however, the non-perturbative structure of the NEC remains largely unexplored. A systematic study of the NEC would therefore provide a complementary probe of nucleon structure. One concrete example is its recently established connection to fracture functions~\cite{Trentadue:1993ka,Chen:2024bpj}. This connection, in turn, offers a natural framework for analyzing the free-hadron scaling of the NEC, in close analogy with the role of DiFFs in the small-angle EEC.

Moreover, because the NEC is collinear, it is largely free from Sudakov suppression and robust against soft contamination, making it a useful probe of the nucleon's intrinsic spin structure. For example, measuring one detector in the central region and the other in the TFR gives access to the linearly polarized gluon NEC through a $\cos(2\phi)$ modulation in the relative azimuth of the two detectors~\cite{Li:2023gkh}. Unlike in TMD dijet observables, where soft radiation can correlate the two measured directions and distort the angular dependence~\cite{Hatta:2020bgy}, this harmonic structure is fixed to all orders by factorization.

The NEC has also been proposed as a probe of the onset of gluon saturation~\cite{Liu:2023aqb} and of the spin-dependent odderon~\cite{Mantysaari:2025mht}, discussed in \Sec{eec-smallx}, and of quantum entanglement and Bell-inequality violation in the spin correlations of gluons~\cite{Guo:2024jch}. Its relation to moments of TMD distributions~\cite{Liu:2024kqt} is discussed in the next subsection.

\subsection{Semi-Inclusive Energy Correlators and TMD Moments}\label{semi-inclusive-energy-correlators}

%

\begin{figure}[tp]
\centering
\pairfig{4.4cm}{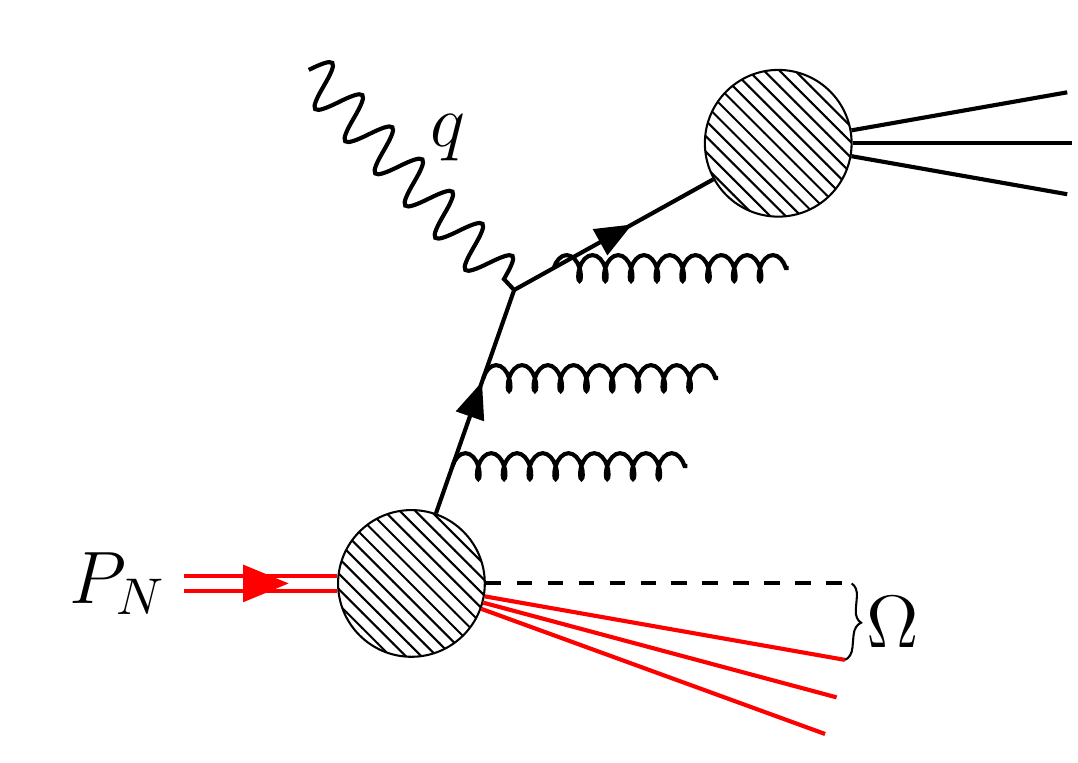}{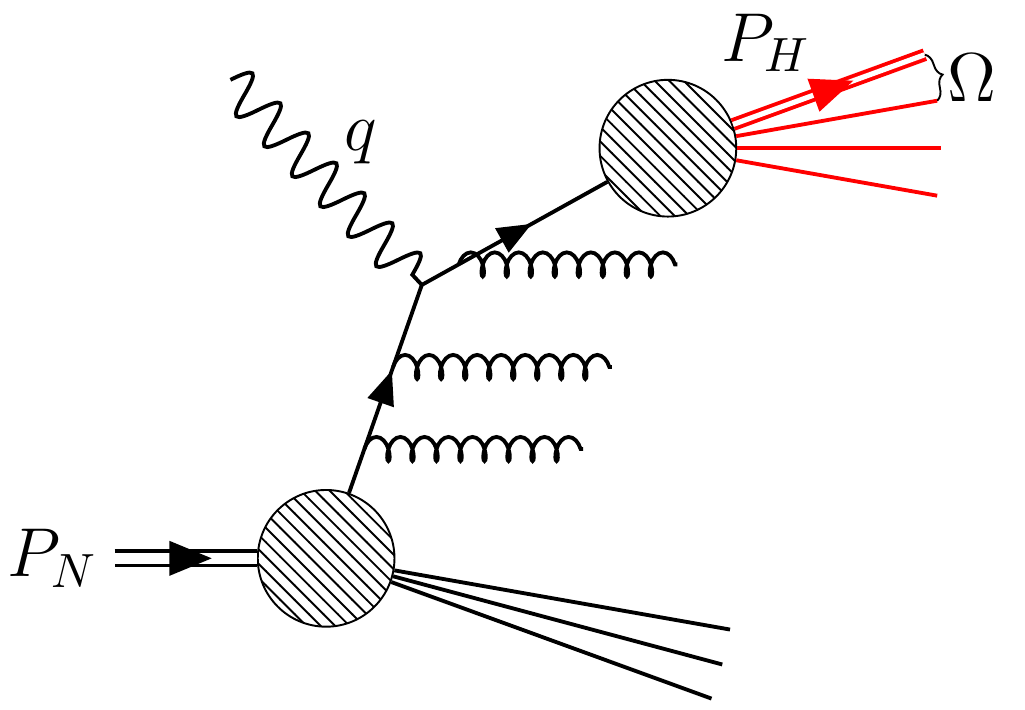}
\caption{Detector configurations for semi-inclusive energy correlators in DIS, in which the energy flow is measured relative to a reference hadron: the incoming nucleon in the target fragmentation region, or an identified hadron in the current fragmentation region. Figures from \cite{Liu:2024kqt}.}
  \label{fig:SIEC_config}
  \end{figure}

We now turn to the role in hadron structure of the semi-inclusive energy correlators (SIECs) and fragmenting energy correlators (FECs) introduced in \Sec{siec-confinement}. In DIS the same construction can be applied on both sides of the collision, with the detector configurations illustrated in \Fig{fig:SIEC_config}. If the reference hadron is the incoming nucleon, one obtains the NEC in the target fragmentation region discussed above; if it is an identified final-state hadron in the current fragmentation region, one obtains the FECs~\cite{Liu:2024kqt,Zhu:2025qkx}. Both cases can be written in a unified way, using an angular weight $w$ to select a particular structure of the radiation pattern:
\begin{eqnarray}
\label{eq:siec_target_weight}
\frac{d\Sigma_{\rm TFR}}{d\sigma}
=
\int d\Omega\,
w(\Omega)\,
\frac{1}{E_P}
{\cal E}(\Omega)
\qquad
{\rm and}
\qquad
\label{eq:siec_current_weight}
\frac{d\Sigma_{\rm CFR}^{h}}{d\sigma^h}
=
\int d\Omega_h\,
w(\Omega_h)\,
\frac{1}{E_h}
{\cal E}(\Omega_h) ,
\end{eqnarray}
where \(w\) is an angular weight, \(\Omega\) is measured with respect to the incoming proton in the first case, and \(\Omega_h\) is measured with respect to the identified hadron in the second case. In the small-angle limit, their factorization takes the form
\begin{eqnarray}
\label{eq:siec_pdf_factorization}
d\Sigma_{\rm TFR}
=
\sum_a
\hat{\sigma}_a\otimes f_a^{\cal E}
+
{\cal O}\!\left(\frac{\Lambda_{\rm QCD}}{Q}\right),
\qquad
\label{eq:siec_ff_factorization}
d\Sigma_{\rm CFR}^{h}
=
\sum_a
d\hat{\sigma}_a\otimes D_{h/a}^{\cal E}
+
{\cal O}\!\left(\frac{\Lambda_{\rm QCD}}{Q}\right),
\end{eqnarray}
where the corresponding non-perturbative objects are the NEC \(f_a^{\cal E}\) of \Sec{nucleon-energy-correlators-and-target-fragmentation-tomography} and the FEC \(D_{h/a}^{\cal E}\) of \Sec{siec-confinement}.

A key observation of Ref.~\cite{Liu:2024kqt} is that SIECs are directly related to transverse-momentum moments (TMMs) of TMD distributions, i.e.\ integrals of TMDs weighted by powers of $\vec k_T$. The reason is simple: for massless particles, the total transverse momentum of a state with respect to the reference axis, $\vec k_T=\sum_i E_i\sin\theta_i\,\vec n_{T,i}$ with $\vec n_{T}=(\cos\phi,\sin\phi)$, is an angular integral of the energy flow weighted by the transverse direction. Moments of the transverse momentum can therefore be written as angular integrals of multi-point energy correlators~\cite{Liu:2024kqt},
\begin{eqnarray}
\label{eq:tmd_pdf_tmm_from_nec}
\int d^2\vec k_T\,
k_T^{i_1}\cdots k_T^{i_N}\,
F_{a/P}(x,\vec k_T)
=
(P^+)^N
\int
\prod_{\ell=1}^{N}
d\Omega_\ell\,
  n_\ell^{i_\ell,T}\,
f_a^{{\cal E}\cdots{\cal E}}
(x,\Omega_1,\ldots,\Omega_N) + {\rm p.c.}\,,
\end{eqnarray}
where \(F_{a/P}\) denotes a generic TMD PDF, \(f_a^{{\cal E}\cdots{\cal E}}\) is the \(N\)-point NEC, and ``p.c.'' denotes perturbatively calculable corrections associated with restricting the angular measurement to the collinear region. A similar relation holds between TMD fragmentation functions and fragmenting energy correlators~\cite{Liu:2024kqt}. This relation is useful in both directions: existing TMD extractions can be used to predict energy correlators, as was done in Ref.~\cite{Huang:2025ljp} to estimate the size of new-physics effects (\Sec{eec-new-physics}), and energy correlator measurements, which do not require the reconstruction of a transverse momentum, provide new constraints on TMD moments.

More generally, by varying the angular weight \(w(\Omega)\), one selects different structures of the radiation pattern. 
As an example, for a transversely polarized target one may choose the azimuthal weight $w^{f_{1T}^{\perp}}(\Omega)=\frac{d\Omega}{\pi}\,\epsilon_t^{\mu\nu}n_{t,\mu}s_{t,\nu}$, with the transverse spin vector \(s_t\) and \(\epsilon_t^{\mu\nu}\) the antisymmetric tensor in the transverse plane, to measure the Sivers effect through the target-side NEC 
\begin{eqnarray}
\int w^{f_{1T}^{\perp}}(\Omega)\,f_{q}^{\cal E}(x,\Omega) \,
\propto
f_{1T}^{\perp(1)}(x)\equiv\int d^2\vec k_T\,\frac{\vec k_T^{\,2}}{2M^2}\, f_{1T}^{\perp}(x,k_T)\,,
\end{eqnarray} 
where $M$ is the nucleon mass, $f_{1T}^{\perp(1)}$ is the first transverse moment of the Sivers function, and the proportionality factor depends on the normalization conventions for the NEC~\cite{Liu:2024kqt}.
Fragmentation-side weights isolate Collins-sensitive moments in the same spirit \cite{Liu:2024kqt,Cao:2025icu}.

\subsection{Transversity, Collins and Sivers Distributions}\label{sec:transversity}

At leading twist, the collinear structure of a spin-1/2 nucleon is characterized by three parton distributions: the unpolarized distribution, the helicity distribution, and the transversity distribution $h_1$. The first two are well constrained, but transversity remains poorly known. Because it is chiral odd, it cannot appear alone in inclusive DIS and must be paired with another chiral-odd function, such as the Collins fragmentation function. The first moment of $h_1$ defines the nucleon tensor charge, which is not only a basic property of the nucleon but also an input to searches for new tensor interactions, for example in neutron $\beta$ decay. Transverse-momentum-dependent effects add further structure: the Sivers function is chiral even but T-odd, correlating the nucleon spin with the transverse motion of unpolarized partons, while the Collins function is both chiral odd and T-odd. In this section we discuss how energy correlators access these distributions: transversity, through one-point and dihadron energy correlators in polarized proton-proton collisions and through transverse charge distributions; the Sivers effect in DIS, through charge correlators; the Collins effect in $e^+e^-$ annihilation; and, finally, a unified treatment of Collins-type effects in all three collider environments with fragmenting energy correlators.

\begin{figure}[tp]
\centering
\begin{subfigure}[b]{0.47\textwidth}
    \panel{4.6cm}{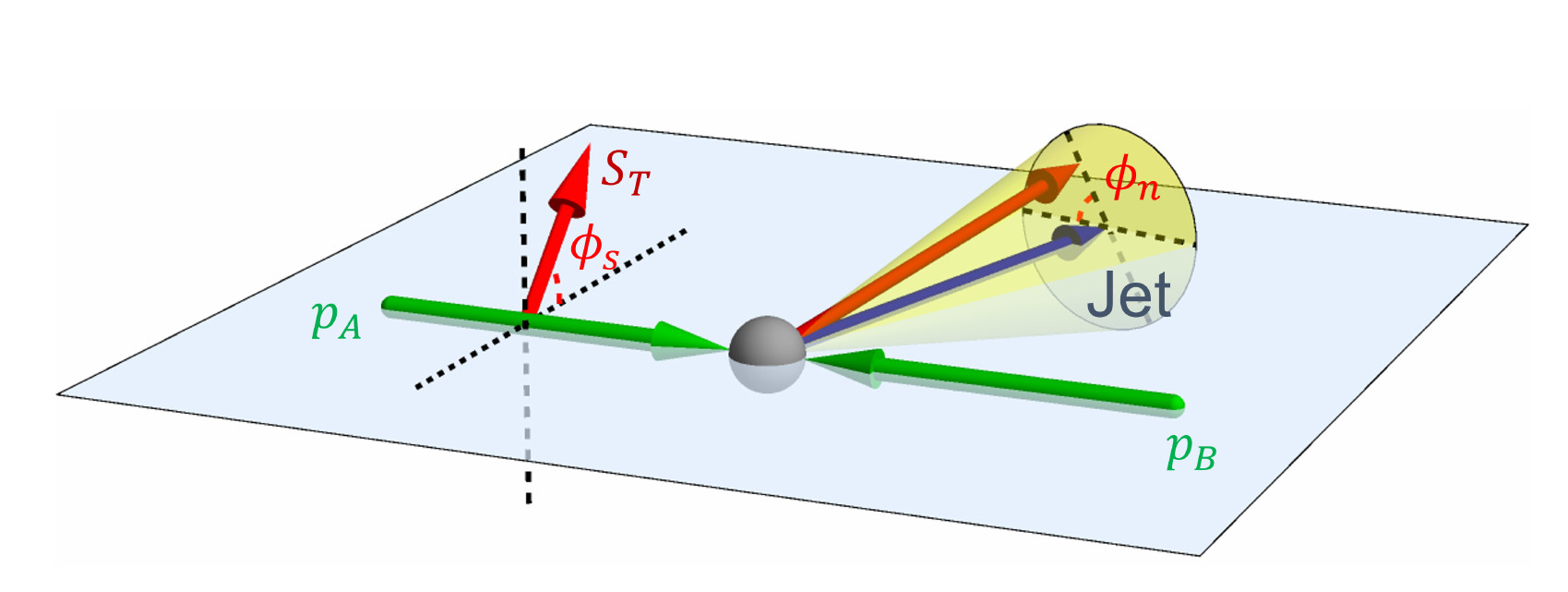}
    \caption{}
    \label{fig:spin_apps_a}
\end{subfigure}\hfill
\begin{subfigure}[b]{0.47\textwidth}
    \panel{4.6cm}{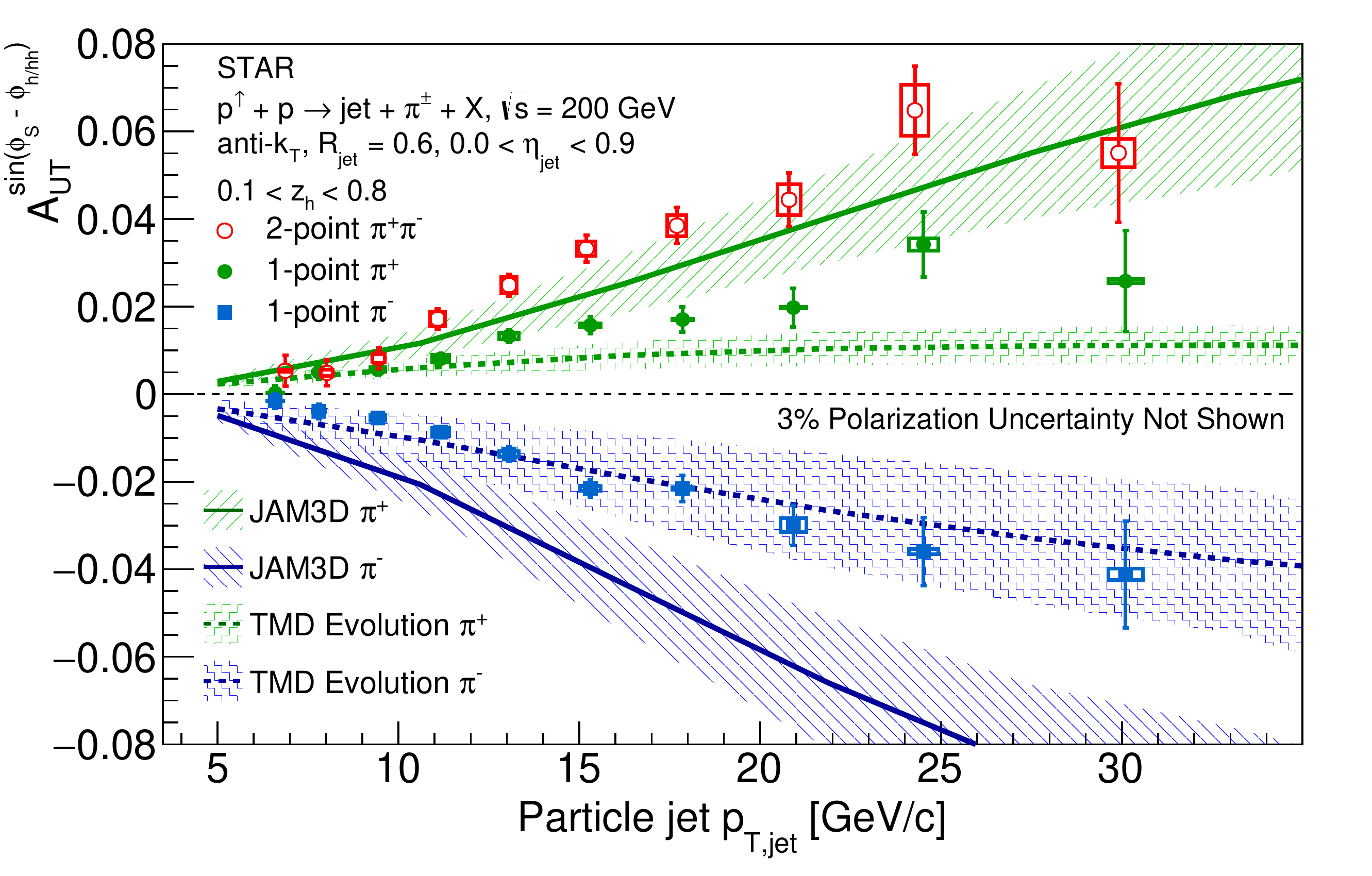}
    \caption{}
    \label{fig:spin_apps_b}
\end{subfigure}\\[4pt]
\begin{subfigure}[b]{0.47\textwidth}
    \panel{4.6cm}{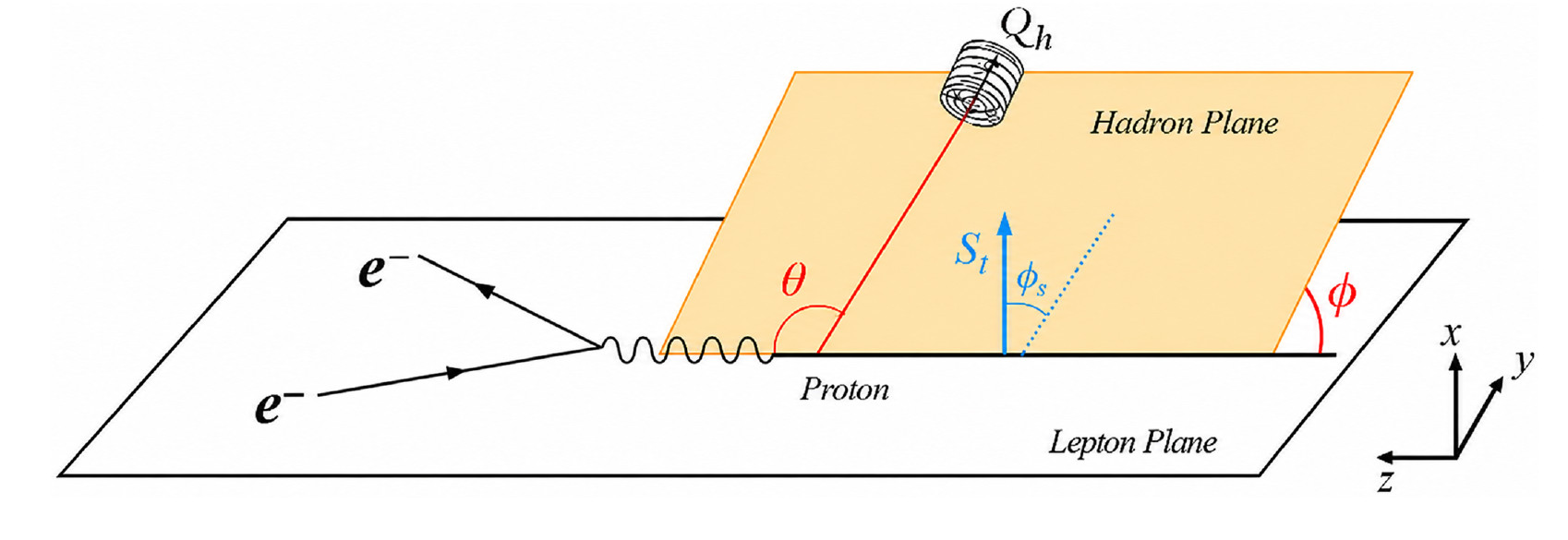}
    \caption{}
    \label{fig:spin_apps_c}
\end{subfigure}\hfill
\begin{subfigure}[b]{0.47\textwidth}
    \panel{4.6cm}{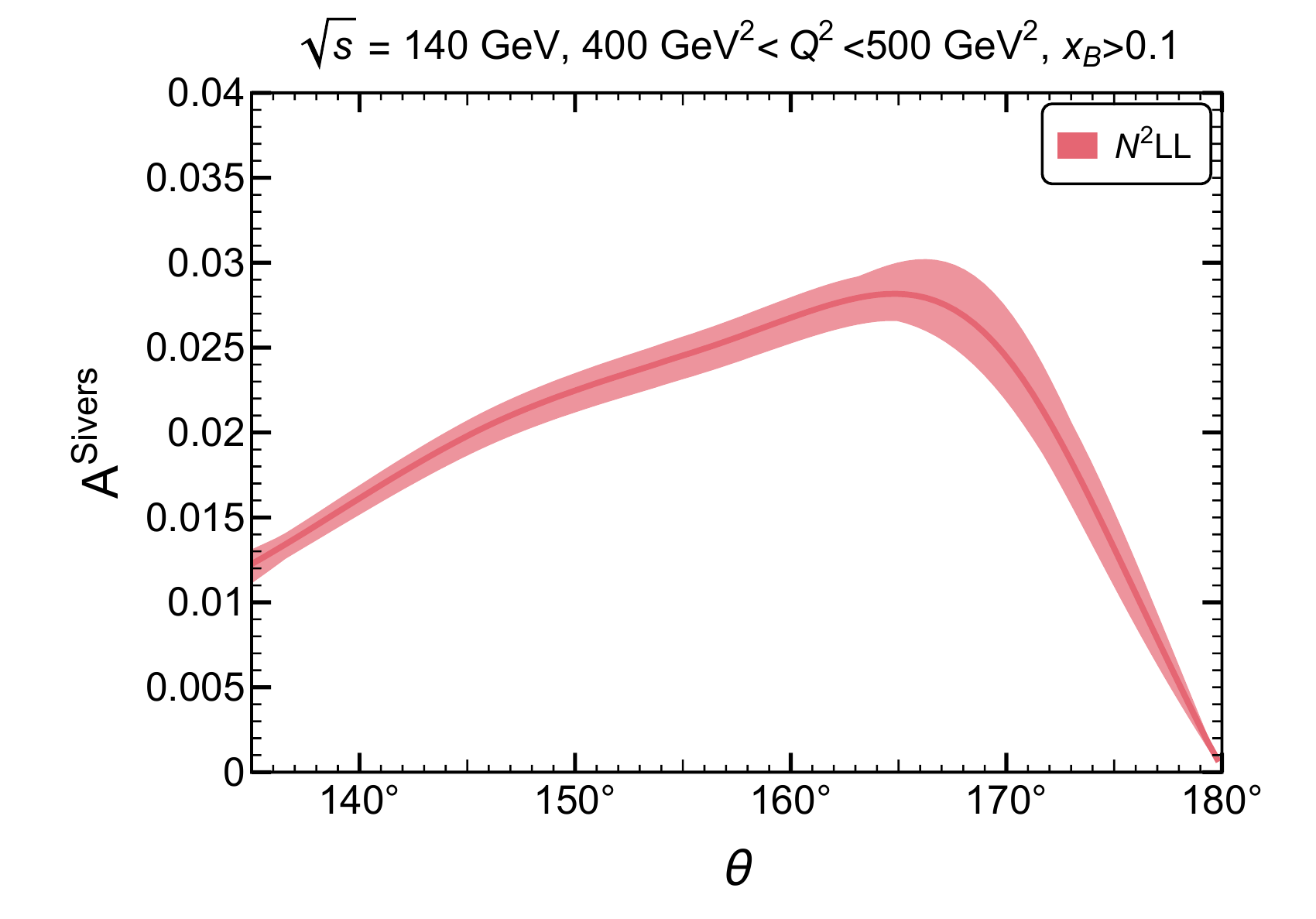}
    \caption{}
    \label{fig:spin_apps_d}
\end{subfigure}\\[4pt]
\begin{subfigure}[b]{0.47\textwidth}
    \panel{4.6cm}{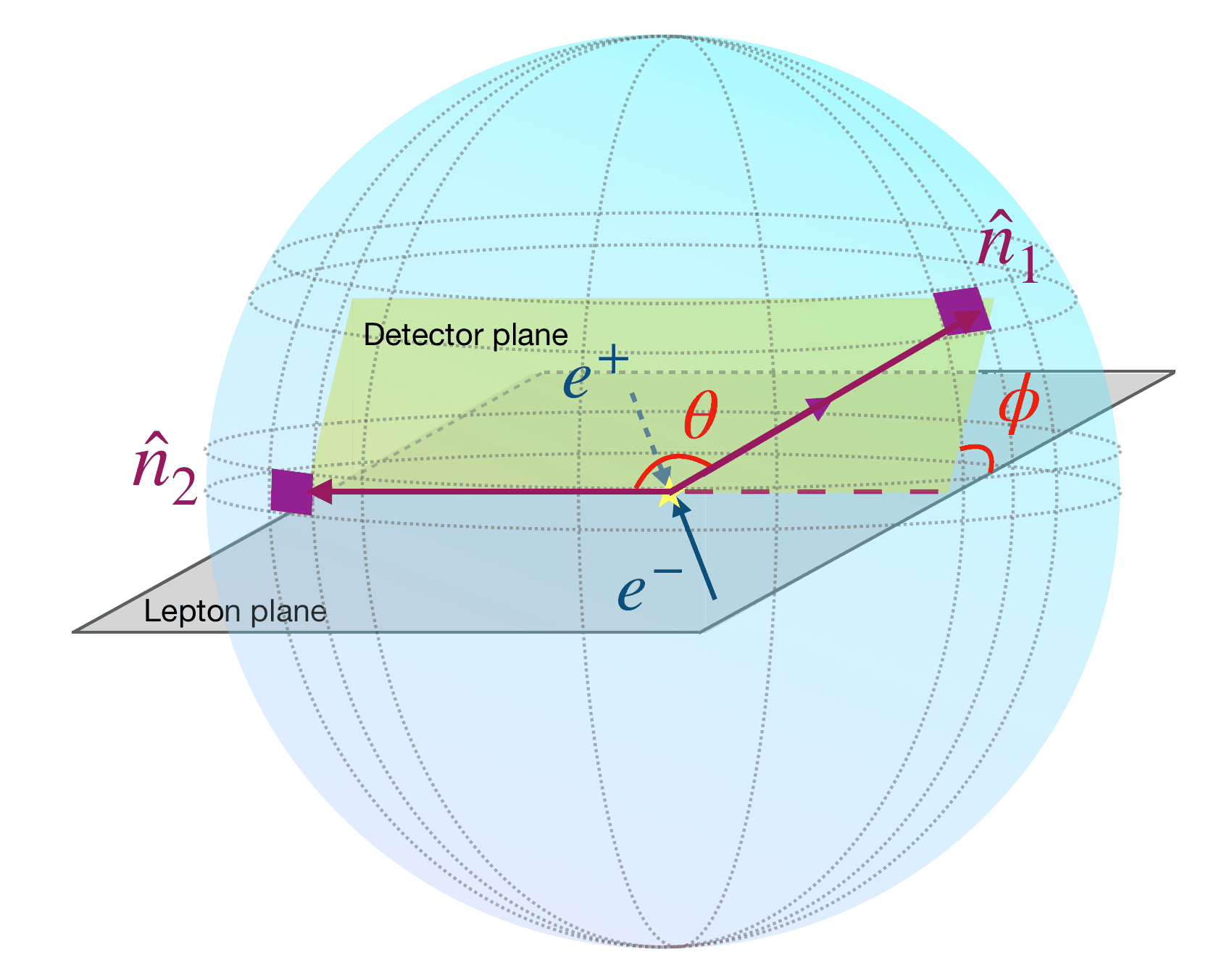}
    \caption{}
    \label{fig:spin_apps_e}
\end{subfigure}\hfill
\begin{subfigure}[b]{0.47\textwidth}
    \panel{4.6cm}{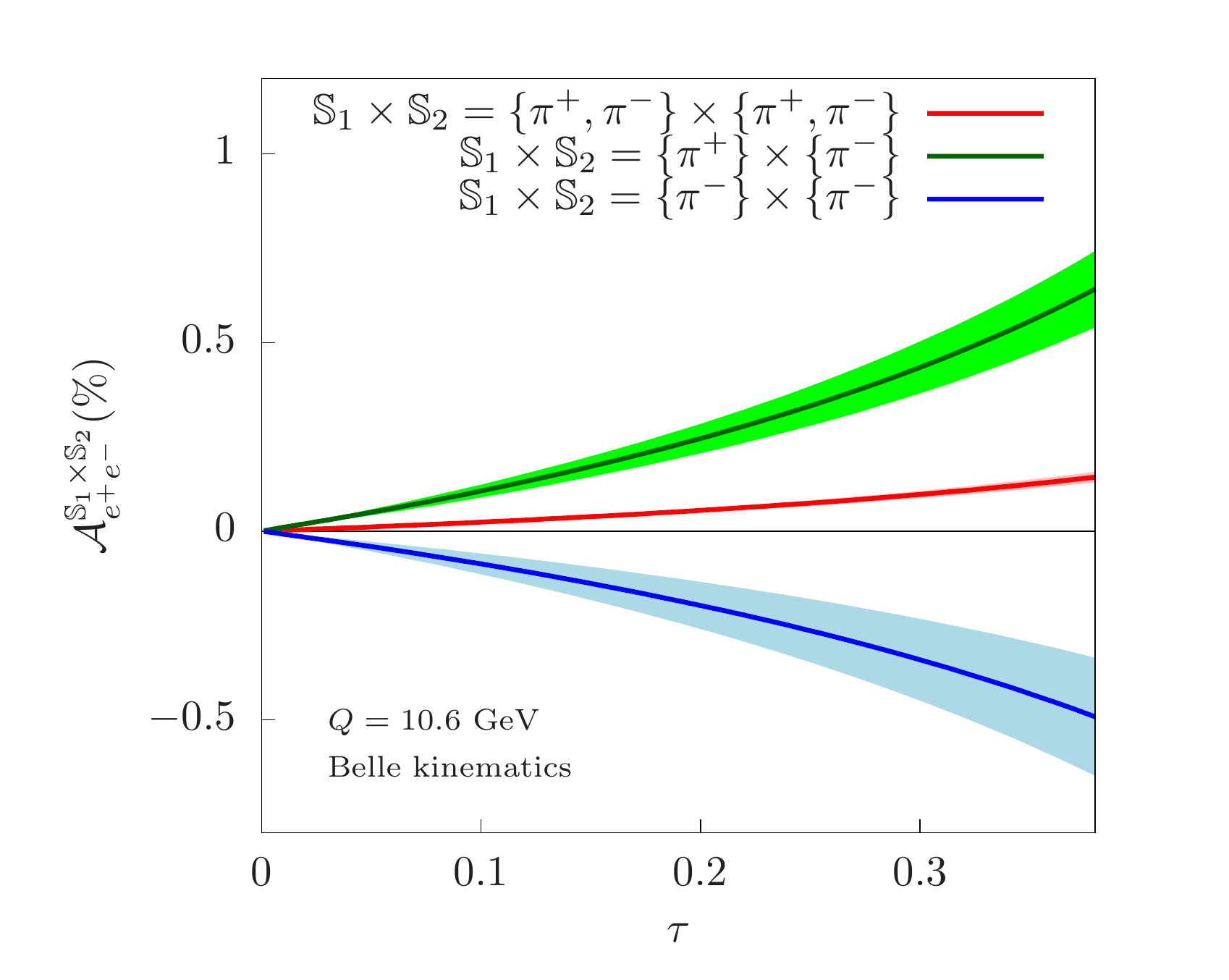}
    \caption{}
    \label{fig:spin_apps_f}
\end{subfigure}
\caption{Applications of energy correlators to spin physics. (a) Schematic of a one-point energy correlator inside a jet produced in $p^\uparrow p$ collisions, used to access the transversity distribution~\cite{Gao:2025evv}. (b) Spin asymmetries measured by STAR using the OPEC and EEC on $\pi^+$ and $\pi^-$ in $p^\uparrow p$ collisions. Figure reproduced from~\cite{STARCollaboration:2026kaa}. (c) Proposal to access the Sivers asymmetry using one-point charge correlators in DIS, and (d) the predicted asymmetry at N$^2$LL. Figures from \cite{Cao:2026fzq}. (e) The azimuthal dependence of the back-to-back energy correlator in $e^+e^-$ collisions, relative to the lepton plane, provides access to the Collins function; (f) the size of the Collins contribution as a function of $\tau=(1+\cos\chi)/2$, with $\chi$ the angle between the two detectors, so that $\tau\to 0$ corresponds to back-to-back kinematics. Figures from \cite{Kang:2023big}.}
    \label{fig:spin_apps}
\end{figure}

We begin with transversity. In transversely polarized $p^\uparrow p$ collisions, a transversely polarized quark from the polarized proton can transfer part of its polarization to the outgoing quark that initiates a jet. The transversely polarized outgoing quark then fragments with an azimuthal asymmetry of the hadrons around the jet axis, the Collins effect, which acts as a polarimeter. Conventionally, this is measured with identified hadrons in jets~\cite{STAR:2017akg,STAR:2025xyp}, or, using the interference fragmentation functions discussed below, with charged-pion pairs~\cite{STAR:2015jkc,STAR:2017wsi}. Energy correlators provide an alternative: one measures the energy flow inside the jet as a function of its angle $\theta_n$ and azimuth $\phi_n$ around the jet axis, i.e.\ a one-point energy correlator within the jet, as illustrated in \Fig{fig:spin_apps_a}. For standard anti-$k_T$ jets, the OPEC within a jet is described by TMD factorization~\cite{Cal:2019hjc,Mi:2025abd,Gao:2025evv}. Its application to transversity was proposed in Ref.~\cite{Gao:2025evv}, where it was shown that the azimuthal dependence takes the form
\begin{eqnarray}
\label{eq:opec_transversity_ssa}
\frac{d\Sigma_{\rm OPEC}}{d\theta_n d\phi_n d\eta dp_T}
=
Z_{UU}+ Z_{UT} \,
\sin(\phi_s-\phi_n)\,,
\end{eqnarray}
where \(\phi_s\) is the azimuthal angle of the proton spin and \(\phi_n\) is the azimuthal angle of the measured energy flow. The spin-dependent structure function $Z_{UT}$ factorizes into the transversity distribution $h_1^q(x)$ of the polarized proton, the unpolarized PDF of the other proton, a perturbative spin-transfer coefficient, and an OPEC jet function,
\begin{eqnarray}
\label{eq:opec_transversity_factorization}
Z_{UT}
= \theta_n 
\frac{\alpha_s^2}{s} p_T^2 
\sum_{a,b,c} 
h_1^a(x,\mu)\,
\otimes f_{b}(x,\mu)
\otimes 
\Delta \hat{H}^{\rm Collins}_{ab\to c}(\mu)
\otimes p_T \theta_n 
{\cal J}^{\cal E}_{c}(\theta_n,\mu)
+
{\cal O}\!\left(\frac{\Lambda_{\rm QCD}}{p_T\theta_n}\right)\, ,
\end{eqnarray}
where $\Delta \hat{H}^{\rm Collins}$ is the spin-dependent partonic cross section and ${\cal J}^{\cal E}_{c}$ is the OPEC jet function, which can be related to moments of the TMD Collins function. The observable therefore probes transversity through the angular distribution of energy in the jet, rather than through the transverse momentum of a single identified hadron. Since the Collins effect has opposite signs for favored and unfavored fragmentation, and so largely cancels when summing over all hadrons, the energy flow is in practice measured separately on positively and negatively charged hadrons, using the detectors $\mathcal{E}_\pm$ of \Sec{charge-eec}. Compared with identified-hadron Collins asymmetries, the energy-flow measurement has a clean theoretical description and can access small angular scales within the jet. A similar one-point construction provides a way to measure the polarization of gluon jets~\cite{Song:2025bdj}, without relying on declustering or tagging algorithms. Following the proposal of Ref.~\cite{Gao:2025evv}, STAR measured OPEC spin asymmetries
in transversely polarized \(pp\) collisions at \(\sqrt{s}=200\) GeV using
\(\pi^+\) and \(\pi^-\) energy flow~\cite{STARCollaboration:2026kaa}; see \Fig{fig:spin_apps_b}.  Similar and larger asymmetries were
also observed in EEC measurements based on \(\pi^+\pi^-\) pairs~\cite{STARCollaboration:2026kaa}, consistent with the expectation that small-angle energy correlators provide access to the same spin structures as TMD measurements, as first pointed out in Ref.~\cite{Liu:2024kqt}.

\begin{figure}[tp]
\centering
\includegraphics[width=0.55\textwidth]{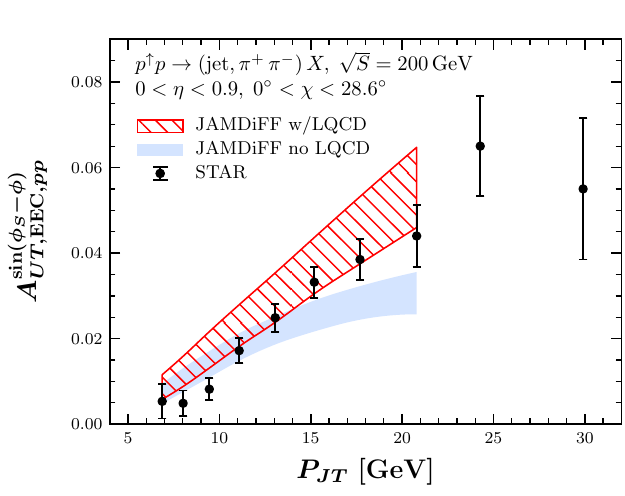}
\caption{Transverse single-spin asymmetry of the two-point energy correlator of $\pi^+\pi^-$ pairs in jets in $p^\uparrow p$ collisions at $\sqrt{s}=200$ GeV versus jet transverse momentum. The data points show the STAR measurement~\cite{STARCollaboration:2026kaa}, and the bands are predictions in the dihadron fragmentation framework, using the JAMDiFF extraction of dihadron fragmentation functions and transversity with (red, hatched) and without (blue) lattice QCD priors on the nucleon tensor charges. Figure from \cite{Kang:2026qbm}.}
\label{fig:dihadron_spin}
\end{figure}

The two-point correlator measurement has a natural interpretation in terms of dihadron fragmentation functions (DiFFs). As discussed in \Sec{dihadron-eec}, the near-side EEC is controlled at small angles by DiFFs, which describe the fragmentation of a parton into a pair of hadrons with a given opening angle. For a transversely polarized quark, the DiFF has an additional chiral-odd component, the interference fragmentation function $H_1^{\sphericalangle}$, which correlates the transverse spin of the quark with the orientation of the plane of the hadron pair. Unlike the Collins function, it does not require the transverse momentum of the hadrons relative to the jet axis to be measured, and so it combines with transversity in a purely collinear framework. Ref.~\cite{Kang:2026qbm} showed that, at leading order, the spin-dependent EEC of a hadron pair in $p^\uparrow p\to({\rm jet},h_1h_2)X$ is given by transversity convolved with an EEC-weighted moment of $H_1^{\sphericalangle}$, while the unpolarized EEC is given by the corresponding moment of the unpolarized DiFF. Using the JAMDiFF global analysis of DiFFs and transversity~\cite{Cocuzza:2023oam} (see also Ref.~\cite{Cammarota:2020qcw}), the resulting predictions agree remarkably well with the STAR data~\cite{STARCollaboration:2026kaa}, as shown in \Fig{fig:dihadron_spin}. Interestingly, the data at the highest jet transverse momenta mildly favor the transversity extraction that incorporates lattice QCD results for the nucleon tensor charges (see Ref.~\cite{FlavourLatticeAveragingGroupFLAG:2024oxs} for a review of lattice determinations). This provides further evidence that the near-side EEC is governed by dihadron fragmentation, and shows that spin-dependent energy correlators can be included directly in global analyses of transversity and DiFFs. Analogous measurements in SIDIS and $e^+e^-$ annihilation would allow the EEC-weighted interference fragmentation function to be extracted independently.

\begin{figure}[tp]
\centering
\pairfig{5.0cm}{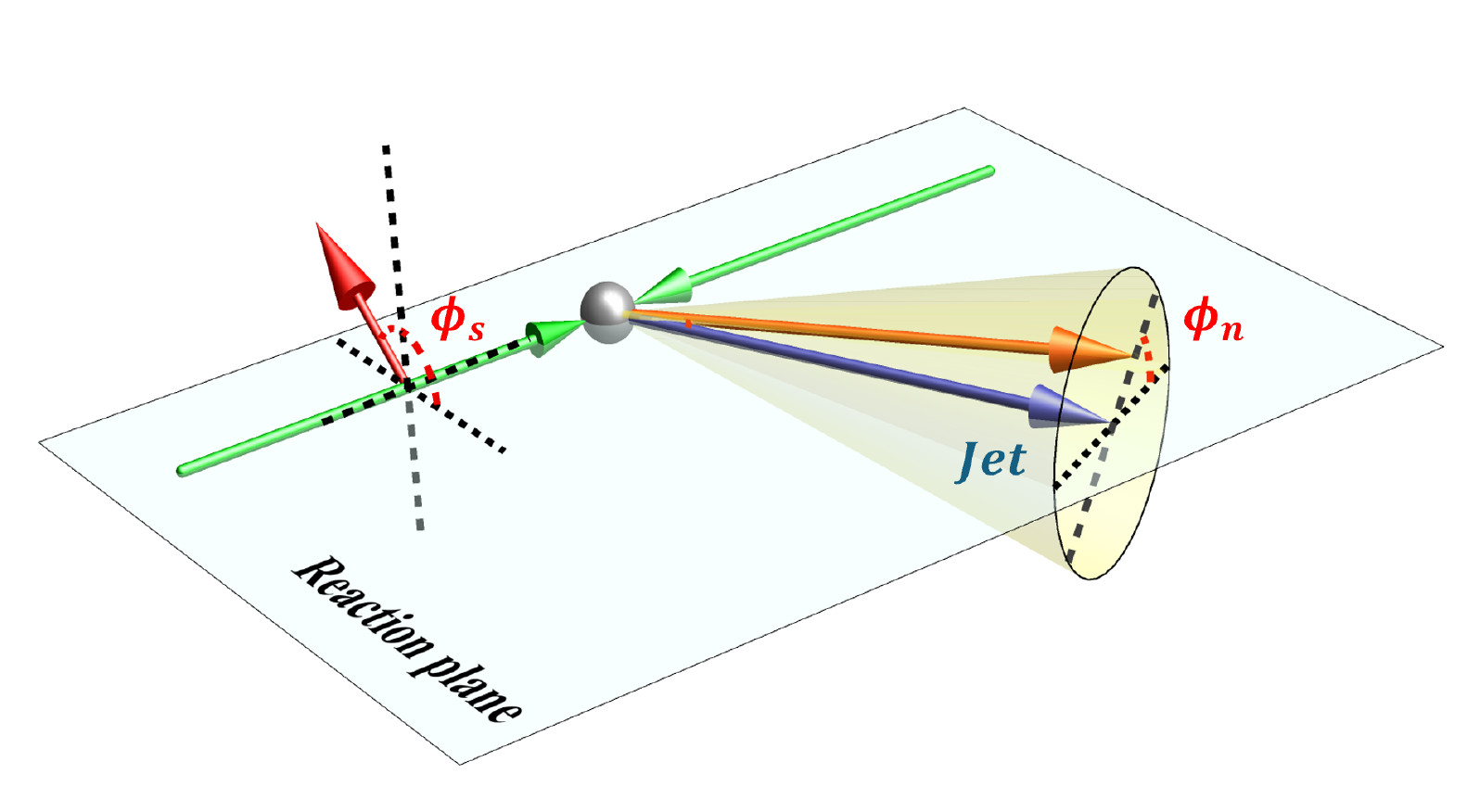}{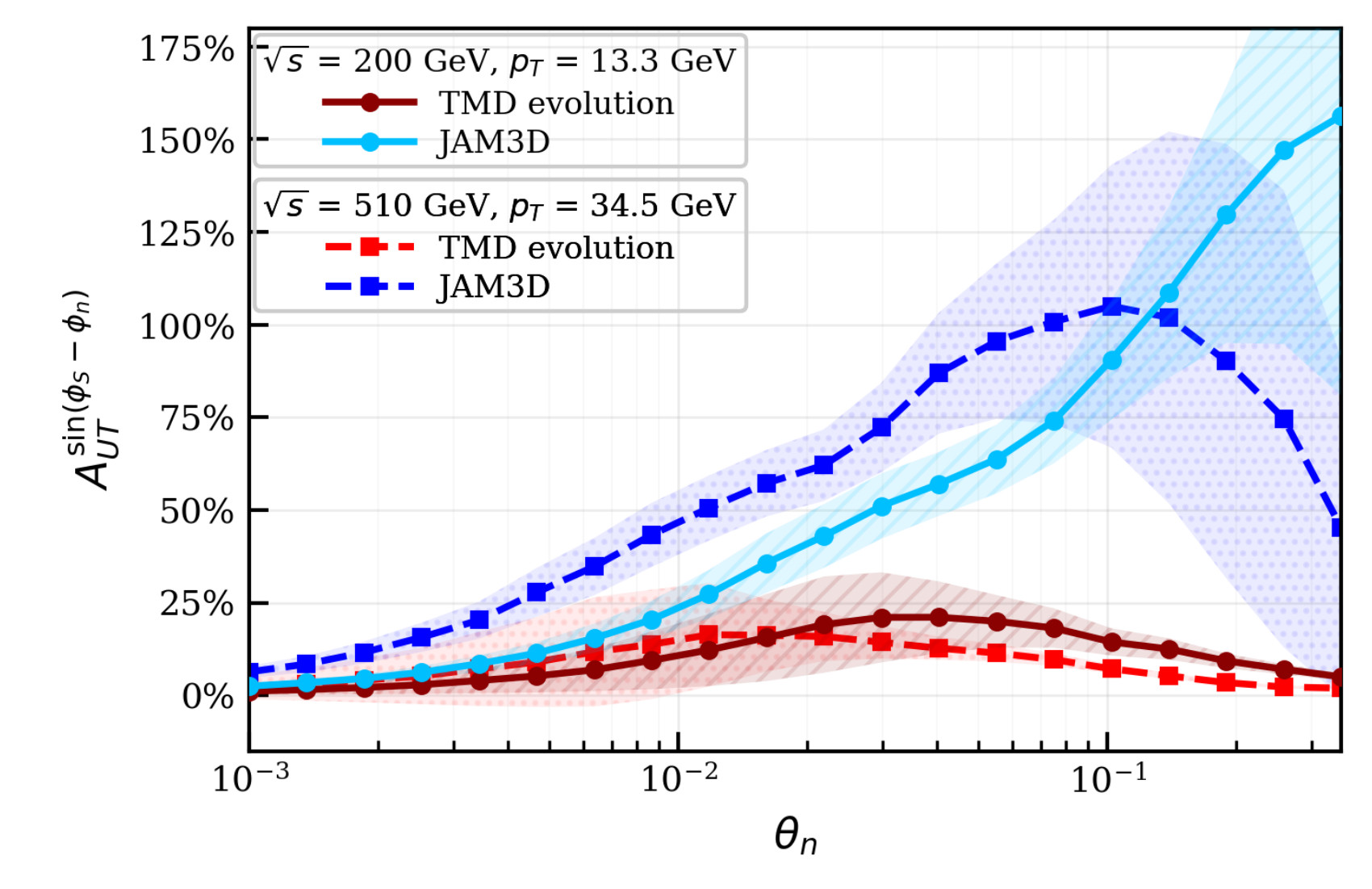}
\caption{Transverse charge distributions as a probe of nucleon transversity. Left: schematic of the measurement. Right: predicted asymmetries. Figures from \cite{Li:2026fhd}.}
\label{fig:charge_transversity}
\end{figure}

A related idea is to replace the energy weighting by a charge weighting. Ref.~\cite{Li:2026fhd} proposed the transverse distribution of charge, measured with the charge detectors of \Sec{charge-eec}, as a probe of nucleon transversity; the setup and predicted asymmetries are shown in \Fig{fig:charge_transversity}. Charge-weighted observables of this kind are naturally sensitive to the flavor structure of the fragmenting quarks, and so provide a complementary handle on the flavor decomposition of $h_1$.

The Sivers effect, which has been established in SIDIS by HERMES~\cite{HERMES:2004mhh,HERMES:2009lmz} and COMPASS~\cite{COMPASS:2012dmt}, can be accessed in a similar spirit. Ref.~\cite{Cao:2026fzq} proposed to measure it in DIS with a one-point \emph{charge} correlator, i.e.\ the angular distribution of hadron charge measured relative to the spin of a transversely polarized nucleon, as illustrated in \Fig{fig:spin_apps_c}. The observable requires only the charge and direction of each track, and does not rely on reconstructing jets or identifying hadrons. The charge weighting is essential: the Sivers functions of up and down quarks have opposite signs, and a charge-weighted measurement enhances, rather than cancels, their contributions. Because the observable is clean theoretically, it can be computed to high precision, as illustrated in \Fig{fig:spin_apps_d}, and the predicted asymmetries are of a size that should be observable at the EIC.


Spin effects can also be studied in $e^+e^-$ annihilation, where no polarized beams are required and measurements could be performed with archival LEP data or at Belle. \Fig{fig:spin_apps_e} illustrates a proposal to measure the EEC in nearly back-to-back kinematics, retaining the dependence on the azimuthal angle $\phi$ between the plane formed by the detectors and the lepton plane. The Collins effect in the two back-to-back jets generates a characteristic $\cos(2\phi)$ modulation. By using detector operators which measure different combinations of charged pions, one is able to achieve sensitivity to the Collins function for Belle kinematics, as shown in \Fig{fig:spin_apps_f}~\cite{Kang:2023big}. This again highlights how the flexibility of energy correlators to focus on specific quantum numbers greatly extends their physics program.

\begin{figure}[tp]
\centering
\includegraphics[width=0.78\textwidth]{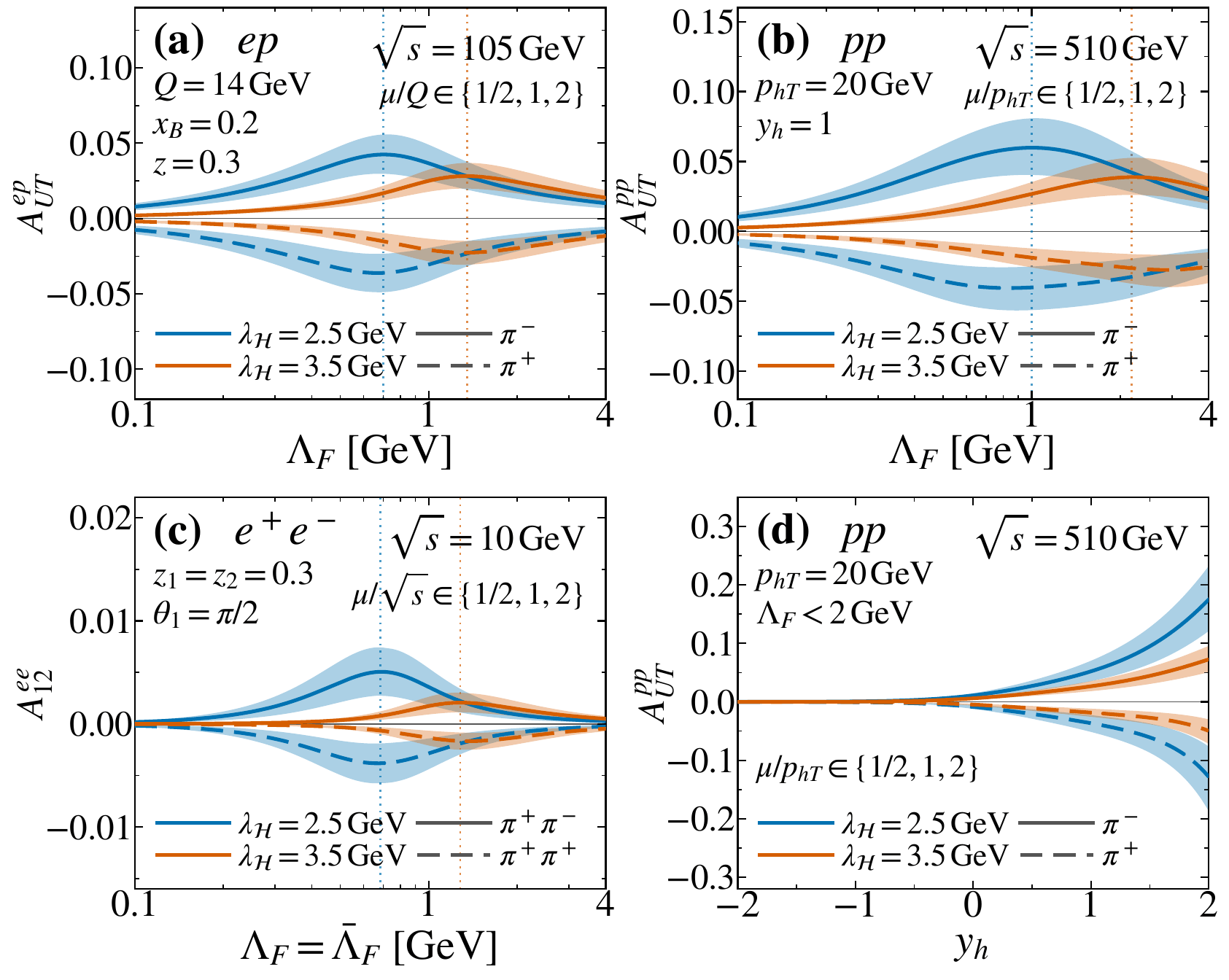}
\caption{Predicted Collins asymmetries of the fragmenting energy correlator for charged pions as a function of the energy-flow scale $\Lambda_F$, in (a) $ep$ collisions at EIC kinematics, (b) polarized $pp$ collisions at RHIC, and (c) back-to-back hadron pairs in $e^+e^-$ annihilation at Belle, together with (d) the rapidity dependence of the $pp$ asymmetry. Here $\Lambda_F=\sqrt2\,p_h^+\tan(\theta/2)\simeq E_h\theta$ is a boost-invariant transverse-momentum scale set by the angle $\theta$ between the energy flow and the tagged hadron. The two colors correspond to two choices of $\lambda_{\mathcal H}$, a free parameter of the model for the Collins FEC, interpreted as a scale associated with chiral symmetry breaking, which sets the position of the peak. Bands show modeling and scale uncertainties. Figure from \cite{Cao:2026hym}.}
\label{fig:FEC_collins}
\end{figure}

Finally, the same spin structures can be accessed in a single framework across all three collider environments using the fragmenting energy correlator of \Sec{siec-confinement}, which measures the energy flow surrounding a single tagged hadron~\cite{Cao:2026hym}. Since the momentum of the hadron itself provides the hard scale, the FEC requires neither a jet algorithm nor an additional tagged object such as a $Z$ boson, and when the energy flow is measured near the hadron it factorizes in the same way as an ordinary fragmentation function. Ref.~\cite{Cao:2026hym} showed, both analytically and with \textsc{Pythia} simulations, that the same FECs describe inclusive hadron production in $e^+e^-$, $ep$ and $pp$ collisions. For a transversely polarized fragmenting quark, the energy flow around an unpolarized hadron acquires an azimuthal modulation, a Collins-type FEC, which can be measured through single transverse-spin asymmetries in $ep$ and $p^\uparrow p$ collisions, or through azimuthal correlations between the energy flows around two back-to-back hadrons in $e^+e^-$ annihilation, without polarized beams. As shown in \Fig{fig:FEC_collins}, the predicted asymmetries reach several percent at EIC and RHIC kinematics, and, in the model of Ref.~\cite{Cao:2026hym}, their dependence on the energy-flow scale peaks at a value set by a parameter associated with chiral symmetry breaking. Since the azimuthally symmetric part of the FEC independently tracks the confinement transition, comparing the two provides a way to separate the scales of confinement and chiral symmetry breaking in hadronization. Once calibrated, the spin analyzing power of the FEC could also serve as a polarimeter for final-state quarks, with potential applications to spin correlations and entanglement in hard-scattering events.



\subsection{Longitudinal Spin Distributions}\label{eec-spin}






A central objective of the EIC is to determine how the spin of the proton is distributed among its constituents. Since the EMC measurement~\cite{EuropeanMuon:1987isl} found that quark spins account for only a small fraction of the proton spin (the ``spin crisis''; modern global analyses give about $30\%$~\cite{Aidala:2012mv}), a central task has been to determine the gluon helicity, which RHIC data have shown to be nonzero~\cite{deFlorian:2014yva,STAR:2014wox}, and the orbital angular momentum of quarks and gluons. The helicity distributions are measured through double-spin asymmetries with a longitudinally polarized lepton beam and target. Ref.~\cite{Gao:2025cwy} extended energy correlators to longitudinally polarized DIS, and obtained a theoretical description of the energy flow all the way from the target to the current fragmentation region, providing access to the spin-dependent parton distributions. In spin-dependent DIS, the energy-weighted correlator in the current-fragmentation, nearly back-to-back region takes the form~\cite{Gao:2025cwy}
\begin{align}
\label{eq:dis_spin_ec}
y\, \frac{d\sigma^{\rm EC}_{\ell+N\to \ell'+X}}{d^2\vec q_\perp\,dx\,dy}
\simeq{}&
\sum_f \int \frac{d^2\vec b_\perp}{(2\pi)^2}
e^{-i\vec b_\perp\cdot \vec q_\perp}
\left[H_f(Q^2,\mu)S_{n\bar n}(b_\perp,\mu,\nu)\right]
J_f(b_\perp,E_{\bar n},\mu,\nu)
\nn\\
&\times
\left[
\sigma_0^U\,x B_{f/N}(x,b_\perp,E_n,\mu,\nu)
+
\lambda_\ell S_\parallel\,\sigma_0^L\,x\Delta B_{f/N}(x,b_\perp,E_n,\mu,\nu)
\right].
\end{align}
Here \(x\) and \(y\) are the DIS Bjorken and inelasticity variables, \(\vec q_\perp\) is the measured transverse recoil, \(E_n\) and \(E_{\bar n}\) are the characteristic energies along the beam and current directions, \(\lambda_\ell\) is the lepton helicity, and \(S_\parallel\) is the longitudinal target polarization. The functions \(B_{f/N}\) and \(\Delta B_{f/N}\) are the unpolarized and polarized TMD beam functions, while \(\sigma_0^{U,L}\) are the corresponding leptonic prefactors. The back-to-back energy correlator in DIS is governed by the same EEC jet function and the same soft sector as in the standard problem; the spin dependence enters through the polarized beam function \(\Delta B_{f/N}\)~\cite{Gao:2025cwy}.

\begin{figure}[tp]
\centering
\pairfig{5.0cm}{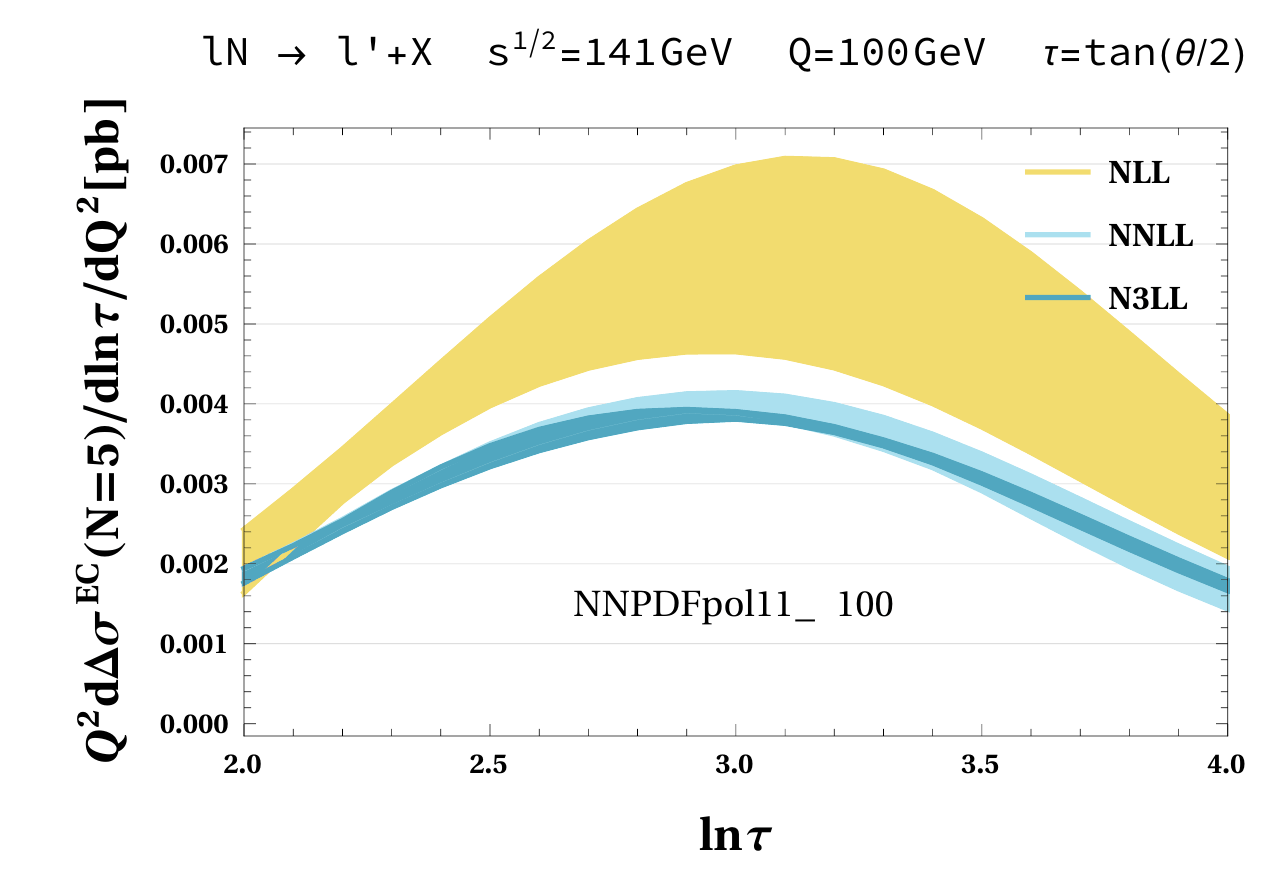}{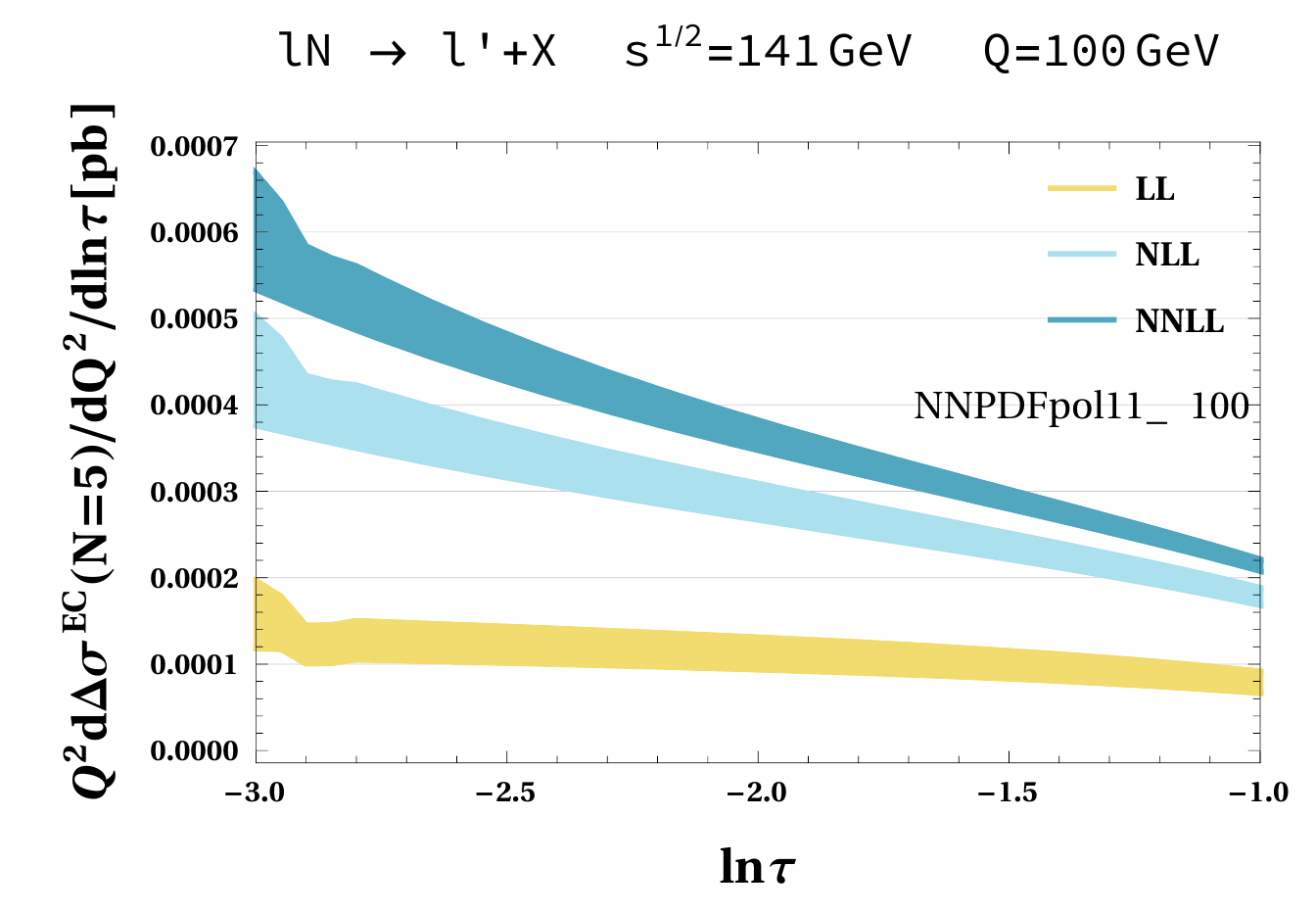}
\caption{ Nucleon energy correlators in spin-dependent DIS, in both the back-to-back (left) and collinear (right) limits. Figures from \cite{Gao:2025cwy}.
}
\label{fig:spin_NEC}
\end{figure}

\Fig{fig:spin_NEC} shows predictions for the spin-dependent energy correlator in DIS in both the back-to-back (current fragmentation) region, at N$^3$LL, and the collinear (target fragmentation) region~\cite{Gao:2025cwy}. The longitudinal double-spin asymmetry of the energy flow thus provides access to the helicity distributions, and their TMD generalizations, through a single calorimetric measurement spanning the entire DIS final state.





\subsection{Small-$x$ Physics and Saturation}\label{eec-smallx}

\begin{figure}[tp]
\centering
\begin{subfigure}[b]{0.47\textwidth}
    \panel{4.4cm}{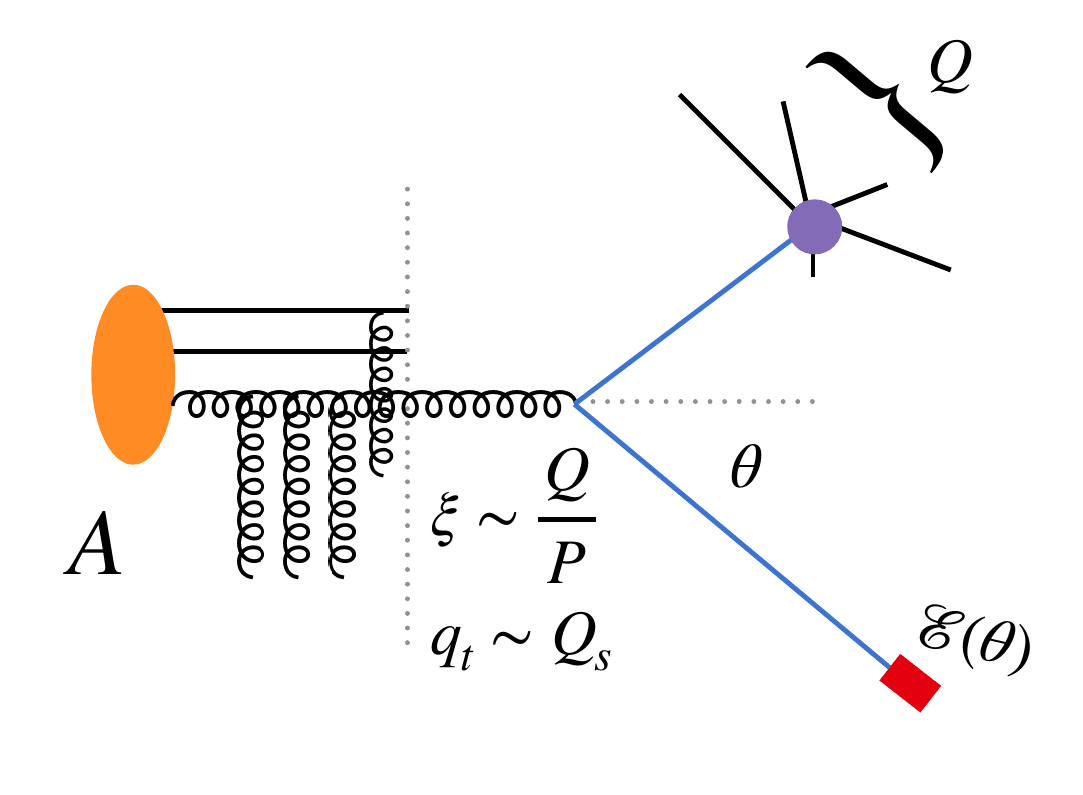}
    \caption{}
    \label{fig:CGC_a}
\end{subfigure}\hfill
\begin{subfigure}[b]{0.47\textwidth}
    \panel{4.4cm}{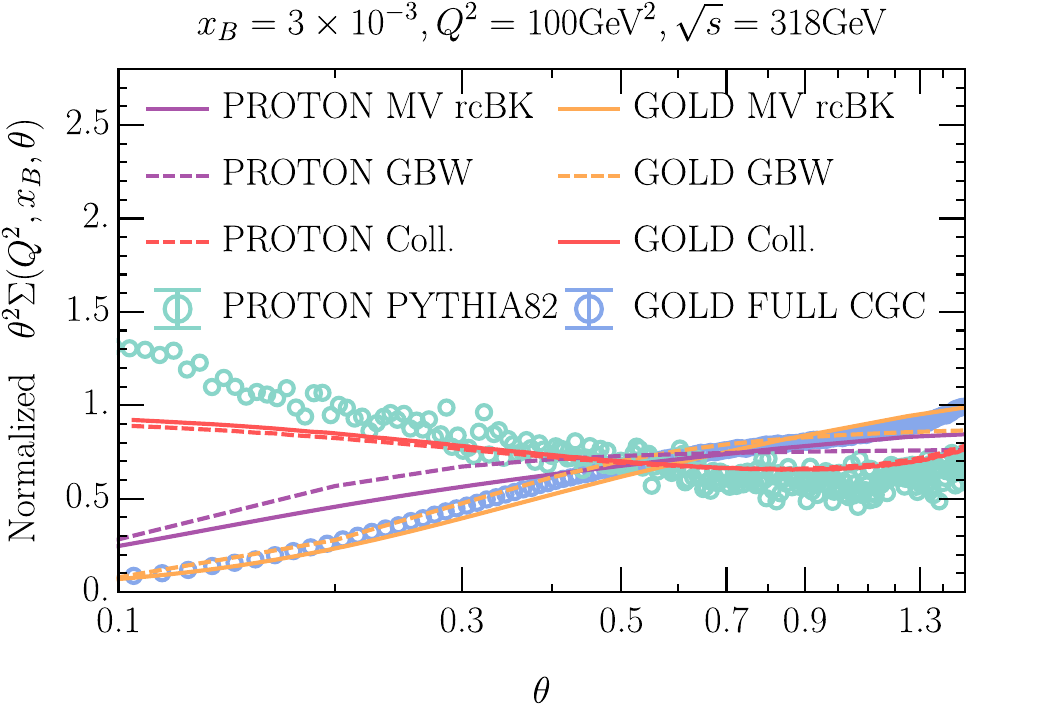}
    \caption{}
    \label{fig:CGC_b}
\end{subfigure}\\[6pt]
\begin{subfigure}[b]{0.47\textwidth}
    \panel{4.4cm}{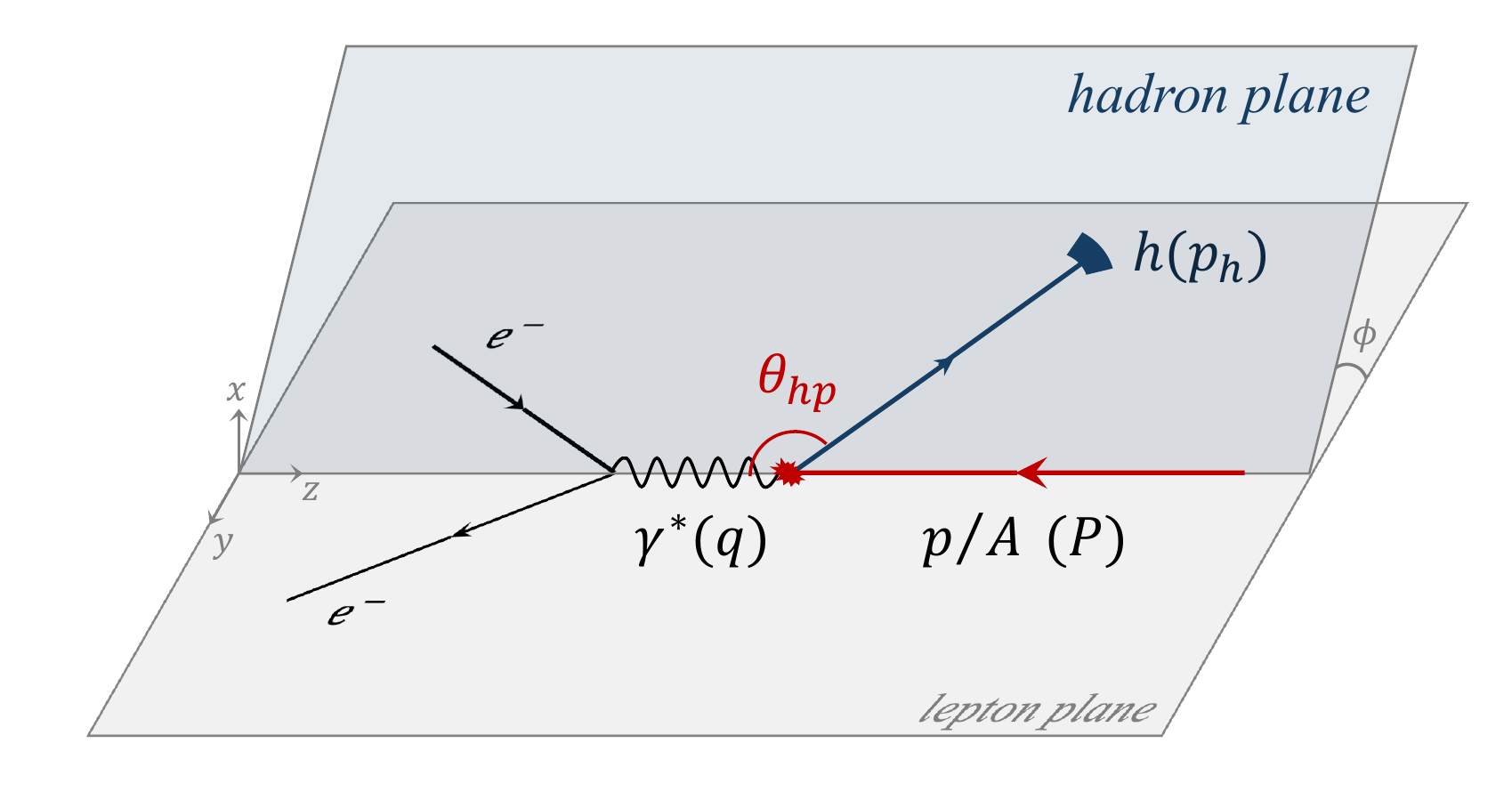}
    \caption{}
    \label{fig:zb_OPEC_a}
\end{subfigure}\hfill
\begin{subfigure}[b]{0.47\textwidth}
    \panel{4.4cm}{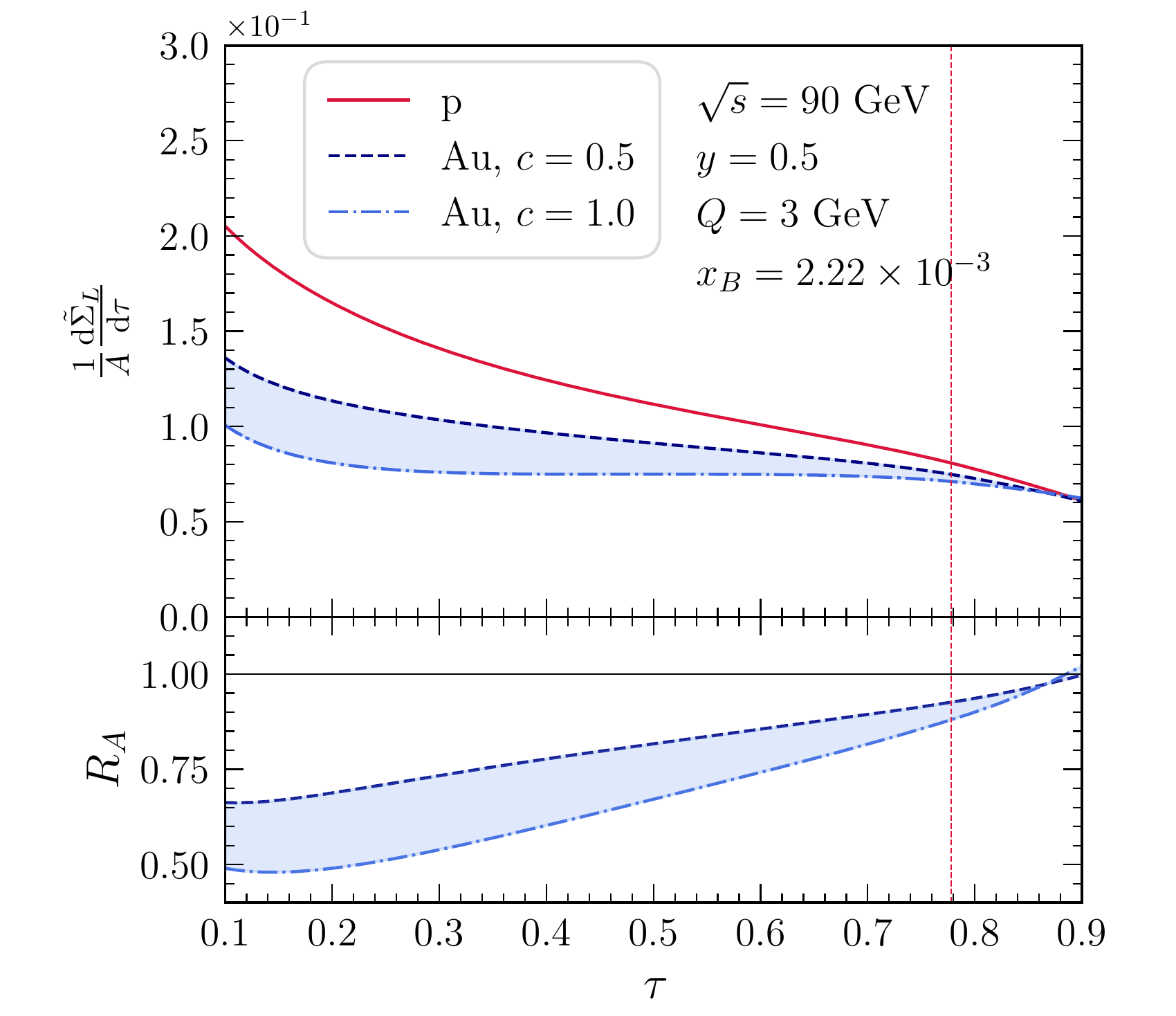}
    \caption{}
    \label{fig:zb_OPEC_b}
\end{subfigure}\\[6pt]
\begin{subfigure}[b]{0.47\textwidth}
    \panel{4.4cm}{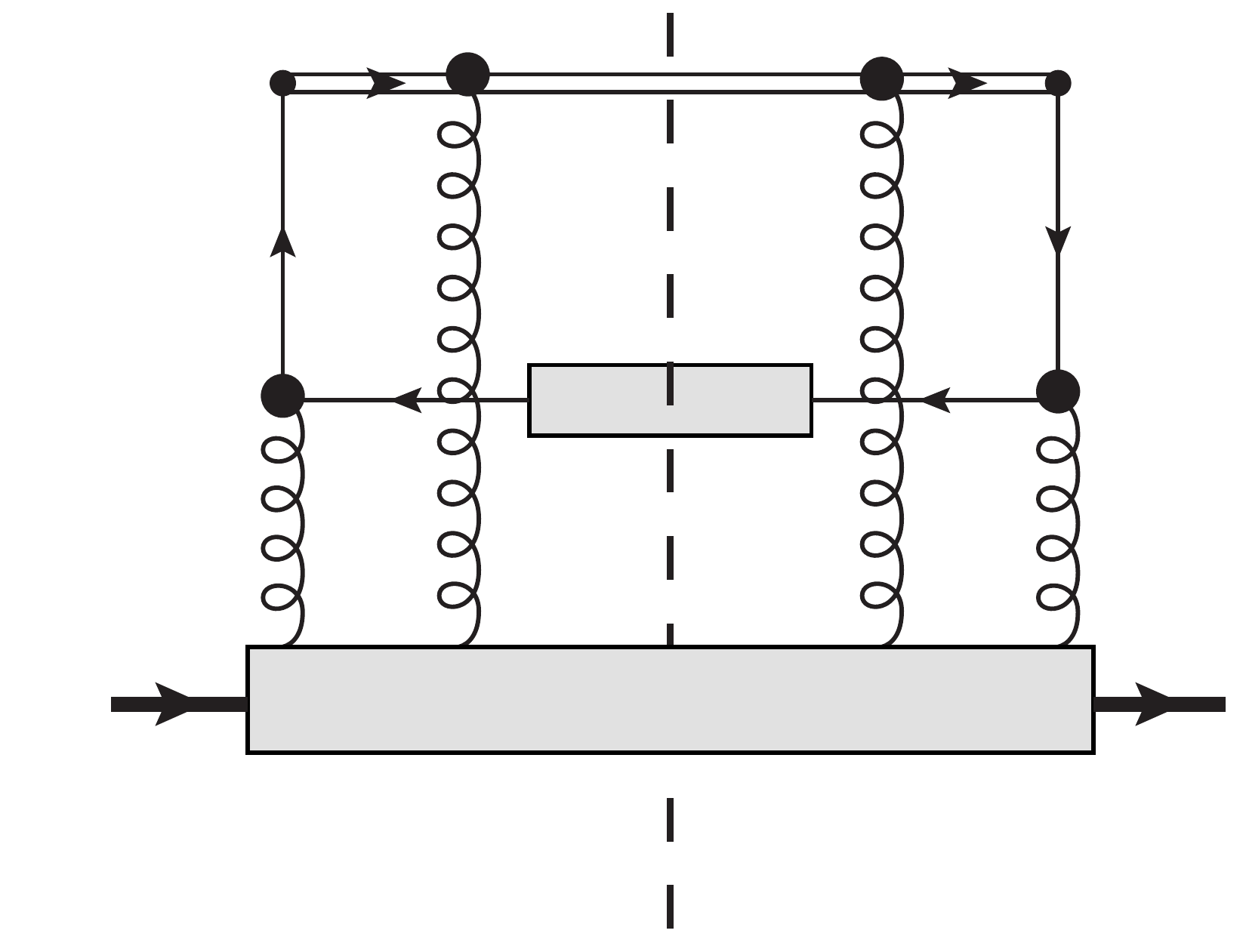}
    \caption{}
    \label{fig:odderon_a}
\end{subfigure}\hfill
\begin{subfigure}[b]{0.47\textwidth}
    \panel{4.4cm}{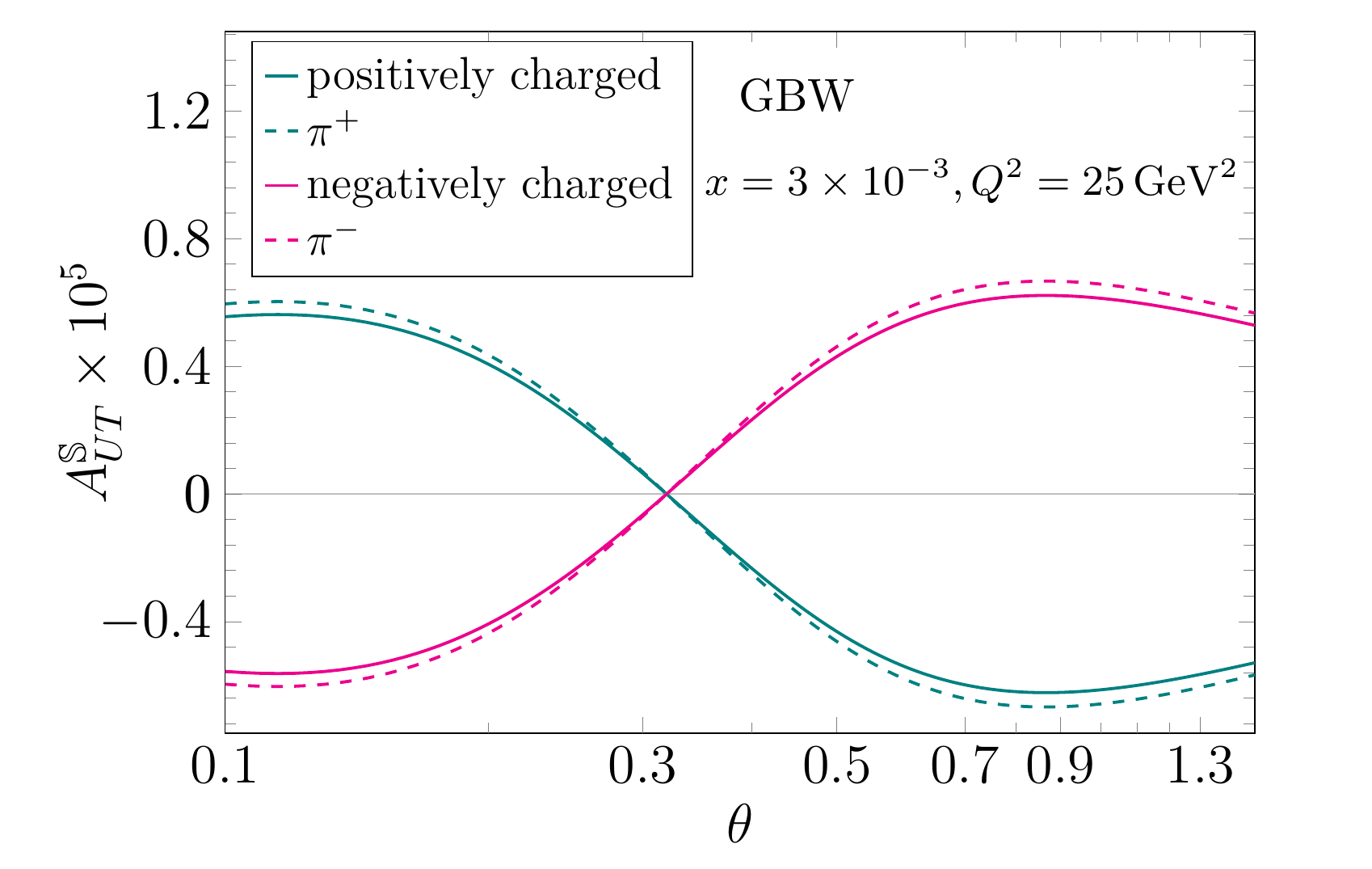}
    \caption{}
    \label{fig:odderon_b}
\end{subfigure}
\caption{Applications of energy correlators to saturation and small-$x$ physics. (a) Detector configuration for the NEC, and (b) the normalized NEC for protons and gold nuclei at $x_B=3\times10^{-4}$, $Q^2=10$ GeV$^2$ and $\sqrt{s} = 318$ GeV, illustrating the onset of saturation. Figures from \cite{Liu:2023aqb}. (c) The one-point energy correlator in DIS, and (d) its calculation in the CGC framework. Figures from \cite{Kang:2026hig}. (e) Leading-order contribution to the quark NEC, and (f) the single-spin asymmetry of the NEC measured on tracks, versus the Breit-frame polar angle $\theta$ to the beam, separately for positive and negative hadrons, providing access to the spin-dependent odderon. Figures from \cite{Mantysaari:2025mht}.}
    \label{fig:smallx}
\end{figure}

\begin{figure}[tp]
\centering
\begin{subfigure}[b]{0.45\textwidth}
    \panel{4.2cm}{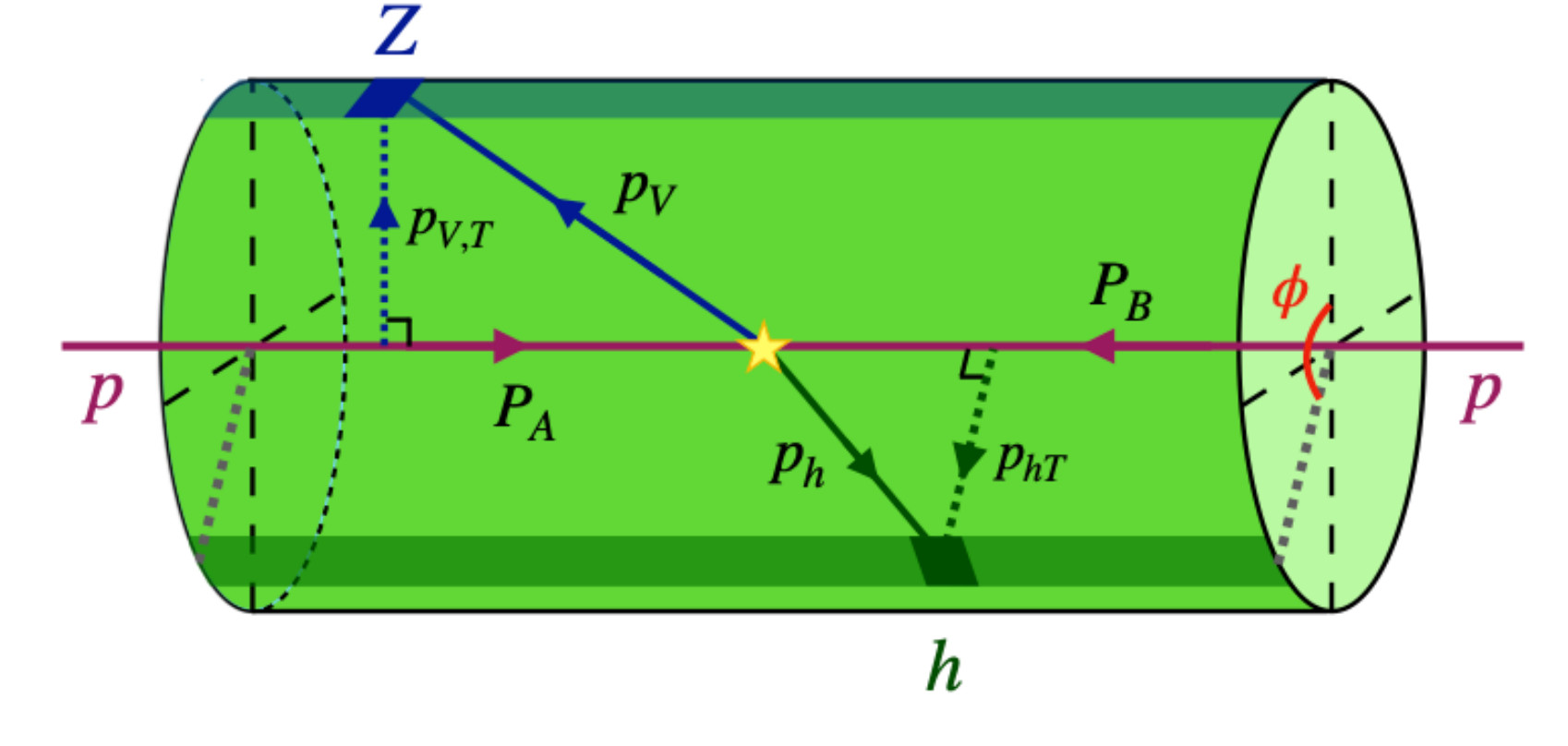}
    \caption{}\label{fig:pA_TEEC_a}
\end{subfigure}\hfill
\begin{subfigure}[b]{0.45\textwidth}
    \panel{4.2cm}{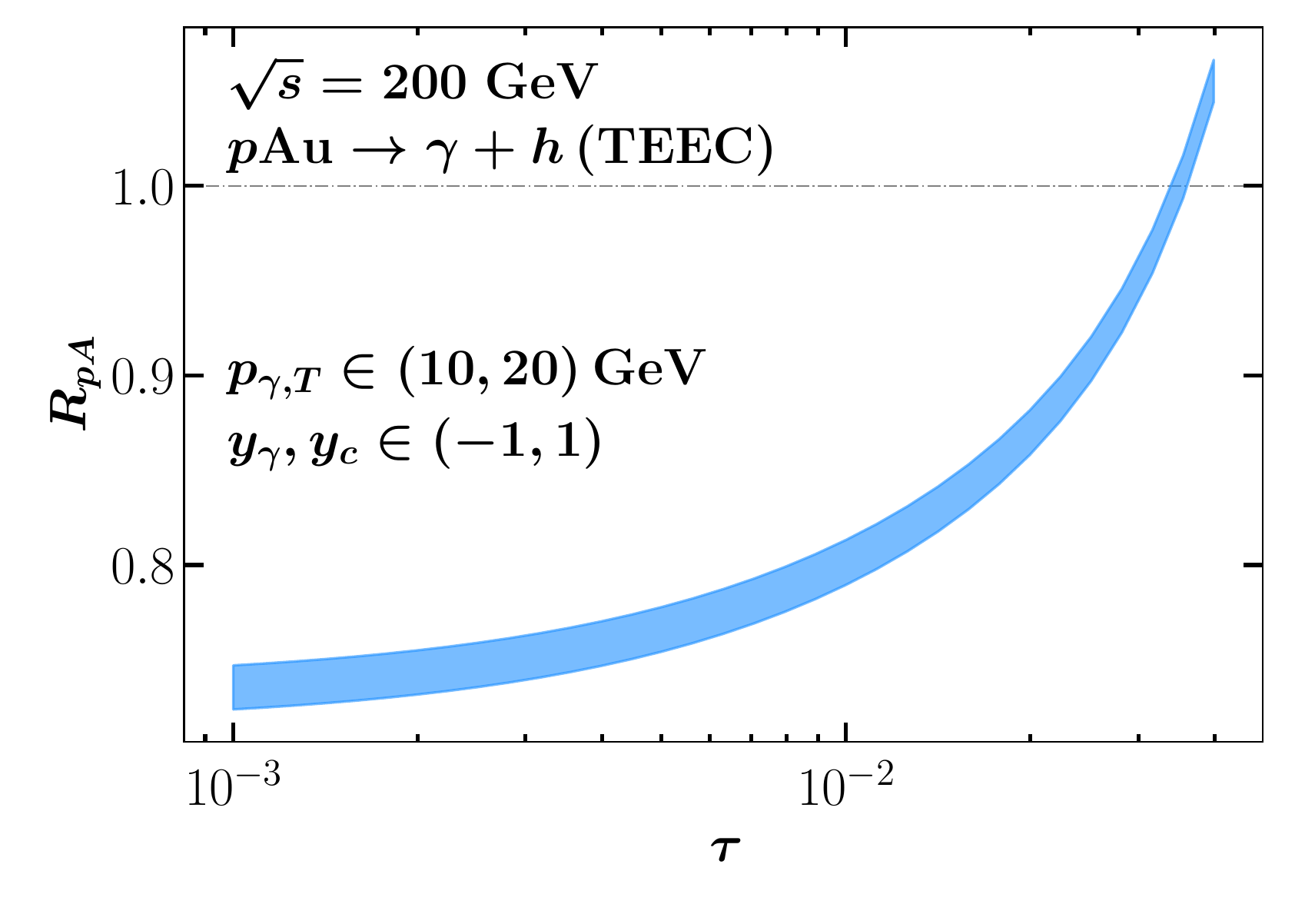}
    \caption{}\label{fig:pA_TEEC_b}
\end{subfigure}\\[4pt]
\begin{subfigure}[b]{0.45\textwidth}
    \panel{4.2cm}{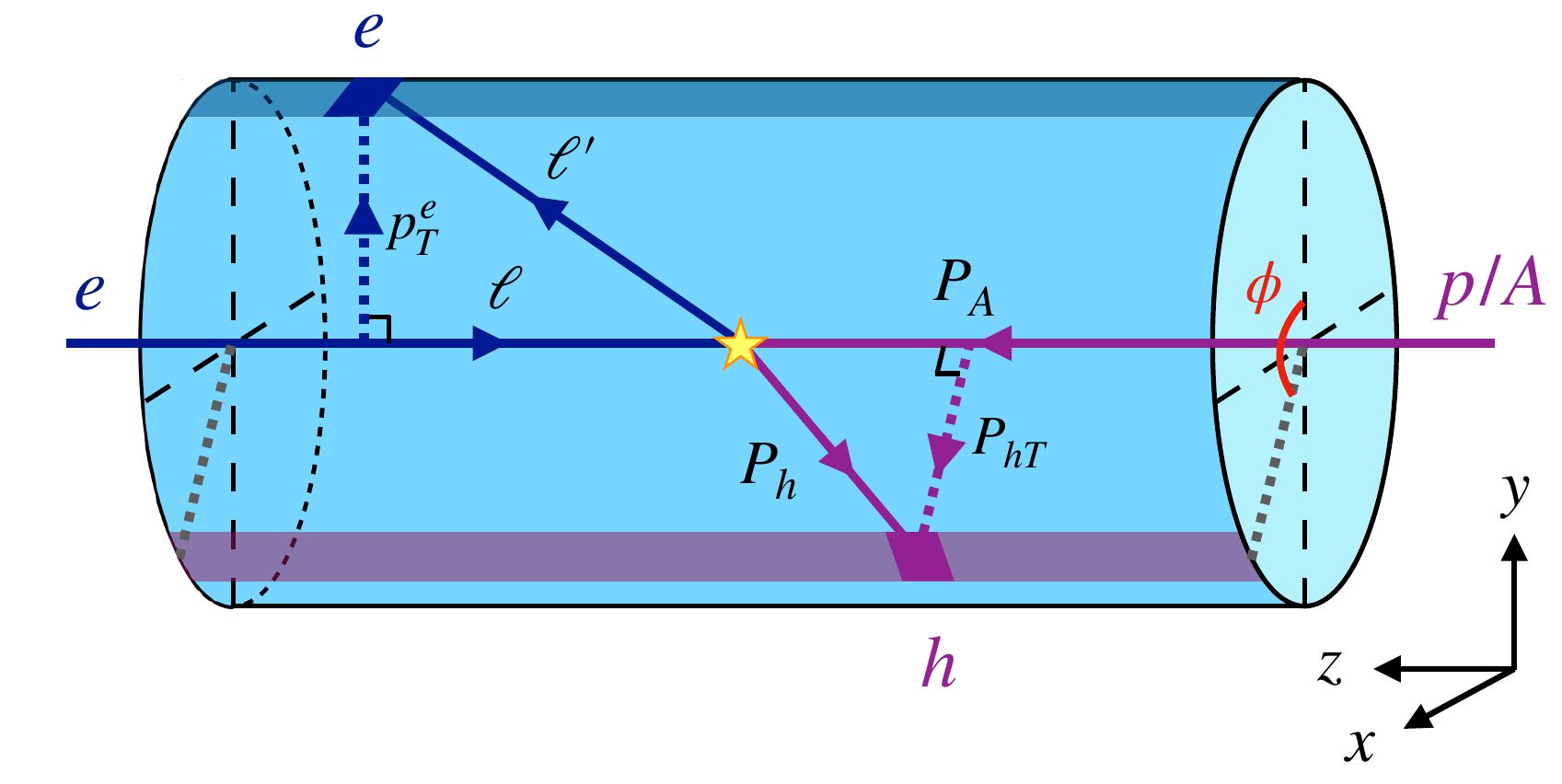}
    \caption{}\label{fig:smallx_TEEC_eA_a}
\end{subfigure}\hfill
\begin{subfigure}[b]{0.45\textwidth}
    \panel{4.2cm}{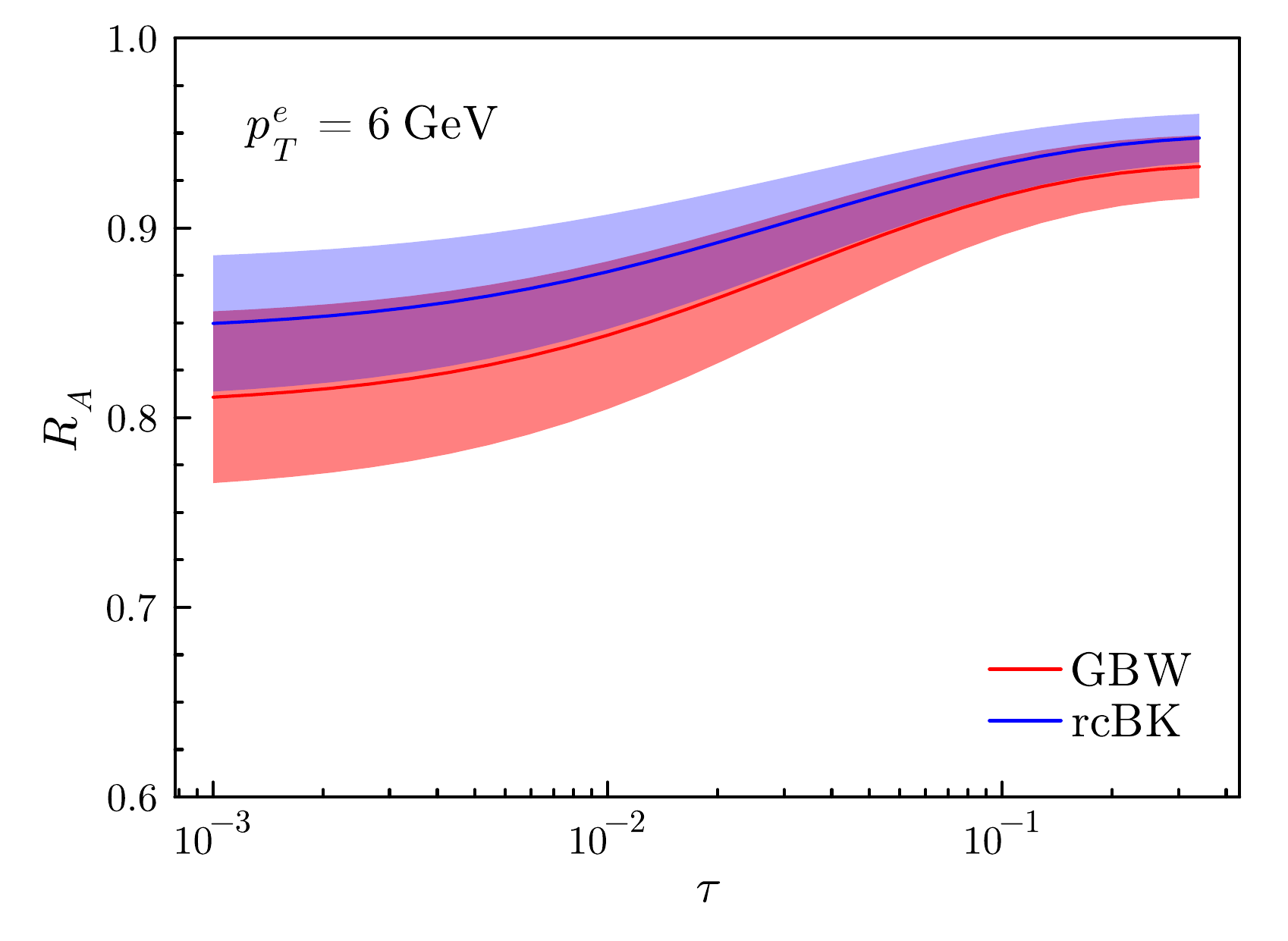}
    \caption{}\label{fig:smallx_TEEC_eA_b}
\end{subfigure}
\caption{The TEEC as a probe of initial-state nuclear effects and gluon saturation. (a) The TEEC in proton-proton and proton-nucleus collisions with a vector boson or photon trigger, and (b) the predicted nuclear effects for $p +\text{Au} \to \gamma+h+X$ at RHIC kinematics. (c) The lepton-jet TEEC in $e+p$ and $e+A$ collisions, and (d) the predicted nuclear modification at EIC kinematics. Here $\tau=(1+\cos\phi)/2$ measures the distance from back-to-back kinematics. Figures from \cite{Kang:2024otf} and \cite{Kang:2023oqj}.}
\label{fig:TEEC_nuclear}
\end{figure}

At small momentum fractions $x$, the gluon density in hadrons and nuclei grows until non-linear recombination effects become important, and the system enters the saturation regime described by the CGC. Establishing this regime unambiguously, and characterizing its properties, is a central goal of the EIC. Existing probes include forward dihadron azimuthal decorrelations at RHIC, where STAR has observed a suppression of back-to-back pairs in $p$+Au relative to $pp$ collisions~\cite{STAR:2021fgw}. Energy correlators offer several new approaches to this problem, some of which can already be pursued with STAR and sPHENIX at RHIC. Ultra-peripheral heavy-ion collisions at RHIC and the LHC, in which the quasi-real photon flux of one nucleus scatters on the other, already provide photon-nucleus collisions at high energies~\cite{Baltz:2007kq}, including photonuclear jet production~\cite{ATLAS:2024mvt}, and offer a further opportunity to test some of these ideas before the EIC. Here we describe four examples, which probe saturation in different ways: the nucleon energy correlator in the target fragmentation region, the back-to-back transverse energy-energy correlator, the one-point energy correlator in DIS, and charge-sensitive nucleon energy correlators that access the spin-dependent odderon. The corresponding figures are collected in \Fig{fig:smallx} and \Fig{fig:TEEC_nuclear}.

The first proposal used the NEC of \Sec{nucleon-energy-correlators-and-target-fragmentation-tomography}~\cite{Liu:2023aqb}. At small $x_B$, the target-side energy flow is produced by the small-$x$ gluons of the target, and its angular distribution reflects their transverse momentum. In the saturation regime the relevant transverse momentum is set by the saturation scale $Q_s$, which grows with the nuclear size, so that the NEC for nuclei is modified relative to that for protons in a characteristic angular region. \Fig{fig:CGC_a} illustrates the detector configuration, and \Fig{fig:CGC_b} compares the normalized NEC for protons and gold nuclei at small $x_B$, showing the onset of saturation effects. These illustrative kinematics ($\sqrt s=318$ GeV) lie beyond the reach of the EIC, whose maximum energy is $\sqrt s\approx140$ GeV, and correspond to a future higher-energy $e$-A collider. Because the NEC is an energy-weighted, inclusive observable, it does not require the identification of hadrons or jets in the forward region.

Saturation can also be probed with the TEEC near back-to-back kinematics, which correlates the transverse energy of a trigger particle or jet with that of hadrons in the opposite hemisphere as a function of their azimuthal separation $\phi$. As $\tau=(1+\cos\phi)/2\to 0$, the azimuthal decorrelation is generated by the transverse momentum of the partons in the target, and at small $x$ it is controlled by the dipole amplitude of the CGC. In $e$-A collisions at the EIC, the lepton-jet or lepton-hadron TEEC provides a clean probe of the nuclear gluon distribution, with a predicted nuclear modification shown in \Fig{fig:smallx_TEEC_eA_b}~\cite{Kang:2023oqj}. In $p$-A collisions, using a color-neutral trigger (a photon or a vector boson), which does not interact with the nucleus, avoids final-state interactions of the trigger and isolates the initial-state broadening and saturation effects. \Fig{fig:pA_TEEC_b} shows predictions for $p+{\rm Au}\to\gamma+h+X$ at RHIC kinematics~\cite{Kang:2024otf}, and a CGC calculation of the same photon-hadron process was presented in Ref.~\cite{Kang:2025vjk}. In both cases the nuclear modification is sizable, and since these measurements can be performed with existing STAR and sPHENIX data, they offer a near-term opportunity to test the saturation picture before the EIC.




A third proposal uses the one-point energy correlator in DIS at small $x$~\cite{Kang:2026hig}, illustrated in \Fig{fig:zb_OPEC_a}. A particular advantage of this observable is that, after the energy-weighted sum over hadrons, the momentum sum rule removes the dependence on fragmentation functions, so that in the CGC framework the only non-perturbative input is the dipole amplitude. \Fig{fig:zb_OPEC_b} shows the resulting predictions, illustrating the modification due to saturation.

Finally, \Fig{fig:odderon_a} and \Fig{fig:odderon_b} show a proposal to access the spin-dependent odderon~\cite{Mantysaari:2025mht}. In the small-$x$ limit, the Sivers-type quark NEC is generated by the spin-dependent odderon, a $C$-odd exchange, so that the single-spin asymmetry of the energy pattern provides a new way to probe it. Because of its $C$-odd nature, however, the effect cancels when summing over all hadrons, and is only visible when the detectors distinguish charges, e.g.\ through energy flow restricted to positively or negatively charged hadrons measured with tracks. This provides a particularly striking example of the utility of the generalized detectors of \Sec{charge-eec}. The charge weighting can also be built directly into the observable. In Ref.~\cite{Cao:2026qtu}, the spin-dependent odderon is accessed through the one-point charge correlator measured with a transversely polarized target in DIS. Because weighting by charge flips sign under charge conjugation, the $C$-even pomeron contribution vanishes identically in the small-$x$ eikonal limit, so that the transverse single-spin asymmetry of the charge correlator, normalized to the unpolarized one-point energy correlator of charged hadrons, directly measures how large the spin-dependent odderon is relative to the pomeron. Since the spin-dependent odderon is at present essentially unconstrained, model estimates for EIC kinematics, which give asymmetries at the level of $10^{-3}$ or below, are illustrative, and a measurement would provide a first quantitative constraint. A related connection between the Sivers asymmetry in back-to-back TEECs and the odderon was discussed in Ref.~\cite{Bhattacharya:2025bqa}.




\FloatBarrier
\section{Energy Correlators for Heavy-Flavor Hadrons}\label{eec-charm}

\begin{figure}[tp]
\centering
\begin{subfigure}[b]{0.30\textwidth}
    \panel{5.0cm}{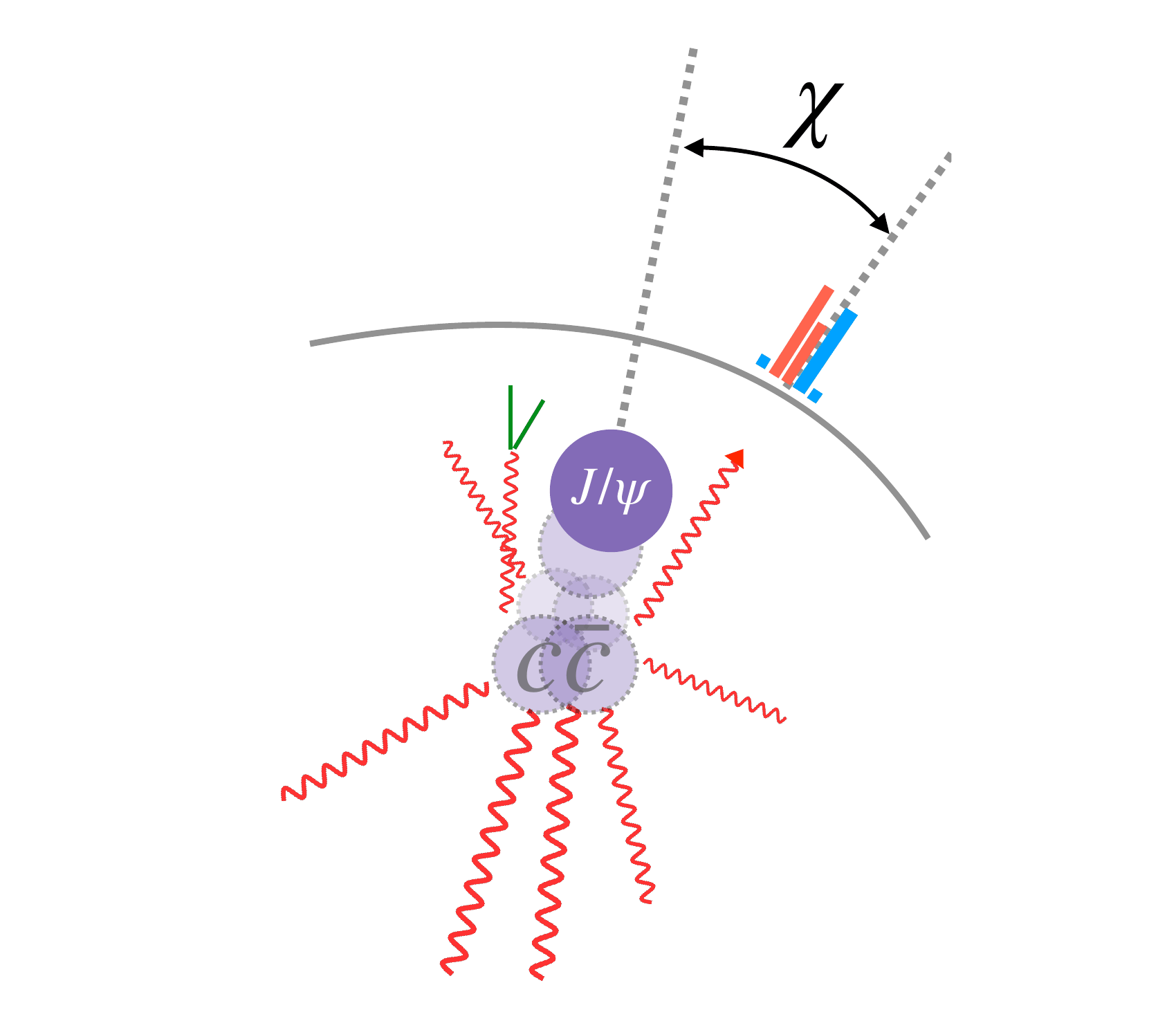}
    \caption{}\label{fig:jpsi_measure_a}
\end{subfigure}\hfill
\begin{subfigure}[b]{0.66\textwidth}
    \panel{5.0cm}{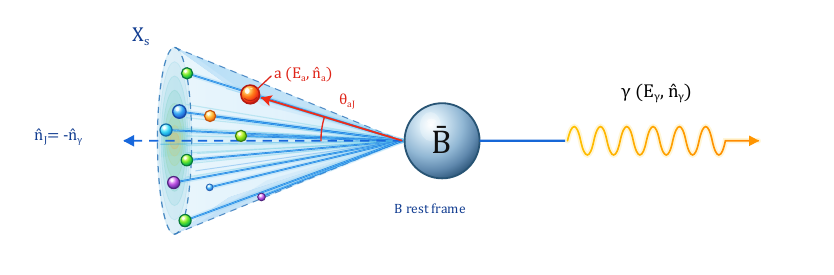}
    \caption{}\label{fig:B_decay}
\end{subfigure}
\caption{Proposals for energy correlators involving heavy-flavor hadrons. (a) The quarkonium energy correlator measures the energy flow at an angle $\chi$ from an identified quarkonium, and is sensitive to the quantum numbers of the heavy-quark pair from which it was formed. (b) The photon-tagged energy correlator in the radiative decay $\bar B\to X_s\gamma$, in the rest frame of the $B$ meson. The photon fixes the direction of the recoiling hadronic system $X_s$, $\hat n_J=-\hat n_\gamma$, and each hadron $a$ contributes with its energy fraction $E_a/E_X$ at its angle $\theta_a$ relative to this axis. Figures from \cite{Chen:2024nfl} and \cite{Zhao:2026wuo}.}
\label{fig:hf_proposals}
\end{figure}

\begin{figure}[tp]
\centering
\begin{subfigure}[b]{0.85\textwidth}
    \panel{9.6cm}{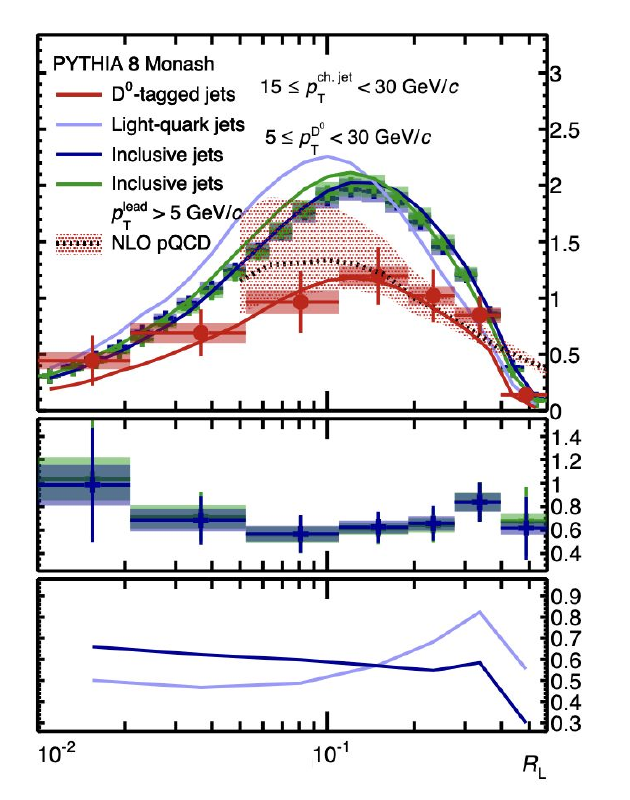}
    \caption{}
    \label{fig:deadcone_b}
\end{subfigure}\\[6pt]
\begin{subfigure}[b]{0.55\textwidth}
    \panel{5.4cm}{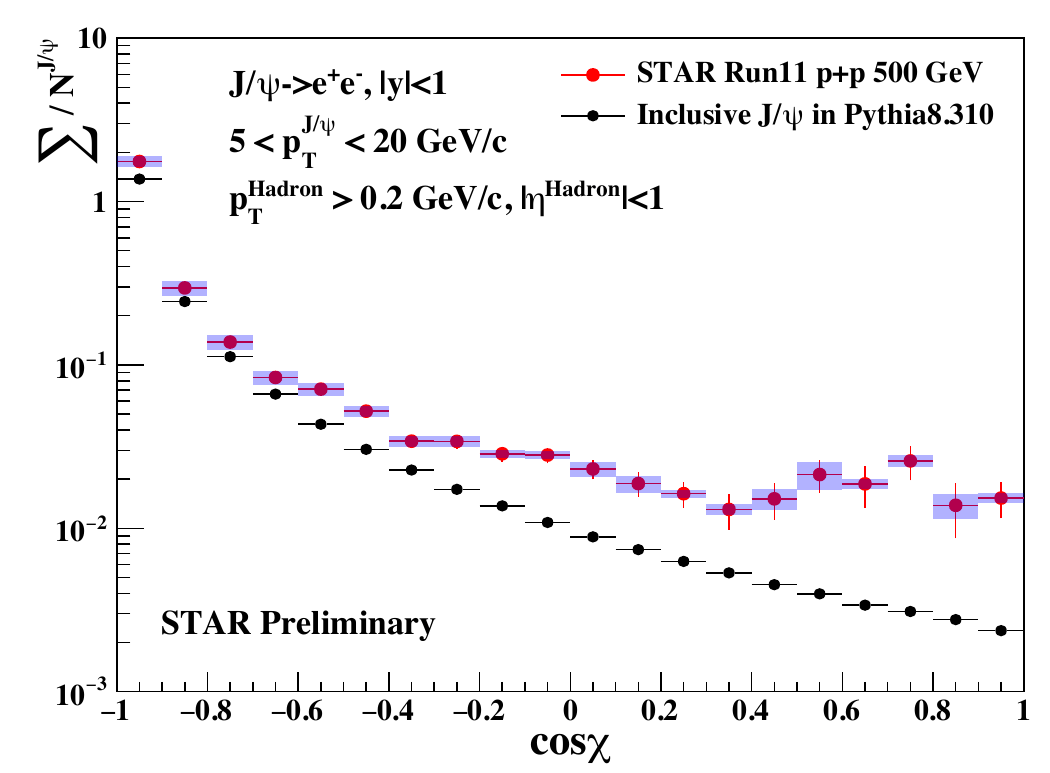}
    \caption{}\label{fig:jpsi_measure_b}
\end{subfigure}
\caption{Measurements of energy correlators for heavy-flavor hadrons. (a) The EEC in $D^0$-tagged jets measured by ALICE in $pp$ collisions at $\sqrt{s}=13$ TeV, compared with inclusive jets and with \textsc{Pythia} predictions for inclusive and light-quark jets, together with their ratios. The suppression at small angles reflects the dead cone of the charm quark. (b) The STAR preliminary measurement of the $J/\psi$ energy correlator. The preliminary data deviate substantially from parton-shower simulations, suggesting that current models may not capture how charmonium forms. Figures from \cite{ALICE:2025igw} and \cite{talk_Shen}.}
\label{fig:hf_measurements}
\end{figure}

Heavy quarks provide several distinct opportunities for energy correlators. In this section we discuss, in turn, the imprint of the heavy-quark mass on the energy flow in jets, the hadronization of heavy quarks, the production of quarkonia, and the decays of $B$ mesons. Two of the proposals are illustrated schematically in \Fig{fig:hf_proposals}, and the measurements discussed are shown in \Fig{fig:hf_measurements}.

Heavy quarks, whose masses $m_{c,b}$ are larger than $\Lambda_{\rm QCD}$, provide a second physical scale in the fragmentation of a jet, and energy correlators allow this scale to be imaged directly. It is well known that radiation from a heavy quark is suppressed at angles smaller than $\theta_m\sim m_Q/E$, the dead cone~\cite{Dokshitzer:1991fd}. From the perspective of the light-ray OPE this has a simple interpretation: since the light-ray OPE is an infrared expansion, the quark mass, much like confinement, enters as an infrared scale that cuts off the scaling behavior of the correlator. Ref.~\cite{Craft:2022kdo} extended the collinear factorization of the two-point correlator to incorporate the quark mass. The correlator in heavy-quark jets follows the massless scaling at angles larger than $\theta_m$, and turns over at the angle set by the quark mass, before the transition to free hadrons. For $b$ quarks, whose mass is well above $\Lambda_{\rm QCD}$, this turnover occurs in a regime that is under perturbative control, and $b$-quark jets therefore provide a clean example of a transition in the energy correlator that can be computed from first principles. For charm quarks, the dead-cone transverse scale $m_c\approx1.3$-$1.5$ GeV is comparable to the transverse momentum of a few GeV at which the confinement transition occurs, so that the two effects overlap.

The first measurement of energy correlators in heavy-flavor jets was performed by the ALICE collaboration, using jets containing a $D^0$ meson in $pp$ collisions at $\sqrt{s}=13$ TeV~\cite{ALICE:2025igw}, and is shown in \Fig{fig:deadcone_b}. As compared with inclusive jets, the correlator in charm-tagged jets is suppressed at small angles, and its peak is shifted to somewhat larger angles, as expected from the dead cone. Since the jets in this measurement have relatively low transverse momenta, the dead-cone angle and the confinement transition are not yet well separated; measurements at higher jet energies, and in $b$-tagged jets, for example at LHCb or at the high-luminosity LHC, would allow the perturbative turnover predicted in Ref.~\cite{Craft:2022kdo} to be resolved. These measurements also provide the vacuum baseline for heavy-flavor jets in heavy-ion collisions, where radiation induced by the medium can populate the dead cone, as discussed in \Sec{energy-correlators-heavy-ion}.

Energy correlators can also be used to study how heavy quarks hadronize. A prominent puzzle is the enhanced production of charm baryons relative to charm mesons in hadronic collisions, as compared with $e^+e^-$ annihilation, which points to hadronization mechanisms beyond independent fragmentation. Ref.~\cite{Vertesi:2026wld} proposed to address this with a hadron-anchored energy correlator, a jet-restricted version of the semi-inclusive and fragmenting energy correlators of \Sec{siec-confinement}, in which the energy flow of the jet is measured as a function of angle from an identified charm hadron rather than from the jet axis. In \textsc{Pythia} simulations of $D^0$- and $\Lambda_c^+$-tagged jets, the energy flow around the $\Lambda_c^+$ is locally suppressed relative to that around the $D^0$, followed by a sharp transition at an angle scaling as $1/p_T$ with little dependence on the tune, while the conventional radial profile relative to the jet axis responds quite differently to the modeling of color reconnection. Since such a measurement appears feasible with existing ALICE data, and an analogous study in the beauty sector would distinguish a heavy-quark-mass origin of the transition from a local origin at the baryon-formation vertex, this offers a promising new window on heavy-flavor hadronization. Complementary information is provided by the heavy-flavor flux correlators of \Sec{charge-eec}, which follow the flow of heavy flavor itself and are protected from hadronization effects up to power corrections in $\Lambda_{\rm QCD}/m_Q$.

Beyond open heavy flavor, heavy quarks also form bound states and weakly decaying hadrons, to which we now turn. Heavy quarkonia, bound states of a charm or bottom quark and its antiquark, were instrumental in establishing QCD \cite{Appelquist:1974zd}. Since the heavy quarks move slowly inside the bound state, quarkonia can be described systematically with non-relativistic effective field theories, most notably non-relativistic QCD (NRQCD) \cite{Bodwin:1994jh,Beneke:1997av,Brambilla:1999xf,Kramer:2001hh}; see \cite{Brambilla:2004jw,Brambilla:2010cs} for reviews. In NRQCD, quarkonium production proceeds through heavy-quark pairs produced at short distances in various color and spin states, which then evolve into the observed bound state with probabilities given by long-distance matrix elements (LDMEs). In spite of this well-defined framework, the production of quarkonia is still not fully understood: different extractions of the LDMEs are in tension with each other, and no single set describes yields and polarization data across all processes.

Jet substructure opened a new window on this problem, since at high energies quarkonia are frequently produced inside jets, and the radiation surrounding them carries information on how they were formed. A number of substructure-based approaches have been proposed \cite{Baumgart:2014upa,Bain:2016clc,Bain:2017wvk,Kang:2017yde,Zhang:2024owr}, but the production mechanism remains an open question. Energy correlators offer a particularly direct approach. The quarkonium energy correlator \cite{Chen:2024nfl}, illustrated in \Fig{fig:jpsi_measure_a}, measures the energy flow around an identified quarkonium,
\begin{align}
\Sigma(\cos \chi) =\int d\sigma \sum_i \frac{E_i}{M} \delta (\cos \chi -\cos \theta_i)\,,
\end{align}
where $E_i$ and $\theta_i$ are the energy of particle $i$ and its angle with respect to the quarkonium of mass $M$. It is a special case of the semi-inclusive energy correlators of \Sec{siec-confinement}, with the identified hadron now a quarkonium. The key idea is that the different NRQCD production channels leave distinct imprints on the surrounding energy: a heavy-quark pair produced in a color-octet state must radiate soft gluons to become color neutral, while a color-singlet pair need not. The angular distribution of energy near the quarkonium therefore discriminates between production mechanisms, and it depends on the LDMEs of different quantum numbers in different angular regions. Ref.~\cite{Chen:2024nfl} showed that different LDME sets lead to clearly distinguishable predictions. More recently, Ref.~\cite{Ee:2026cml} presented a systematic analytic calculation of the QEC in $pp$ collisions at leading order, further clarifying how the angular dependence reflects the quantum numbers of the intermediate heavy-quark pair.

A first, preliminary measurement of the $J/\psi$ energy correlator has been presented by STAR \cite{talk_Shen} (see \Fig{fig:jpsi_measure_b}). It differs significantly from parton-shower simulations, suggesting that the energy flow around the $J/\psi$ may not be well described by current models of quarkonium formation. This makes the observable a valuable handle on how quarkonia are formed. 
A first, preliminary measurement of the $J/\psi$ energy correlator has been presented by STAR \cite{talk_Shen} (see \Fig{fig:jpsi_measure_b}). It differs significantly from parton-shower simulations, suggesting that the energy flow around the $J/\psi$ may not be well described by current models of quarkonium formation. This makes the observable a valuable handle on how quarkonia are formed. ALICE has also presented a preliminary measurement of the inclusive $J/\psi$ energy correlator in $pp$ collisions at $\sqrt{s}=13.6$ TeV \cite{talk_Lin_ALICE_ICHEP2026}. Measurements at higher transverse momenta at the LHC, for other charmonium states, and for bottomonium would provide a much more complete picture, and, combined with calculations of the energy correlator in NRQCD, could help to resolve the long-standing puzzles in quarkonium production. It will also be interesting to study the same observable in nuclear collisions, where the modification of the energy flow around quarkonia would provide information on their formation and dissociation in the nuclear medium.

Energy correlators can also be used to study the decays of heavy-flavor hadrons, where they resolve the angular structure of the hadronic final state. An interesting example is the radiative decay $\bar B\to X_s\gamma$, a flavor-changing neutral-current process that is an important probe of physics beyond the Standard Model. In the endpoint region, where the photon carries nearly half of the $B$-meson mass, the recoiling strange hadronic system $X_s$ has a large energy but a small invariant mass, and forms a narrow jet. In this region the photon spectrum is described by a factorization theorem involving a hard function, a jet function, and the $B$-meson shape function, which describes how the light-cone momentum of the $b$ quark is distributed inside the $B$ meson. The shape function is a non-perturbative object closely analogous to a parton distribution function, and its determination is an important source of uncertainty in the extraction of Standard Model parameters from inclusive $B$ decays. The photon spectrum, however, provides no information on how the energy of $X_s$ is distributed in angle. Ref.~\cite{Zhao:2026wuo} defined a one-point energy correlator for this decay that uses the photon as a tag, illustrated in \Fig{fig:B_decay}: the photon fixes the recoil axis in every event, and the energy flow of all hadrons in $X_s$ is measured as a function of angle relative to this axis, without the need for a jet algorithm. At leading power, the observable factorizes into the same hard function and $B$-meson shape function as the photon spectrum, and a new angle-dependent quark jet function. Remarkably, no new non-perturbative function is introduced, and the jet function was computed at one loop. The angular distribution therefore provides a closure test of endpoint factorization once the shape function is constrained from the photon spectrum, and is sensitive to power corrections and to resolved-photon contributions, in which the photon is not emitted directly from the weak vertex. The angular information may also help to separate signal from background. Such measurements are well suited to Belle~II, and illustrate how the energy correlator approach can be applied to precision flavor physics as well as to the structure of heavy hadrons.


\FloatBarrier
\section{Energy Correlators for Neutron-Rich Matter}\label{eec-neutron}

So far we have discussed energy correlators in relativistic QCD at high energies. Remarkably, the same ideas can be applied at the opposite extreme of nuclear physics, to low-energy neutrons. How systems of pure neutrons behave has long been an open question in nuclear physics~\cite{Zeldovich:1960neut}. Beyond its intrinsic interest, it is directly relevant to neutron halo nuclei~\cite{Tanihata:1995yv}, to nuclei close to the neutron drip line~\cite{Nowacki:2021fjw}, and to the crusts of neutron stars~\cite{Chamel:2008ca}. Since multi-neutron systems cannot be put in a target, they are studied through nuclear reactions in which several neutrons (typically two to six) are produced in the final state, such as radiative capture of $\pi^-$ on tritium ($\pi^-+{}^3{\rm H}\to\gamma+3n$)~\cite{Miller:1980pn}, double charge exchange of $\pi^-$ on $^4$He ($\pi^-+{}^4{\rm He}\to\pi^++4n$)~\cite{Ungar:1984ty}, or knockout of the $\alpha$ core of $^8$He ($p+{}^8{\rm He}\to p+{}^4{\rm He}+4n$)~\cite{Duer:2022ehf}. A particularly intriguing question is whether multi-neutron resonances exist. The experimental situation for the tetraneutron is especially interesting: a candidate resonant state was reported in Ref.~\cite{Kisamori:2016jie}, and a correlated free four-neutron system was observed near threshold in Ref.~\cite{Duer:2022ehf}; see Ref.~\cite{Faestermann:2025our} for a recent review. Theoretically, the existence of a tetraneutron resonance remains controversial, with ab initio calculations reaching different conclusions~\cite{Pieper:2003dc,Shirokov:2016ywq,Gandolfi:2016bth}. Interpreting such low-energy enhancements requires understanding what the final-state neutrons would look like in the absence of a genuine resonance, and it is here that the conformal symmetry of neutrons near unitarity becomes useful. Modern neutron detector arrays, such as SAMURAI at RIBF~\cite{Kobayashi:2013tha} and NeuLAND at FAIR~\cite{R3B:2021lzy}, are able to register several outgoing neutrons, and therefore to measure not only production rates but also the angular and energy distributions of multi-neutron final states.

The neutron-neutron scattering length, $a_{nn}\approx -19$ fm, is much larger than the range of the nuclear force, $r_0\sim 1$-$3$ fm. For momenta in the window $1/|a_{nn}|\ll p\ll 1/r_0$, systems of a few neutrons are therefore close to the unitarity limit, in which the scattering length is infinite and the only remaining scale is the momentum itself. In this limit the dynamics is invariant under the non-relativistic conformal (Schr\"odinger) group, and is described by a non-relativistic conformal field theory (NRCFT)~\cite{Mehen:1999nd,Nishida:2007pj}. The same NRCFT describes the unitary Fermi gas realized with ultracold atoms, and is relevant for dilute neutron matter in the crusts of neutron stars.

\begin{figure}[tp]
\centering
\begin{subfigure}[b]{0.36\textwidth}
    \panel{4.4cm}{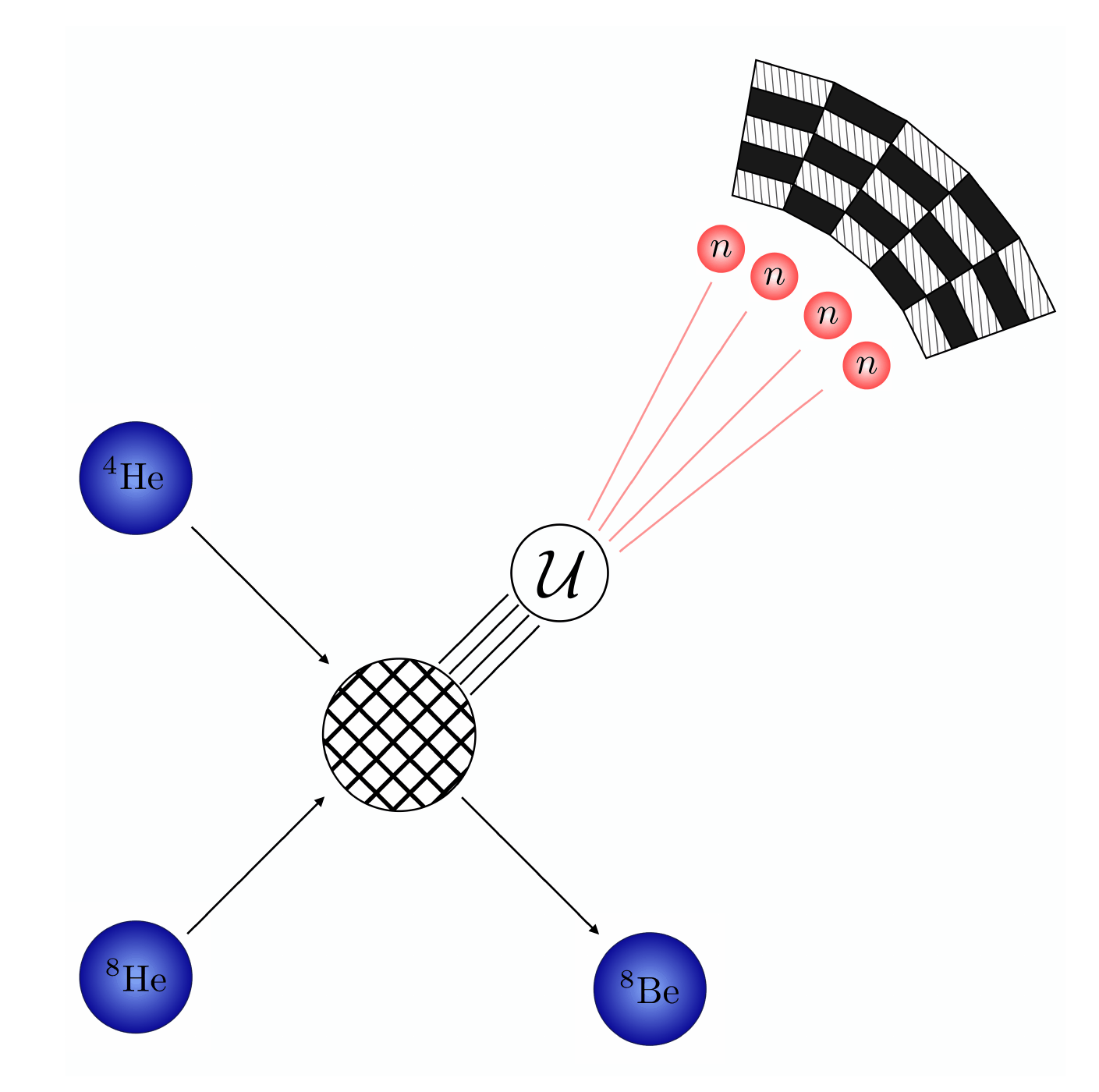}
    \caption{}
    \label{fig:nrcft_a}
\end{subfigure}\qquad
\begin{subfigure}[b]{0.46\textwidth}
    \panel{4.4cm}{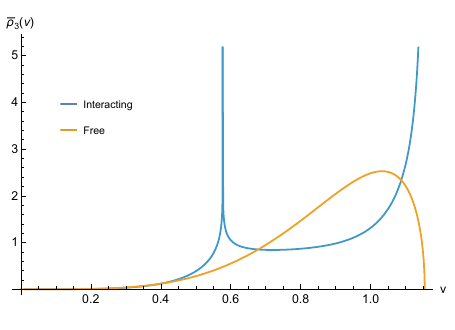}
    \caption{}
    \label{fig:nrcft_rho}
\end{subfigure}
\caption{(a) In analogy with jets at the LHC, nuclear reactions can produce ``jets'' of slow neutrons through an intermediate ``unnucleus'' $\mathcal{U}$, a state with fixed quantum numbers in the NRCFT describing neutrons near unitarity. (b) The velocity distribution $\bar\rho_3(v)$ of the energy flux for three fermions produced by the leading $l=1$ operator, for fermions at unitarity (blue) and free fermions (orange), with $\omega=1$. The sharp features in the interacting case arise from configurations in which two fermions move together as a resonantly interacting pair. Panel (a) from Ref.~\cite{Chang:2026pok}, panel (b) from Ref.~\cite{Chang:2026wrl}.}
\label{fig:nrcft}
\end{figure}

Hammer and Son pointed out that this conformal symmetry has direct consequences for nuclear reactions that produce several low-energy neutrons~\cite{Hammer:2021zxb}. If the neutrons are produced at a short distance, compared with $|a_{nn}|$, by a reaction involving a much larger momentum transfer, the multi-neutron final state behaves as an ``unnucleus'' (\Fig{fig:nrcft_a}): it is created by a local operator of the NRCFT, and its production rate near threshold grows with the relative energy $E$ of the neutrons as $E^{\Delta_N-5/2}$, where $\Delta_N$ denotes the scaling dimension of the lowest-lying $N$-neutron operator. This generalizes Wigner's threshold law~\cite{Wigner:1948zz} to unitary fermions, and is a non-relativistic analogue of ``unparticle'' physics~\cite{Georgi:2007ek}. Corrections from the finite scattering length, and the interpolation between the unitary and free-fermion limits, have also been studied~\cite{Chowdhury:2023oas,Beane:2025tum,Backert:2026yjx,Higgins:2025dnz}. This closely parallels the situation discussed throughout this review, in which a local source creates a state whose asymptotic distribution of energy is measured by detectors at infinity.

This analogy has recently been made precise~\cite{Chang:2026wrl,Chang:2026pok}. In a non-relativistic theory, particles do not all travel at the speed of light, and the asymptotic flux is distributed in both angle and velocity. The natural detector is therefore the energy flux in direction $\hat n$, differential in velocity $v$~\cite{Chang:2026pok},
\begin{equation}
\label{eq:nrcft_detector}
\mathcal{E}_v(\hat n)=\frac{m v}{2}\lim_{r\to\infty} r^3\, n\!\left(\frac{r}{v},r\hat n\right)=\frac{m}{2}\lim_{r\to\infty} r^3\,\hat n\cdot\vec j\!\left(\frac{r}{v},r\hat n\right)\,,\qquad
\mathcal{E}(\hat n)=\int_0^\infty dv\, \mathcal{E}_v(\hat n)\,,
\end{equation}
where $n$ and $\vec j$ are the particle-number density and current, and $m$ is the particle mass. The first form has a simple interpretation as a time-of-flight measurement: the particles that reach a detector at distance $r$ in the direction $\hat n$ at time $r/v$ are those with velocity $v\hat n$, and $\mathcal{E}_v(\hat n)$ counts them weighted by their kinetic energy. Like the relativistic energy flow operator, Eq.~\eqref{eq:nrcft_detector} is defined in terms of local operators of the theory, and therefore makes sense in strongly interacting systems such as neutrons at unitarity, where a particle-by-particle definition of the energy is not available.

Remarkably, although $\mathcal{E}_v(\hat n)$ is local in velocity space rather than a light-ray operator, it satisfies the same properties as relativistic detectors~\cite{Chang:2026pok}: it commutes with the Hamiltonian, momentum and particle number; it annihilates the vacuum; detectors in different directions or at different velocities commute; they admit an OPE as two detectors approach each other in velocity space; and they are positive, $\mathcal{E}_v(\hat n)\succeq 0$. Integrating over angle and velocity gives the conserved charges,
\begin{equation}
\label{eq:nrcft_ward}
\int d\Omega\!\int dv\,\mathcal{E}_v(\hat n)=H\,,\qquad
\int d\Omega\!\int dv\,\frac{2\hat n}{v}\,\mathcal{E}_v(\hat n)=\vec P\,,\qquad
\int d\Omega\!\int dv\,\frac{2}{m v^2}\,\mathcal{E}_v(\hat n)=N\,,
\end{equation}
the non-relativistic analogues of the energy and momentum sum rules of relativistic energy correlators. Schr\"odinger symmetry strongly constrains the correlators of these detectors in states created by a local operator $\mathcal{O}$ with scaling dimension $\Delta_{\mathcal{O}}$: Galilean invariance fixes the dependence on the total momentum, and scale invariance fixes the dependence on the total energy $\omega$ up to a function of the dimensionless ratio $v/\sqrt{\omega}$ (in units $m=\hbar=1$).

The one-point function in a state of angular momentum $l=1$ provides a particularly nice illustration, since it is the direct analogue of the one-point correlator discussed in \Sec{ec}. For three fermions at unitarity produced in a state with angular momentum $l=1$ and polarization $\hat\epsilon$, rotational invariance implies~\cite{Chang:2026wrl,Chang:2026pok}
\begin{equation}
\label{eq:nrcft_onepoint}
\langle\mathcal{E}_v(\hat n)\rangle=\frac{\sqrt\omega}{4\pi}\,\bar\rho_3\!\left(\frac{v}{\sqrt\omega}\right)\left[1+\alpha_2\!\left(\frac{v}{\sqrt\omega}\right)\left(\cos^2\theta-\frac13\right)\right]\,,\qquad \cos\theta=\hat\epsilon\cdot\hat n\,,
\end{equation}
where $\bar\rho_3$ is the velocity distribution and $\alpha_2$ its angular anisotropy. Positivity of $\mathcal{E}_v$ then implies the bound $-3/2\leq\alpha_2(v)\leq 3$ for every velocity, a velocity-resolved, non-relativistic version of the Hofman-Maldacena bound of Eq.~\eqref{eq:opec_vector_current}. The functions $\bar\rho_3$ and $\alpha_2$ can be computed from the exact three-body wave function at unitarity, and the velocity distribution $\bar\rho_3$ is shown in \Fig{fig:nrcft_rho}. Compared with free fermions, the velocity distribution exhibits sharp features at $v=\sqrt{\omega/3}$ and $v=\sqrt{4\omega/3}$. These correspond to configurations in which two of the fermions move together as a resonantly interacting pair, recoiling against the third: the non-relativistic analogue of the formation of jets. Integrating over velocity, one finds $\langle\mathcal{E}(\hat n)\rangle\propto 1+a_2(\cos^2\theta-1/3)$ with $a_2\approx 2.51$, compared with $a_2=15/8$ for free fermions, so that the interactions at unitarity push the angular distribution close to the upper bound. For real neutrons, the finite scattering length smooths these singularities, and the approach to the unitarity limit can be studied as a function of the total energy~\cite{Chang:2026pok}.

These predictions for multi-neutron final states can be tested with modern neutron detector arrays at radioactive beam facilities such as FRIB, RIBF, and FAIR (with the R$^3$B setup~\cite{R3B:2021lzy}), where reactions with neutron-rich nuclei produce several neutrons at low relative energy. The same detectors can also be realized in cold-atom experiments, where fermions at unitarity are routinely studied. We find it striking that the same operator language describes the flow of energy in TeV-scale jets and in few-neutron systems with relative energies of order an MeV, and we hope that it will lead to further interaction between these communities.

\section{Energy Correlators and Physics Beyond the Standard Model}\label{eec-new-physics}

Although this review is centered on nuclear physics applications of energy correlators, an improved understanding of nuclear physics also enables new ways to search for physics beyond the Standard Model (BSM). The logic is simple. Many BSM signals are small distortions of distributions dominated by QCD, and the reach of a search is often limited not by statistics but by how well the QCD ``background'' is understood. The tools developed for nuclear physics are precisely those needed to control it: an understanding of hadron structure and spin, which allows one to design observables in which specific BSM operators interfere with the Standard Model at leading power; and a precise understanding of the scaling and hadronization of energy correlators in jets, which allows one to look for small deviations from QCD predictions in a controlled way. Conversely, the nuclear physics program provides the data (from HERA, RHIC and the EIC) and the non-perturbative inputs (such as TMD distributions) that such searches require. Here we highlight two examples, one at the future EIC and one at the LHC, which illustrate these two directions.

\begin{figure}[tp]
\centering
\begin{subfigure}[b]{0.47\textwidth}
    \panel{4.4cm}{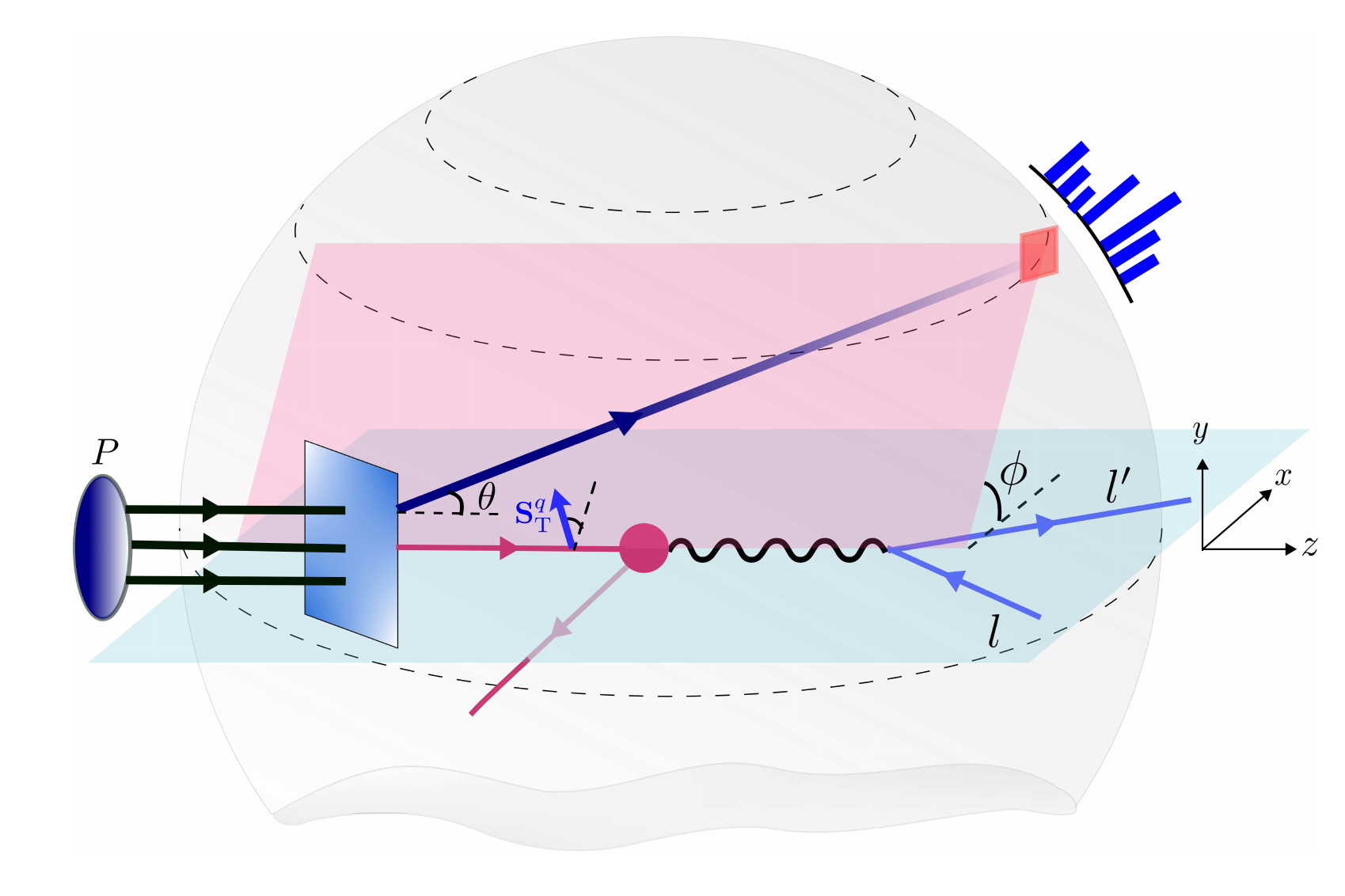}
    \caption{}
    \label{fig:nec_dipole_a}
\end{subfigure}\hfill
\begin{subfigure}[b]{0.47\textwidth}
    \panel{4.4cm}{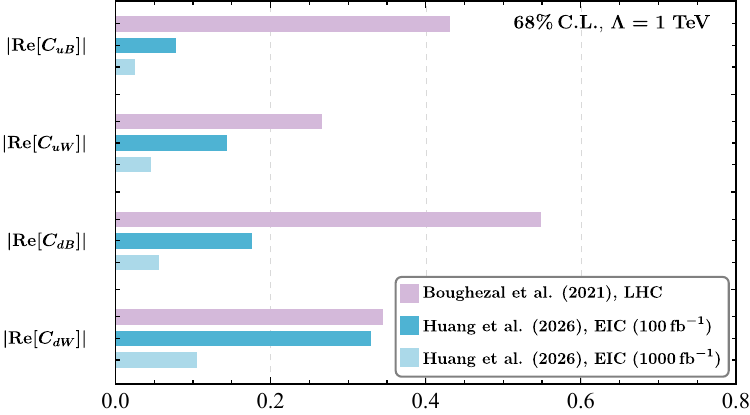}
    \caption{}
    \label{fig:nec_dipole_b}
\end{subfigure}
\caption{Searches for new physics with the nucleon energy correlator at the EIC. (a) The NEC as a probe of new physics, and (b) a comparison between the NEC single-operator constraints at the EIC and those reported in Ref.~\cite{Boughezal:2021tih} based on Drell-Yan measurements at the LHC. Figures from \cite{Huang:2025ljp}.}
    \label{fig:bsm}
\end{figure}

Our first example uses the NEC to probe chirality-flipping interactions in $ep$ collisions~\cite{Huang:2025ljp}, as illustrated in \Fig{fig:nec_dipole_a}. In the Standard Model Effective Field Theory (SMEFT), new physics at a scale $\Lambda$ can generate electroweak dipole couplings of the light quarks,
\begin{eqnarray}
\label{eq:dipole_operator_neec}
{\cal L}_{\rm dipole}
=
\frac{1}{\Lambda^2}
\left[
C_{uB}\,\bar Q\sigma^{\mu\nu}u_R\,\widetilde H\,B_{\mu\nu}
+
C_{uW}\,\bar Q\sigma^{\mu\nu}\tau^I u_R\,\widetilde H\,W^I_{\mu\nu}
+
C_{dB}\,\bar Q\sigma^{\mu\nu}d_R\,H\,B_{\mu\nu}
+
C_{dW}\,\bar Q\sigma^{\mu\nu}\tau^I d_R\,H\,W^I_{\mu\nu}
\right]
+{\rm h.c.}\, .
\end{eqnarray}
These operators flip the chirality of the quark, while Standard Model gauge interactions preserve it. In ordinary unpolarized inclusive DIS, the interference between the two is therefore suppressed by the light-quark mass, and the leading sensitivity is quadratic in $1/\Lambda^2$. To obtain linear sensitivity one needs a second chiral-odd object, exactly as for transversity in \Sec{sec:transversity}. A chiral-odd NEC provides it by using the azimuthal direction of the target-side energy flow as a transverse-spin analyzer, restoring the leading interference term for new-physics dipole operators without requiring a polarized nucleon beam or identified final-state hadrons. The relevant chiral-odd quark NEC, of Boer-Mulders type, has the form
\begin{eqnarray}
\label{eq:transversity_nec}
\epsilon_{\perp}^{ij}n_{T,j}\,
h^{\perp{\cal E}}_{1,q}(x,\theta) =
\int \frac{dy^-}{4\pi} e^{-ixP^+y^-}
\langle P|
\bar\psi(y^-)\,
W^\dagger(y^-)
[i\sigma^{i+}\gamma_5]\,
\frac{{\cal E}(\Omega)}{P^+/2}\,
W(0)\psi(0)
|P\rangle
 \,,
\end{eqnarray}
so that the dipole-SM interference generates \(\cos\phi\) and \(\sin\phi\) calorimetric asymmetries,
\begin{eqnarray}
\label{eq:dipole_nec_asymmetry}
A_{\cal E}^{\sin\phi}\,,A_{\cal E}^{\cos\phi}
\sim
\frac{h^{\perp{\cal E}}_{1,q}(x,\theta)}
     {f^{\cal E}_{q}(x,\theta)}
\,
\frac{Q\,v}{\Lambda^2}
\,
{\rm Re/Im}\,C_{q\gamma,qZ}.
\end{eqnarray}
Here $v$ is the Higgs vacuum expectation value and \(C_{q\gamma,qZ}\) denote the photon and \(Z\)-dipole combinations after electroweak symmetry breaking. The size of the dipole-SM interference can be estimated using the relation between the NEC and the Boer-Mulders TMD transverse-momentum moment (TMM)~\cite{Liu:2024kqt}, with existing TMD extractions as non-perturbative
input~\cite{Barone:2009hw,Christova:2020ahe,Zhang:2008ez}. The resulting calorimetric azimuthal asymmetries require neither a polarized proton beam nor identified final-state hadrons. This makes the observable experimentally simpler than proposals based on single transverse-spin asymmetries or dihadrons, and applicable not only at the EIC but in principle also to existing HERA data, although the limited acceptance of the HERA detectors in the target fragmentation region would restrict such an analysis. The projected EIC reach is competitive with, and in several comparisons stronger than, existing LHC Drell-Yan bounds~\cite{Boughezal:2021tih}, see \Fig{fig:nec_dipole_b}, and proposed EIC dihadron probes~\cite{Wen:2024cfu}, while retaining separate sensitivity to the real and imaginary parts of the light-quark dipole couplings.


Energy correlators can also be used to search for new physics within jets at the LHC. Rather than tagging jets one by one, Ref.~\cite{Ricci:2026fkj} proposed statistical searches, in the spirit of searches for new physics in the CMB, that exploit the simple scaling laws of energy correlators in the collinear limit: a boosted hadronically decaying light $Z'$ boson would produce a small bump on top of this scaling, at an angle set by its mass and transverse momentum, whose shape can be computed accurately~\cite{Holguin:2026vld,Gao:2026xuq}. The resulting bounds are competitive with state-of-the-art jet substructure searches~\cite{Larkoski:2017jix}.

These examples suggest that precision measurements of energy correlators can be repurposed to search for new physics, taking advantage of both the quality of the measurements and the increasing precision of QCD calculations. There are a number of other interesting proposals to search for BSM physics by taking advantage of an understanding of nuclear physics effects closely related to those in this review. In particular, Ref.~\cite{Michel:2025afc} proposed to constrain light-quark Yukawa couplings using azimuthal modulations of fragmenting hadrons, while Ref.~\cite{Cao:2025wfg} proposed to constrain them using dihadron fragmentation functions. We hope that these examples will generate more interaction between the nuclear physics and BSM communities.




\section{Conclusions and Outlook}\label{eec-conc}

Energy correlators have emerged as a powerful approach to a wide range of questions in nuclear physics. Experimentally, their main virtue is that they separate physics at different scales in a clean and controlled way: the angle between detectors acts as a dial that selects the momentum scale being probed, from the perturbative regime to confinement and, in nuclear collisions, to the scales at which the nuclear medium resolves a jet. Theoretically, their definition in terms of the stress tensor makes available a variety of new techniques, from the light-ray OPE to effective field theory factorization, and ultimately opens the door to non-perturbative calculations. Driven in large part by interest from the nuclear physics community, energy correlators have been generalized well beyond their original definition, to detectors carrying charge, flavor, and spin information, to states containing initial hadrons and nuclei, and to a wide variety of colliders. They now enable precision studies of confinement, of hot and cold nuclear matter, of spin physics and hadron structure, of saturation, and of heavy-flavor hadrons, and the same ideas extend to settings as different as electroweak anomalies at the $Z$ pole and few-neutron systems near unitarity.

In this review we have attempted to collect the many recent measurements of energy correlators in different collision systems, from $e^+e^-$ and $pp$ to $p$-A, A-A, and $ep$. Many of these measurements appeared in 2025 and 2026, and we hope that collecting them in one place will motivate the theoretical community to understand them. We have also tried to gather the many theoretical proposals for energy correlator measurements with specific nuclear physics targets, particularly in DIS and spin physics, which have not yet been measured. In the process we have tried to bridge the language of formal theory, in which much of the recent progress on energy correlators has been formulated, and the language of TMD and collinear factorization, familiar to much of the nuclear physics community.

Looking forward, we see several clear opportunities. At RHIC, the final data sets from STAR and sPHENIX, including polarized $pp$ and $p$-Au collisions, offer the chance to measure spin-dependent energy correlators and back-to-back correlators sensitive to saturation, building on the first STAR measurements of spin asymmetries. At the LHC, higher-statistics heavy-ion data, higher-point correlators, track functions, photon- and $Z$-tagged events, and the light-ion runs will make it possible to disentangle the different mechanisms responsible for the observed nuclear modification, to understand its surprising presence in $p$-Pb collisions, and to probe the initial stages of the collision and the structure of the colliding nuclei. Measurements in heavy-flavor jets at ALICE and LHCb can image the dead cone and the hadronization of heavy quarks. Archival $e^+e^-$ data from LEP, as well as data from Belle~II and BESIII, can provide precision tests of confinement, the Collins-Soper kernel, and the flow of the one-point correlator from hadronic to partonic energies. HERA data can already be used to measure energy correlators in DIS, as the first (preliminary) H1 measurement demonstrates. Ultra-peripheral heavy-ion collisions, discussed in \Sec{eec-smallx}, already provide photon-nucleus collisions at high energies. Measurements of energy correlators in photonuclear events would offer a first look at many of the observables proposed for $e$-A collisions at the EIC, including nuclear modifications of the energy flow and signatures of saturation, and would help to develop the experimental techniques needed at the EIC.

On the theoretical side, several challenges stand out: a first-principles description of the confinement transition in the collinear limit, calculations of multi-point correlators in nuclear media that go beyond models, and non-perturbative computations of detector correlators using lattice QCD and quantum simulation, building on the first steps described in \Sec{nonpert-eec}. The operator definition of energy correlators provides a common framework for all of these, and progress on them will be essential for extracting quantitative information from the growing body of data.

The measurements collected in Table~\ref{tab:measurements} illustrate how rapidly this field has developed: within only a few years, energy correlators have been measured by essentially every major collider experiment, in collision systems ranging from $e^+e^-$ annihilation to Pb-Pb collisions. Nevertheless, a comparison of Table~\ref{tab:measurements} with Table~\ref{tab:energy_correlators} makes clear that this is only the beginning. The existing measurements are dominated by the two-point correlator inside jets, and are concentrated in the areas of confinement and jet quenching. By contrast, most of the observables proposed to probe the structure of the nucleon and of nuclei have not yet been measured at all. This includes nucleon energy correlators in the target fragmentation region, the spin-dependent correlators sensitive to transversity and to the Sivers and Collins functions, with the notable exception of the first STAR measurements, the correlators sensitive to the helicity structure of the nucleon, the back-to-back and charge-sensitive correlators proposed as probes of gluon saturation and of the odderon, and correlators in $e$-A collisions. For many of these observables, the theoretical framework is by now well developed, but their experimental feasibility, including the required acceptance, tracking and particle identification, the reach in $x$ and $Q^2$, and the sensitivity to detector effects and backgrounds, has not yet been studied in detail. Such feasibility studies, carried out with realistic simulations of the planned detectors, are an important next step, and should play an active role in informing the design of the EIC detectors and its physics program, rather than being carried out only once the machine is running.

Most importantly, the forthcoming Electron-Ion Collider will provide an ideal environment for energy correlators. Its detectors, designed for excellent tracking and particle identification over a wide acceptance, together with its polarized electron and hadron beams and its range of nuclear targets, match the requirements of nearly every proposal described in this review: nucleon energy correlators spanning the target and current fragmentation regions, spin-dependent correlators sensitive to transversity and the Sivers and Collins functions, charge-sensitive correlators for the odderon, and correlators in $e$-A collisions that image the space-time structure of hadronization inside nuclei and the onset of saturation. We hope that the observables summarized here, and the physics motivations behind them, will help to shape the EIC physics program and motivate further phenomenological and experimental studies. We look forward to the wealth of new data from ongoing and future experiments, which will allow us to image the dynamics of QCD with increasing precision and clarity, and to the role that energy correlators will play in this endeavor.

\FloatBarrier
\addtocontents{toc}{\protect\setcounter{tocdepth}{0}}
\begin{ack}[Acknowledgments]
 We are grateful to numerous colleagues from the nuclear and particle physics communities who have significantly influenced the perspective presented here, have contributed to the experimental and theoretical understanding of energy correlators, and have shared material used in figures. In particular, we would like to thank Haotian Cao, Yingsheng Huang, Ding Yu Shao, Xuan-Bo Tong, Hao-Lin Wang, Lance Dixon, Kai Yan, Hao Chen, Yibei Li, Wouter Waalewijn, Jesse Thaler, David Simmons-Duffin, Kyle Lee, Bianka Mecaj, Iain Stewart, Wenqing Fan, Jack Holguin, Carlota Andres, Fabio Dominguez, Cyrille Marquet, Xiaoyuan Zhang, Tong-Zhi Yang, Gherardo Vita, Anjie Gao, Aditya Pathak, Xin-Nian Wang, Massimiliano Procura, Cyuan-Han Chang, Subham Dutta Chowdhury, Dam Thanh Son, Helen Caines, Ananya Rai, Andrew Tamis, Yen-Jie Lee, Yi Chen, Rithya Kunnawalkam Elayavalli, Barbara Jacak, George Sterman, Krishna Rajagopal, Max Jaarsma, Hai Tao Li, Joao Barata, Youqi Song, Ben Nachman, Meng Xiao, Anjali Nambrath, Weiyao Ke, Enrico Herrmann, Fanyi Zhao, Berndt Mueller, Raju Venugopalan, Zhiquan Sun, Christine Aidala, Pier Monni, Alfred Mueller, Ming-xing Luo, Feng Yuan, Werner Vogelsang, Duff Neill, Wenbiao Yan, Yuxiang Zhao, Zhen Xu, Ji-Chen Pan, Hao-Yu Liu, Yuxun Guo, Xiao Lin Li, Vladyslav Shtabovenko, Jun Gao, Zhongbo Kang, Jian-ping Ma, Yu Jia, Huajia Wang. We acknowledge the use of ChatGPT and Claude  for assistance with literature research and manuscript organization.
I.M. thanks the KITP Santa Barbara for hospitality while portions of this review were written. X.~L. is supported by the National
Natural Science Foundation of China under Grant No.~12547109 and Fundamental Research Funds for the Central Universities, Beijing Normal University. H.~X.~Z is supported by the National Natural Science Foundation of China under grant No.~12425505. I.~M. is supported by the Sloan Foundation, and the Simons Collaboration on Confinement and QCD Strings.
\end{ack}






\bibliographystyle{Harvard}

\bibliography{main_v2_2}

\end{document}